%% file: main.tex
\documentclass[11pt,a4paper,twoside]{book}

\newif\ifhighlights
\highlightsfalse

\newif\ifcovers
\coverstrue

\input{preamble}

\begin{document}
	\ifcovers
		\includepdf[pages=-,pagecommand={\thispagestyle{empty}}]{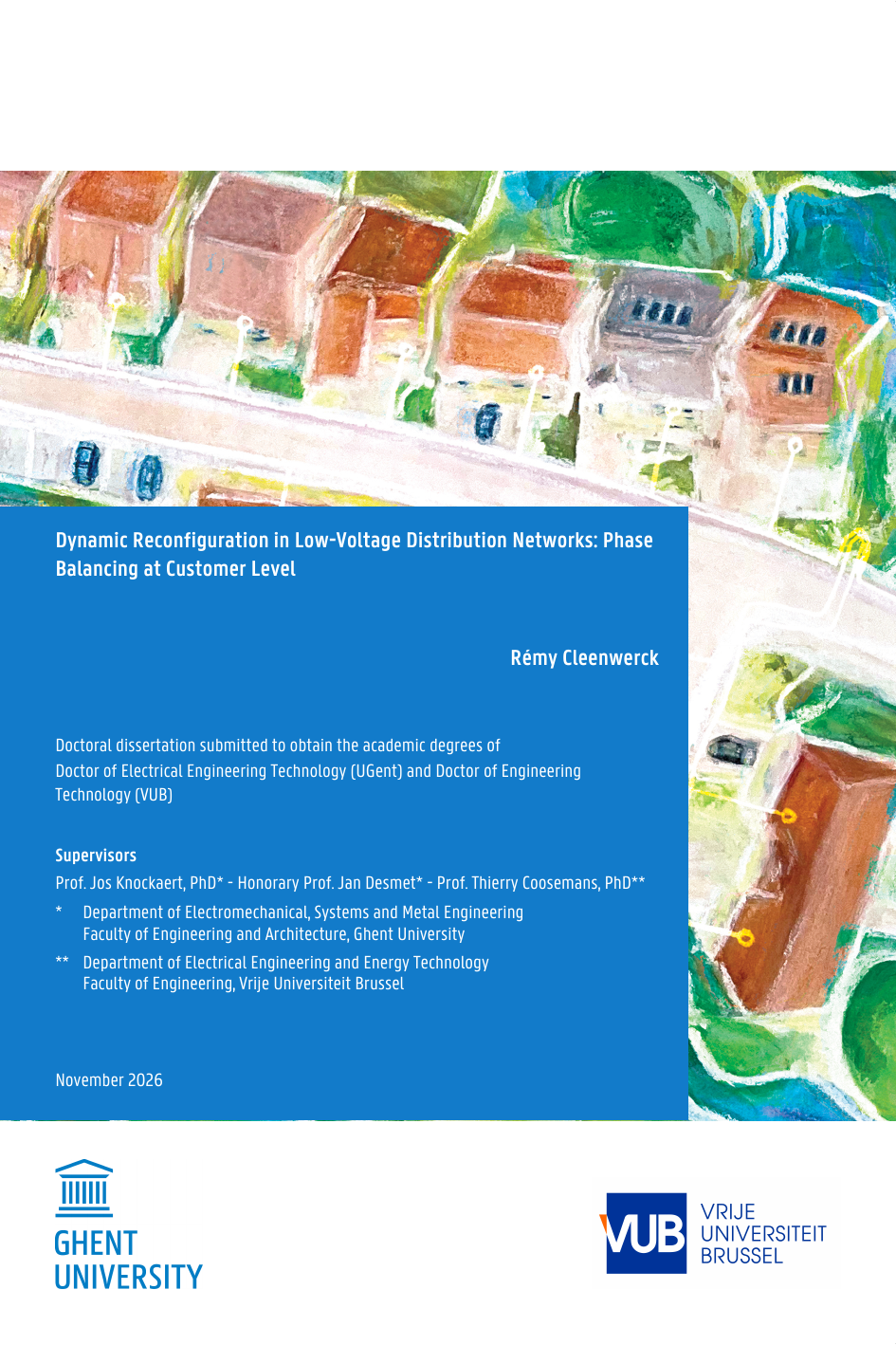}
		\thispagestyle{empty}\null\newpage
	\fi
	\thispagestyle{empty}\null\newpage
	\thispagestyle{empty}\null\newpage
	\includepdf[pages=-,pagecommand={\thispagestyle{empty}},fitpaper=true]{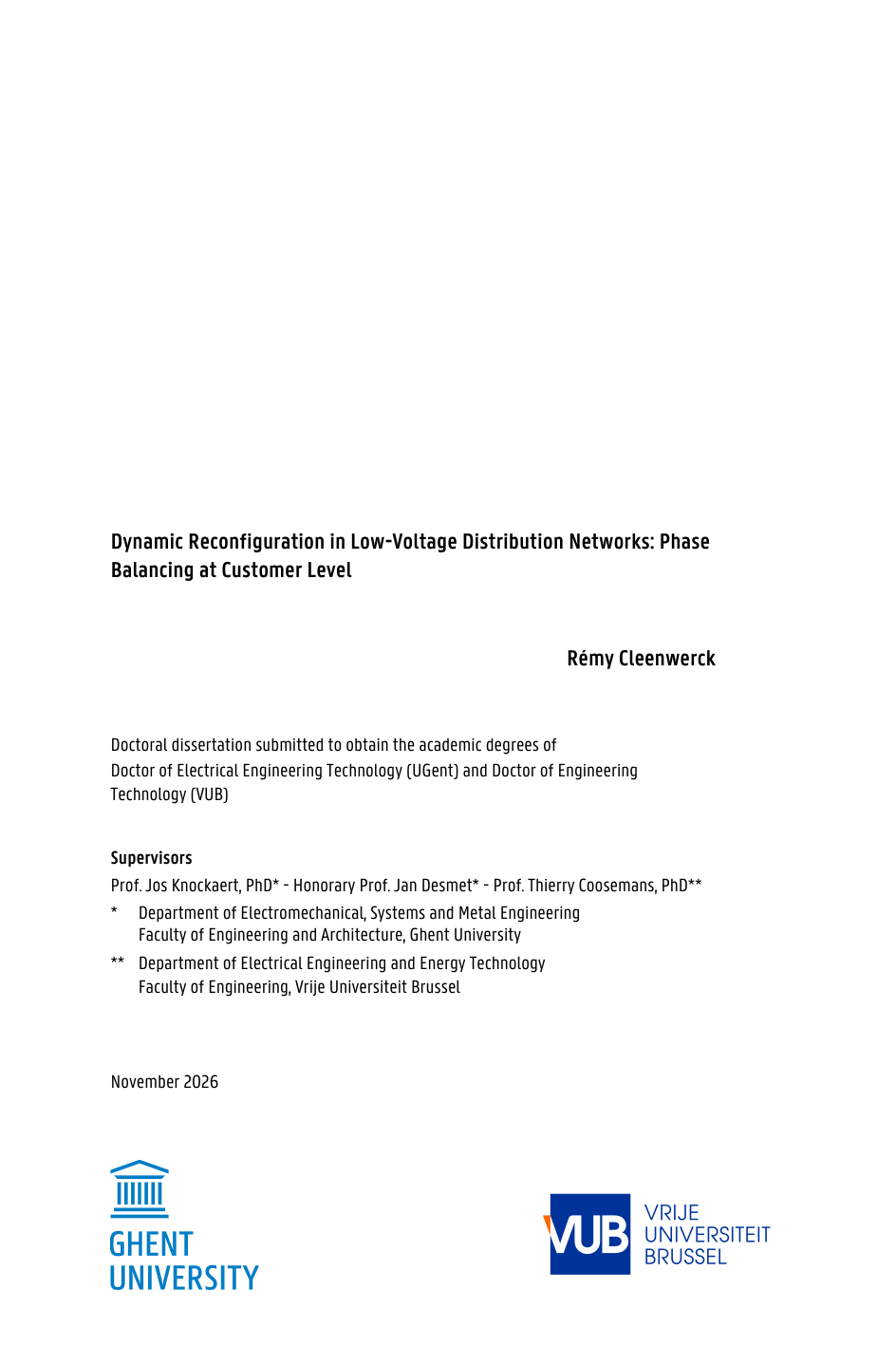}
	\sloppy
	
	\pagenumbering{gobble}
	
	\frontmatter
	    \pagenumbering{roman}
	
	
	
	    \newpage
	    \thispagestyle{empty}
	    \noindent
		\mbox{ }
	    \vfill
	    {\small \noindent {This research has been conducted at \textbf{EnSy/Lemcko}, the branch of the Energy \& Systems Laboratory of Ghent University located on its campus in Kortrijk and \textbf{EVERGi}, part of the MOBI Electromobility Research Centre of Vrije Universiteit Brussel.}}
        
		\setcounter{page}{1}
	
	    \include{preface}
		\include{acknowledgements}
	    \input{summary}	
		\input{samenvatting}
	    \cleardoublepage\tableofcontents
		\cleardoublepage\addcontentsline{toc}{chapter}{\listfigurename}\listoffigures
		\cleardoublepage\addcontentsline{toc}{chapter}{\listtablename}\listoftables
		\cleardoublepage\include{nomenclature}
	
	\mainmatter
	\pagestyle{fancy}
	\part[A Paradigm Shift in Low-Voltage Distribution Networks]{A Paradigm Shift in Low-Voltage Distribution Networks}
	 
	\clearpage\input{Chapters/chapter_1}\clearpage
	\clearpage\input{Chapters/chapter_2}\clearpage
	\clearpage\input{Chapters/chapter_3}\clearpage
	\clearpage\input{Chapters/chapter_4}\clearpage
	\clearpage\input{Chapters/chapter_5}\clearpage
	\clearpage\input{Chapters/chapter_6}\clearpage
	\clearpage\input{Chapters/chapter_7}\clearpage
	\clearpage\input{Chapters/chapter_8}\clearpage

	\bookmarksetupnext{level=part} 
	\phantomsection
	\addcontentsline{toc}{chapter}{Bibliography}
	\bibliography{bibliography}

	\appendix
	\part[Appendices]{Appendices}
	\clearpage\input{Chapters/appendix_C}\clearpage
	\clearpage\input{Chapters/appendix_A}\clearpage
	\clearpage\input{Chapters/appendix_B}\clearpage

	\backmatter

	\part{Published Papers}
	\setcounter{chapter}{0}
	\renewcommand\thechapter{\Alph{chapter}}
	\setcounter{secnumdepth}{0}

	\setcounter{secnumdepth}{0}
	\include{listpapers}

	\ifcovers
		\cleardoublepage
		\thispagestyle{empty}\null\newpage
		\includepdf[pages=-,pagecommand={\thispagestyle{empty}}]{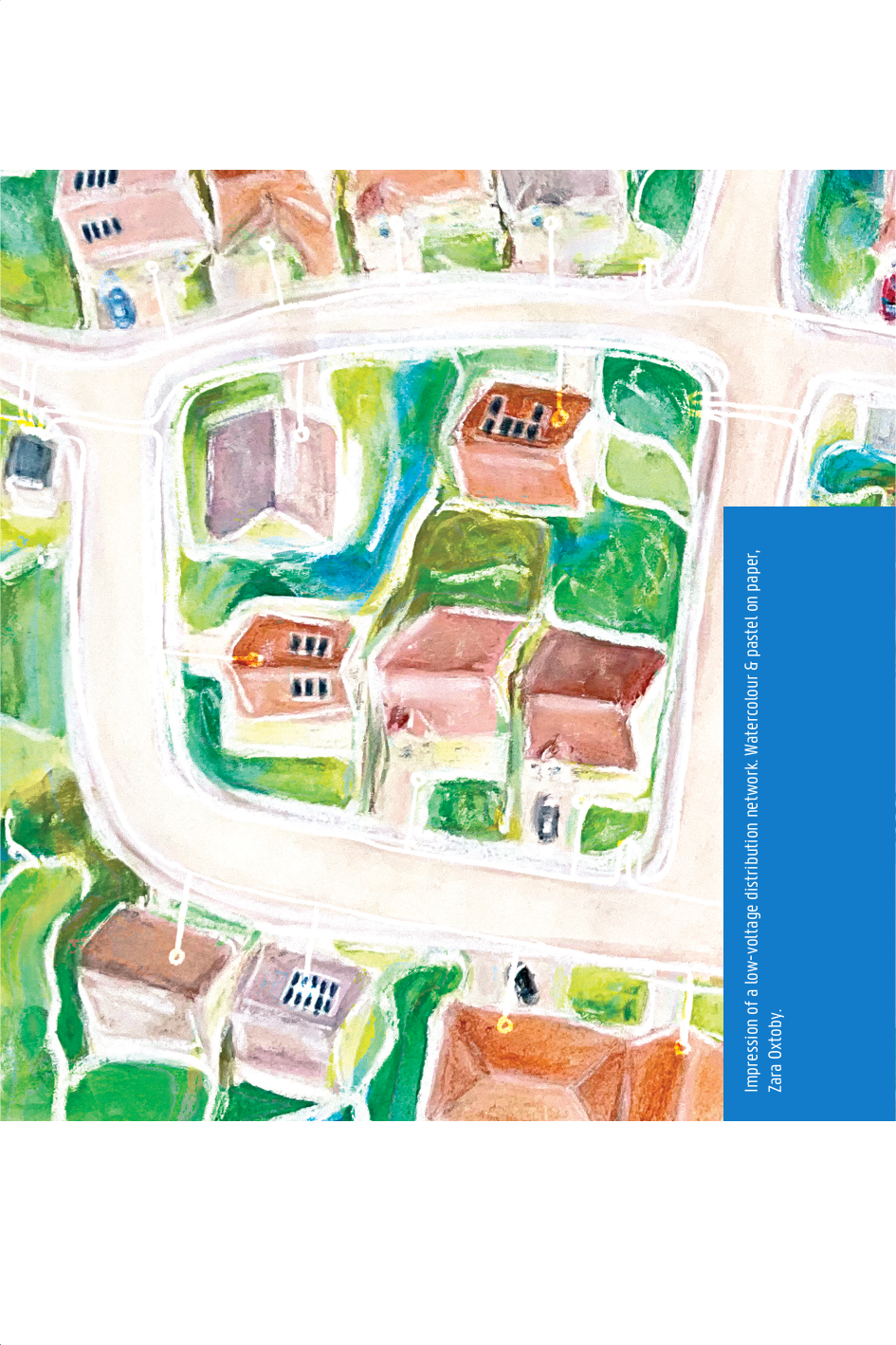}
	\else
		\thispagestyle{empty}
		\mbox{ }
		\cleardoublepage
	\fi

\end{document}

%% file: preamble.tex
\usepackage{varioref}
\usepackage[hyphens]{url}
\usepackage[dvipsnames]{xcolor}
\definecolor{PhD-dark-blue}{RGB}{46, 89, 189}
\definecolor{PhD-royal-blue}{RGB}{22, 137, 242}
\definecolor{PhD-purple}{RGB}{129, 76, 224}
\definecolor{PhD-cyan}{RGB}{35, 207, 203}
\usepackage[hidelinks]{hyperref}
\usepackage{doi}
\usepackage{a4wide}
\usepackage[dutch,english]{babel}
\usepackage{amsmath, amssymb}
\usepackage[]{graphicx} 
\usepackage{float, subfloat}
\usepackage{soul}
\ifhighlights
  \ExplSyntaxOn
  \NewDocumentCommand{\hlc}{O{yellow} +m}{{
      \colorlet{foo}{#1}\sethlcolor{foo}
      \tl_set:Nn \l_tmpa_tl {#2}
      \tl_replace_all:Nnn \l_tmpa_tl { \  } { ~ }
      \exp_args:NV \hl \l_tmpa_tl
  }}
  \ExplSyntaxOff
\else
  \newcommand{\hlc}[2][yellow]{#2}
  \renewcommand{\hl}[1]{#1}
\fi
\usepackage{comment}

\usepackage[format=plain,bf]{caption} 
\usepackage{subcaption}
\usepackage{pdfpages}
\usepackage{bm}
\usepackage{enumerate}
\usepackage[shortlabels]{enumitem}

\usepackage[toc]{glossaries}
\usepackage{imakeidx}

\usepackage{rotating}
\usepackage[shortcuts]{extdash}
\usepackage{booktabs}
\usepackage{array}
\usepackage{tabularx}
\usepackage[table]{xcolor}
\usepackage{threeparttable}
\usepackage{tablefootnote}
\usepackage{emptypage}
\usepackage[utf8]{inputenc}

\usepackage{notoccite}  
\usepackage[square,numbers,sort&compress]{natbib}
\usepackage{nicefrac}
\usepackage{nicematrix}
\usepackage{arydshln}  
\usepackage{pifont}

\usepackage{algorithm, algpseudocode}

\usepackage{bookmark}
\usepackage{mathrsfs}

\usepackage{listings}
\usepackage[Gray,squaren,thinqspace,thinspace]{SIunits}

\usepackage{braket}
\usepackage{csquotes}
\usepackage{amsthm}
\usepackage[toc,page]{appendix}
\usepackage{mathtools}
\usepackage{bbold} 
\usepackage{dsfont} 
\usepackage{xfrac}
\usepackage{chemfig} 
\usepackage{combelow}
\usepackage{memhfixc}
\usepackage{mdframed}
\usepackage{lscape, lipsum}

\usepackage{tikz}

\usepackage{afterpage} 

\usepackage{epigraph}

\usepackage{bibentry}

\usepackage{scrextend}
\deffootnote{0em}{1.6em}{\thefootnotemark.\enskip}

\usepackage{etoolbox}
\counterwithout{footnote}{chapter}
\let\bbordermatrix\bordermatrix
\patchcmd{\bbordermatrix}{8.75}{4.75}{}{}
\patchcmd{\bbordermatrix}{\left(}{\left[}{}{}
\patchcmd{\bbordermatrix}{\right)}{\right]}{}{}

\preto\subequations{\ifhmode\unskip\fi}

\usepackage{titlesec}
\titleformat{\chapter}[display]
  {\flushright\normalsize \huge  \color{black}}%
  {\flushright\huge \color{lightgray}%
   {\rmfamily\fontsize{120}{60}\selectfont\thechapter}}%
  {10 pt}%
  {\bfseries\huge}%

\makeatletter
\patchcmd{\ttlh@hang}{\parindent\z@}{\parindent\z@\leavevmode}{}{}
\patchcmd{\ttlh@hang}{\noindent}{}{}{}
\makeatother

\DeclareRobustCommand{\vect}[1]{\bm{#1}}
\hypersetup{
    pdfauthor={R\'{e}my Cleenwerck},
    pdftitle={},
    pdfkeywords={},
    pdfsubject={},
    pdfcreator={\LaTeX\ with package \flqq hyperref\frqq}
    pdfpagelabels,
    bookmarksopen=true,
    bookmarksnumbered=true,
    unicode=true,
}		

\usepackage{geometry}
\usepackage[strict]{changepage}

\usepackage{times}

\DeclareTextFontCommand{\textcyr}{\cyr}

\usepackage{fancyhdr}
\AtBeginEnvironment{adjustwidth}{\partopsep0pt}

\renewcommand{\chaptermark}[1]{
\markboth{#1}{}
}

\makeatletter
\newif\iftoc@afterhead
\patchcmd{\l@chapter}{\vskip 1.0em \@plus\p@}
  {\iftoc@afterhead\else\vskip 1.0em \@plus\p@\fi\global\toc@afterheadtrue}
  {}{\PackageWarning{preamble}{Could not patch \string\l@chapter}}
\patchcmd{\l@part}{\addvspace{2.25em \@plus\p@}}
  {\iftoc@afterhead\else\addvspace{2.25em \@plus\p@}\fi\global\toc@afterheadtrue}
  {}{\PackageWarning{preamble}{Could not patch \string\l@part}}
\pretocmd{\l@section}{\global\toc@afterheadfalse}{}{}
\pretocmd{\l@subsection}{\global\toc@afterheadfalse}{}{}
\pretocmd{\l@subsubsection}{\global\toc@afterheadfalse}{}{}
\makeatother

\newcommand\myhashtag{\scalebox{0.7}{\raisebox{0.4ex}{\#}}}

\graphicspath{{Figures/}}

\usepackage{enumitem}

\makeatletter
\@addtoreset{chapter}{part}
\makeatother

\usepackage{cleveref}

\numberwithin{equation}{chapter}
\numberwithin{figure}{chapter}
\numberwithin{table}{chapter}

\usepackage{relsize}
\newcommand{\ttimes}{\mbox{\smaller$\times$}}

%% file: preface.tex
\chapter*{Preface}

\setlength{\epigraphrule}{0pt}
\setlength{\epigraphwidth}{0.75\textwidth}
\epigraph{\flushright\textit{``Humanity as an act of resistance.''}}{\textemdash\ David Holmes}

In the midst of presenting the concept of my doctoral research to a distribution system operator with the aim of starting a collaboration, the idea of addressing the pressing need to delay, or ideally avoid, costly grid reinforcements was initially met with enthusiasm. The conversation, however, took an unexpected turn when a provocative question arose from the other side of the table: \textit{``What if you could prove that we actually need to invest heavily in more copper?''} \textemdash\ a question that, anno 2021, would become a defining moment in shaping my research trajectory. This inquiry not only shifted the focus of my work but also highlighted the paradox at the heart of modern grid development: `how can we balance the imperative to innovate with the seemingly inevitable need for increased infrastructure investment?' In this dissertation, I explore this very tension, with the aim of uncovering alternatives to conventional reinforcements, whose technical, economic and environmental merits can be weighed against them. With that in mind, I invite you, the reader, to embark on this journey through an exploration of the contemporary challenges network operators face at the low-voltage distribution level and the concept of dynamic phase balancing to unlock new possibilities.

\vspace{3cm}

\begin{flushright}
Cleenwerck R\'{e}my, \\
Brussels, November $2026$\\
\end{flushright}

\makeatletter
\@openrightfalse
\chapter*{Disclosure on the use of AI}
\@openrighttrue
\makeatother
\section*{Disclaimer}
During the preparation of this work, the author acknowledges to have used the following tool(s) and service(s): Github Copilot (Claude Sonnet 5) for the auto-completion and debugging of code; \LaTeX\ formatting (i.e.\ tables and layout); and language-related assistance (i.e.\ spelling, punctuation and grammar checking). The use of generative AI was conducted in accordance with the guidelines of both institutions (Ghent University and Vrije Universiteit Brussel) and after using the aforementioned tool(s) and service(s), all the content has been carefully reviewed and edited by the author, who takes full responsibility for the final version of this thesis.

%% file: acknowledgements.tex
\chapter*{Acknowledgements}

\setlength{\epigraphrule}{0pt}
\setlength{\epigraphwidth}{0.75\textwidth}
\epigraph{\flushright\textit{``Life has become immeasurably better\\ since I have been forced to stop taking it seriously.''}}{Hunter S. Thompson}

My gratitude first goes to my supervisors for their guidance, support, and the freedom to pursue my own research interests as well as for the opportunities and trust they placed in me to coordinate both the ECOFLEX and LEVEL projects. I would particularly like to thank Prof.\ dr.~Jan Desmet for his invaluable insights and constructive feedback, which shaped much of this thesis. The countless discussions that began with \textit{`Let me freewheel for a bit $\left[\ldots\right]$'} invariably set the tone and ultimately led to several of the research directions explored here. Above all, they routinely encroached on the next colleague's meeting slot \textemdash\ my apologies to all those affected. 

I would also like to extend my gratitude to Prof.\ dr.~Thierry Coosemans for always bringing levity to the office. I recall the countless meetings that opened with a joke \textemdash\ more often several \textemdash\ a good laugh, and ended with \textit{`by the way, I actually had a serious question'}. Further, I appreciate your amusement at my pronunciation of `phase' \textcolor{gray}{(/fe{\footnotesize{I}}z/)}, which sounded more like `face' \textcolor{gray}{(/fe{\footnotesize{I}}s/)}, and which ultimately helped me pronounce my own title correctly. I can only imagine the audience's reaction had I spent the talk discussing face swapping.

I am equally grateful to Prof.\ dr.~Jos Knockaert, who, although not officially appointed as my supervisor until the very end, was always willing to lend a critical ear. I have truly appreciated your ability to cut through complexity and make even the hardest problems accessible to everyone in the room.

My thanks also extend to my examiners, Prof.\ dr.\ Maarten Messagie, Prof.\ dr.\ Mónica Aragüés Peñalba, dr.\ Dimitar Bozalakov, dr.\ Lieven Degroote, and Prof.\ dr.\ Marta Vanin, whose time, constructive criticism and insightful comments helped refine the parts of this thesis that required clarification and Prof.\ Hennie De Schepper and Prof.\ Sebastiaan Eeltink for chairing the defence.

Combining research and project coordination with the most joyful \textemdash\ yet demanding \textemdash\ chapter in my existence, parenting, was at times challenging. But it also shed light on how fortunate I was to be surrounded by amazing colleagues. I want to thank all of them, past and present, for their support and collaboration, especially Hakim Azaioud, Robbert Claeys, Kamran Jalilpoor, Saeed Naghdizadegan Jahromi, Alex Felice, Julian Ruddick, Ander Martinez Alonso, Evgenii Genov, Bart Maesschalck and Dominik Huber. Of course, this list is not exhaustive$^\dagger$; a full one would run for miles, just like the neutral conductor in this thesis\dots{} To all of you, a sincere thank you for making this journey so much more enjoyable.

Finally, I am grateful for the love and support of my family and friends. To my parents and brother, your encouragement helped me shape this journey and pursue my goals. Ludo, thanks for the endless musical adventures in every corner of the country and beyond. Last, but above all, the greatest support came from my partner Zara. Your presence was constant and often went unnoticed, yet no one has left a deeper mark on this work. Thank you for your unconditional support through every high and low. Without your encouragement, sacrifices and unwavering belief, I would not be where I am now. To Nova, your innocent smile, infectious laughter and boundless curiosity (not to mention your unstoppable energy!) brought light to every day and reminded me of what truly matters.

Lastly, this research would not have been possible without the project partners who shared data, use cases and feedback. The work presented in this thesis was funded by the following projects:
\begin{itemize}[noitemsep]
    \item The cSBO project LEVEL funded by VLAIO through Flux50 (HBC.2025.0421);
    \item The ETF project ECOFLEX funded by the FPS Economy, SMEs, Self-employed and Energy;
    \item The H2020 BD4OPEM project, funded by the EU's Horizon 2020 research and innovation program (Grant Agreement No 872525);
    \item The ICON project ROLECS funded by VLAIO through Flux50 (HBC.2018.0527).
\end{itemize}
\vfill

{\footnotesize $^\dagger$ To make up for it, I hid your names throughout the manuscript, so enjoy the read!\par}

%% file: summary.tex
\chapter[Abstract]{\hlc[PhD-purple!20]{Abstract}}
\vspace{-0.8cm}

Low-voltage distribution networks were designed for unidirectional power flow and relied on well-established assumptions regarding load patterns, which allowed grid planners to adopt a so-called `fit-and-forget' policy, embedding considerable headroom. The increasing penetration of low-carbon technologies (e.g.\ rooftop solar panels, electric vehicles, heat pumps) is intensifying operational stress on the grid. Uneven phase allocation and asymmetric loading, aggravated by the uptake of large single-phase resources, drive phase imbalance, elevated neutral conductor currents and voltage violations long before the installed cable ampacity is reached. Conventional responses such as (i) manual rephasing fall short and cannot follow time-varying conditions; whilst (ii) grid reinforcements (cable overlays and transformer upgrades) are capital- and labour-intensive, slow to deploy and disruptive to communities. European policy \textemdash\ through the Action Plan for Grids and the reform of the Electricity Market Design \textemdash\ now steers network operators towards flexibility and other non-wire solutions, so that investments become more targeted and reinforcement is deferred. Unlocking the latent hosting capacity already present in the grid is therefore a priority.

At the same time, the ongoing digitalisation of the electricity sector offers network operators the means to monitor and actively manage low-voltage installations, and marks a shift away from the `fit-and-forget' dogma towards dynamic, data-driven practices. This dissertation contributes directly to that shift by asking to what extent dynamic phase balancing of single-phase customers can raise the hosting capacity of low-voltage distribution networks to accommodate more low-carbon technologies, and thereby defer grid reinforcement. Two objectives follow. The first quantifies, probabilistically and on real networks, how low-carbon technologies degrade voltage quality and thermal headroom, and which modelling fidelity and network factors govern the outcome. The second quantifies the hosting capacity gain obtained by dynamically rebalancing residential end-users through individual phase switching devices, how it scales with the number of devices, and to what extent it defers reinforcement.

By 2050, over 70\% of low-carbon technologies are expected to be connected at the distribution level, posing unprecedented challenges for maintaining secure operation. To characterise these challenges, a survey of 48 European distribution network operators across 25 countries, complemented by a systematic literature review, gathered insights on the technical challenges operators already face. The empirical evidence establishes overvoltage as the most widely reported power quality concern, and shows that the share of single-phase connections does not, on its own, predict voltage imbalance: network design and service area dominate. The review further exposes a persistent gap between academic research and system operator practice. Firstly, academic research tends to favour complex models trained on smart meter data, whereas regulators require transparent, auditable methods. Secondly, physical characteristics such as phase allocation and cable parameters are often poorly documented, and erroneous phase connectivity records are a source of uncertainty that academic work typically assumes away. Improving visibility at the low-voltage level is therefore a precondition for any data-driven operation.

Quantifying this impact requires an adequate network model: only a full three-phase, four-wire impedance model reliably reproduces the voltage excursions that matter. Modelling approximations pull the voltage distribution towards its mean and undercount statutory violations by four to six, whilst erroneous Carson formulations misplace nodal voltages by up to 10\,V. On this foundation, deterministic and probabilistic hosting capacity methods are contrasted across five low-voltage distribution networks, using Monte Carlo quasi-static time-series simulations with random low-carbon technology allocation, size and demand. The results show that the binding constraint is a property of the network rather than of the low-carbon technology connected, and that the worst-case deterministic scenarios on which operators rely systematically overstate the risk and understate the hosting capacity. A probabilistic view instead supports a risk-based assessment, in which operators plan against an accepted violation probability.

The core of this PhD research formalises individual phase switching as a customer-level optimisation problem that minimises the substation neutral current, subject to voltage and switching constraints. Applying a constrained switching policy on two real low-voltage grids reduces the peak neutral current by 40\%, with roughly 70\% fewer switching operations than an unconstrained policy at only a marginal loss in balancing performance. Crucially, this benefit translates into hosting capacity. With only five devices deployed across a network with 91 dwellings, the median photovoltaic hosting capacity rises from 61\% to 83\% of full adoption, and with every single-phase adopter equipped, no overvoltage occurs in any Monte Carlo draw for that case. The curves also steepen, so that the outcome no longer depends on which end-users adopt or on which phase, which lowers planning risk. For electric vehicles, the gain saturates more rapidly, as the residual undervoltage stems from aggregate loading. Dynamic phase balancing can thus defer, and where imbalance is the binding constraint potentially avoid, grid reinforcement. For networks without an accurate model, a smart meter-based surrogate is proposed, which likewise reduces voltage violations, albeit with an optimistic bias inherent to its power-transfer proxy.

Finally, customer-level switching is benchmarked against a feeder-level phase switch system and against a conventional cable overlay on a real network. Both dynamic strategies reduce the maximum neutral current by a third, whereas the cable overlay raises the mean voltage but leaves the imbalance untouched. A seven-day field trial of the feeder-level system on the same network confirms the direction of the simulated gains, recovering 202\,A of current hosting capacity on average, with the device commissioned within a single day, without excavation or supply interruption. Neither dynamic strategy removes the short undervoltage excursions caused by coincident electric vehicle charging, which identifies voltage regulation as a complementary measure.

These results support the thesis that dynamic phase balancing is a technically viable, low-capital means of unlocking latent hosting capacity in existing assets, and a credible complement to, rather than a substitute for, conventional reinforcement. This research also forms the starting point for follow-up studies. A linearised formulation should replace the exhaustive search through candidate phase configurations to reduce its computational burden. A techno-economic assessment should position the approach against conventional reinforcement, including the fairness of cost allocation, since imbalance is caused by a subset of customers whilst its mitigation is socialised. The data-driven \textemdash\ smart meter-based \textemdash\ surrogate should be extended to genuine phase re-assignment, coupled with distribution system state estimation for robustness under partial meter coverage. Lastly, since deferring a copper-intensive overlay does not in itself guarantee a lower environmental impact, a comparative life-cycle assessment must establish whether phase balancing devices genuinely offer a smaller footprint than the reinforcement they defer or avoid.

%% file: samenvatting.tex
\begin{otherlanguage}{dutch}
\chapter[Samenvatting]{\hlc[yellow!40]{Samenvatting}}

\vspace{-0.8cm}

Laagspanningsdistributienetten werden ontworpen voor unidirectionele vermogenstroom en steunden op gevestigde aannames m.b.t.\ de belastingpatronen, wat planners in staat stelde om een zogenaamd `fit-and-forget'-beleid te hanteren, waarbij aanzienlijke reservecapaciteit werd ingebouwd. De toenemende penetratie van koolstofarme technologie\"{e}n (zoals fotovolta\"{i}sche panelen, elektrische voertuigen, warmtepompen) versterkt de operationele druk op het net. Ongelijke faseverdeling en asymmetrische belasting, geaccentueerd door grote eenfasige bronnen, leiden tot fase-onbalans, verhoogde nulleiderstromen en spanningsovertredingen, nog voor de ge\"{i}nstalleerde kabelcapaciteit bereikt is. Conventionele oplossingen zoals (i) manuele fasewissels schieten tekort en kunnen de tijdsvari\"{e}rende omstandigheden niet volgen; terwijl (ii) netversterkingen (kabel- en transformatorverzwaringen) kapitaal- en arbeidsintensief en traag in uitrol zijn, en bovendien de lokale omgeving verhideren. Het Europese beleid \textemdash\ via het `Action Plan for Grids' en de `Electricity Market Design'- hervormingen \textemdash\ stuurt netbeheerders in de richting van flexibiliteit en alternatieven oplossingen, zodat investeringen gerichter en/of uitgesteld worden. Het ontsluiten van de latente netcapaciteit, verdient dan ook prioriteit.

Gelijktijdig biedt de voortschrijdende digitalisering van de elektriciteitssector netbeheerders de middelen om laagspanningsinstallaties te monitoren en actief te beheren, wat een verschuiving markeert weg van het `fit-and-forget'-dogma richting dynamische, datagedreven praktijken. Dit proefschrift draagt bij aan die verschuiving door na te gaan in welke mate dynamische fasewissels van eenfasige klanten, de netcapaciteit kan verhogen om meer koolstofarme technologie\"{e}n op te vangen, en zo netversterkingen uitstellen. Hieruit volgen twee doelstellingen, nl.\ de eerste kwantificeert, probabilistisch en op re\"{e}le netten, hoe koolstofarme technologie\"{e}n de spanningskwaliteit en de thermische marge negatief be\"{i}nvloeden en welke modelleringsnauwkeurigheid en netfactoren de uitkomst bepalen. De tweede kwantificeert de winst in netcapaciteit die door het wisselen van de fase-aansluiting bij de residenti\"{e}le eindverbruikers wordt verkregen, hoe deze winst schaalt met het aantal toestellen, en in welke mate ze netversterking uitstelt.

Tegen 2050 zal naar verwachting meer dan 70\% van de koolstofarme technologie\"{e}n op het distributieniveau aangesloten zijn, wat ongeziene uitdagingen met zich meebrengt die de netstabiliteit kunnen bedreigen. Om deze uitdagingen in kaart te brengen, verzamelde een bevraging bij 48 Europese netbeheerders uit 25 landen, aangevuld met een systematische literatuurstudie, inzichten over de technische uitdagingen waarmee netbeheerders vandaag reeds worden geconfronteerd. Overspanning is het meest gerapporteerde netkwaliteitsprobleem en het aandeel eenfasige aansluitingen voorspelt op zich geen spanningsonbalans: netontwerp en beheersgebied zijn doorslaggevend. De literatuurstudie legt bovendien een hardnekkige kloof bloot tussen academisch onderzoek en de praktijk van netbeheerders. Ten eerste neigt academisch onderzoek naar complexe (black-box) modellen, getraind op digitale metergegevens, terwijl regulatoren transparante en controleerbare methoden vereisen. Ten tweede zijn fysieke netkarakteristieken, zoals faseaansluitingen en kabelparameters, vaak onvoldoende gedocumenteerd, waarbij foutieve faseregistraties een bron van onzekerheid vormen waaraan academisch werk doorgaans voorbijgaat. Het verbeteren van de zichtbaarheid op het laagspanningsniveau is bijgevolg een noodzakelijke voorwaarde voor datagedreven netuitbating.

Deze impact kwantificeren vereist een volledig driefasig vierdraadsimpedantiemodel: enkel dat model geeft de relevante spanningsafwijkingen betrouwbaar weer. Vereenvoudigde modellen trekken de spanningsverdeling naar het gemiddelde en onderschatten het aantal limietovertredingen met een factor vier tot zes, terwijl foutieve formuleringen van de Carson-vergelijkingen verschuiven de knooppuntspanningen tot 10\,V. Op die basis worden deterministische en probabilistische methoden voor netcapaciteit vergeleken. De analyses berusten op vijf laagspanningsnetten, a.d.h.v.\ Monte Carlo quasi-statische tijdreekssimulaties met een willekeurige toewijzing, grootte en vraag van de koolstofarme technologie\"{e}n. Resultaten tonen aan dat de bindende beperking een eigenschap is van het net, veeleer dan van de aangesloten koolstofarme technologie, en dat de worst-case deterministische scenario's waarop netbeheerders steunen het risico systematisch overschatten en de netcapaciteit onderschatten. Een probabilistische benadering daarentegen, ondersteunt een risico gebaseerde beoordeling die netbeheerders toelaat te plannen met een aanvaardbare risico.

De kern van dit onderzoek formuleert fasewissels op klantniveau als een optimalisatieprobleem dat de nulleiderstroom aan het onderstation minimaliseert, onder spannings- en schakelbeperkingen. Op twee re\"{e}le laagspanningsnetten reduceert een begrensd schakelbeleid de piekwaarde van de nulleiderstroom met 40\% en het aantal schakelhandelingen met 70\%, tegen slechts een marginaal verlies aan balanceringsgraad. Cruciaal is dat dit voordeel zich vertaalt in verhoogde netcapaciteit. Met slechts vijf toestellen in een net met 91 woningen stijgt de mediane netcapaciteit voor fotovolta\"{i}sche installaties van 61\% naar 83\% bij volledige adoptie; zijn alle eenfasige eindgebruikers met een installatie uitgerust met een toestel, dan treedt in geen enkele Monte Carlo-iteratie nog overspanning op. De steilere curves maken de uitkomst bovendien onafhankelijk van welke eindgebruikers adopteren en op welke fase, wat het planningsrisico verlaagt. Voor elektrische voertuigen satureert de winst sneller, omdat de resterende onderspanning voortvloeit uit de totale belasting. Bijgevolg kunnen dynamische fasewissels netversterking effectief uitstellen en, waar onbalans de beperking vormt, mogelijk vermijden. Tot slot, voor netten zonder nauwkeurig model reduceert een surrogaat op basis van digitale metergegevens eveneens de ontoelaatbare spanningen, zij het optimistisch vertekend door de gebruikte proxy voor stroomoverdracht.

In een laatste stap worden fasewissels op klantniveau vergeleken met een fasewisselsysteem op feeder-niveau en met een conventionele kabelverzwaring. Beide dynamische strategie\"{e}n reduceren de maximale nulleiderstroom met een derde, terwijl de kabelverzwaring de gemiddelde spanning verhoogt maar de onbalans ongewijzigd laat. Een veldtest van zeven dagen met het systeem op feeder-niveau, op hetzelfde net, bevestigt de richting van de gesimuleerde winsten: gemiddeld werd 202\,A aan stroom onthaalcapaciteit teruggewonnen, waarbij het toestel binnen \'{e}\'{e}n dag in dienst werd gesteld, zonder graafwerken of stroomonderbreking. Geen van beide dynamische strategie\"{e}n verhelpt de korte onderspanningen veroorzaakt door het gelijktijdig laden van elektrische voertuigen, wat spanningsregeling als aanvullende maatregel aanwijst.

Deze resultaten ondersteunen de stelling dat dynamische fasewissel een technisch haalbaar, kapitaalarm middel is om latente netcapaciteit in de bestaande infrastructuur te ontsluiten. Bovendien zijn fasebalanceringstoestellen een aanvulling op, veeleer dan een vervanging van, conventionele netversterking. Dit onderzoek vormt tevens het vertrekpunt voor vervolgstudies. Een gelineariseerde formulering zou de exhaustieve zoektocht doorheen kandidaat-faseconfiguraties moeten vervangen om de rekenlast te verminderen. Een techno-economische evaluatie zou de aanpak moeten positioneren tegenover conventionele netversterking, met inbegrip van de rechtvaardigheid van de kostenverdeling, aangezien onbalans veroorzaakt wordt door een subgroep van klanten, terwijl de mitigatie ervan wordt gesocialiseerd. Het datagedreven \textemdash\ op digitale metergegevens gebaseerde \textemdash\ surrogaat zou moeten worden uitgebreid naar fysieke fasetoewijzingen, gekoppeld aan een toestandsschatting van het net voor robuustheid onder parti\"{e}le dekking van digitale meters. Ten slotte, aangezien het uitstellen van een koperintensieve kabelverzwaring op zich geen lagere milieu-impact garandeert, moet een vergelijkende levenscyclusanalyse uitwijzen of fasebalanceringstoestellen werkelijk een kleinere ecologische voetafdruk biedt dan de netversterking die ze uitstelt of vermijdt.

\end{otherlanguage}

%% file: nomenclature.tex
\phantomsection
\addcontentsline{toc}{chapter}{Nomenclature}
\chapter*{Nomenclature}

\vspace{0.0cm}

\section*{Acronyms}
\begin{longtable}{@{}p{2.5cm}p{\dimexpr\linewidth-2.5cm-2\tabcolsep\relax}@{}}
ADMD   & After-Diversity Maximum Demand \\
AMI    & Advanced Metering Infrastructure \\
AUF    & Average Unbalance Factor \\
BFS    & Backward-Forward Sweep \\
CO     & Cable Overlay \\
DER    & Distributed Energy Resource \\
DOE    & Dynamic Operating Envelope \\
DR     & Demand Response \\
DSO    & Distribution System Operator \\
DSSE   & Distribution System State Estimation \\
EMS    & Energy Management System \\
EV     & Electric Vehicle \\
HC     & Hosting Capacity \\
HP     & Heat Pump \\
IPS    & Individual Phase Switching \\
LCT    & Low-Carbon Technology \\
LV     & Low-Voltage ($\leq 1$\,kV Line-Neutral)\\
LVDN   & Low-Voltage Distribution Network \\
MC     & Monte Carlo \\
MV     & Medium-Voltage ($> 1$\,kV Line-Neutral)\\
NTL    & Non-Technical Losses \\
OHL    & Overhead Line \\
OLTC   & On-Load Tap Changer \\
PCC    & Point of Common Coupling \\
PLE    & Peak Load Estimation \\
PSS    & Phase Switch System \\
PV     & (Solar) Photovoltaic \\
QSTS   & Quasi-Static Time Series \\
SCADA  & Supervisory Control and Data Acquisition \\
SM     & Smart Meter \\
UGC    & Underground Cable \\
VUF    & Voltage Unbalance Factor \\
µPMU   & Micro Phasor Measurement Unit \\
\end{longtable}

\section*{Shared notation: Operators}
\begin{longtable}{@{}p{2.5cm}p{\dimexpr\linewidth-2.5cm-2\tabcolsep\relax}@{}}
$\left|\cdot\right|$            & Absolute value (modulus) of a scalar \\
$(\tilde{\cdot})$               & Mean value of a scalar\\
$(\mathring{\cdot})$            & Normalised value of a scalar \\
$(\check{\cdot})$               & Approximate value of a scalar \\
$\left(\cdot\right)^{*}$        & Complex conjugate \\
$(\cdot)^{\intercal}$           & Matrix transpose \\
$(\cdot)^\star$                 & Associated with an optimum (or value to be assigned) \\
$(\cdot)_{i,j}$                 & ($i$,$j$)th element (of a matrix) \\
$(\cdot)_{i}$                   & $i$th element (of a vector) \\
$(\cdot)^{\mathrm{ref}}$        & Reference value of a scalar \\
$(\cdot)_{\mathrm{th}}$         & Threshold value of a scalar \\
$\text{j}$                      & \hlc[PhD-purple!20]{Imaginary unit} \\
$\mathbb{1}{[\cdot]}$           & Indicator function \\
$\mathcal{A} $                  & Fortescue transformation \\
$\mathrm{cdf}(\cdot)$           & Cumulative distribution function \\
$h(\cdot)$                      & Power flow mapping function \\
$\mathbf{Pr}(\cdot)$            & Probability function \\
$\mathbf{corr}(\cdot)$          & Pearson correlation \\
\end{longtable}

\section*{Shared notation: Variables \hlc[pink]{and parameters}}
\begin{longtable}{@{}p{2.5cm}p{\dimexpr\linewidth-2.5cm-2.2cm-4\tabcolsep\relax}>{\raggedleft\arraybackslash}p{2.2cm}@{}}
$(\cdot)_{-}$, $(\cdot)_{+}$    & Lower/upper constraint on a quantity & [\textendash] \\
$\kappa$                        & Material temperature coefficient & [°$\mathrm{C}^{-1}$] \\
$\rho$                          & Material resistivity & [$\Omega\!\cdot$\!m] \\
$\mu_{(\cdot)}$                 & Magnetic permeability & [\textendash] \\ 
$\delta_{\mathrm{con}}$         & Connection time of an EV & [$\mathrm{hr}$] \\
$\gamma$                        & Loading factor & [\%] \\
$\lambda$                       & R/X ratio of an impedance & [\textendash] \\
$\sigma$                        & Standard deviation & [\textendash] \\
$\tau$                          & Empirical frequency distribution & [\textendash] \\
$\epsilon$                      & Adoption factor & [\%] \\
$\Lambda$                       & Hosting capacity & [\%] \\
$\psi$                          & Cumulative impact score & [\textendash] \\
$v^{-}$, $v^{+}$                & Occurrences of undervoltage/overvoltage & [\textendash] \\
$w_{(\cdot)}$                   & Weight factors & [\textendash] \\
$\mathring{\boldsymbol{w}}_{j,t}$ & Regression feature vector & [\textendash] \\
$\mathbf{x}_t$                  & Network state vector at time step $t$ & [\textendash] \\
$\Phi_t$                        & Joint phase assignment at time step $t$ & [\textendash] \\
$N_{(\cdot)}$                   & Number of elements, integer & [\textendash]\\
$R$                             & Conductor resistance & [$\Omega\,/\,\mathrm{km}$] \\
$X$                             & Conductor reactance & [$\Omega\,/\,\mathrm{km}$] \\
$P_{(\cdot)} $                  & Active power & [kW] \\
$Q_{(\cdot)} $                  & Reactive power & [kVAr] \\
$S_{(\cdot)} $                  & Apparent power & [kVA] \\
$I_{(\cdot)} $                  & Current & [A] \\
$U_{(\cdot)} $                  & Voltage & [V] or [p.u.] \\
$U_{k_i}$                       & Phase voltage at node $k$, phase $i$ & [V] or [p.u.] \\
$I_{k_i}$                       & Current injection at node $k$, phase $i$ & [A] \\
$k^{(\cdot)}$                   & Generic equation constant & [\textendash] \\
$p^{(\cdot)}$                   & \textsuperscript{($\cdot$)th} percentile & [\textendash] \\
$(\cdot)^{OL}$                  & Overloading index (cf.\ for lines ($l^{OL}$) and transformers $T^{OL}$, respectively) & [\%] \\
$u_{cc}$                        & Short-circuit voltage & [\%] \\
$A_{l}$                         & Cross-sectional area of line $l$ & [mm²] \\
$d_{\left(\cdot\right)}$        & Generic length, thickness, or distance & [mm] or [m]\\
$GMR$                           & Geometric mean radius & [mm] \\
$D_{ij}$                        & Distance between conductors $i$ and $j$ & [mm] \\
$\mathbf{Z}^s_{l}$              & Series impedance matrix of line segment $l$ & \\
$\mathbf{Z}^{kr}_{l}$           & Kron-reduced impedance matrix of line $l$ & \\
$\mathbf{Z}^{seq}_{l}$          & Sequence impedance matrix of line $l$ & \\
$\mathbf{Y}^{sh}_{l}$           & Shunt admittance matrix of line segment $l$ & \\
$\mathbf{U}_{i}$                & Voltage vector at bus $i$ & \\
$\mathbf{I}_{lij}$              & Current vector flowing from bus $i$ to bus $j$ through line $l$ & \\
\end{longtable}

\section*{Shared notation: Indices and sets}
\begin{longtable}{@{}p{2.5cm}p{\dimexpr\linewidth-2.5cm-2\tabcolsep\relax}@{}}
$l\in\mathcal{L}$               & Set of line segments \\
$i,j\in\mathcal{S} $            & Set of strands \\
$k\in\mathcal{N} $              & Set of all network nodes \\
$k\in\mathcal{N}^k$             & Set of load nodes ($\mathcal{N}^k\,\subseteq\,\mathcal{N}$) \\
$t\in\mathcal{T}$               & Set of discrete time steps \\
$k\in\mathcal{C}$               & Set of candidates \\
$\mathcal{G}$                   & Set of operational constraint function \\
$\mathcal{F}$                   & Set of feasible operation \\
$m\in s^{[m]}$                  & Scenario index ($\forall\,m\!=\!\{1\ldots M\} \mapsto s^{[m]}$) \\
$i\in\phi$                      & Set of the conductor phases ($\phi = \{a,b,c,n\}$) \\
\end{longtable}

%% file: Chapters/chapter_1.tex

\chapter{Introduction}\label{chap:chapter_1}
\setlength{\epigraphrule}{0pt}
\setlength{\epigraphwidth}{0.75\textwidth}
\epigraph{\flushright\textit{``Fail we may, sail we must.''}}{\textemdash\ Andrew Weatherall}

\vspace{-2mm}

\section{Problem statement and motivation}
\begin{figure}[htbp]
    \centering
    \includegraphics[width=\textwidth]{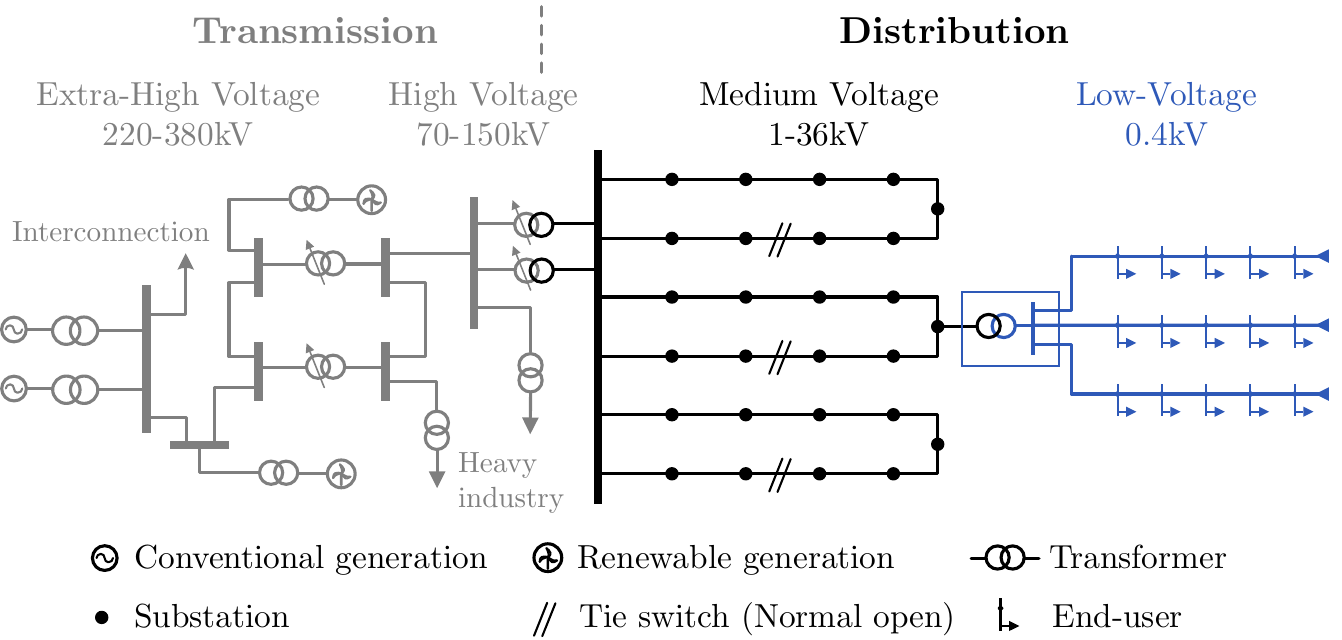}
    \caption[Representation of the electricity supply chain. The present work focuses on the low-voltage distribution networks.]{Illustrative representation of the electricity supply chain. The present work focuses on the low-voltage distribution networks, consisting of several LV feeders (highlighted in blue), including the MV/LV substation.}
    \label{fig:1_1}
\end{figure}

Historically serving a passive role, low-voltage distribution networks (LVDNs) were catalysts to facilitate unidirectional power flow from the transmission system to end-users, as shown in \autoref{fig:1_1}. Their design predominantly relied on established assumptions regarding load patterns and consumption behaviour, rather than accounting for emerging high-power loads such as, electric vehicles (EVs) and heat pumps (HPs); or the widespread integration of distributed energy resources (DERs), including rooftop photovoltaic systems (PVs). Owing to the predictable nature of peak demand and the limited availability of granular data, LVDNs were treated as lumped loads with analytical focus placed primarily on the medium-voltage (MV) segment~\cite{Procopiou2020}. \autoref{tab:1_1} provides a comparative overview of the properties of the different voltage levels. A salient difference between transmission and distribution networks pertains to the fact that it cannot be assumed that distribution networks are balanced. In addition, LVDNs are distinguished by their high resistance-to-reactance ($R/X$) ratio, leading towards more pronounced voltage drops and elevated losses, especially under heavy loading conditions.

Furthermore, distribution networks were designed to withstand the maximum anticipated demand, often exceeding the actual operating conditions, leading to underutilisation of the network assets, commonly referred to as the \textit{fit-and-forget} policy, which incorporates conservative safety margins~\cite{cigre2014}. The proliferation of low-carbon technologies (e.g.\ PVs, HPs, EVs) has prompted a fundamental shift, reshaping both the physical infrastructure and operational paradigms of distribution networks. Consequently, the way distribution network operators plan and manage LVDNs has evolved, expanding their responsibilities. Hence, their role evolved to actively manage and operate increased volumes of low-carbon technologies (LCTs)~\cite{irena2019}. A concept embodied in the transition to a distribution system operator (DSO), which entails active coordination and real-time management of DERs to ensure \hlc[cyan!30]{secure operation}.

LVDNs are clearly at the forefront of the energy transition, as the successful electrification of multiple sectors relies on their ability to accommodate the increasing demand and the growing share of LCTs. Meeting Europe's ambitious climate and competitiveness targets will therefore require substantial investments in energy infrastructure. Looking ahead, these developments are expected to fundamentally reshape the power flow dynamics within distribution networks. Projections indicate that by 2050, over 70\% of the LCTs will be connected at distribution level~\cite{grids4speed}. Such substantial amounts present unprecedented operational and technical challenges~\cite{Al-Jaafreh2019, Abideen2020}, that could potentially jeopardise grid stability~\cite{Ahmed2023}. Subsequently, enhancing network visibility becomes paramount, particularly as the rate of end-user adoption of LCTs outpaces the typical grid expansion planning and execution processes~\cite{Beckstedde2023}. Nonetheless, this step encounters two main barriers~\cite{Strachan2018}: (i) the vast geographical coverage and the multitude of nodes in distribution networks compared to transmission systems; and (ii) the restricted availability of measurement data, which also necessitates higher temporal and spatial resolution. Overcoming these challenges is essential to ensure long-term grid resilience and sustainability.
\begin{table}[htbp]
    \centering
    \caption{Typical properties of European transmission and distribution networks, ad\hlc[pink]{a}pted from~\cite{Claeys2020}. Cross-country variations exist owing to historical development, regulatory frameworks, and geographical characteristics.}
    \label{tab:1_1}
    \small%
    \begin{NiceTabular*}{\linewidth}{p{0.21\linewidth}p{0.23\linewidth}p{0.22\linewidth}p{0.22\linewidth}}[notes/style = \footnotesize]
    \toprule
     & Transmission (HV) & Distribution (MV) & Distribution (LV) \\
    \midrule
    \textbf{Voltage levels} & 70--380\,kV & 1--36\,kV & 0.23--0.4\,kV \\
    \textbf{Topology} & meshed & radial or\newline\ weakly meshed & radial \\
    \textbf{Visibility} & high & medium/high & low \\
    \textbf{Total line length} & low & medium & high \\
    \textbf{Line type} & OHL\tabularnote{OHL: Overhead line.} & OHL and UGC\tabularnote{UGC: Underground cable.} & OHL and UGC \\
    \textbf{Wires} & three-phase & three-phase & single-, two- or three-phase (with or without neutral conductor) \\
    \textbf{R/X ratio, $\lambda$} & $\ll 1$  & $< 1$ & $> 1$  \\
    \textbf{No.~of end-users} & few & moderate & many \\
    \textbf{Phase imbalance} & negligible & non-negligible & non-negligible \\
    \bottomrule
    \end{NiceTabular*}
\end{table}

Concurrently, global and national sustainability targets are accelerating the integration of LCTs. As further detailed in~\autoref{chap:chapter_2}, their connection to LVDNs introduces voltage violations and unbalance, thermal overloads, and increased losses. \hlc[cyan!30]{Throughout this dissertation, the terms operational and grid stability refer to these voltage and thermal phenomena.} In addition, a substantial share of the existing infrastructure is ageing: approximately 30\% of the low-voltage distribution cables have been in service for over 40 years~\cite{grids4speed}, with projections suggesting that this figure could rise to 90\% by 2050. Grid reinforcement is often regarded as the default response, yet it is capital-intensive, time-consuming, and potentially disruptive to local communities. The problem addressed in this dissertation is therefore twofold: DSOs lack (i) up-to-date approaches to assess the impact of LCTs, as operational data remain largely unexploited and the effect of modelling choices on the estimated hosting capacity is seldom quantified, and (ii) quantitative evidence on whether operational measures, such as phase balancing, can raise the hosting capacity to defer or avoid reinforcement, whilst maintaining secure operation.

\section[Background and knowledge gaps]{\texorpdfstring{\hlc[orange!40]{Background and knowledge gaps}}{Background and knowledge gaps}}\label{sec:1_gaps}
Assessing and increasing the capacity of LVDNs to host LCTs relies on three building blocks: knowledge of the network and its data, a sufficiently accurate network model, and a mitigation measure that acts on the binding constraint. Research on each of these blocks is extensive, yet it is fragmented, and four knowledge gaps remain:
\begin{enumerate}[leftmargin=*, label=\textbf{G\arabic*.}, topsep=2pt, itemsep=2pt]
    \item \textbf{Limited empirical evidence on DSO practice.} Smart meter roll-out and the digitalisation of LVDNs are widely studied from an academic perspective, but surveys of DSOs are scarce, cover few operators, or focus on a single country. As a result, it remains unclear which operational data DSOs actually use, which power quality issues they encounter most frequently, and where academic assumptions depart from practice.
    \item \textbf{Unexploited potential of operational data for LVDNs.} Data-driven methods (e.g.\ hosting capacity analysis, state estimation, forecasting) are applied by DSOs, yet a gap persists between the approaches used in practice and the advanced methods proposed in the literature, as the latter face barriers to deployment at low voltage. Moreover, the concrete opportunities that operational data offers for monitoring and actively managing LVDNs have not been consolidated from the DSO viewpoint.
    \item \textbf{Modelling simplifications undermine hosting capacity assessment.} Impedance parameters of LV cables are frequently unavailable or simplified (e.g.\ neglecting mutual coupling or the neutral conductor), whilst hosting capacity studies are often deterministic. These directly determine the calculated voltage violations, and an accurate impedance model combined with a probabilistic hosting capacity assessment is a prerequisite for reliably evaluating mitigation measures.
    \item \textbf{Phase balancing is rarely evaluated in terms of hosting capacity.} Dynamic phase balancing is mostly studied at feeder level or for imbalance mitigation as such. Its effect on the probabilistic hosting capacity, its scaling with the number of devices installed at customer level, and its position relative to feeder-level balancing and conventional reinforcement have not been quantified.
\end{enumerate}

\section[Research question and objectives]{\texorpdfstring{\hlc[yellow!40]{Research question and objectives}}{Research question and objectives}}\label{sec:1_rq_obj}
This dissertation aims to mitigate the need for grid reinforcement in LVDNs by developing methods to reliably assess the impact of LCTs, and evaluating operational measures that maintain secure operation at higher LCT penetration. Focusing on dynamic phase balancing, this research addresses the following research question:

{\setlength{\fboxsep}{8pt}\noindent\fbox{%
    \parbox{\dimexpr%
        \linewidth-2\fboxsep-2\fboxrule}%
        {\textit{\textit{To what extent can dynamic phase balancing of single-phase customers raise the hosting capacity of low-voltage networks to accommodate more low-carbon technologies, and thereby defer grid reinforcement?}}}}
        }%

\vspace{2mm}
Answering this question requires two steps, which form the research objectives of this dissertation and are formulated according to the SMART criteria (Specific, Measurable, Achievable, Relevant and Time-bound). \autoref{tab:1_objectives} specifies for each objective the deliverable and a measurable success criterion.

\begin{table}[htbp]
    \centering
    \caption{Research objectives and their measurable success criteria.}
    \label{tab:1_objectives}
    \small%
    \begin{NiceTabular*}{\linewidth}{p{0.08\linewidth}p{0.38\linewidth}p{0.45\linewidth}}
    \toprule
    \textbf{ID} & \textbf{Objective} & \textbf{Success criterion} \\
    \midrule
    \textbf{Obj.\,1} &
    Review and quantify, probabilistically and on real networks, how low-carbon technologies degrade voltage quality and/or thermal limits, and establish which modelling fidelity and which network factors govern the outcome (Ch.~\ref{chap:chapter_2}--\ref{chap:chapter_5}). &
    (a) The DSO practice and the reported power quality issues are documented through a systematic review and a survey of European DSOs (48 respondents). (b) The deviation in the number of voltage violations between the full three-phase four-wire impedance model and the commonly used simplifications is quantified on benchmark and real networks. (c) Deterministic and probabilistic hosting capacity are compared on five networks, and the factors governing the binding constraint are identified. \\
    \addlinespace
    \midrule
    \textbf{Obj.\,2} &
    Quantify the hosting capacity gain obtained by customer-level phase switching, how it scales with the number of devices and the selection of the end-users equipped, and to what extent it allows existing grid assets to be used better and reinforcement to be deferred (Ch.~\ref{chap:chapter_6}--\ref{chap:chapter_7}). &
    (a) The gain is expressed as the shift of the probabilistic hosting capacity curve, i.e.\ the change in the median hosting capacity $\Lambda_{50}$, relative to a no-switching reference, for an increasing number of devices (PV and EV, on two real networks). (b) The effect on neutral current and voltage compliance is benchmarked against feeder-level phase balancing and cable overlay on a real network, and compared with field-measured evidence. \\
    \bottomrule
    \end{NiceTabular*}
\end{table}

\section[Research contributions]{\texorpdfstring{\hlc[yellow!40]{Research contributions}}{Research contributions}}
The research objectives are addressed through a set of contributions, which collectively form the core outcomes of this thesis. Each contribution addresses one of the knowledge gaps identified in \autoref{sec:1_gaps} and serves one of the two research objectives. The contributions are summarised below, and \autoref{tab:1_mapping} maps them to the objectives, the chapters and the publications on which these chapters build.
\begin{enumerate}[leftmargin=*, label=\textbf{Contr.\,\arabic*.}, topsep=2pt, itemsep=2pt]
    \item Empirical investigation of the contemporary utilisation of operational data and which use cases emerge from the digitalisation of distribution networks, based on a systematic review \hlc[pink]{and a questionnaire-based survey of DSO} practices (\autoref{chap:chapter_2}, \autoref{chap:chapter_3}).
    \item Investigating the opportunities that emerge from operational data, e.g.\ smart meter data, to enhance the understanding and management of LVDNs (\autoref{chap:chapter_2}, \autoref{chap:chapter_3}).
    \item Reviewing load flow modelling approaches and quantifying their implications for the accuracy of the \hlc[pink]{calculation} outcomes (\autoref{chap:chapter_4}, \autoref{chap:chapter_5}).
    \item Developing and validating a model-based approach to assess and mitigate power quality-related issues by deploying phase switching devices at customer level, and benchmarking it against alternative methods (\autoref{chap:chapter_6}, \autoref{chap:chapter_7}).
    
\end{enumerate}

\begin{table}[htbp]
    \centering
    \caption{Contributions mapped to objectives, chapters and publications.}
    \label{tab:1_mapping}
    \small
    \begin{NiceTabular*}{\linewidth}{@{}p{0.195\linewidth}p{0.04\linewidth}p{0.05\linewidth}p{0.60\linewidth}@{}}
    \toprule
    \textbf{Contribution} & \textbf{Obj.} & \textbf{Ch.} & \textbf{Publication} \\
    \midrule
    Contr.\,1 (\textbf{G1}) \& Contr.\,2 (\textbf{G2}) & 1 & \ref{chap:chapter_2}--\ref{chap:chapter_3} & \textit{Distribution networks in transition: A European survey on challenges and opportunities} (Renewable and Sustainable Energy Reviews, 2026)\\
    Contr.\,3 (\textbf{G3}) & 1 & \ref{chap:chapter_4}--\ref{chap:chapter_5} & \textit{An approach to the impedance modelling of low-voltage cables in digital twins} (Electric Power Systems Research, 2022) \\
    Contr.\,4 (\textbf{G4}) & 2 & \ref{chap:chapter_6} & \textit{Smart meter-based re-phasing for voltage imbalance enhancement through topology reconstruction} (IEEE ISGT Europe, 2023) \\
     & 2 & \ref{chap:chapter_7} & \textit{Dynamic phase balancing for voltage quality improvement in LV networks: Field trial results} (CIRED Workshop, 2026) \\
    \bottomrule
    \end{NiceTabular*}
\end{table}

\section{Thesis structure and organisation}
\begin{figure}[htbp]
    \centering
    \includegraphics[width=\textwidth]{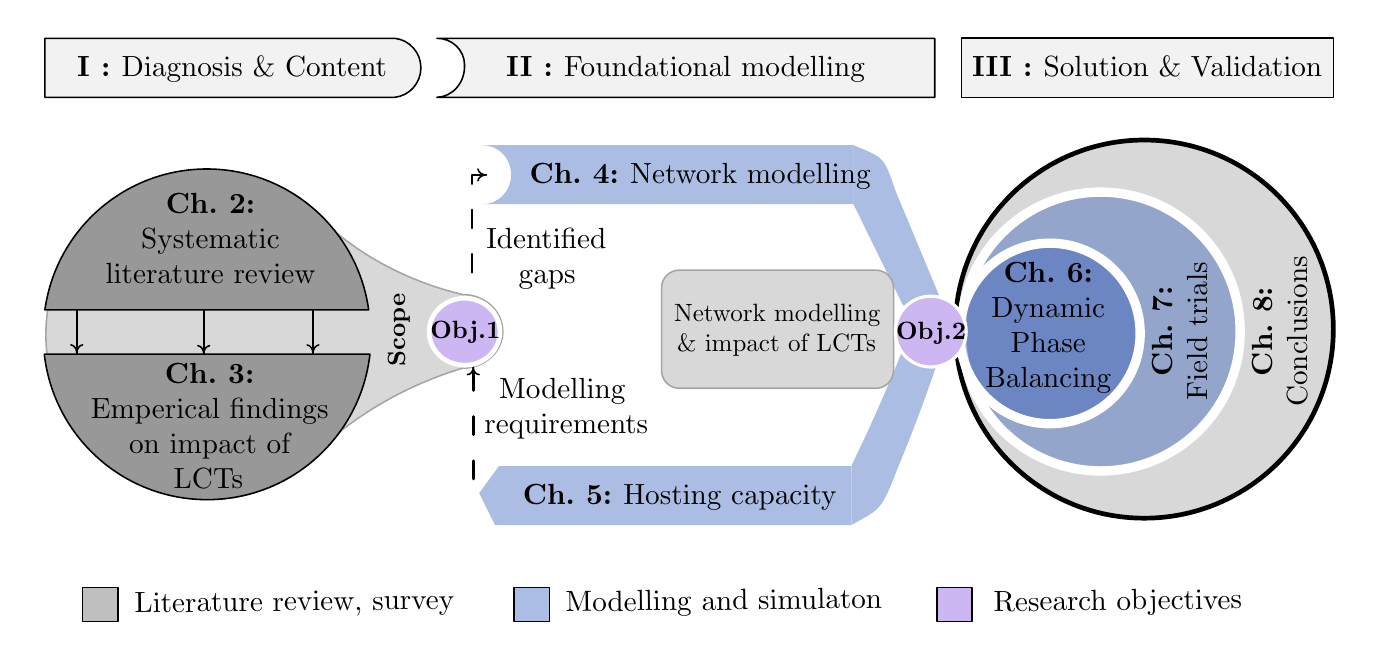}
    \caption{Outline of the dissertation.}
    \label{fig:1_2}
\end{figure}

Beyond the introduction, this dissertation consists of \hlc[cyan!30]{7} chapters, each of which addresses a specific aspect of the research question and objectives. The structure of the dissertation is designed to provide a comprehensive understanding of the research context, methodology, and findings. The chapters are structured as shown in \autoref{fig:1_2}, and are briefly described as follows:\\

\textbf{\autoref{chap:chapter_2}} provides a combined questionnaire-based survey of 48 European DSOs and a systematic literature review on the digitalisation of LVDNs. To this end, the chapter examines the challenges associated with the smart meter roll-out, the contemporary utilisation of operational data across five application domains, and the development of data-driven methods ranging from hosting capacity analysis to distribution system state estimation. In addition, technical, organisational, regulatory, economic, and human-factor barriers hindering the large-scale adoption of these methods are identified, and gaps between academic research and DSO practices are highlighted, setting the stage for the subsequent chapters.

\textbf{\autoref{chap:chapter_3}} examines the role of operational data in the assessment and mitigation of operational stability issues in LVDNs. To this end, the chapter introduces the key stability metrics, namely voltage deviations, current congestion and transformer overloading, and investigates their frequency and root causes based on the survey findings. Additionally, it illustrates how operational data enables DSOs to transition from a complaint-driven approach towards proactive monitoring and mitigation, supported by concrete deployment examples from European network operators, and concludes with targeted recommendations to bridge the gap between academic research and DSO practice.

\textbf{\autoref{chap:chapter_4}} addresses the impedance modelling of low-voltage cables, which is a fundamental prerequisite for accurate load flow analysis and the assessment of LCT impacts on LVDNs. Despite its importance, this aspect is frequently overlooked or approximated in practice. Therefore, the chapter derives the impedance matrices via the Modified Carson's equations, examines common simplifications (i.e.\ the Kron reduction and sequence impedance model), and quantifies their implications for voltage accuracy through different use cases.

\textbf{\autoref{chap:chapter_5}} formalises the concept of hosting capacity (HC) and contrasts the deterministic and probabilistic paradigms for quantifying the impact of LCTs on LVDN grid stability, in particular voltage quality. The chapter first develops a deterministic HC formulation, in which LCT capacity is scaled by a penetration factor and evaluated against the network's operational constraints. The chapter then extends this framework to a probabilistic setting, treating LCT location, size, and load demand allocation as random variables within a Monte Carlo, quasi-static time-series simulation, from which HC curves and risk-based percentiles are derived.

\textbf{\autoref{chap:chapter_6}} introduces the concept of dynamic phase balancing as an operational solution to mitigate phase imbalance and voltage quality degradation caused by uneven phase loading. The chapter formalises this through customer-level phase switching, \hlc[yellow!40]{quantifies its effect on the probabilistic HC for an increasing number of devices,} and proposes a data-driven smart meter-based surrogate for when accurate network models are unavailable.

\textbf{\autoref{chap:chapter_7}} benchmarks the proposed phase balancing approach at customer-level against conventional reinforcements such as cable overlay, and with dynamic phase balancing at feeder-level. Using a real-world UK residential distribution network as a case study, the approaches are evaluated across key performance indicators, including voltage imbalance, neutral current, and voltage magnitude compliance, with field trial results validating the simulation framework.

\textbf{\autoref{chap:chapter_8}} concludes this dissertation by summarising the key contributions and providing prospective recommendations for future research directions.  
\clearpage

\subsection*{Selected use cases}
Since the properties of the considered LV network significantly affect the outcome of a load flow analysis and the effectiveness of a proposed strategy for mitigating voltage limit non-compliance; or current imbalance due to LCT integration, a range of LVDNs are studied, with their properties summarised in \autoref{tab:studiedNetworks}. The complexity of a network depends on the number of loads, the number of nodes and on its topology (e.g.\ amount of feeders). 

The IEEE EU LV Test Feeder (Ntwk.\,IEEE\,EULV) is a radial benchmark network commonly used to analyse the behaviour of algorithms on low-voltage distribution networks~\cite{IEEE_Datasets}. Similarly, the Electricity Northwest Ltd.\ network (Ntwk.\,ENWL\,1) is part of the Low Voltage Network Solutions project~\cite{ENWL_Datasets}, which was developed to understand the impact of DERs, with the aim of investigating how the proposed solutions scale. Notably, this network \hlc[pink]{includes} the `Ntwk.\,IEEE\,EULV'. Both networks are supported by the open-source network modelling software {\normalsize{\texttt{OpenDSS}}}~\cite{Dugan2011} and were therefore deliberately selected to ensure reproducibility of the proposed solutions. Accordingly, to support the impedance modelling as detailed in \autoref{chap:chapter_4}, we include the impedance values provided by Heidari \textit{et al.}~\cite{Heidari_Datasets} for these benchmark LVDNs. Unless explicitly stated otherwise, all power-flow simulations throughout this thesis are performed in {\normalsize{\texttt{OpenDSS}}} through the python extension {\normalsize{\texttt{DSS-Python v}}}$0.15.7$.

It should be noted, however, that both open-source networks (Ntwk.\,IEEE\,EULV and Ntwk.\,ENWL\,1) employ a multi-grounded neutral by default, which \hlc[cyan!30]{differs from Belgian practice. To ensure a consistent earthing assumption across all networks,} the neutral was modified to be grounded exclusively at the substation transformer prior to any simulation. Furthermore, the initial Ntwk.\,ENWL\,1 configuration encompasses four feeders, with each feeder being designated a separate transformer. As a consequence, a modification was implemented to ensure that all feeders are connected to the same transformer.

\begin{figure}[htbp]
    \centering
    \includegraphics[width=0.6\textwidth]{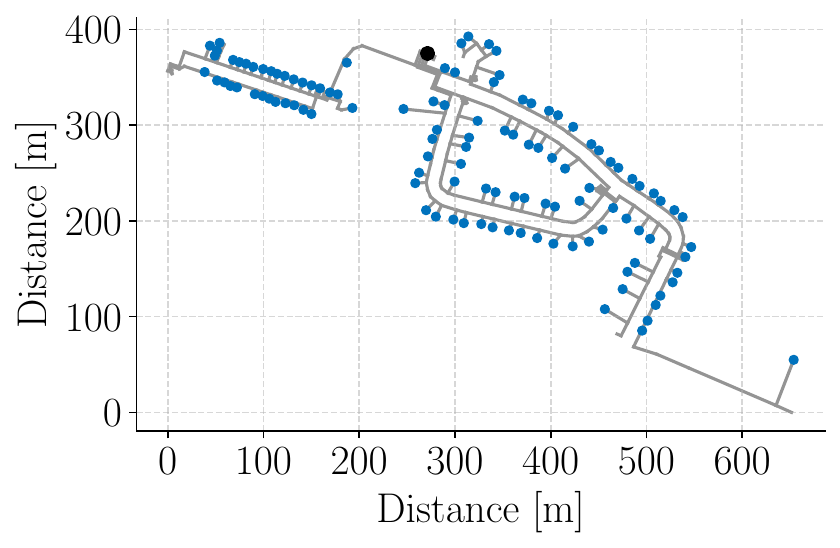}
    \caption{Topology of Ntwk.\,Fluv.\,Ckt-2.}
    \label{fig:1_3}
\end{figure}

\begin{figure}[htbp]
    \centering
    \includegraphics[width=0.6\textwidth]{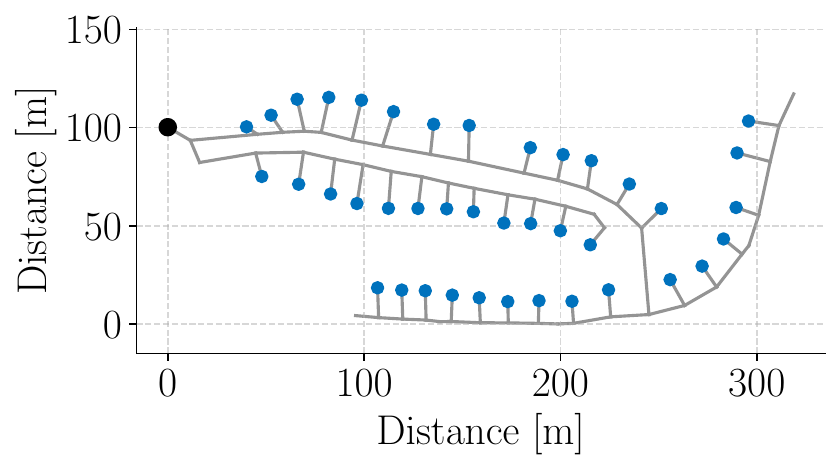}
    \caption{Topology of Ntwk.\,UKPN.}
    \label{fig:1_4}
\end{figure}

Three additional real networks were provided by DSOs as test cases within the scope of this thesis: `Ntwk.\,Fluv.\,Ckt-1'; `Ntwk.\,Fluv.\,Ckt-2' (illustrated in \autoref{fig:1_3}); and `Ntwk.\,UKPN'. The first two were obtained from the Fluvius System Operator CV as representative circuits for Flanders, Belgium. The latter was provided by UK Power Networks Ltd.\ (shown in \autoref{fig:1_4}) as a real network in London, United Kingdom, and was selected for field trials of the phase switch system (PSS, described in \textbf{\autoref{chap:chapter_7}}), making it a suitable test case for benchmarking individual phase balancing against feeder-level phase balancing.

\begin{table}[htbp]
	\begin{threeparttable}
		\caption{Networks studied in this thesis and the chapters in which they appear.}
		\label{tab:studiedNetworks}
        \footnotesize%
		\begin{tabular*}{\linewidth}{@{}lp{0.05\linewidth}p{0.05\linewidth}>{\centering\arraybackslash}p{0.05\linewidth}>{\centering\arraybackslash}p{0.16\linewidth}>{\centering\arraybackslash}p{0.045\linewidth}>{\centering\arraybackslash}p{0.045\linewidth}>{\centering\arraybackslash}p{0.045\linewidth}>{\centering\arraybackslash}p{0.045\linewidth}>{\centering\arraybackslash}p{0.04\linewidth}@{}}
			\toprule
            \textbf{Name ntwk.}       & \textbf{Loads} & \textbf{Nodes} & \textbf{Feeder} & \textbf{Length$^\ast$\,[m] $\left(d_{f}^{\mathrm{avg}}, d_{f}^{\max}\right)$} & \textbf{Ch.\,\ref{chap:chapter_4}} & \textbf{Ch.\,\ref{chap:chapter_5}} & \textbf{Ch.\,\ref{chap:chapter_6}} & \textbf{Ch.\,\ref{chap:chapter_7}} & \textbf{Ref.} \\
			\midrule
            IEEE\,EULV.    & 55    & 906   & 1     & (171.3, 293.7)  & $\bullet$     & $\bullet$ &           &      & \cite{IEEE_Datasets} \\
            Fluv.\,Ckt-1.  & 91    & 242   & 5     & (234.9, 433.1)  & $\bullet$     & $\bullet$ & $\bullet$ &      & $[-]$ \\
            Fluv.\,Ckt-2.  & 113   & 348   & 5     & (264.6, 723.3)  &               & $\bullet$ & $\bullet$ &      & $[-]$ \\
            ENWL\,1.       & 200   & 3145  & 4     & (208.8, 651.0)  & $\bullet$     & $\bullet$ &           &      & \cite{ENWL_Datasets} \\
            UKPN.          & 40    & 90    & 1     & (240.6, 425.0)  &               & $\bullet$ &           & $\bullet$ & $[-]$ \\
			\bottomrule
		\end{tabular*}
    \end{threeparttable}
    \begin{tablenotes}
    \footnotesize
    \item $^\ast$ The average and maximum feeder lengths are denoted by $d_{f}^{\mathrm{avg}}$ and $d_{f}^{\max}$, respectively. In the case of networks with only one feeder, $d_{f}^{\mathrm{avg}}$ is calculated by considering the radial branches of that feeder. 
	\item $[-]$ indicates the network was provided exclusively for this research and therefore cannot be made publicly available.
	\end{tablenotes}
\end{table}

%% file: Chapters/chapter_2.tex

\chapter{European distribution networks in transition: A digital journey}\label{chap:chapter_2}
\chaptermark{Distribution networks in transition}
\setlength{\epigraphrule}{0pt}
\setlength{\epigraphwidth}{0.75\textwidth}
\epigraph{\flushright\textit{``Without data, you're just another person with an opinion.''}}{\textemdash\ W. Edwards Deming}

\vspace{-2mm}

\section{Introduction}
Amidst the growing integration of LCTs, significant complexity has been added to grid management, reshaping the strategies distribution system operators employ for grid observation and planning. This chapter investigates the evolving role of distribution system operators, focusing on their challenges and digitalisation strategies, particularly in maintaining operational stability and leveraging operational data for control and decision-making within LVDNs. By combining a targeted questionnaire-based survey with a systematic literature review, the findings reveal that a persistent gap exists between academic advancements and practical implementations. In doing so, it affords a unique large-scale perspective on current practices, data limitations, and discrepancies in modelling approaches, alongside emerging concerns regarding power quality degradation. Notably, data (telecom) congestion has been identified as the primary smart meter issue, whilst occasional to frequent occurrences of overvoltage were reported by survey respondents. Despite these challenges, successful implementations of automated end-user disconnection using operational data demonstrate promising use cases. By mapping these findings against academic research, this chapter identifies key misalignments and highlights technical and organisational barriers that hinder the leverage of operational data. In brief, this chapter offers evidence-based recommendations to various stakeholders to accelerate the digitalisation of LVDNs.

This chapter is based on work previously published in the following journal article~\cite{Cleenwerck2026}, and therefore includes some verbatim excerpts from that publication: \textit{\textcolor{gray}{R. Cleenwerck, et al. ``Distribution networks in transition: A European survey on challenges and opportunities'', Renewable and Sustainable Energy Reviews, Vol. 234, 116885, 2026, doi: 10.1016/j.rser.2026.116885}}


\section{Background}
Traditionally, grid resilience has been managed through costly grid reinforcements (e.g.\ increased transformer rating, cable overlays)~\cite{Saele2023, Lersch2025}. In contrast, the EU Directive 2019/944~\cite{EU2019158125} emphasises the role of DSOs in adopting cost-effective alternatives, including flexibility measures. The shift encourages the optimal use of the available hosting capacity (HC), thereby reducing the need for physical upgrades. To quantify the maximum penetration level of LCTs at which the \hlc[pink]{distribution network operates within its operational limits}, both researchers and DSOs commonly rely on the HC method~\cite{Deakin2019, Bollen2005}. Whilst some treat it as a deterministic metric~\cite{Ismael2019, Mulenga2020}, recent studies highlight its temporal and spatial variability, thereby necessitating more granular, data-driven approaches. Accordingly, hosting capacity should be redefined as a temporal-spatial limit reflecting the additional load or injection a grid can accommodate at a specific time. Such metric is instrumental in estimating the available headroom for the uptake of LCTs~\cite{Edmunds2021}. More recently, data-driven approaches emerge~\cite{McGarry2023} where geographic information system (GIS) data is used to evaluate the impact of LCT uptake on thermal overload, voltage excursions (i.e.\ over- and undervoltage), phase imbalance and HC limits. 

Although HC assessment literature is extensive, representative networks are less common, while these are imperative to propose scalable solutions as elaborated in subsequent chapters. In recent years, several articles have made significant contributions to the field. For instance, Guo \textit{et al.}~\cite{Guo2023} conducted a rigorous techno-economic review of LVDNs and parametrised them. Economic parameters related to LV grid components are also included. Ref.~\cite{Rigoni2015} applies clustering to obtain a set of representative feeders from residential LV feeders, while~\cite{Mateo2018} collected data from DSOs to construct synthetic networks aligned with DSO indicators. Yet, the most representative synthetic LV networks to assess the LCT's uptake in terms of scalability are presented in~\cite{Hartvigsson2021,Hartvigsson2021bis}. Ideally, if confidentiality permits, representative non-synthetic LVDNs can be obtained~\cite{Koirala2020,Taye2024}.

\subsection{State-of-the-art and gaps} 
To rigorously assess the implications of LCTs on LV grids, it is imperative to establish an understanding of the present-day practices adopted by DSOs. This necessitates a thorough evaluation of prevailing network inadequacies, which will inform the formulation of strategies to support LCT integration and mitigate potential grid impacts. In this context, CIGR\'{E}~\cite{cigre2019} surveyed 19 DSOs in 2019 to investigate the functionalities of smart meters (SM), focusing on general configuration (granularity, measured data) and the existing and emerging use cases. However, only six European DSOs participated, which precludes the drawing of generic conclusions at EU-level. Subsequently, authors in~\cite{ciredwg2021} also distributed a survey, offering valuable insights into SM data availability, implementation progress and control functionalities. While the state-of-the-art monitoring and control techniques are examined, it lacks a description of the methodologies employed. The most extensive investigation to date, was conducted by the European Commission's Joint Research Centre through its DSO Observatory program~\cite{JRC_dso_obs_20, JRC_dso_obs_22, JRC_dso_obs_24}, which reports on digitalisation~\cite{Vitiello2022}, the uptake of LCTs and associated challenges such as capacity constraints. While the DSO Observatory aims to identify regulatory gaps and inform policy-makers~\cite{Prettico2022}, this chapter seeks to identify gaps between academia and the industry and provide recommendations. Ref.~\cite{Belay2021} explores the differences between utilities' needs and the perceptions held by solution providers (e.g.\ technology developers or researchers). However, it does not explicitly address the barriers associated with specific use cases. Additionally, our findings include empirical evidence of the frequency and origins of power quality disturbances, as reported by the participating DSOs. Given that power quality constitutes an umbrella term, the scope of this chapter is deliberately confined to those phenomena on which DSOs place the greatest operational and strategic emphasis, namely voltage-related disturbances (overvoltage, undervoltage and voltage imbalance) and operational stability aspects including transformer overloading and current congestion~\cite{Haque2017, Jaskolski2025}. These issues are prioritised due to their high societal relevance, as they directly inform daily monitoring practices and underpin long-term investment decisions, thereby exerting a substantial influence on grid management and associated societal costs.

Recently, DSOs have raised concerns or even witnessed instances of grid congestion, notably in the Netherlands. Tomar \textit{et al.}~\cite{tomar2021} identified key technical barriers through a survey of Dutch DSOs. However, as highlighted in~\cite{dewinkel2025}, the proposed solutions may give rise to issues of injustice warranting further policy attention. Given the complex causal relationships with technical barriers and the influence on grid performance metrics, policy recommendations for the digitalisation of LVDNs demand cross-domain expertise~\cite{Vilaplana2025}. Within this framework, Monaco \textit{et al.}~\cite{Monaco2024} examined the barriers to DSO digitalisation, categorising them as technical, organisational, regulatory, economic and human-factor related. Regarding the applications of artificial intelligence (AI), Barja-Martinez \textit{et al.}~\cite{Barja-Martinez2021} identified AI techniques relevant for LVDNs and explored the interrelationships among various data-driven energy services. Similarly, Athanasiadis \textit{et al.}~\cite{Athanasiadis2024} investigated SM data use cases, classifying them into online or offline applications, and outlined their contributions to the different grid performance metrics. The findings presented herein not only discuss the role of AI applications but also assess the DSO readiness to adopt these promising data-driven techniques. To emphasise the contributions of the research, we provide a comparison of the relevant literature in \autoref{tab:2_1}.
\begin{table*}[htbp]
    \centering
    \caption{Comparison of the relevant literature.}
	\label{tab:2_1}
    \footnotesize%
    {\setlength{\tabcolsep}{2.5pt}
    \begin{NiceTabular}{l|cccccc|[tikz=dashed]ccc|[tikz=dashed]c}
         & \Block{1-6}{Survey-based} & & & & & & & & \Block{1-2}{Literature} & This\\
         & \cite{cigre2019} & \cite{ciredwg2021} & \cite{JRC_dso_obs_24} & \cite{Belay2021} & \cite{tomar2021} & \cite{Monaco2024} & \cite{Guo2023} & \cite{Barja-Martinez2021} & \cite{Athanasiadis2024} & work \\
        \midrule
        \textbf{Publication year}           & 2019 & 2021 & 2025 & 2021 & 2021 & 2024 & 2023 & 2021 & 2024 & \hlc[pink]{2026} \\
        \textbf{No. of respondents (EU-27)} & 7          & 13           & 68            & 20\tabularnote{\textbf{N.B.} Includes 10 countries (nine from EU); precise EU-27 count not disclosed.} & 4 & 21\tabularnote{\textbf{N.B.} Reports 21 DSO representatives, but not necessarily representing distinct DSOs.}                        & ---  & ---  & ---  & 40 \\
        \textbf{No. of respondents (Total)} & 19         & 19           & 68            & 21 & 4 & 21          & ---  & ---  & ---  & 48 \\
        \textbf{Digitalisation}             & \checkmark & \checkmark & \checkmark & \checkmark & \checkmark & \checkmark &   & \checkmark  & \checkmark & \checkmark\\
        \textbf{Use cases of SMs}           & \checkmark & \checkmark   & \checkmark    & \checkmark &   &             &      & \checkmark  & \checkmark & \checkmark\\
        \textbf{Applications of AI}         &            &              &               &  &  &             &      & \checkmark  & \checkmark & \checkmark\\
        \textbf{LVDN characterisation}      &            &              & \checkmark    &  &  &             & \checkmark         &       &    & \checkmark\\
        \textbf{Grid performance metrics}   &            &              &               & & \checkmark &    &      &             & \checkmark & \checkmark\\
        \textbf{Challenges due to LCTs}     &            &              & \checkmark    & & \checkmark &    &      &             &            & \checkmark\\
        \textbf{Technical barriers}         & \checkmark &              & \checkmark    & \checkmark & \checkmark      & \checkmark  &      & \checkmark &       & \checkmark\\
        \textbf{Policy recommendations}     &            &              & \checkmark    & &   & \checkmark  &      &             &            & \checkmark\\
        \textbf{Academia--DSOs gap}         &            &              &               & \checkmark &  &             & \checkmark  &      &            & \checkmark\\
        \bottomrule
    \end{NiceTabular}
    }
\end{table*}

\subsection{Contributions of the review}
Despite growing academic interest, practical implementation of data-driven methods remains limited. Many DSOs lack accurate digital twin models or smart meter data, while researchers frequently employ non-representative LV networks, emphasising the differing pace of advancement between both. Through a targeted questionnaire-based survey, we aim to uncover the operational challenges DSOs face at low-voltage and propose recommendations to support scalable LCT integration, by seeking to address the following research questions:
\begin{description}
    \item[RQ1:] What are the state-of-the art operational data use cases and how mature are DSOs in integrating them?
    \item[RQ2:] To what extent are LVDNs currently facing power quality deterioration, and how does operational data support DSOs in addressing this?
    \item[RQ3:] What are the challenges and discrepancies between DSOs and academic research regarding the applications of operational data?
\end{description}
As illustrated in \autoref{tab:2_1}, research on the utilisation of operational data by DSOs seldom covers the challenges of LCTs. Additionally, novel techniques to evaluate and mitigate power quality problems are subject of extensive research, but a comprehensive assessment of the existing issues network operators are confronted with, is currently missing. To this end, this chapter is directly linked to \textbf{Contr.\,1.}:
\begin{itemize}
	\item Assessing the problems encountered during the data gathering process and which DSO-oriented use cases for operational data are applied by grid operators;
    \item Evaluating the contemporary operational stability concerns of DSOs in depth, by means of a questionnaire-based survey (with follow-up interviews) and complemented by a systematic literature review;
    \item Reviewing the modelling approaches adopted by network operators in the context of digitalisation and their associated challenges;
    \item Identifying the primary factors contributing to the discrepancy between academic research and DSO practices.
\end{itemize}

\section{Data collection}
\subsection{Methodology}
\begin{figure}[htbp]
	\centerline{\includegraphics[width=\linewidth]{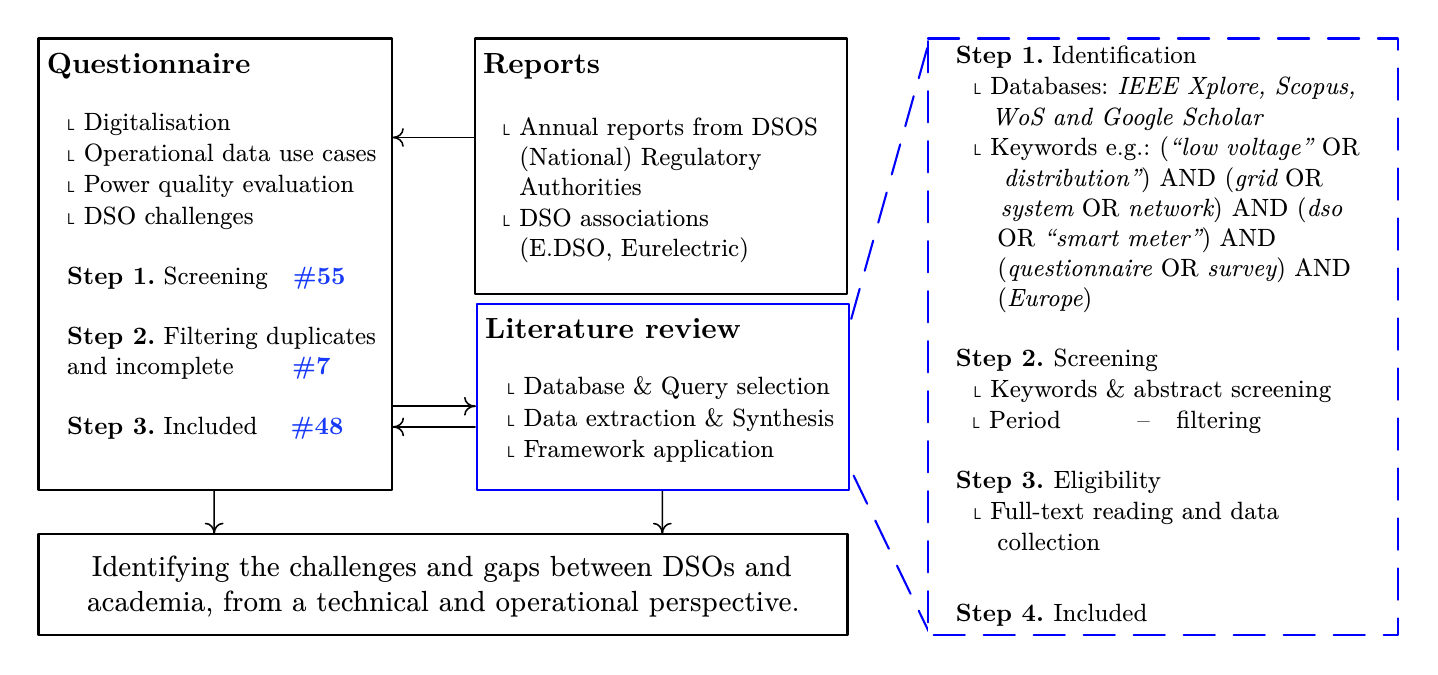}}
	\caption{Overview of the systematic review methodology and the literature review process.}
	\label{fig:2_1}
\end{figure}

The data collection was based on three methods: (1) a questionnaire-based survey that was digitally distributed; (2) reports from network operators, European DSO associations and policy documents from governments; and (3) a review of the relevant existing scientific literature as shown in~\autoref{fig:2_1}. The questionnaire consisted of seventeen questions beginning with information about the respondents so that they could be categorised and conclusions drawn. \hlc[pink]{The questions fell into four technical categories}: (i) the digitalisation of the LVDN; (ii) the applications of the operational data, e.g.\ smart meter data; (iii) the deployment of LCTs and their impact on the grid; and (iv) open questions regarding the modelling and design rules applied by DSOs, and the challenges they encounter. \hlc[cyan!30]{The complete questionnaire is provided in}~\autoref{app:C_questionnaire}. First a screening step involved cross-validating or correcting certain fields against annual reports from the DSOs themselves. For instance, fields such as {\footnotesize \texttt{`smart meter deployment'}} were fact-checked against reports from regulatory authorities or DSO associations. Second, a filtering process was applied to omit duplicate or incomplete responses. In cases where multiple submissions were received from the same company, we selected the response based on organisational role and relevance. \hlc[cyan!30]{To contextualise the survey responses, follow-up interviews were held with several respondents. The resulting insights are reported qualitatively in the discussion sections and are explicitly marked as such, as they reflect the views of individual DSOs.} Next, a literature review was conducted to compare the use cases of operational data as found in literature with the applications considered by DSOs. The systematic approach relied on the PRISMA method~\cite{Moher2009}, as depicted in~\autoref{fig:2_1}.

\subsection{About the respondents}
\begin{figure}[H]
	\centerline{\includegraphics[width=0.7\linewidth]{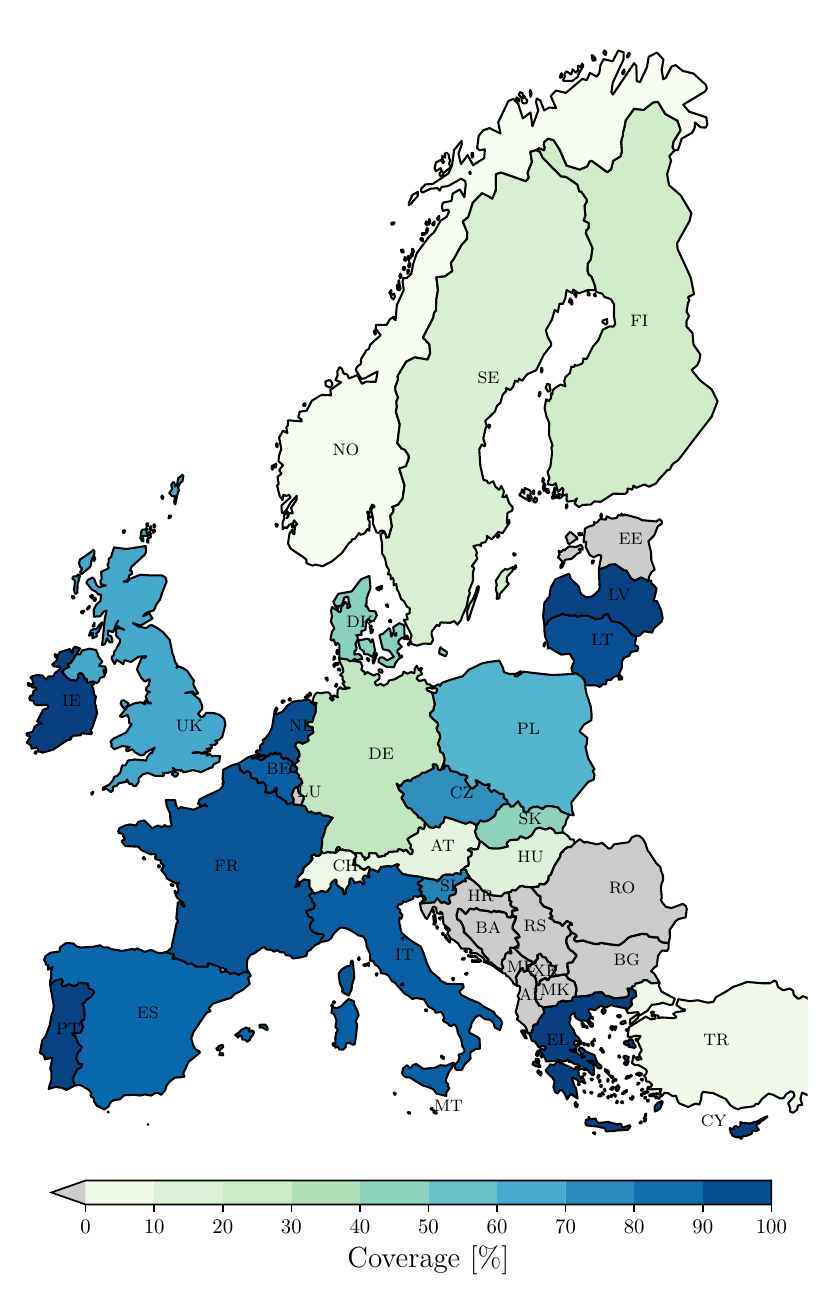}}
	\caption[Spatial distribution of the respondents, with the coverage of connected customers at country-level.]{Spatial distribution of the respondents (using the NUTS-0 dataset~\cite{eurostat_gisco}). The colour palette indicates the coverage of connected customers at country-level.}
	\label{fig:2_2}
\end{figure}

\begin{figure}[htbp]
	\centerline{\includegraphics[width=0.6\linewidth]{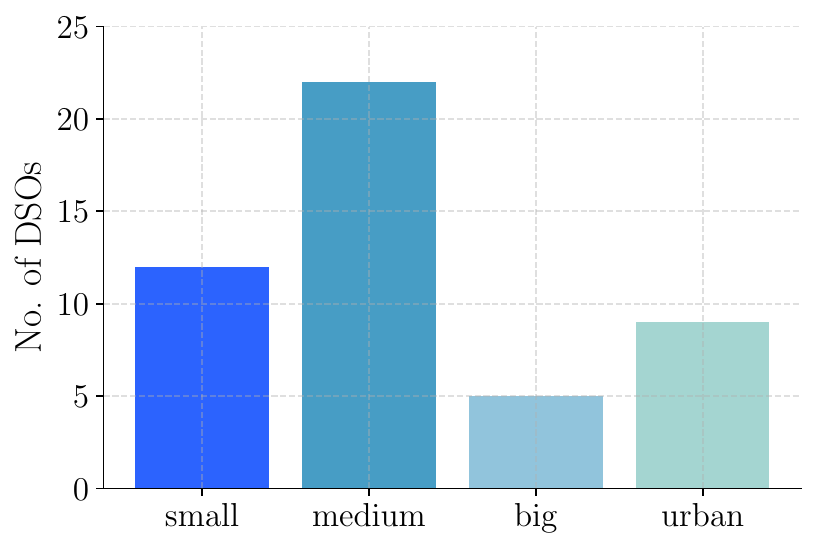}}
	\caption{Categorisation of the responding DSOs, based on the service area and customer base size.}
	\label{fig:2_3}
\end{figure}

Following the data filtering procedure (\autoref{fig:2_1}), data were collected from 48 DSOs based in 25 countries, collectively serving approximately 193.1 million customers. As some of the respondents are from non-EU Member States (MS), certain questions were less applicable; however, these responses nonetheless demonstrate how other countries compare. For anonymity and confidentiality reasons, specific information about the DSOs cannot be disclosed. The survey was conducted over a six-month period, from March 2024 to August 2024 and the geographic distribution of the respondents is illustrated in~\autoref{fig:2_2}. 
As summarised in~\autoref{tab:2_2}, certain countries exhibit a disproportionate ratio of respondents relative to the number of DSOs. This can be attributed to the respondent being an inter-municipal company that represents several DSOs, owned by a municipality or regional authority. Accordingly, the share of connected customers represented by each country's respondent(s) is reported to support a more robust statistical interpretation. While the total number of DSOs in the surveyed region exceeds 2500, only 182 serve a customer base higher than 100\,000~\cite{JRC_dso_obs_20} and are thus subject to the unbundling rules. 
\begin{table}[H]
	\begin{threeparttable}
		\caption{Collected responses per country and their respective customer coverage. \textit{\textcolor{gray}{Italicised: countries outside EU-27.}}}
		\label{tab:2_2}
        \footnotesize%
        \begin{tabular*}{\linewidth}{@{}p{0.22\linewidth}p{0.17\linewidth}p{0.15\linewidth}p{0.17\linewidth}p{0.18\linewidth}l@{}}
			\toprule
			\textbf{Country} & \textbf{\myhashtag{Responses}} 		& \textbf{\myhashtag{DSOs}}		& \textbf{\myhashtag{Customers}~\cite{EUDSOEntitymap2024}} 	& \textbf{Coverage} \\
			\midrule
			Austria          & 2     & 124   & 4.9M  & 11\%    \\
            Belgium          & 3     & 16    & 6.3M  & 90\%    \\
            Bulgaria         & 0     & 4     & 4.6M  & 0\%       \\
            Croatia          & 0     & 1     & 2.5M  & 0\%       \\
			Cyprus           & 1     & 1     & 0.6M  & 100\%     \\
			Czech Republic, the      & 2     & 252   & 6.2M  & 74\%    \\
			Denmark          & 1     & 38    & 3.2M  & 47\%    \\
            Estonia          & 0     & 32    & 0.6M  & 0\%       \\
            Finland          & 2     & 77    & 3.8M  & 23\%    \\
			France           & 1     & 138   & 42.0M & 93\%    \\
			Germany          & 2     & 866   & 52.2M & 29\%    \\   
			\textcolor{gray}{\textit{United Kingdom, the}}          & \textcolor{gray}{\textit{4}}    & \textcolor{gray}{\textit{8}}    & \textcolor{gray}{\textit{31.7M}~\cite{ukgov2023}} & \textcolor{gray}{\textit{66\%}}    \\
			Greece           & 1     & 1     & 7.7M  & 100\%     \\
			Hungary          & 1     & 6     & 7.5M  & 14\%    \\
			Ireland, Republic of     & 1     & 1     & 2.4M   & 100\%   \\ 
			Italy            & 2     & 123   & 37.1M & 90\%    \\
			Latvia           & 1     & 10    & 1.1M  & 99\%      \\
			Lithuania        & 1     & 5     & 1.9M  & 95\%    \\
            Luxembourg       & 0     & 5     & 0.3M  & 0\%       \\
            Malta            & 0     & 1     & 0.3M  & 0\%       \\
			Netherlands, the         & 3     & 6     & 9.0M  & 95\%    \\
			\textcolor{gray}{\textit{Norway}}      & \textcolor{gray}{\textit{1}}    & \textcolor{gray}{\textit{129}}  & \textcolor{gray}{\textit{3.1M}~\cite{Saele2023}} & \textcolor{gray}{\textit{1\%}}    \\           
			Poland           & 3     & 231   & 19.1M & 61\%    \\
			Portugal         & 1     & 13    & 6.5M  & 99\%    \\
            Romania          & 0     & 8     & 9.4M  & 0\%       \\
			Slovakia         & 1     & 146   & 2.7M  & 45\%    \\
			Slovenia         & 3     & 5     & 0.8M  & 78\%    \\
			Spain            & 6     & 333   & 29.6M & 87\%    \\
			Sweden           & 2     & 150   & 5.6M  & 17\%    \\
			\textcolor{gray}{\textit{Switzerland}} & \textcolor{gray}{\textit{2}}    & \textcolor{gray}{\textit{617}~\cite{Lonergan2022, Mari2025}}  & \textcolor{gray}{\textit{5.1M}}     & \textcolor{gray}{\textit{6\%}} \\ 
			\textcolor{gray}{\textit{Turkey}}      & \textcolor{gray}{\textit{1}}    & \textcolor{gray}{\textit{21}}   & \textcolor{gray}{\textit{44.9M}}    & \textcolor{gray}{\textit{4\%}} \\ 
            \midrule
            \textbf{EU-27}   & \textbf{40}   & \textbf{2593}     & \textbf{267.8M}   & \textbf{64\%} \\ 
            \textbf{Total}   & \textbf{48}   & \textbf{3368}     & \textbf{352.7M}   & \textbf{55\%} \\
			\bottomrule
		\end{tabular*}
	\end{threeparttable}
\end{table}
The surveyed network operators exhibit considerable variation in terms of operating voltages, number of connected customers and coverage of their service area. In this respect, the DSOs were categorised in accordance with the methodology outlined in~\cite{JRC_dso_obs_22}. For analytical purposes, DSOs operating within an area comprising less than $1500$\,km² are categorised as urban grid operators. Conversely, for larger areas, the DSO classification is based on the number of customers it serves. Accordingly, the term `\textit{small}' is used to delineate entities with less than 1 million customers, `\textit{medium}' for those serving between 1--10 million and finally those exceeding 10 million are categorised as `\textit{big}'. In alignment with the aforementioned classification, this study encompasses 12 small, 22 medium, 5 big and 9 urban DSOs as shown in \autoref{fig:2_3}.

\section{Smart meters: roll-out, data governance and challenges}
In accordance with the Third Energy Package, MSs were required to commence the implementation of SMs. This study also considers former MS the United Kingdom, as well as Norway, Switzerland and Turkey for which a cost-benefit analysis regarding SM roll-out is not applicable. Participating DSOs were asked to self-evaluate the SM roll-out within their perimeter, the results are compared to the latest findings from ACER\footnote{\textbf{ACER:} Agency for the Cooperation of Energy Regulators} and CEER\footnote{\textbf{CEER:} Council of European Energy Regulators} 2024 retail market study~\cite{ACER2024}. Accordingly, our findings revealed a comparatively higher penetration level in Poland and a lower level in the UK. This is attributable to the sample of responding DSOs, which does not cover the whole area. Another interesting aspect to consider, is the granularity of the time intervals, which significantly affects the applicability of operational data~\cite{Athanasiadis2024}. Consistent with the European Commission's recommendation 2012/148/EU~\cite{EU2012148}, MSs reached a general consensus to adopt a 15-minute update frequency for SM readings. The latter allows the information to be used to achieve energy savings via e.g.\ demand response (DR) schemes. In practice, while the reading intervals are not uniformly mandated at a 15-minute resolution, the majority of the countries have adopted this interval. Nonetheless, notable deviations emerged. For instance, one urban Czech DSO reported 15min, a small Finnish DSO indicated 5min; and big DSOs in Spain and Germany reported 15min. The latter were mainly privately owned by international investment firms, active in other countries. \autoref{tab:2_3_SM_rollout} summarises the SM deployment and the sampling intervals adopted by each country.
\begin{table}[htbp]
    \caption{Smart meter roll-out and sampling intervals.}
    \label{tab:2_3_SM_rollout}
    \footnotesize%
    \centering
    \begin{tabular}{@{}lll@{}}
        \toprule
        \textbf{Country} & \textbf{Deployment} & \textbf{Granularity} \\ 
        \midrule
        Austria 		& 94\%	& 15min \\
        Belgium 		& 37\%	& 15min \\
        Cyprus			& 1\%	& 30min \\
        Czech Republic, the     & 4\%	& 60min \\
        Denmark 		& 100\%	& 60min	\\
        Finland 		& 100\%	& 15min \\
        France 			& 100\%	& 15min \\
        Germany 		& 1\%	& 60min \\
        \textcolor{gray}{\textit{United Kingdom, the}}				& \textcolor{gray}{\textit{53\%}}	& \textcolor{gray}{\textit{30min}} \\
        Greece 			& 4\%	& 15min \\
        Hungary 		& 10\%	& 15min \\
        Ireland, Republic of 	& 73\%	& 15min \\
        Italy 			& 100\%	& 15min \\
        Latvia 			& 100\%	& 15min \\
        Lithuania 		& 48\%	& 15min \\
        Netherlands, the 	& 92\%	& 15min \\
        \textcolor{gray}{\textit{Norway}} 			& \textcolor{gray}{\textit{100\%}}	& \textcolor{gray}{\textit{60min}} \\
        Poland 	        & 34\%	& 15min \\
        Portugal 		& 92\%	& 15min \\
        Slovakia 		& 19\%	& 15min \\
        Slovenia 		& 92\%	& 15min \\
        Spain 			& 99\%	& 60min \\
        Sweden 		 	& 100\%	& 15min \\
        \textcolor{gray}{\textit{Switzerland}} 	& \textcolor{gray}{\textit{29\%}}	& \textcolor{gray}{\textit{15min}} \\
        \textcolor{gray}{\textit{Turkey}}	        & \textcolor{gray}{\textit{2\%}}	& \textcolor{gray}{\textit{60min}} \\
        \bottomrule
    \end{tabular}
\end{table}

To facilitate data-driven services, access to historical data is crucial, regardless of the data handling policy. Therefore, the Electricity Directive 2019/944~\cite{EU2019158125} mandates that relevant stakeholders have unrestricted access to SM data. These policies are categorised into three models: (i) \textit{DSO as market facilitator (DMF)}, whereby DSOs fulfil the role of a regulated entity, bearing responsibility for the collection, processing and provision of access to historical SM recordings through data hubs; (ii) \textit{Centralised Data Hub (CDH)}, involving a central communication platform that interacts with all stakeholders, which inherently is non-discriminatory; and (iii) \textit{Data Access-point Manager (DAM)}, where a commercial entity provides data handling services. The selected policy greatly affects the usability of operational data by DSOs and since DSO regulation is a national prerogative, MSs possess the autonomy to select their preferred policy \cite{EU2019158125}. Finally, regarding the issues pertaining to the SM data gathering process, four categories were discerned:
\begin{enumerate}
	\item Power line communication or telecom congestion takes the crown, with 47\% of the DSOs identifying it as the primary issue, representing the most prevalent challenge reported. A principal contributing factor is the excessive volume of data transmitted through wired networks that were not originally designed for such traffic.
	\item Limited coverage of the cellular communication network ranked second (30\%), predominantly affecting rural and remote areas, while roaming possibilities are restricted for border regions. In addition to the communication network (principally the responsibility of a third-party provider), respondents occasionally mentioned a weak Narrowband Internet of Things (NB-IoT) signal due to the SMs being installed indoors (mainly in the UK). Another reason is the phasing out of the GPRS services.
	\item To a lesser extent, complications related to the SMs themselves were delineated, including both invalid or missing meter readings and hardware failures, which to some extent required a reactivation of the SM by the network operator.
	\item Data privacy concerns were mainly identified by British DSOs, due to the implementation of the UK Data Protection Act and the Data Access and Privacy Framework. However, individual interviews revealed that privacy often hindered use cases of operational data \hlc[pink]{for DSOs outside the UK, even though they did not report it as an issue in the questionnaire.}
\end{enumerate}
Remarkably, 19\% of the respondents indicated they do not encounter issues. This group predominantly comprised DSOs with a limited operating area or modest customer base (i.e.\ urban and small DSOs respectively). By contrast, big DSOs within this subset had a relatively marginal SM roll-out (${<}\,15$\%), or were already engaged in the deployment of second generation SMs. Article 59(1) of the EU Directive 2019/944, stipulates that national regulatory authorities (NRAs) submit periodic reports on the performance of DSOs concerning smart grid developments and founded on a series of indicators. In this regard, Rodriguez-Perez \textit{et al.}~\cite{Rodriguez-Perez2024} recently proposed a novel set of performance indicators to objectively evaluate the DSO's extent of digitalisation. Their methodology encompasses three fundamental components: (i) the actuators and sensors, (ii) the connectivity, and (iii) the data processing; collectively constituting the digital culture of a DSO. Incorporating these metrics on a EU-level would facilitate comparison of the advancements and challenges DSOs face.

\section{Use cases of operational data}
The range of potential applications for advanced metering infrastructure (AMI), including smart meters is extensive and diverse. These applications are well documented in the literature, addressing a variety of topics pertinent to a diverse set of stakeholders, ranging from end-users \cite{Yildiz2017} to aggregators, flexibility providers \cite{Gkatzikis2013}, and DSOs \cite{Al-Wakeel2017, Gerdroodbari2023}. However, developing and operating distribution grid energy services requires massive amounts of heterogeneous data which is not solely provided by AMI, but also from supervisory control and data acquisition (SCADA) systems, or micro phasor measurement units (µPMU). Aforementioned advanced sensor devices are being classified as operational data sources, referring to information extracted from the distribution grid measurement devices~\cite{Barja-Martinez2021}. A comparative overview of the three types of measuring devices is presented in \autoref{tab:2_4}.\\
\begin{table}[htbp]
	\begin{threeparttable}
		\caption{Comparison of the measurement devices.}
		\label{tab:2_4}
        \footnotesize%
		\begin{tabular*}{\linewidth}{@{}p{0.08\linewidth}p{0.11\linewidth}p{0.11\linewidth}p{0.11\linewidth}p{0.44\linewidth}l@{}}
			\toprule
			\textbf{Category} & \textbf{Level} & \textbf{Sample rate} & \textbf{Parameters} & \textbf{Application}\\
			\midrule
			SCADA & Substation-level & 2$\sim$5s &  $\left|U\right|$, $P$, $Q$ & Measurement and control (e.g.\ send control command to switching devices), fault detection, and communication.\\     
            \rowcolor{gray!10}µPMU & Substation \& Feeder-level & $>$ 512/s &  $\underline{U}$, $\underline{I}$, $P$, $Q$, PF & Achieve a better visibility (in real-time) of the distribution network. DSOs can use the data from µPMUs as input for the SCADA system.\\
            AMI & Customer-side & 15min up to 1h & $\left|U\right|$, $\left|I\right|$, $E$, $P$, $Q$ & Besides its main purpose (i.e.\ billing), AMI can be used for near-real time control through demand response schemes.\\
			\bottomrule
		\end{tabular*}
	\end{threeparttable}
    \begin{tablenotes}
    \footnotesize
	\item \textit{Legend:} $\left|\,\cdot\,\right|$: magnitudes; $(\underline{\cdot})$: phasor measurements; $(\cdot)$: rms-values; $\mathbf{P}$, $\mathbf{Q}$: active and reactive power; $\mathbf{E}$: energy; $\mathbf{PF}$: power factor; $\mathbf{U}$: voltage; $\mathbf{I}$: current.
	\end{tablenotes}
\end{table}
\clearpage

On the question whether they had a SCADA system, µPMUs, AMI or similar measurement devices in place to control and monitor their assets, participating DSOs responded as follows:
\begin{itemize}
    \item Approximately 90\% utilise SCADA systems\hlc[green!30]{, predominantly at the MV level, although some DSOs have extended it to (parts of) the LV network};
    \item 17\% have µPMUs in place, corresponding to the 21\% observed by the JRC (2020,~\cite{JRC_dso_obs_20});
    \item 70\% indicate to use AMI as control and monitoring device;
    \item 30\% mentioned other/additional devices (e.g.\ automatic meter reading or power quality meters).
\end{itemize} 

\begin{figure}[htbp]
	\centerline{\includegraphics[width=0.8\textwidth]{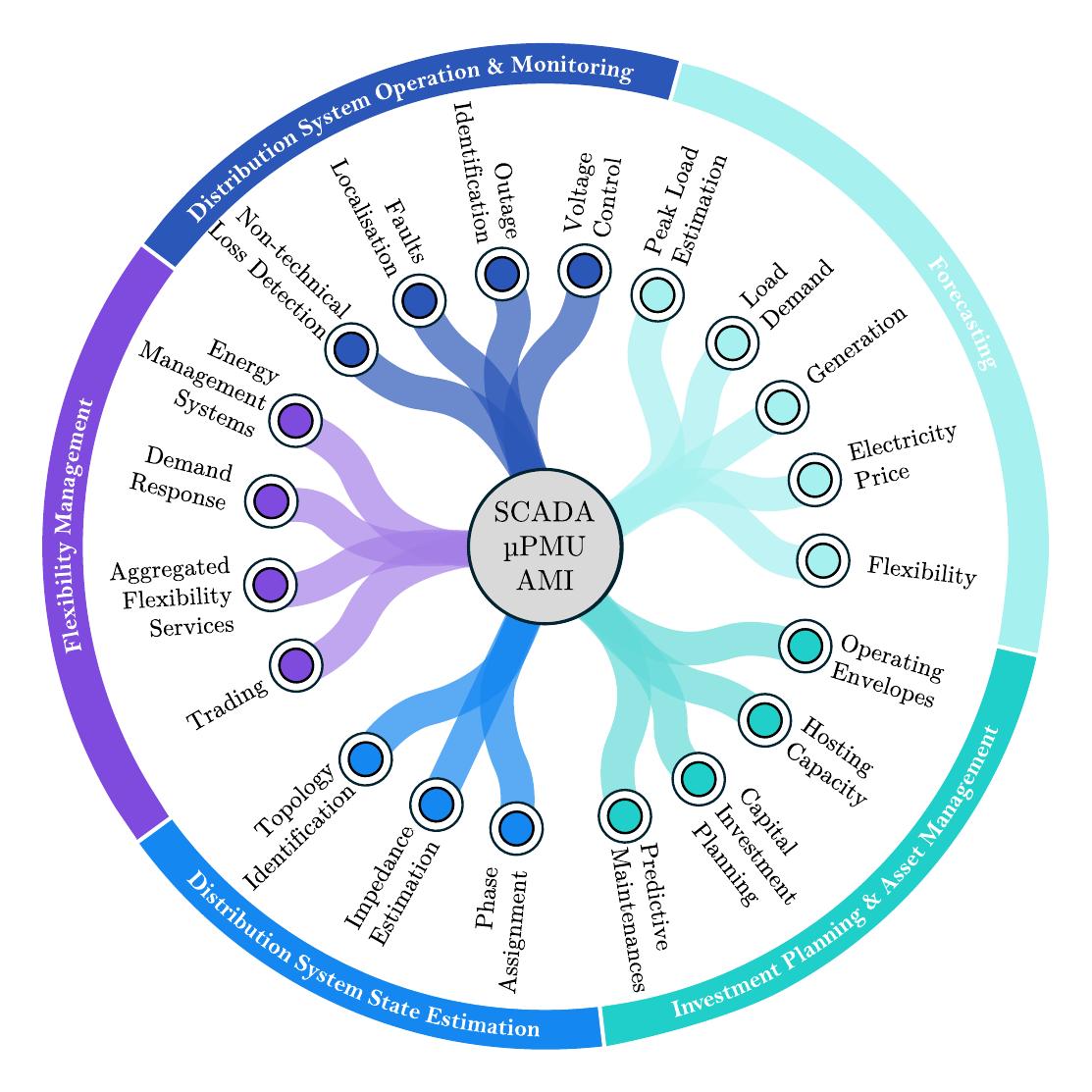}}
	\caption{Taxonomy of operational data applications.}
	\label{fig:2_4} 
\end{figure}

Through a meticulous literature review, several distribution network-oriented topics using operational data have been identified~\cite{Athanasiadis2024, Barai2015, Bahmanyar2016, Barja-Martinez2021}, embracing: (i) \hlc[cyan!30]{distribution} system operation \& monitoring, (ii) investment planning \& asset management, (iii) distribution system state estimation (DSSE), (iv) forecasting, and (v) flexibility management. Each of these categories is characterised by specific services that necessitate different measurement units from the operational data. While some topics may overlap, distinctions between subcategories are maintained to ensure clarity, even if the boundaries are sometimes fine or nuanced. \autoref{fig:2_4} visualises the taxonomy of the dominating distribution network-oriented topics.

\subsection{\texorpdfstring{\hlc[cyan!30]{Distribution}}{Distribution} system operation \& monitoring}
\subsubsection*{Voltage control}\vspace{-1em}
\hlc[green!30]{MV networks} have traditionally been monitored and controlled through SCADA systems, where the main functions are telemetry, event logging and remote control of switching devices. The SCADA system receives the data from data acquisition devices such as remote terminal units and/or programmable logic controllers systems~\cite{Sayed2017}. \hlc[green!30]{In practice, SCADA coverage typically ends at the primary substations and MV feeders. Secondary substations and LV feeders are only seldom equipped with real-time monitoring, so LVDNs have historically been operated with little or no visibility beyond the MV/LV transformer.} Controlling the voltage of LVDNs is nowadays riddled with challenges due to the nature of renewable energy sources. Therefore, traditional methods such as OLTCs, step voltage regulators, static VAR compensators including D-STATCOMs may require to operate more frequently~\cite{Dong2018}. Consequently, the active management of distribution networks must be conducted in a manner that harnesses the advantages offered by the emerging operational data. Mahmud \textit{et al.}~\cite{Mahmud2016} differentiate between three types of control strategies: centralised control; decentralised autonomous control; and decentralised coordinated control. In the context of a centralised control approach such as network reconfigurations, it is anticipated that data from the different network components will be readily available, typically provided by SCADA. The low-observability of LVDNs is a common occurrence, necessitating DSSE as a compensatory measure~\cite{Akrami2022}. A more suitable classification method of active network management schemes is presented by Kong \textit{et al.}~\cite{Kong2020}, where a source-network-load ternary structure is proposed. In this view, the `network' component is regarded as a discrete entity, characterised by coordinated voltage control strategies (e.g.\ on-load tap changers or OLTCs), shunt compensation (e.g.\ capacitor banks) and network reconfigurations. The `source' component pertains to active and reactive power curtailment, while the `load' can be managed through demand-side management and DR schemes, both located at the end-users.\newline
The efficacy of network reconfiguration is demonstrated in \cite{Hachemi2024}, indicating that significant voltage enhancements can be achieved through reconfigurations in conjunction with D-STATCOMs, as compared to D-STATCOMs alone. Similarly, Ayrir \textit{et al.}~\cite{Ayrir2023} illustrate the on-line operation of switches, under various load variations with the objective of achieving a resilient network. In their study, Long \textit{et al.}~\cite{Long2016} evaluated a constant set-point control, a time-based control and a remote monitoring-based control strategy for OLTC transformers located in the United Kingdom. Meanwhile, the source component is exemplified in \cite{Stetz2014}, where active and reactive power control of PV inverters are studied and compared to the operation of an OLTC transformer by means of a techno-economic assessment. To include fairness in the active power curtailment, an alternative approach based on the interaction between the prosumers and the distribution grid is presented in \cite{Eihab2024}. Following the interaction between the network user and the DSO, Vanin \textit{et al.}~\cite{Vanin2022} propose a mixed-integer linear programming approximation to mitigate the voltage congestion in LVDNs, by considering network limitations and the user preferences.

\subsubsection*{Outages identification and localisation}\vspace{-1em}
Zhao \textit{et al.}~\cite{Zhao2013} propose a Bayesian probabilistic model to detect real-time outages via AMI data and provides insights on the optimal allocation of sensor devices. Ref.~\cite{Hosseini2018} presents an alternative approach based on multi-label support vector machines. While fault localisation could a priori be classified as DSSE, this chapter classifies the identification and localisation of faults among the monitoring of the \hlc[cyan!30]{distribution} system. The low-observability combined with the nature of LVDNs, i.e.~(i) radial structure, (ii) non-uniform distribution lines lengths and cross-sections, and (iii) imbalanced loads and/or generation across the phases, makes outage localisation a complex task. To tackle these obstacles, Sapountzoglou \textit{et al.}~\cite{Sapountzoglou2020} developed a deep learning methodology that allows detecting and localising outages regardless of the grid characteristics. Finally, Akrami \textit{et al.}~\cite{Akrami2022} approach the low-observability problem from a different angle, proposing a sparse tracking linear DSSE method through the use of differential phasors and applying it to three-phase \hlc[cyan!30]{distribution} systems. To this end, the authors divided the state variables into four types based on their group sparsity priorities and identified an event zone beforehand to support the DSSE with unknown vectors. 

\subsubsection*{Non-technical loss detection}\vspace{-1em}\label{ssec:NTLs}
Losses occurring at the distribution level are classified as either technical or non-technical, with the distinction being that non-technical losses (NTLs) correspond to unaccounted energy not attributable to Joule losses in lines, transformers, or other network equipment. Specifically, NTLs reflect energy withdrawn from the grid but not billed, e.g.\ meter tampering or bypassing \cite{Jene-Vinuesa2024} and are commonly categorised as electricity theft. Yet, unmeasured street lighting or unlicensed DERs also fall within this subcategory. According to \cite{Messinis2018}, NTL \hlc[pink]{detection} can be organised into three categories, i.e.\ data-oriented, network-oriented and hybrid, depending on the origin of the data. Data-oriented refers to methods using consumer-related data from SMs, while network-oriented refers to data provided by LVDN equipment and techniques such as power flows. Finally, the hybrid category integrates concepts from both classes. For instance, Jen\'{e}-Vinuesa \textit{et al.}~\cite{Jene-Vinuesa2024} present a hybrid algorithm to detect and classify frauds by providing features such as the duration; the magnitude; and the type, derived from both, SMs' and transformers' active power measurements. Moghaddass \textit{et al.}~\cite{Moghaddass2018} provide anomaly-related insights through the correlations of response count variables from SMs. To this end, a response count variable is defined as a variable representing the total number of binary events based on power quality and voltage sag characteristics. Authors of Ref.~\cite{Wang2024} present a two-stage methodology to identify electricity theft and achieve high-accuracies for regions lacking labels. \autoref{tab:2_5} summarises the applications of operational data for \hlc[cyan!30]{distribution} system operation and monitoring.
\begin{table}[htbp]
	\begin{threeparttable}
		\caption{Use cases of operational data for \hlc[cyan!30]{distribution} system operation and monitoring.}
		\label{tab:2_5}
        \footnotesize%
		\begin{tabular*}{\linewidth}{@{}p{0.23\linewidth}p{0.58\linewidth}p{0.2\linewidth}@{}}
			\toprule
			\textbf{Subcategory}		& \textbf{Short description}   & \textbf{Refs.} \\
			\midrule 
            Voltage control             & Network reconfigurations                      & \cite{Hachemi2024, Ayrir2023} \\
                                        & OLTC transformers and capacitor banks         & \cite{Long2016}  \\   
                                        & Active and/or reactive power of PV inverters  & \cite{Stetz2014, Eihab2024}  \\ 
                                        & Incentive-based demand response               & \cite{Vanin2022} \\
            Outage identification       & Decoupling combined with a Bayesian inference & \cite{Zhao2013} \\
                                        & Supervised model using AMI data               & \cite{Hosseini2018} \\
            Faults localisation         & Supervised model to identify and localise outages   & \cite{Sapountzoglou2020}  \\
                                        & Compensation theorem to identify event zone   & \cite{Akrami2022} \\
            Non-technical loss          & Active power profiles from SM and transformer & \cite{Jene-Vinuesa2024} \\  
            detection                   & SM response count variables                   & \cite{Moghaddass2018} \\
                                        & Two-step approach using transfer learning     & \cite{Wang2024} \\
			\bottomrule
		\end{tabular*}
	\end{threeparttable}
\end{table}
\subsubsection*{Discussion on \hlc[cyan!30]{distribution} system operation \& monitoring}\vspace{-1em}
Although advanced AI models for fault localisation, anomaly detection, and voltage control are actively researched, large-scale deployment by DSOs remains limited. Key barriers include a lack of skilled personnel, inadequate infrastructure, fragmented data systems, and regulatory constraints (e.g.\ reactive power control~\cite{Maudoux2024}). \hlc[cyan!30]{In follow-up interviews,} DSOs also questioned the scalability and whether the incremental accuracy gains justify the cost. For example, narrowing fault location from hundreds to tens of metres rarely impacts restoration logistics, as labour and civil works dominate outage costs. \hlc[cyan!30]{In our interpretation, the deployment of} widespread sensors and complex algorithms adds operational burdens that DSOs struggle to replicate at scale. Transparency is another concern: NRAs require explainable, auditable methods, yet many academic models are too opaque for regulatory approval. \hlc[cyan!30]{We further argue that} EU interoperability rules further complicate adoption, as DSOs are cautious of sharing granular smart meter data that could erode their informational advantage. Ref.~\cite{Kerckhove2024} proposes a scalable reconfiguration method, but its reliance on detailed network models may hinder implementation. Despite these challenges, OLTC applications are growing, but high costs remain a barrier for certain DSOs. Encouragingly, DSOs are exploring operational data for NTL detection, with the `last gasp' as a typical example mentioned by respondents.

\subsection{Investment planning \& asset management}
Metering and data collection enhance network operation and inform maintenance and investment decisions. Accurate condition monitoring of the assets is essential for preventive maintenance scheduling, and can significantly reduce costs and more importantly, prevent outages~\cite{Sarajcev2020}. Data from SCADA systems can play a role to estimate failure probabilities~\cite{Zambrano2023}. Since DSOs are required to adopt long-term planning vis-à-vis their investments, long-term forecasting enables a systematic weighing of passive measures (e.g.\ grid reinforcements) against active flexibility measures~\cite{Saldana-Gonzalez2024}, a process rooted in HC studies. To this end, Damianakis \textit{et al.}~\cite{Damianakis2025} provide an extensive literature review on HC studies, covering all kinds of LCTs. Similarly, Benzerga \textit{et al.}~\cite{Benzerga2024} tackle the HC concept from a definitional perspective and propose a unified definition, while Koirala \textit{et al.}~\cite{Koirala2022} benchmarked deterministic and stochastic HC calculations for PV systems. Furthermore, the authors propose a framework that could assist DSOs in defining appropriate uncertainties.

Accompanied by a transition in scenery characterised by the prevalence of LCTs, DSOs are now encouraged to contemplate a paradigm shift, exploring more adaptable HC limits in lieu of rigid constraints that currently govern grid operations. In fact, the flexible limits, designated as dynamic operating envelopes (DOEs), represent a convex set of active and reactive power that can be consumed or generated, while preserving the network within its safe operational range~\cite{Attarha2021, Lankeshwara2023}. Consequently, DOEs determine feasible time-varying import and export limits in real-time or in advance (e.g.\ 24-hour forecast) at the customer's connection point or for an aggregated pool of customers in a designated area. Therefore, the utilisation of DOEs facilitates the optimal integration of LCTs in a grid, while avoiding violations (e.g.\ over- and undervoltage, thermal stress of lines and transformers). Eventually, calculated envelopes are disseminated to aggregators who must adhere to them when managing their DER portfolios.

\subsubsection*{Discussion on \hlc[cyan!30]{distribution} system planning \& asset management}\vspace{-1em}
\hlc[cyan!30]{Survey responses show that} the majority of DSOs continue to rely on rule-based approaches for predictive maintenance and long-term investment planning, \hlc[cyan!30]{which points to} a persistent gap between industry practice and academic research. Scaling advanced data-driven solutions is hindered by limited access to high-quality training data, alongside concerns over data privacy and cybersecurity. While Ref.~\cite{Becker2025} includes substantial volumes of SM data, the authors acknowledge representativeness bias, as 15min recordings are self-activated by more engaged households. Furthermore, these dwellings are predominantly newer and equipped with LCTs. DSOs are also reluctant to share granular or synthetic datasets, as this may weaken their role as data stewards. \hlc[cyan!30]{In our view,} synthetic data initiatives risk undermining trust and accountability without clear governance frameworks. In planning, most respondents adopt deterministic worst-case snapshots for HC \textendash\ maximum demand and maximum generation \textendash\ due to their simplicity and evident justification during regulatory audits. Although academia promotes probabilistic HC and DOEs to enhance DER integration, these methods face scalability and transparency challenges. Oversizing cables and transformers remains common, as infrastructure works dominate \hlc[cyan!30]{the overall} costs, rendering hyper-accurate peak forecasts economically irrelevant. Probabilistic models, while technically superior, are harder to justify to regulators, creating approval hurdles. Recent research, however, stresses the potential of operational data to support probabilistic approaches and DOEs, offering greater grid flexibility.

\subsection{Distribution system state estimation}\label{ssec:DSSE}
Accurate state estimations are crucial for the effective operation of distribution systems. However, this task is often hindered by unreported network reconfigurations~\cite{Cavraro2015} and erroneous phase connectivity registrations in the operator's GIS platform~\cite{Guzman2018}. These inaccuracies can lead to unpredictable consequences such as false alarms, voltage deterioration risks, suboptimal optimisation, and ambiguous planning actions~\cite{Krsman2017}. To address these challenges, the integration of operational data has proven to be a key catalyst. However, the data used for DSSE are often susceptible to errors~\cite{Bragantini2024, Geth2024bis}, necessitating a pre-processing stage to detect anomalies and exclude erroneous measurements~\cite{Akagic2023}. Similarly, GIS-based state estimations are also prone to inaccuracies, such as discontinuities in network lines or unknown starting and ending nodes~\cite{Antic2024}. In this context, three thematic clusters have been delineated: topology identification, impedance estimation, and phase assignment.

\subsubsection*{Topology identification}\vspace{-1em}
The poor visibility of LVDNs stems from the scarcity of measurement devices and the high variability of network configurations. Consequently, topology identification emerges as a primary application and can be further divided into: (i) meter-to-transformer mapping~\cite{Cook2022}; (ii) switch configuration~\cite{Bolognani2023}; and (iii) phase connectivity~\cite{Garcia2023}. Analogous to~\cite{Deka2024} and given its significance, the present study disaggregates phase connectivity from topology identification and treats it as a distinct section.
The first category of approaches relies on static GIS data to reconstruct the topology~\cite{Tomaselli2023, Guzman2017, Liu2025}. Conversely, the second category embraces operational data. For instance, linear regression is used in~\cite{Zhang2020} to reconstruct the grid topology, without prior knowledge. Ref.~\cite{Ma2022} demonstrates the application of µPMUs and SMs to identify the topology of a network by proposing a framework depending on the characteristics of the measurement data, nodal voltages and currents. By incorporating physical constraints on line parameters and a variable slack bus voltage, the authors proved this enhanced the identification of suitable pairings between metered nodes, thereby improving the accuracy of topology estimation~\cite{Flynn2023}. Fang \textit{et al.}~\cite{Fang2024} propose a recursive grouping approach based on the sensitivity between voltages at one node and currents at another, reflecting the electrical weighted distance between a pair of nodes. Authors in~\cite{deJongh2024} bridge the gap between the three designated DSSE clusters. To this end, de Jongh \textit{et al.} developed an algorithm that relies on voltage and current measurements at the feeder level to estimate the switch states of the known configuration of the grid. Similarly,~\cite{Marulli2021} solved the topology reconstruction problem by combining voltage and current data at each phase of the MV/LV substation with the available SMs, thus focusing on solutions for networks with limited observability. Finally,~\cite{Chen2022} also investigated the influence of measurement noise.

\subsubsection*{Impedance estimation}\vspace{-1em}
Accurate line impedances estimations (LIE) are directly related to the performance of the \hlc[cyan!30]{distribution} system operation and monitoring, as well as to the settings of protection relays~\cite{Pegoraro2018, Mortazavi2018} and are often part of a broader-scoped DSSE workflow, where the topology is also being estimated~\cite{deJongh2024,Yu2019}. Researchers in~\cite{Cunha2020} approximate LIE as a linear problem, omitting the non-linear physics that characterise LVDNs. Nevertheless, the results obtained have proven to be satisfying, provided that a sufficient amount of historical data is available to train the models. A two-step LIE approach via nodal active and reactive power and voltage magnitudes is presented in~\cite{Liao2024}, where the first step consists of assessing the admittance matrix. The second step involves Newton-Raphson iterations to correct the values. Unlike the former, Ref.~\cite{Zhao2024} tackles the LIE problem for both single and three-phase LVDNs by utilising SM data. In addition to estimating the phase line impedances, Zhao \textit{et al.}~\cite{Zhao2024} propose a hierarchical-multiple regression model that is able to retrieve the self-impedance of the neutral line, and apply it on a three-phase four-wire system. In~\cite{Vanin2023}, both line lengths and the impedance matrix are investigated. Both methods are built on a three-phase static framework using unbalanced power flow equations, whereas the authors assume the phase connectivity and the global topology to be known.

\subsubsection*{Phase assignment}\vspace{-1em}
Following the discussion in \autoref{ssec:DSSE}, effective planning necessitates accurate models, as erroneous phase connections significantly compromise model precision and consequently the estimation of available network capacity. Moreover, inaccuracies can lead to adverse outcomes, exacerbating voltage imbalance constraints due to the misallocation of loads. As discussed in~\cite{Li2021}, utility GIS platforms may contain incorrect or incomplete phase data. Before the introduction of SMs, DSOs typically addressed these discrepancies by dispatching technicians for on-site verification \textendash\ a method that is not only labour-intensive but also economically not efficient. This highlights the need for more advanced, data-driven approaches which improve the network identification and reliability. To ascertain the phase connectivity,~\cite{Li2021} proposes a spectral clustering algorithm based on voltage measurements from SMs. However, the authors acknowledge the limitation of their work as they consider single-phase consumers only. In contrast, Refs.~\cite{Bolognani2023, Lee2022, Jimenez2020} approach the phase identification problem from a three-phase point of view. In this context, data-segmentation approaches employing voltage measurements from SMs have garnered significant popularity, with linear regression or the establishment of covariance or correlation matrices being the most widely adopted methods. However, when multiple substations are present in the dataset, the correlation analysis can be prone to misallocated relationships of end-users, particularly when the voltage measurements from different substations are closely aligned. This issue was explored in~\cite{Lee2022}, under two scenarios: (i) where the meter phase labels were known and (ii) for unlabelled meters. The meter-to-transformer association and the phase identification were studied in~\cite{Jimenez2020}, by exploiting consumption profiles from SMs. The authors claim to achieve high accuracies with barely \hlc[pink]{any} SMs available. Alternatively,~\cite{GonzalezCagigal2022} proposes an equality-constrained least squares approach with confidence-based sequential phase assignment, using aggregated active and reactive energy from SMs and the substation. Despite reduced accuracy with larger systems, it achieves 80\% success for up to 600 end-users.

\begin{table}[htbp]
	\begin{threeparttable}
		\caption{Applications of operational data for DSSE.}
		\label{tab:2_6_taxonomyDSSE}
        \footnotesize%
		\begin{tabular*}{\linewidth}{@{}lll@{}}
			\toprule
			\textbf{Subcategory}		& \textbf{Short description}   & \textbf{Refs.} \\
			\midrule
            Topology identification      & Nodal (re)active power and voltages from SMs  & \cite{Zhang2020} \\
                                         & Nodal voltages and currents from SMs \& µPMUs & \cite{Ma2022} \\
                                         & Sensitivity on voltage/current measurements   & \cite{Flynn2023, Fang2024, deJongh2024} \\
                                         & Substation voltages and SM measurements       & \cite{Marulli2021} \\
            Impedance estimation         & Regression models                             & \cite{Cunha2020, Zhao2024}  \\
                                         & Active/reactive power and voltages from SMs   & \cite{Liao2024, Vanin2023} \\
             Phase assignment            & Voltage correlation                           & \cite{Lee2022,Bariya2021, Jimenez2020}  \\
                                         & Sequential assignment via supervised model    & \cite{GonzalezCagigal2022}  \\
			\bottomrule
		\end{tabular*}
	\end{threeparttable}
\end{table}

\subsubsection*{Discussion on distribution system state estimation}
\begin{figure}[h]
    \centering
    \begin{subfigure}[b]{0.49\textwidth}
        \centering
        \includegraphics[width=\textwidth]{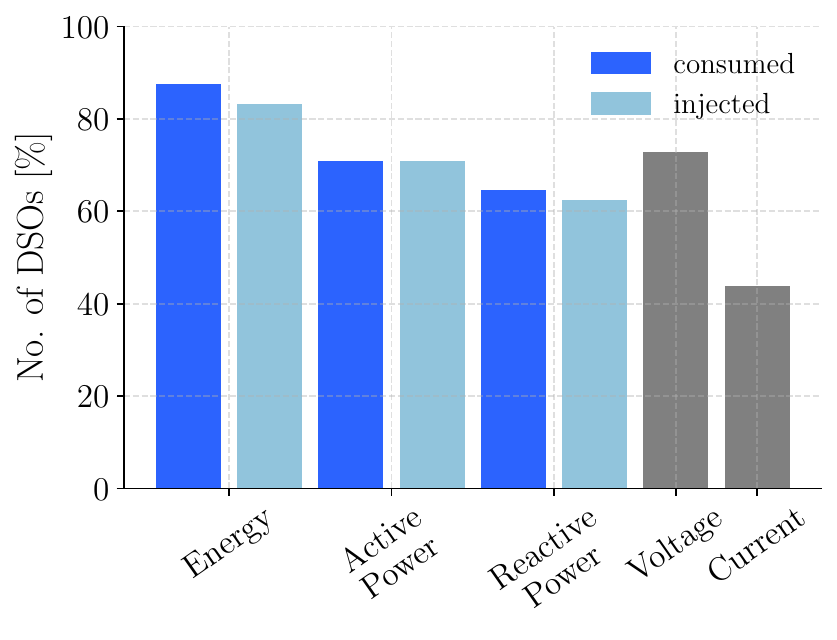}
        \caption{Collected smart meter readings.}
        \label{fig:2_collectedReadings}
    \end{subfigure}
    \hfill
    \begin{subfigure}[b]{0.49\textwidth}
        \centering
        \includegraphics[width=\textwidth]{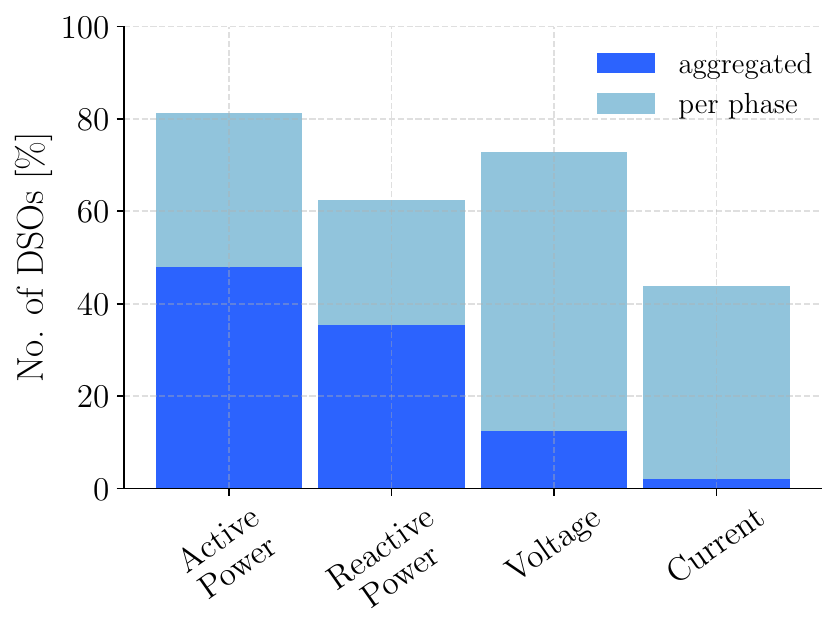}
        \caption{Breakdown of the meter reading.}
        \label{fig:2_PerPhaseData}
    \end{subfigure}
    \caption{Collected smart meter readings by the DSOs and breakdown into aggregated or per phase measurements.}
\end{figure}

\vspace{-1em}
The survey revealed considerable potential for leveraging SM data in DSSE (as shown in \autoref{tab:2_6_taxonomyDSSE}), and was identified as a priority by many DSOs. To this end, utilities collect multiple meter readings (\autoref{fig:2_collectedReadings}), with the majority used for billing (87\% of respondents). Active and reactive power readings are also widely reported, with active power frequently used in regression-based DSSE models. To assess data suitability, we examined the ratio of single-phase to aggregated measurements. While energy and power data are typically aggregated, voltage and current records are predominantly per phase (\autoref{fig:2_PerPhaseData}), enabling DSOs to apply non-complex models to infer phase connectivity~\cite{Hoogsteyn2022}.

\hlc[pink]{For DSSE, the pursuit of higher estimation accuracy must be weighed against its scalability in practice.} Academic research on operational data promises near-real-time observability. Yet, DSOs report diminishing returns when pushing accuracy from approx.\ 95\% to 99\%, given the disproportionate investment in monitoring. For utilities using DSSE primarily for situational awareness, such marginal gains offer limited operational benefit. Scaling DSSE is further hindered by incomplete SM rollouts and inconsistent GIS data \textendash\ although GIS correction can be achieved with operational data. As previously discussed, NRAs require validated and explainable methods before DSSE outputs can inform regulated decisions, \hlc[pink]{whilst many data-driven} DSSE algorithms remain opaque.

\subsection{Forecasting}
Based on the literature, we have subdivided the numerous forecasting tools based on their implementation, i.e.: peak load estimation (PLE); load demand; generation; electricity prices; and flexibility purposes. While this contribution does not intend to deep-dive into the numerous forecasting algorithm, readers should be aware that for each forecasting purpose a different time horizon \textendash\ \textit{short, medium, or long term}\footnote{Depending on the scope, short-term can range from seconds to several minutes; medium-term from hours to days (or weeks); long-term from weeks (or months) to years.} \textendash\ might apply~\cite{Aslam2021}. Further, it is imperative to acknowledge that a comprehensive understanding of the peak load demand, whether at the individual or aggregated level, constitutes a pivotal component of \hlc[cyan!30]{distribution} system operations. Consequently, the ability to predict peak load demand is the sine qua non for the DSO to effectively execute its duties. Yet, SMs open up new possibilities by substituting these traditional methods with more accurate ones using historical data and forecasting tools, as suggested by Sun \textit{et al.}~\cite{Sun2019} who developed a model to estimate the probabilistic peak demand. Ref.~\cite{Usman2022} demonstrates a novel approach to estimate the ampacity of a distribution transformer by retracing reactive power from SM data, thus helping to determine the loss of life and failure of a transformer. Researchers in~\cite{Genov2021} investigated three distinct load demand forecasting methodologies, including: a feed-forward artificial neural network; a recurrent neural network; and a cross-learning model for both a day-ahead and a three-day-ahead forecasting. Remarkably, the cross-learning method shows competitive results while being advantageous in terms of training time. Finally, Ref.~\cite{Munoz2024} investigates the forecast of aggregated demand for various time horizons via dynamic mode decomposition and concludes that their approach can satisfactorily capture short and long term patterns, while being favourable in processing large amounts of data. This is particularly beneficial for DSOs with a vast portfolio of assets, with regard to network operation and investment planning.

In contrast, the generation forecast takes advantage of non-operational data such as weather data. For instance, Ref.~\cite{Massidda2024} studied the probabilistic day-ahead forecasting of PV generation, while~\cite{Zheng2023} developed a hybrid framework \textendash\ consisting of convolutional neural networks, a long short-term memory network and a auto-regression model \textendash\ that (i) extract local correlations among DERs, (ii) capture non-linear time-series characteristics of the weather conditions and (iii) extract the linear time-series characteristics of each DER.

Ref.~\cite{Leiva2020} suggests a methodology to predict the flexibility of LVDNs through indexes. Such predictions could stimulate DSOs to undertake a more active role and hence provide close to real-time information regarding the manoeuvres they shall take, e.g.\ sending upward and/or downward regulation set-points. Whilst the subject of electricity price forecasting does not represent the focal point of the DSO's interests, it has attracted increased attention in recent years due to its association with the intermittent nature of DERs. In this regard,~\cite{Lago2018} delved into the topic by making an empirical comparison between traditional algorithms and deep learning approaches. \autoref{tab:2_7_taxonomyForecasting} summarises the discussed use cases of operational data in the forecasting context.

\begin{table}[htbp]
    \caption{Operational data use cases in forecasting.}
    \label{tab:2_7_taxonomyForecasting}
    \footnotesize%
    \begin{tabular*}{\linewidth}{@{}p{0.22\linewidth}p{0.58\linewidth}p{0.2\linewidth}@{}}
        \toprule
        \textbf{Subcategory}		& \textbf{Short description}   & \textbf{Refs.} \\
        \midrule
        Peak load estimation         & Framework using SM and socio-demographic data & \cite{Sun2019} \\
        Load demand                  & Transformer load via current and voltage matrices  & \cite{Usman2022} \\
                                     & Deep learning \& cross-learning methods       & \cite{Genov2021} \\
                                     & Data-driven decomposition model               & \cite{Munoz2024} \\
        Generation                   & Probabilistic approach to forecast PV output  & \cite{Massidda2024} \\
                                     & Deep learning models and auto-regression      & \cite{Zheng2023} \\
        Electricity prices           & Deep learning approaches                      & \cite{Lago2018} \\
        Flexibility                  & Indexes for upwards and downwards regulation  & \cite{Leiva2020} \\
        \bottomrule
    \end{tabular*}
\end{table}

\subsubsection*{Discussion on forecasting}\vspace{-1em}
According to the survey, DSOs predominantly rely on fixed rule-based methodologies (e.g.\ Velander's formula, after diversity maximum demand, coincidence factor), which embed conservative approximations \cite{Furst2020}. \hlc[cyan!30]{Arguably,} these approaches are increasingly misaligned with evolving \hlc[yellow!40]{load} patterns due to LCTs, prompting a need to leverage operational data for more accurate (peak) load estimation in long-term planning. While academic models for feeder-level load, PV/EV forecasting, and flexibility availability have achieved high accuracy, DSOs tend to favour conservative headroom rules over marginal accuracy gains. Decisions such as maintaining static limits are seldom altered by 1--2\% improvements, and the governance or training burden of complex models is non-trivial.\\
Flexibility solutions have made significant progress, often supported by DSOs (as stakeholders) through short-term forecasting for congestion management. However, being by nature regulated monopolies, DSOs typically delegate implementation to market-based mechanisms \cite{Attar2024}. Further, a granularity mismatch also persists: while per-customer forecasts benefit retailers and aggregators, DSOs operate mainly at the feeder or transformer level. \hlc[cyan!30]{Follow-up interviews suggest that DSOs therefore} see limited value in enabling third-party analytics, \hlc[yellow!40]{particularly as they bear} the privacy, cybersecurity, and reputational risks of data sharing.

\subsection{Flexibility management}
Energy management systems (EMSs) have garnered broad attention with the uptake of LCTs. The range of EMS applications using SM data found in literature is extensive, covering areas such as self-consumption increase, peak demand reduction, energy cost optimisation, etc. In terms of cost optimisation, Ruddick \textit{et al.}~\cite{Ruddick2025} developed a novel metaheuristic algorithm to generate interpretable control policies modelled as a decision tree. Moreover, the authors validated and compared against reinforcement learning and model predictive control algorithms in a real-world setup~\cite{Ruddick2024}. In~\cite{Muller2023}, the trade-off between profitability, complexity, and security of forecasting-based EMSs is investigated by evaluating optimisation-based control algorithms. To this end, the authors compared multiple scenarios of data availability and modelling strategies with the same gradient-boosted decision trees model type to minimise the exchange of energy between the prosumers and the grid. On the other hand, Ref.~\cite{Mendaza2015} presents a hierarchical DR control to reduce grid congestion. The proposed control strategy allows HPs and EVs to be controlled in such a way that a DSO could trade the aggregated flexibility in the energy markets~\cite{Mendaza2016}, while simultaneously decongesting the local network. Gerdroodbari \textit{et al.}~\cite{Gerdroodbari2023} use a linear programming method to estimate the $R$ and $X$ matrices of an LVDN, and integrate these estimated values into a data-driven optimal power flow model designed to curtail DERs while incorporating a fairness objective. Finally, in addition to DR and aggregated flexibility services, a distinct paradigm emerges: peer-to-peer energy trading~\cite{Khorasany2022}, which empowers prosumers to collaboratively balance energy surpluses and deficits. Within this framework, DSOs assume the role of grid supervisor, ensuring that the scheduled energy exchanges do not compromise the integrity of the LVDN. A summary of the flexibility management examples found in literature can be found in \autoref{tab:2_8_taxonomyFlexibility}.

\begin{table}[htbp]
	\begin{threeparttable}
		\caption{Applications of operational data for flexibility management.}
		\label{tab:2_8_taxonomyFlexibility}
        \footnotesize%
		\begin{tabular*}{\linewidth}{@{}p{0.22\linewidth}p{0.58\linewidth}p{0.2\linewidth}@{}}
			\toprule
			\textbf{Subcategory}		& \textbf{Short description}   & \textbf{Refs.} \\
			\midrule
            Energy management           & Metaheuristic-based decision tree for cost optimisation & \cite{Ruddick2025, Ruddick2024} \\
            system                      & Gradient-boosted decision trees to minimise grid exchange & \cite{Muller2023} \\
            Demand response             & Rule-based hierarchical control of HPs and EVs & \cite{Mendaza2015} \\
                                        & Model-free on-line active power curtailment   & \cite{Gerdroodbari2023} \\
            Aggregated flex.            & Modified approach of \cite{Mendaza2015} for flexibility services  & \cite{Mendaza2016} \\
            Trading                     & Peer-to-peer trading and DSO flexibility request    & \cite{Khorasany2022} \\
			\bottomrule
		\end{tabular*}
	\end{threeparttable}
\end{table}

\subsubsection*{Discussion on flexibility management}\vspace{-1em}
Despite significant advances, DSOs face persistent implementation barriers. Research approaches often assume seamless access to high-resolution data and interoperable platforms, whereas DSOs operate with legacy systems, limited real-time visibility, and are constrained by regulatory frameworks. Privacy concerns and unclear market roles further restrict the use of aggregated flexibility services~\cite{Chen2025}. \hlc[yellow!40]{Even where} technically feasible, DSOs may lack the regulatory mandate to procure or facilitate such services, highlighting the need for pilot projects and regulatory sandboxes to scale promising solutions found in literature. Flexibility management exemplifies incentive misalignment and scalability constraints. Academic work explores optimisation techniques, demand response, and peer-to-peer trading solutions to unlock distributed flexibility. Yet, these are treated by DSOs as short-term/temporary measures until grid reinforcement becomes viable. Due to the localised nature of congestion, \hlc[yellow!40]{the associated} costs (procurement, verification, etc.) can be prohibitive. \hlc[yellow!40]{Arguably, this reluctance is reinforced by the prevailing remuneration models. In many regulatory regimes, reinforcement is treated as capital expenditure (CAPEX) that enters the regulated asset base and earns an allowed return, whilst flexibility procurement is treated as operational expenditure (OPEX) that is passed through at cost or subject to efficiency targets}~\cite{Ruiz2023}. \hlc[yellow!40]{This creates a structural bias towards capital-intensive solutions. TOTEX-based approaches, as adopted by some NRAs, treat both expenditure types equally and would allow flexibility to be weighed against reinforcement on cost alone} (cf.~\autoref{chap:chapter_3}). Transparency adds further complexity. NRAs emphasise neutrality and consumer protection, requiring clear procurement rules and auditable processes.
\vfill

\section[Barriers hindering large-scale adoption of operational data]{Barriers hindering large-scale adoption of operational data use cases}\label{sec:barriers}
To conclude this chapter, we categorise the identified barriers by adopting the framework proposed by Monaco \textit{et al.}~\cite{Monaco2024}. Technical barriers primarily stem from legacy infrastructure (and platforms) with interoperability limitations and concerns related to cybersecurity and data protection. Organisational barriers reflect the lack of awareness from DSOs, apprehension about business disruption, cultural misalignment and coordination challenges among stakeholders. Regulatory barriers arise from policy frameworks governing digitalisation, including obligations for data security and explainability. Complemented with the lack of standardisation. Financial investment constraints\hlc[yellow!40]{, compounded} by uncertainty regarding the \hlc[yellow!40]{cost-effectiveness} of digital solutions, \hlc[yellow!40]{constitute the main} economic barriers. Besides, incentive-based regulation often prioritises OPEX-efficiency as noted in \cite{Monaco2024}, thereby intensifying digitalisation challenges. Finally, human factor-based barriers are largely associated with the shortage of skilled personnel required to implement and manage advanced systems. \hlc[yellow!40]{Drawing on the survey responses, follow-up interviews and the reviewed literature,} \autoref{tab:2_9_adoptionBlockers} \hlc[yellow!40]{maps the dominant barriers to each use case. This qualitative mapping is intended to be indicative rather than exhaustive.}

\newpage
\begin{landscape}
\begin{table}[htbp]
	\begin{threeparttable}
		\caption{Dominant barriers to large-scale adoption by use case.}
		\label{tab:2_9_adoptionBlockers}
        \footnotesize%
		\begin{tabular*}{0.9\linewidth}{lp{0.12\linewidth}p{0.12\linewidth}p{0.12\linewidth}p{0.12\linewidth}p{0.18\linewidth}}
			\toprule
			\textbf{Use case} 	& \textbf{Technical\newline Barriers}     & \textbf{Organisational\newline Barriers} & \textbf{Regulatory\newline Barriers} & \textbf{Economic\newline Barriers}  & \textbf{Human Factor-\newline based Barriers}\\
			\midrule
            \rowcolor{gray!10}\textbf{Operation \& monitoring} & & & & & \\
            Voltage control         & X &   & $\bullet$ &   & X  \\
            Outage identification   & X &   &   &   & $\bullet$ \\
            Faults localisation     &   & $\bullet$  &   & X & $\bullet$ \\
            NTL detection           &   & $\bullet$  &   &   & X \\
            \rowcolor{gray!10}\textbf{Planning \& asset mgmt.} & & & & & \\
            Predictive maintenance  & X &          &         & $\bullet$ & $\bullet$ \\
            Investment planning     & X & X        & $\bullet$ &         &   \\
            Hosting capacity        & X & $\bullet$  & $\bullet$ &         &   \\
            Operating envelopes     &   &          & X       & $\bullet$ & X \\
            \rowcolor{gray!10}\textbf{DSSE}           &   &   &   &   & \\
            Topology identification & $\bullet$ & X       & $\bullet$ &         & $\bullet$  \\
            Impedance estimation    & $\bullet$ & X       & $\bullet$ & $\bullet$ & X \\
            Phase assignment        &  X      & $\bullet$ &         &         &   \\
            \rowcolor{gray!10}\textbf{Forecasting}    &   &   & &   & \\
            Peak load estimation    & $\bullet$   & X        &         &   &   \\
            Load demand             & $\bullet$   & X        &         &   &   \\
            Generation              & $\bullet$   & X        &         &   & $\bullet$ \\
            Flexibility             & X         & $\bullet$  & $\bullet$ &   & X  \\
            \rowcolor{gray!10}\textbf{Flexibility mgmt.}  &   &   & &   & \\
            Energy management system    &           & X &   & $\bullet$ &   \\
            Demand response             &           & $\bullet$ & X & $\bullet$ &   \\
            Aggregated flex. services   & $\bullet$   & $\bullet$ & X & X &   \\
            Trading                     & $\bullet$   & $\bullet$ & X & X &   \\
			\bottomrule
		\end{tabular*}
        \begin{tablenotes}
		\item \textit{Legend:} \textbf{X} = primary barrier; $\bullet$ = secondary barrier.
		\end{tablenotes}
        \end{threeparttable}
\end{table}
\end{landscape}

\section{Conclusions}
Distribution networks are at the core of the energy transition, as the vast majority of decentralised generation and electrification will take place at the low-voltage level. In this context, operational data from SMs holds considerable potential to accelerate the shift towards a carbon-free future, serving as a cornerstone of this transformation. To investigate this potential and its practical limitations, a questionnaire-based survey addressing DSOs was conducted. The collected data covers 64\% of the European connected customers at distribution level and provides beneficial understanding into the contemporary state of LVDNs and the modus operandi of DSOs. This chapter addressed the following research questions:
\begin{itemize}
    \item \textbf{RQ1} What are the state-of-the art operational data use cases and how mature are DSOs in integrating them?
    \item \textbf{RQ3} What are the challenges and discrepancies between DSOs and academic research regarding the applications of operational data?
\end{itemize}

With respect to RQ1, the chapter reviewed the SM roll-out and discussed the challenges utilities face during the data gathering process and examined the applications of operational data by DSOs. At present, beyond enhancing the \hlc[cyan!30]{distribution} system operation and monitoring aspect, DSOs are particularly focused on DSSE applications, especially topology identification and phase connectivity. Accordingly, SM data significantly enhances strategic planning \textendash\ spanning both short- and long-term investments and maintenance decisions \textendash\ by improving the accuracy of PLE and supporting the evaluation of available HC. Nonetheless, differences were identified between academic progress and DSO practices, arising from regulatory barriers, computational burden and transparency concerns. 

To address RQ3, the findings collectively revealed a persistent gap between academic capabilities and DSO practice. Operational data holds considerable promise across the use cases surveyed, yet its large-scale uptake remains constrained by the interplay of the identified barriers. With this landscape established, the following chapter narrows its focus to a domain where this gap is especially pronounced, i.e.\ the assessment and mitigation of operational stability issues in LVDNs, from network planning under LCT integration to the root causes of, and operational responses to, power quality degradation (e.g.\ voltage deviations, current congestion and transformer overloading).

%% file: Chapters/chapter_3.tex

\chapter{The role of data in operational stability assessment and mitigation}\label{chap:chapter_3}
\setlength{\epigraphrule}{0pt}
\setlength{\epigraphwidth}{0.75\textwidth}
\epigraph{\flushright\textit{``Everything we see hides another thing; \\we always want to see what is hidden by what we see.''}}{\textemdash\ Ren\'{e} Magritte}

\vspace{-2mm}

\section{Introduction}
Building on the operational data use cases and adoption barriers surveyed in \autoref{chap:chapter_2}, this chapter examines in greater depth the specific role of data in maintaining operational stability within LVDNs. The same survey evidence~\cite{Cleenwerck2026} is drawn upon to characterise current network planning practices, to evaluate the frequency and root causes of power quality phenomena reported by DSOs, and to illustrate how operational data is increasingly deployed to detect and mitigate these issues.

\section{Network planning and grid design}
At present, approximately 30\% of LV distribution cables are over 40 years old~\cite{grids4speed} and projections indicate that this figure could rise to 90\% by 2050. Conjointly, global and national sustainability goals are accelerating the integration of LCTs. Therefore, a comprehensive reassessment of the validity of the sizing methods employed by DSOs is imperative. Moreover, the substantial expansion of LCTs introduces a discrepancy between anticipated network loading and the actual demand associated with EVs or the simultaneity of HP operation. In addition, the ramifications of reverse power flows resulting from DERs merit explicit consideration. To this end, PLE are considered as crucial to capture the diverse dynamics from the consumers' diversified demand pattern. Depending on the availability of operational data, different methods are valid. For instance, if only annual electricity consumption from the connected customers is at hand, the substation or feeder's maximum demand can be approximated by means of aggregation. Alternatively, a frequently applied method is to convert the annual consumption into standardised (synthetic) load profiles that represent typical customer types based on their annual demand. In contrast, operational data allows for enhancing the standardised load profiles by introducing more realistic patterns~\cite{Claeys2023, Claeys2024} which results in a more \hlc[pink]{adequate} approach.

\begin{figure}[htbp]
	\centerline{\includegraphics[width=0.8\columnwidth]{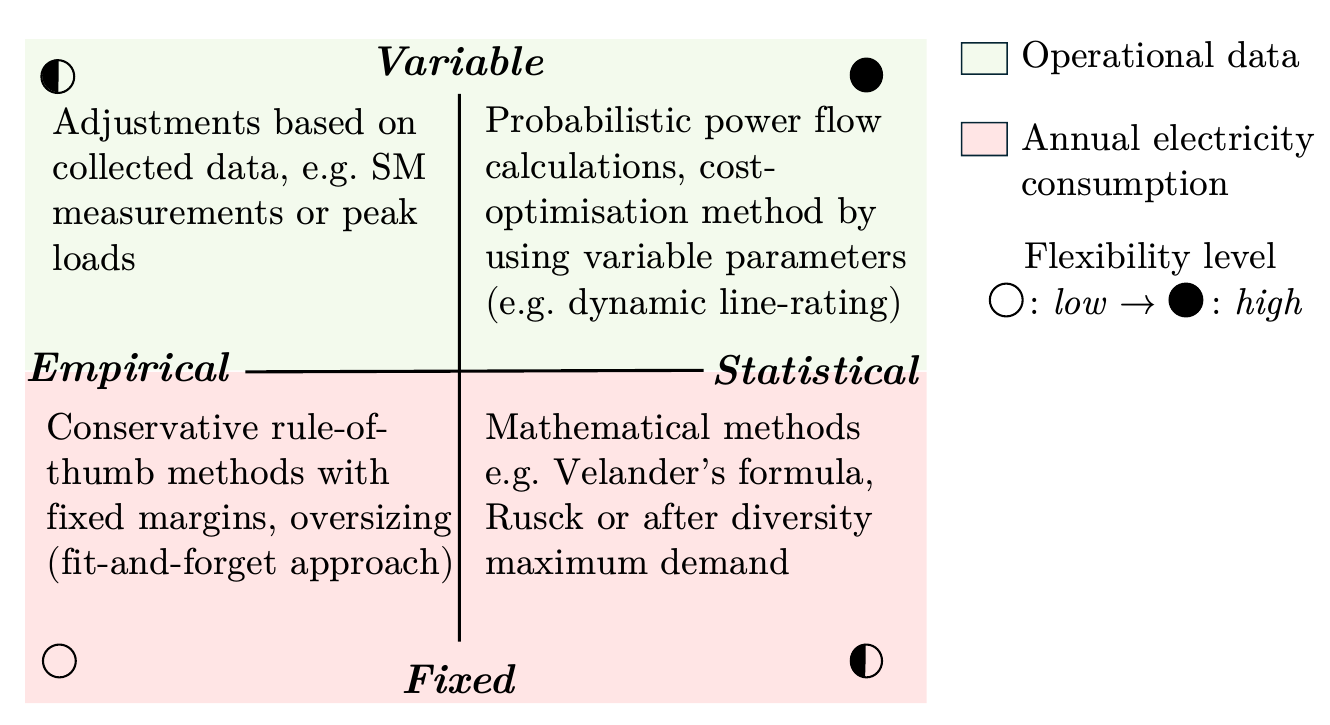}}
	\caption{Classification of the network design approaches.}
	\label{fig:3_gridDesign}
\end{figure}

Building upon the acquired responses, we classify the network design approaches \hlc[yellow!40]{along two dimensions}, as illustrated in \autoref{fig:3_gridDesign}. \hlc[yellow!40]{The horizontal axis reflects the basis of the design rule, ranging from empirical to statistical approaches, whilst the vertical axis reflects the adaptability of the design parameters, ranging from fixed values that are predefined and seldom revised, to variable values that are periodically updated.}
Bearing in mind that the majority of LV cables are buried for a long period, the design of the LVDN must be meticulously conceived. Established design approaches, therefore typically assume worst-case scenarios, aligned with the fit-and-forget doctrine, as a cost-efficient investment strategy. The predefined values depend on: (i) the type of customers; (ii) the operating region; and (iii) the number of dwellings connected to the feeder. Some respondents have specified considering a margin of $30$--$40$\% above the expected maximum demand. Moreover, statistical methods like Velander's formula (typically in Scandinavian countries) and/or the Rusck model for the coincidence factor are commonly applied for PLE~\cite{Furst2020}.

In this regard, most DSOs consider a low coincidence factor ($0.2$ to $0.4$) for conventional households, depending on the contractual power of the dwelling. This factor is periodically re-evaluated based on regional aggregated consumption and national regulations. Alternatively, a widely used approach in the United Kingdom for PLE is the \textit{after diversity maximum demand} (or ADMD) index~\cite{Love2017, Hartvigsson2021ter}, which estimates peak load during the highest demand on the substation. However, this method tends to be less accurate for networks with a limited number of connections. For PV installations, a coincidence factor of unity is regularly assumed \textendash\ without considering loads \textendash\ to reflect worst-case injection scenario. The integration of LCTs introduces a trans-axial shift in traditional grid design methodologies (i.e.~\autoref{fig:3_gridDesign}), prompting DSOs to progressively adjust the coincidence factor, or alternatively, incorporate operational data into long-term planning~\cite{vergnes2019}. Becker \textit{et al.}~\cite{Becker2025} demonstrate that operational data can improve the understanding of LCTs' impact on both the timing and the magnitude of the peak demand. However, the use of operational data remains in its early stages, partly due to an incomplete SM deployment (\autoref{tab:2_3_SM_rollout}) and the limited accessibility of SM data \textendash\ hindered by privacy and regulatory concerns \textendash\ which is confined to R\&D purposes. As no one-size-fits-all solution exists, margin criteria vary depending on the region of interest and are applied either through predefined assumptions or based on field expertise. In the absence of precautionary measures, the contractual capacity of the connection point, or the HC of the feeder becomes the limiting factor. Meanwhile, smart functions for controlling PV inverters (e.g.\ DR schemes) are emerging.

\section{Evaluation of the operational stability metrics}
\begin{figure}[htbp]
	\centerline{\includegraphics[width=0.8\columnwidth]{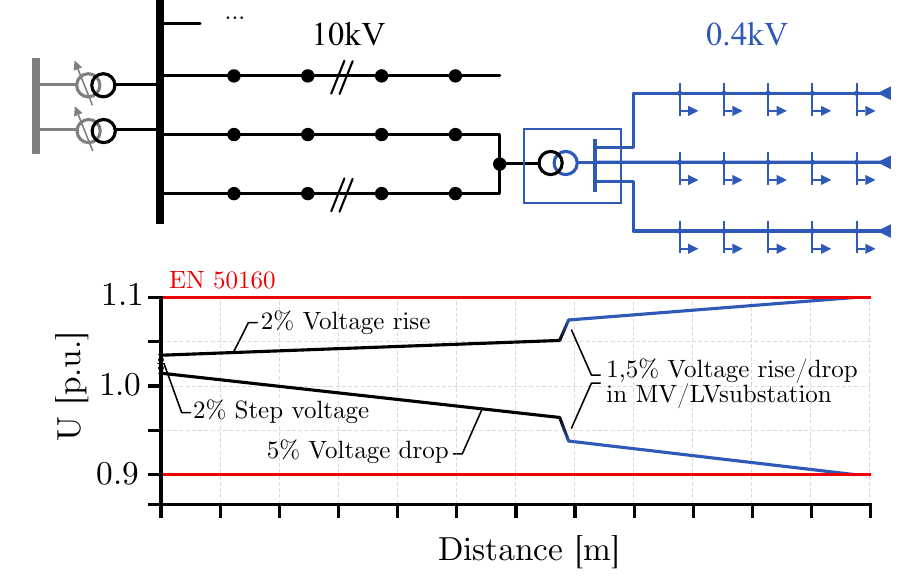}}
	\caption{Illustrative example of the voltage band split for the MV and LV levels (adapted from~\cite{Dickert2015}).}
	\label{fig:3_voltage_limits}
\end{figure}

\autoref{fig:3_voltage_limits} illustrates how the permissible voltage band is allocated across the MV and LV levels and different operating conditions such as feed-in and loading conditions. Since voltage regulating devices are generally only located at the primary substation, the allowable voltage range of typically $\pm10\%$ must accommodate all voltage variations occurring along the MV and LV networks up to the final customer connection point, which renders the coordination of the entire downstream network a complex task for DSOs. These voltage regulating devices, i.e.~OLTCs, maintain the MV busbar voltage relatively stable regardless of actual load or feed-in conditions by adjusting the transformer ratio in discrete steps (typically between 0.8 and 2.5\% of the rated voltage)~\cite{Dickert2015}. However, the voltage at the end-user connection point can vary significantly due to the voltage drop along the feeder, which is influenced by the load and generation patterns. Consequently, the voltage at the MV/LV transformer secondary is conventionally set above the nominal voltage ($U^{nom}$) to ensure that the end-user connection point remains within the permissible limits \textemdash\ a practice originating from historically consumer-dominated grids. Conventional approaches rely on off-load tap changing to maintain the voltage at the secondary side of the transformer within the voltage band. However, the increasing penetration of DERs challenges this practice.

To evaluate the technical impacts of LCTs, a set of operational stability metrics encompassing both voltage and thermal implications is defined, with reference to the limitations imposed by the EN\,50160:2022~\cite{IEC2022}. Firstly, let us consider the voltage deviation at each connected customer, which is evaluated based on 10\,min.\ rms voltage measurements, which must remain within the range of $0.9$--$1.1$\,p.u.~for at least 95\% of the time over a one-week period. Besides, instantaneous measurements shall not exceed $1.1$\,p.u.~or fall below $0.85$\,p.u. Similarly, the voltage imbalance is evaluated over a weekly period and is subject to remain below 2\% for 95 percent of the time. In practice, however, DSOs with limited visibility rely on customer complaints to identify instances of overvoltage, undervoltage and voltage imbalance. As such, operational data analytics has proven to be a promising alternative to proactively detect and mitigate aforementioned issues.

\begin{figure}[htbp]
    \centerline{\includegraphics[width=0.7\columnwidth]{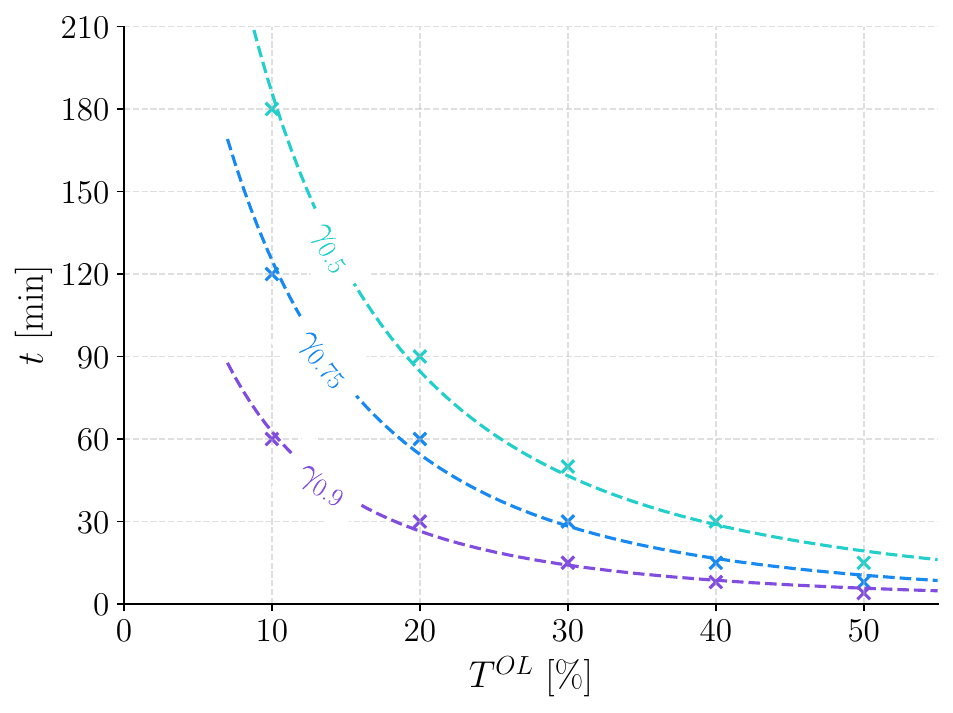}}
    \caption{Best-fit curves approximating tolerable overload durations for oil-immersed transformers \cite{schneider2024}, for various preload conditions ($\gamma_T^{\mathrm{init}}$).}
    \label{fig:3_transformerOverload}
\end{figure}

Another criterion is the line overloading ($l^{OL}$) and refers to the condition where the current flowing through a cable exceeds its nominal cable ampacity ($I_{l}^{rated}$). It can be evaluated by considering, for instance, the hourly average current flowing through the conductors~\cite{Navarro-Espinosa2015, Meunier2021}. This metric may be referred to as a feeder or network's current congestion, and is governed by:
\begin{equation}
	l^{OL}=\max\left(\frac{\left|I_{l}^{avg_{1h}}\right|}{I_{l}^{rated}}-1,\qquad 0\right)
\end{equation}
where $l$ denotes a line part of the subset of lines under consideration. To evaluate $l^{OL}$, utilities typically rely on digital twin models and power flow analyses. Through periodic assessments based on time-varying load profiles (e.g.\ SM data), priority regions requiring investment can be identified. Consequently, accurate GIS information is crucial for network operation and targeted expansion, emphasising the applications of GIS correction. Similarly, transformer overloading ($T^{OL}$), is quantified as the apparent power ($S_{T}$) divided by the transformer rating ($S_T^{rated}$):
\begin{equation}
	T^{OL}=\max\left(\frac{\left|S_{T}\right|}{S_{T}^{rated}}-1,\qquad 0\right)
\end{equation}
whereby, the severity of an overload (i.e.\ $T^{OL}\,{>}\,0$) can be assessed by considering the initial loading factor ($\gamma_T^{\mathrm{init}}$). For oil-immersed transformers ($250$--$630\,$kVA), the thermal time constant typically ranges between 2--4 hours~\cite{Wang2020}. Let $\gamma_T^{\mathrm{init}}$ be the bi-hourly average apparent power divided by the transformer rating:
\begin{equation}
	\gamma_T^{\mathrm{init}}= \frac{\left|S^{avg_{2h}}_{T}\right|}{S_{T}^{rated}}
\end{equation}
Hence, depending on the preload condition ($\gamma_{0.5}$, $\gamma_{0.75}$ or $\gamma_{0.9}$), the maximum tolerable overload duration can be approximated via interpolation of the empirical data points depicted from~\cite{schneider2024}, as visualised in \autoref{fig:3_transformerOverload}.
In practice, DSOs monitor the state of the distribution transformers through SCADA systems. Finally, network (or power) losses are defined as variable, since they depend on the power flow and vary proportionally to the square of the current~\cite{Girigoudar2020}. Here, operational data will play a key role in detecting NTLs as discussed in \autoref{ssec:NTLs}.

\begin{figure}[htbp]
	\centerline{\includegraphics[width=0.8\columnwidth]{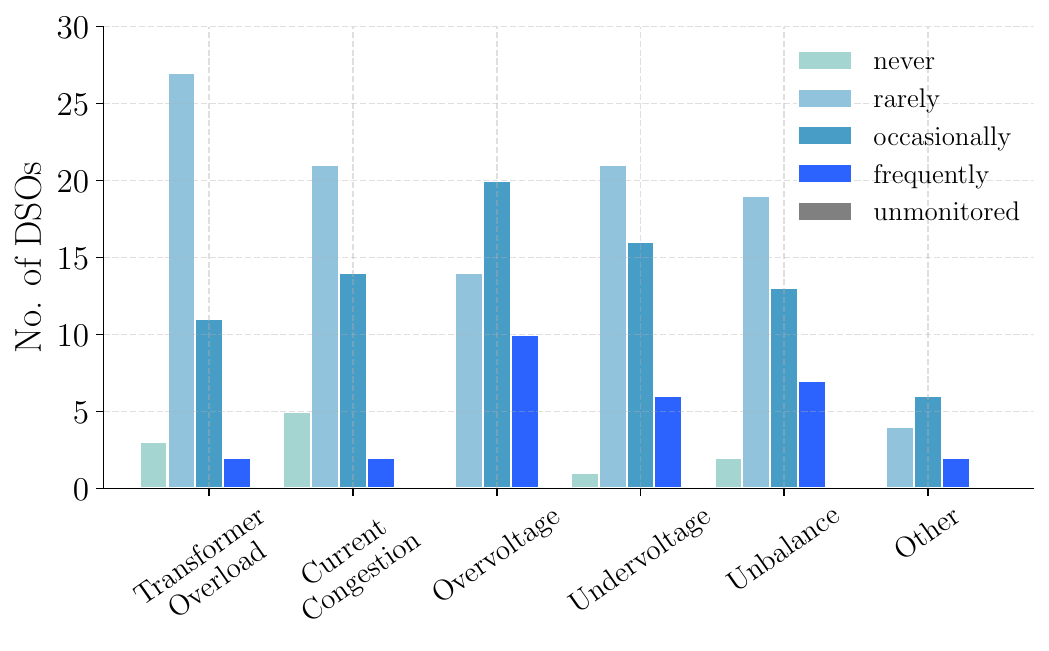}}
	\caption{Frequency of occurrences of power quality indicators according to the different responses collected in the survey.}
	\label{fig:3_pq_occurrences}
\end{figure}

To examine the extent to which the surveyed DSOs encounter the aforementioned power quality metrics, one question was devoted to the frequency at which the various phenomena are experienced. \autoref{fig:3_pq_occurrences} offers a more aggregated representation of the frequency of occurrence of a specified operational stability metric. 

\begin{figure}[htbp]
	\centerline{\includegraphics[width=0.7\columnwidth]{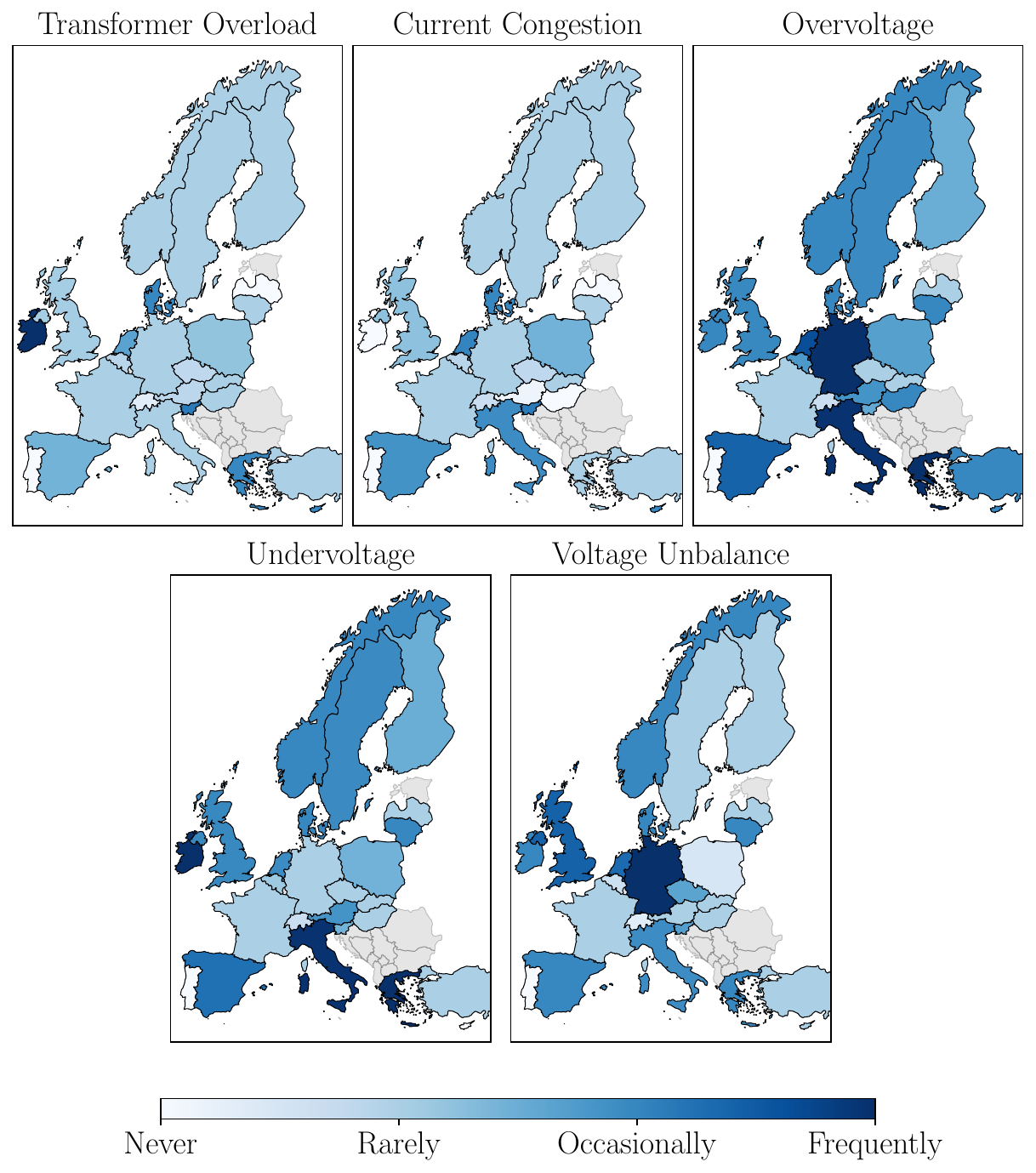}}
	\caption{Spatial distribution of the investigated power quality parameters, mapped occurrence frequency and weighted by customers per country.}
	\label{fig:3_pq_geospatial}
\end{figure}

Most \hlc[pink]{surveyed} DSOs report a lower incidence of transformer overload and intermittent current congestion. In contrast, voltage deterioration; particularly overvoltage is more widespread, with the majority of the DSOs experiencing it occasionally or frequently across their control areas. Interviews revealed growing concerns regarding overvoltage, largely due to increasing PV inverter disconnections caused by elevated voltage levels in areas with high DER penetration. Although undervoltage is currently less prevalent, future projections of LCTs (e.g.\ electric vehicles or heat pumps) might reverse this tendency due to their substantial load demand. It is therefore incumbent upon regulatory entities to encourage smart charging initiatives~\cite{Vankriekinge2021}, supported by appropriate compensation mechanisms. Voltage imbalance shows a comparable pattern to undervoltage, with 42\% of respondents reporting occasional or frequent occurrences. \hlc[cyan!30]{Since imbalance arises from the uneven allocation of single phase loads and generation,} \autoref{sec:3_powerQuality} examines the ratio of single- to three-phase connections. Regional disparities in operational stability metrics are visualised in \autoref{fig:3_pq_geospatial}. Finally, among the responses categorised as `Other', harmonic distortion was most often reported as an occasional issue, while load and reactive power imbalance were frequently cited deviations.

\section{Root causes of power quality issues}\label{sec:3_powerQuality}

According to the survey results, voltage quality problems are currently the most pressing concern, as shown in \autoref{fig:3_pq_occurrences} and \autoref{fig:3_pq_geospatial}. Overvoltage, undervoltage and voltage imbalance are the predominant aspects DSOs do encounter. On the one hand, the emergence of high loads including EVs and HPs increases the risk of undervoltage or even imbalance~\cite{Held2019} in LVDNs, unless anticipatory measures are implemented~\cite{Clement-Nyns2010}. On the other hand, the advent of DERs has introduced reverse power flows resulting in overvoltage events~\cite{Gonzalez2012, Navarro-Espinosa2015}. Reasons for voltage imbalance have been extensively studied in~\cite{Ma2020}, which identified four main causes: (i) random phase and loads allocation, (ii) use of single-phase service cables, (iii) asymmetrical load behaviour and (iv) imbalanced faults (e.g.\ line-to-earth fault). While (i) and (ii) relate to power system planning, (iii) and (iv) are less predictable.

\begin{figure}[htbp] 
	\centerline{\includegraphics[width=0.7\columnwidth]{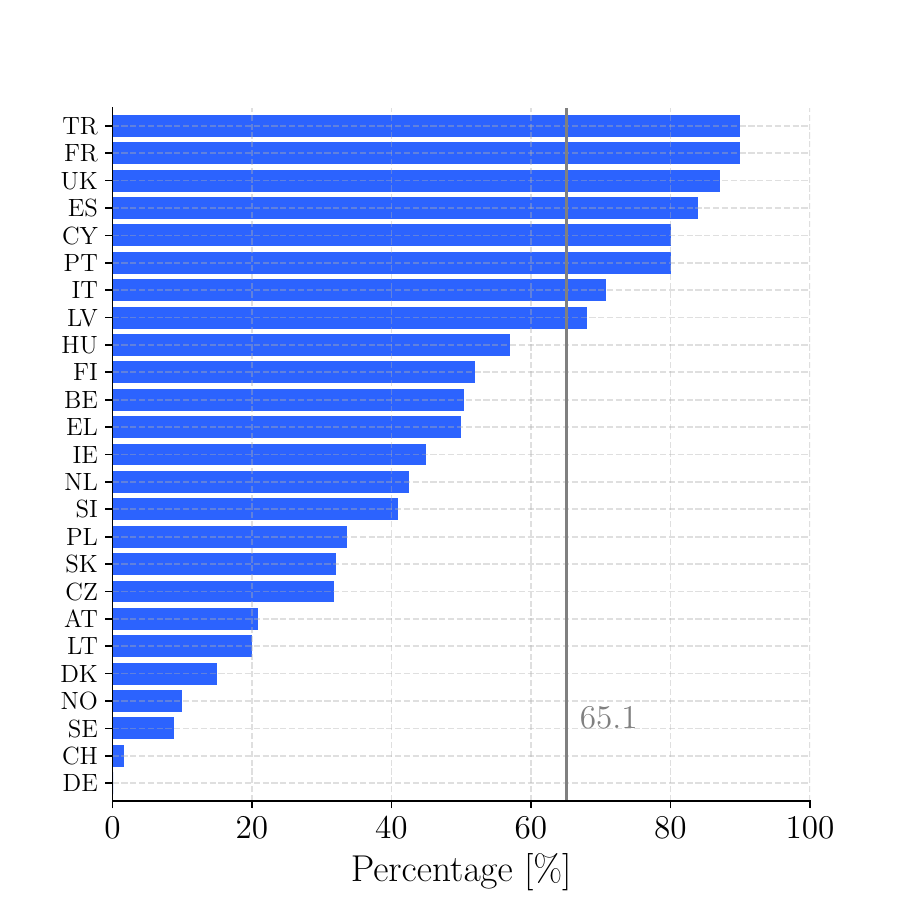}} 
	\caption{Indicative proportions of single-phase connections at the LV-side. Median: 65.1\%, considering the number of customers as weight.}
	\label{fig:3_singlePerc}
\end{figure}

To explore possible links with the reported power quality issues, we examined the proportion of single-phase consumers (\autoref{fig:3_singlePerc}). Results were subject to a weighted average filter at country level, based on the DSO coverage (i.e.\ connected customers). National representativeness is detailed in \autoref{tab:2_2}. \newline

\begin{figure}[h]
	\centerline{\includegraphics[width=0.9\columnwidth]{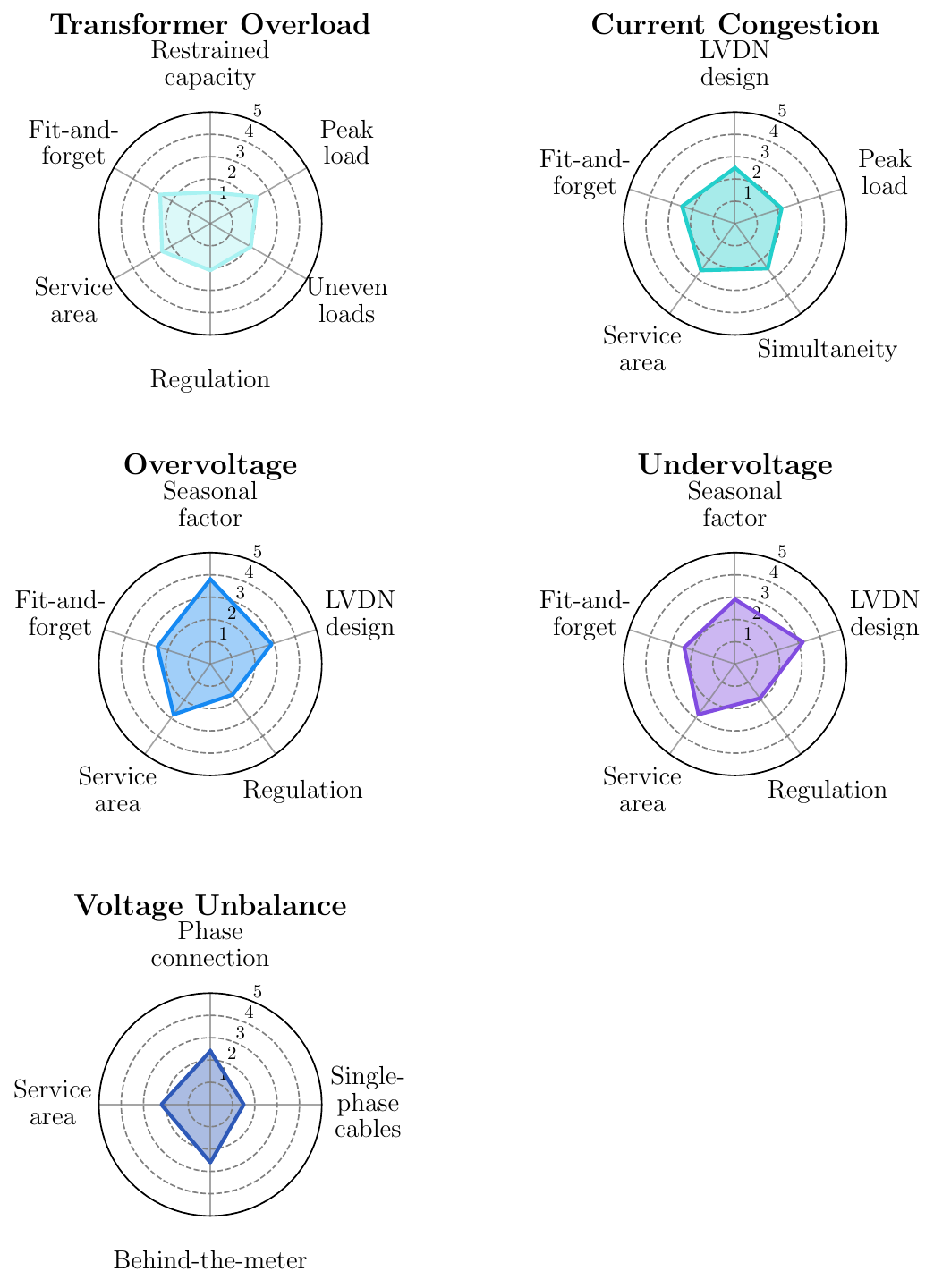}}
	\caption{Perceived origins of power quality issues, as ranked by DSO experts during the interviews.}
	\label{fig:3_PQ_causes}
\end{figure}

Linking the results of the single-phase percentage with the power quality occurrences was not compelling. For example, France, with a high proportion of single-phase connections, reports few voltage violations, whereas the United Kingdom (with similar ratio) experiences frequent voltage imbalance despite comparable LCT penetration. As the initial survey did not aim to identify root causes, isolating contributing factors remained challenging, especially given the diversity among DSOs. Instead, to quantify influencing factors, a follow-up survey was conducted with the same respondents. The objective was to discover the most significant proxies (e.g.\ network design, seasonal pattern, regulation) affecting power quality metrics. For each metric, predefined causes \textendash\ according to expert knowledge \textendash\ were rated on a severity scale from 0 ({\footnotesize\texttt{'no influence'}}) to 5 ({\footnotesize\texttt{'critical'}}). Seventeen DSOs participated, comprising: 3 urban; 4 small; 9 medium; and 1 big DSO. \autoref{fig:3_PQ_causes} displays the results.

\textit{Transformer overload} is influenced equally by peak demand and uneven phase loading (imbalanced situation), but loading patterns vary significantly depending on the operating regions (i.e.\ rural, sub-urban and urban areas), which must therefore be taken into account. The fit-and-forget principle has proven to be an adequate design method to mitigate overload risks. DSOs monitor substations periodically and take corrective actions to prevent an escalation in overload. Moreover, some respondents quoted that: `LV transformers are usually kept in stock', allowing rapid intervention if needed. \textit{Current congestion} is loosely associated with voltage deviations. For instance, overvoltage incentivises DSOs to implement measures such as voltage regulators, which can enable additional connections and potentially lead to current congestion. Furthermore, network design and peak load simultaneity cannot be overlooked, alongside the operational region.

LVDNs primarily experience \textit{overvoltage} during summer months (or periods of high solar irradiance and simultaneity) driven by the DERs' intermittent nature. Network design did not fully account for high penetrations of DERs, as evidenced by the survey respondents. Service area will also influence the root origin in this case, as longer LV lines (typically found in rural areas) manifest greater voltage rises. In contrast, \textit{undervoltage} shows less seasonal variation, likely due to a lower prevalence of flexible LCTs such as EVs and HPs. Overall, results reveal a clear pattern, with network design and the operating area being the predominant contributing factors. As noted earlier, the proportion of single-phase connections does not directly correlate with \textit{voltage imbalance}. First, two small DSOs attributed frequent occurrences to single-phase service cables. Second, end-user phase connectivity and behind-the-meter configuration (e.g.\ three-phase connection with single-phase PV systems) were cited by other respondents. \newline
\newpage
\vspace*{\fill}
\newpage

\section{Mitigation of power quality issues through operational data}
Operational data has become a cornerstone of data-driven distribution system operation and planning, enabling DSOs to move beyond historically limited visibility of LVDNs. Rather than relying on complaint-driven insights, operational data enables near-real-time monitoring of network conditions, including statutory voltage limits and service continuity. Several DSOs have demonstrated mature operational use of such data to inform both short-term control actions and long-term investment strategies. For instance, the DSO Fluvius introduced a client voltage indicator based on SM measurements, providing continuous insight into voltage compliance at individual delivery points~\cite{Fluvius2025}. This capability facilitates targeted interventions and prioritisation of reinforcement needs, embedding power quality assessment within routine network management processes. Similarly, E-REDES employs SM data to: (i) remotely disconnect end-users in response to detected overvoltage events~\cite{Matos2024}, while (ii) also leveraging built-in functionalities such as last-gasp signals for outage anticipation and fault localisation~\cite{Ferreira2025}. These practices illustrate how power quality metrics are increasingly integrated with broader operational analytics aimed at enhancing grid reliability and operational efficiency.

Beyond voltage magnitude, operational data is being explored actively to address asymmetrical loading conditions. Several operators report ongoing or deployed solutions for mitigating voltage imbalance through data-driven phase identification and active phase balancing~\cite{Cleenwerck2023bis,Shahnia2014}. Field trials on UK Power Networks' grid confirmed the cost-effective nature of active phase balancing compared to conventional reinforcements~\cite{Caton2024}. \hlc[yellow!40]{The potential of active dynamic phase balancing, including its dependence on (SM-based) phase connectivity information, is investigated further in} \autoref{chap:chapter_6}. Collectively, these examples reflect a growing level of maturity in the operational exploitation of SM data. Nevertheless, despite clear progress, the large-scale and fully integrated deployment of such data-driven approaches remains constrained by challenges related to data volume, system interoperability and organisational readiness. As a result, while several use cases have transitioned beyond pilot stages, their widespread and harmonised adoption across DSO operations is still evolving, as demonstrated in~\autoref{tab:3_DSOusecases}. A recent survey by E.DSO~\cite{edso2025} accentuates the importance of operational data for congestion management and at the same time, confirms the low maturity level of implementing DSSE tools (i.e.\ 75\% of the respondents have not started or have a low maturity, while only 25\% have a moderate maturity). 
\vspace*{\fill}

\begin{table}[htbp]
	\begin{threeparttable}
		\caption{Example applications of operational data by network operators.}
		\label{tab:3_DSOusecases}
        \footnotesize%
		\begin{tabular*}{\linewidth}{@{}lp{0.52\linewidth}p{0.1\linewidth}l}
			\toprule
			\textbf{Country}    & \textbf{Use case}           & \textbf{Maturity}  & \textbf{Refs.} \\
			\midrule
            Belgium & Hexagon-based visualisation of current and potential problem areas, by combining GIS and SM data to anticipate voltage issues and improve grid stability. & Large-scale & \cite{Fluvius2025bis} \\
            \rowcolor{gray!10}
            Czech Republic, the & Support operational decisions through voltage deviation identification and verification of smart PV inverters settings. & Pilot project & \cite{Kula2025} \\
            Denmark & Improved observability: investigation of the phase voltage measurements to identify topology errors and mitigate phase imbalance. & Proof-of-concept & \cite{Rahbek2025} \\
            \rowcolor{gray!10}
            France & Automated calculations of the average interruption duration, instead of manually entered outage data from field operators & Fully operational & \cite{Viallis2023} \\
            France & Automatic disconnection of the end-users if one of the supply phases faces overvoltage. & Fully operational & \cite{Enedis2025} \\
            \rowcolor{gray!10}
            Netherlands, the & Development of a real-time interface for DSOs to communicate with DERs and dynamically control the power at the point of common coupling. & Pilot project & \cite{deBruijn2025} \\
            Slovenia & Voltage limitation state estimator as indicator to inform the decision-making process of DER curtailment. & Proof-of-concept & \cite{Davidov2024} \\
            \rowcolor{gray!10}
            Spain & Predicting phase imbalances and harmonics to provide a 24h traffic-light schedule, to compensate power quality issues via flexible assets. & Pilot project & \cite{Gadelha2023} \\
            Spain & Improved observability \& control: combining GIS with real-time SM measurements, allows to monitor over- and undervoltage events, and enhance the power quality. & Proof-of-concept & \cite{UFD2025} \\
			\bottomrule
		\end{tabular*}
	\end{threeparttable}
\end{table}

\section{Discussion}
The questionnaire, complemented by a systematic literature review, addresses a broad range of topics pertaining to DSOs. Despite the valuable insights obtained, it is also subject to a series of limitations. First, responses collected from small DSOs are assumed to be representative of a specific demographic area, e.g.\ rural network. This assumption may not hold for DSOs covering larger territories, typically spanning multiple demographic regions encompassing rural, suburban and urban areas. Consequently, some of the obtained figures may reflect aggregated averages or highlights from specific regions. Accordingly, the severity of certain responses could vary, potentially appearing milder or more pronounced. Second, several respondents were affiliated with inter-municipal companies (or umbrella organisations) representing several \textit{small} DSOs. While it is not expected to significantly alter the operational status reported, subtle differences in interpretation between the inter-municipal entity and its constituent regional DSOs may nonetheless arise, obscuring the heterogeneity. Third, the diversity in respondents' roles and departmental affiliations also constitutes a limitation. Although the majority were positioned within innovation departments, a smaller subset represented regulatory affairs, strategy, or planning divisions. Regardless of their formal roles, respondents indicated that they consulted internally for technical questions, which may have introduced variability in the depth or framing of certain responses. Finally, it can be observed that responses are representative at national level (cf.~\autoref{tab:2_2}, Coverage), unless a restricted quantity of responses were obtained.

Several limitations also arose from the included studies themselves. One concerns the scale or representativeness of the data, as illustrated by~\cite{Becker2025}, where the authors acknowledge a bias in the SM data employed. Another is the lack of standardised definitions or methodologies to measure them. For instance, a salient observation of the study pertains to the ambiguity surrounding LCT adoption. In the case of PV installations, some DSOs rely on rough estimates based on subsidy applications, or mandatory reporting obligations. The EV-landscape is similarly fragmented, with DSOs having low visibility into residential charging infrastructure, mainly inferred from connection upgrade requests or subsidies applied for. 

\begin{figure}[htbp]
	\centerline{\includegraphics[width=0.9\columnwidth]{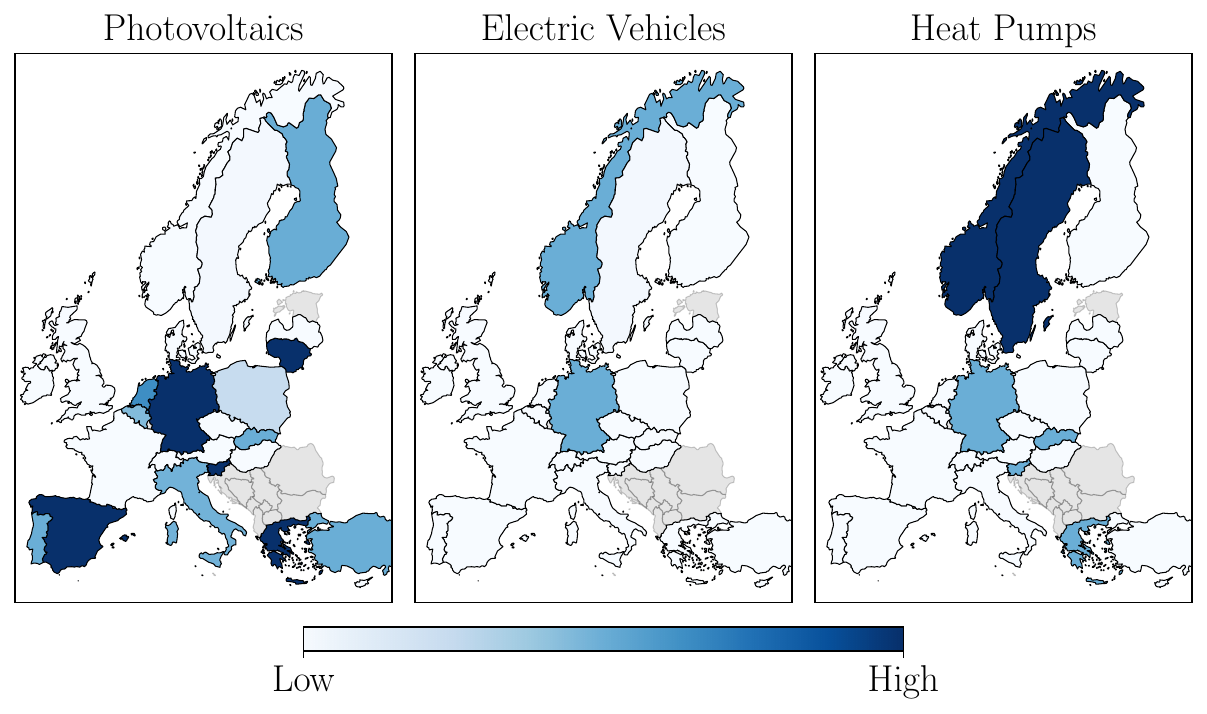}}
	\caption{Self-assessment of the current adoption levels of the different LCTs, as reported by the respondents.}
	\label{fig:3_LCT_mapping}
\end{figure}

Despite growing interest in LCTs, conventional technologies such as ICE vehicles, gas boilers and traditional air conditioning units remain dominant~\cite{EEA2024}. LCT penetration levels are illustrated in~\autoref{fig:3_LCT_mapping}. Note that the figures are subjective, insofar as they do not always cover the whole country (cf.~\autoref{tab:2_2}). Additionally, our survey employed a multiple-choice format, with penetration levels segmented in 20\% intervals (e.g.\ 0--20\% and so forth).
Nonetheless, we observed analogous trends to those documented in other studies, e.g.\ the PV shares~\cite{Bodis2019}; the EV penetration (Eurostat~\cite{Eurostat_EV_share}) which is predominantly below 3\%, expect from Norway, reporting a 20\% share. Scandinavian countries dominate the adoption of HPs, and in the absence of official numbers, the residential HP sales reported in~\cite{EHPA2024} were used to validate our findings. It should be noted that air conditioning units are excluded from this analysis, although these significantly impact the distribution grid (i.e.\ Italy, Spain). Finally, the absence of a unified definition for the frequency of the various power quality issues hinders cross-border comparability. While quality of supply is quantified by both, the \textit{system average interruption duration index} (SAIDI) and the \textit{system average interruption frequency index} (SAIFI), their interpretation and application vary significantly. For example, voltage levels are not always distinguished when reporting these indices~\cite{CEER2022}. Moreover, the origins of the interruption are region-specific: heavy snowfall impacting overhead lines will be more prevalent in Nordic countries, whereas wildfires in Southern Europe, can lead to widespread regional outages.

Aforementioned methodological variability complicates direct comparisons and generalisation at European level. European DSO associations and NRAs are therefore urged to undertake a comprehensive study using standardised definitions to quantify the extent of digitalisation among DSOs and the current state of power quality and the related challenges, with the 2050 targets in mind. Notwithstanding these limitations, this chapter provides valuable insights into the extent LVDNs are currently facing power quality deterioration. Overall, no clear trend emerged between power quality indicators and potential influencing factors (including LCTs adoption). Several reasons may contribute to the lack of a discernible pattern: (i) the considerable diversity in operating regions, (ii) differing network design and expansion criteria across DSOs, (iii) regulatory frameworks such as tariff structures that incentivise consumer behaviour (e.g.\ peak demand reduction) and impact transformer loading, current and voltages congestion, (iv) the spatial and temporal variability of DERs, which can mask underlying patterns, and (v) the relatively early stage of LCT adoption in many MSs. While a strong correlation between voltage imbalance and the proportion of single-phase connections might be expected, the findings did not support this assumption. Voltage imbalance was observed across networks with both low and high single-phase rates, suggesting that additional factors must be considered to draw meaningful conclusions. To this end, the follow-up survey provided valuable insights.

Overall, the findings demonstrate a significant diversity among DSOs and reveal a lack of regulatory consistency across regions. In addition, European DSOs differ markedly in the degree of unbundling, which has important implications for their institutional capacity~\cite{Anaya2022}. This suggests that not all DSOs may possess the necessary resources and competencies to effectively fulfil a facilitative role in the management and provision of operational data. Furthermore, the use cases and scalability of operational data are also affected by the regulatory inconsistency, given that communication protocols are not uniform, as concluded in~\cite{Salomon2025}. 

In our opinion, fostering best-practice sharing among DSOs (as exemplified by the E.DSO initiative~\cite{EDSOstories}), alongside increased transparency and involvement from DSOs in academic research is imperative. Narrowing the gap between academic innovation and DSO implementation demands coordinated action. Such collaborations would not only support the development of harmonised approaches for effective LCT integration, but also ensure that academic efforts are more consistently aligned with DSO practices and operational needs. For DSOs, open-source benchmark networks and realistic synthetic SM data, co-developed with academia, can mitigate data-sharing barriers whilst preserving privacy and cybersecurity. For policy-makers and NRAs, mandating clear frameworks that support controlled data-sharing mechanisms, and clarify DSOs' roles in flexibility procurement is essential. Moreover, transparency requirements in network development plans should be addressed, distinguishing acceptable descriptive or probabilistic methods from opaque, non-explainable black-box models. Finally, academic research should consider scalability and computational burdens, which form barriers for DSO implementation. \autoref{tab:3_suggestions} outlines our recommendations, highlighting actions each actor should address to strengthen collaboration and reduce implementation barriers.

\begin{landscape}
\begin{table}[htbp]
	\begin{threeparttable}
		\caption{Recommendations to bridge gaps between academic research and DSO practices.}
		\label{tab:3_suggestions}
        \footnotesize%
		\begin{tabular*}{0.9\linewidth}{@{}p{0.16\linewidth}p{0.26\linewidth}p{0.25\linewidth}p{0.26\linewidth}@{}}
			\toprule
			\textbf{Area} 	& \textbf{NRAs}     & \textbf{DSOs}  & \textbf{Academia} \\
			\midrule
			  \textbf{Data governance \& access}          &  Enable controlled research access to anonymised and/or aggregated SM data; set privacy baseline   & Publish a field-level data dictionary for operational data used in decisions    & Focus on privacy-preserving analytics \\
            \rowcolor{gray!10}
            \textbf{Model acceptance \& explainability} &  Issue acceptance checklists with diagnostics   & Adopt model-risk management    & Deliver auditable methods with uncertainty; benchmark against heuristic baselines; Consider scalability and computational burden \\
            \textbf{Digitalisation \& observability}   &  Incentivise min. observability and annual digitalisation performance   & Prioritise GIS and topology/phase reconciliation; deploy DSSE-lite where feasible     & Create robust methods for missing and noisy data \\
            \rowcolor{gray!10}
            \textbf{Planning incentives}               &  Move toward TOTEX-style treatment; define transparency rules; launch regulatory sandboxes   & Provide criteria for reinforcement vs. flexibility cases    & Conduct techno-economic and data-quality sensitivity analysis\\
            \textbf{Power quality}                     &  Incentivise data-driven instead of complaint-led detection   & Pilot alternative solutions instead of grid reinforcement; Organise competitions to solve in-field problems; \hlc[pink]{Consider phase balancing before reinforcement}  & Provide open-source code for the solutions; \hlc[pink]{Develop phase identification and balancing methods, compatible with incomplete data} \\
			\bottomrule
		\end{tabular*}
	\end{threeparttable}
\end{table}
\end{landscape}

\section{Conclusion}
Building on the survey evidence of \autoref{chap:chapter_2}, this chapter examined the specific role of operational data in maintaining operational stability of LVDNs. The findings provide an answer to the question \textit{`To what extent are LVDNs currently facing power quality deterioration, and how does operational data support DSOs in addressing this?'} (\textbf{RQ2}, from \autoref{chap:chapter_2}) and can be summarised along four dimensions: (i) network planning and grid design; (ii) operational stability metrics; (iii) root causes of operational stability deviations; and (iv) the application of operational data to mitigate operational stability deviations.

First, the findings indicate that DSOs are moving away from the conventional fit-and-forget dogma, embracing more dynamic approaches that leverage SM data. The latter has also proved to be an invaluable tool for monitoring and proactively mitigating grid stability disturbances. However, this transition remains constrained by incomplete SM deployment or limited data accessibility. Second, at present, overvoltage, undervoltage and voltage imbalance are the most prevalent power quality issues, with the majority of the surveyed DSOs reporting occasional to frequent occurrences. This prompted enquiry into how LCTs are currently affecting these metrics. To this end, a follow-up survey \hlc[cyan!30]{identified network design and the operating area as the main contributors to} voltage violations. Contrary to initial expectations, voltage imbalance \hlc[cyan!30]{was not consistently linked to} the proportion of single-phase service cables; instead, \hlc[cyan!30]{respondents pointed to} end-user phase connectivity, behind-the-meter appliances (e.g.\ single-phase PV on three-phase connections). More broadly, no clear trend emerged between grid stability indicators and LCT adoption levels across the surveyed DSOs. This may partly reflect current LCT penetration levels, which remain relatively modest compared with the scale required to meet net-zero targets. \hlc[cyan!30]{These findings shape the mitigation strategy studied in} \autoref{chap:chapter_6}: \hlc[cyan!30]{since the reported causes of voltage imbalance lie at the customer connection, and since LCT-driven demand and generation vary over time. Manual re-phasing or a feeder-wide reinforcement is unlikely to resolve it. This motivates a dynamic, customer-level phase balancing approach.}

Finally, despite persistent barriers to large-scale deployment, several European DSOs have demonstrated mature operational exploitation of SM data for power quality monitoring and mitigation. These examples reflect a tangible shift from complaint-driven towards proactive grid management, where operational data use cases offer a compelling means of improving network visibility. To consolidate and accelerate this transition, targeted recommendations are formulated across five thematic areas: data governance and access; model acceptance and explainability; digitalisation and observability; planning incentives; and power quality (see \autoref{tab:3_suggestions}).


Collectively, \autoref{chap:chapter_2} and \autoref{chap:chapter_3} address \textbf{Obj.\,1} and substantiate \textbf{Contr.\,1} and \textbf{Contr.\,2}. The empirical evidence gathered through the systematic review and DSO questionnaire survey maps the contemporary landscape of operational data utilisation across the sector (cf.~\textbf{Contr.\,1}), whilst the operational case examples and survey findings presented in this chapter demonstrate that smart meter data provides tangible opportunities to enhance both the understanding and management of LVDNs (cf.~\textbf{Contr.\,2}).

A main outcome is, that it is indispensable not only to invest in infrastructure, but also to develop innovative, cost-efficient solutions to accommodate LCTs. A fundamental prerequisite for translating these operational data insights into actionable grid assessments is the availability of accurate network models. Evaluating the impact of LCTs on LVDNs through load flow analysis requires, in particular, a precise impedance modelling approach. The accuracy of these models and the implications of common simplifications are examined in \autoref{chap:chapter_4}.

%% file: Chapters/chapter_4.tex

\chapter{Low-voltage distribution network modelling}\label{chap:chapter_4}
\setlength{\epigraphrule}{0pt}
\setlength{\epigraphwidth}{0.75\textwidth}
\epigraph{\flushright\textit{``An approximate answer to the right problem is worth a good deal more than an exact answer to an approximate problem.''}}{\textemdash\ John Tukey}

\vspace{-2mm}


\section{Introduction}
Accurately modelling low-voltage distribution networks is a fundamental prerequisite for assessing the influence of LCTs on distribution system operation. In practice, however, the impedance parameters of multi-conductor cables and lines are frequently unavailable, or subject to simplifying approximations. A prevalent approach among DSOs in the context of LV networks is to retain only the real part of the self-impedances \textemdash\ readily obtained from manufacturer datasheets, while the imaginary part is often neglected. Neglecting the off-diagonal elements of the impedance matrix, which represent mutual coupling between conductors, introduces errors that propagate into downstream network analyses. At its core, the objective of this chapter is to review the impedance modelling within LVDNs and examine its validity against commonly applied approximations. Moreover, the established theoretical framework defines the cable modelling methodology adopted throughout the subsequent chapters. The content of this chapter is strongly based on the following publication~\cite{Cleenwerck2022}:
\textit{\textcolor{gray}{R. Cleenwerck, et al. ``An approach to the impedance modelling of low-voltage cables in
digital twins'', Electric Power Systems Research, Vol. 210, 108075, 2022, doi: 10.1016/j.epsr.2022.108075}}


\section{Impedance modelling}

The layouts of European and North-American-style distribution networks are completely different, where the former is typically characterised by extensive use of LV feeders, whereas the latter relies more heavily on MV feeders. As a result, European-style LV networks generally supply hundreds of customers, while their North-American counterparts typically serve only several end-users. \hlc[cyan!30]{Another fundamental distinction lies in the treatment of the ground return path, where North-American systems feature a multi-grounded neutral conductor \textemdash\ a practice also common in the United Kingdom, i.e.\ protective multiple earthing (PME). Within Europe, the earthing arrangement differs per country. For instance, TT earthing system prevails in Belgium and France, in which the neutral is grounded exclusively at the MV/LV transformer; whereas TN-C(-S) systems with repeated earthing of the neutral are predominant in e.g.\ Germany and the Netherlands. This thesis adopts the TT system, in line with the Belgian LVDNs.} Despite its significance, \hlc[cyan!30]{the earthing arrangement} is frequently overlooked in open-source LVDN datasets such as the Ntwk.\,IEEE\,EULV, which \hlc[cyan!30]{assumes a perfectly grounded neutral and is therefore non-representative of TT networks}~\cite{Gonzalez-Moran2021}. 

If the neutral is perfectly grounded (i.e.\ $0\,\Omega$) at both ends, its impedance becomes negligible and the `Kron reduction' can be applied. This reduction transforms the $4{\times}4$ impedance matrix (including the neutral conductor explicitly) to an equivalent $3{\times}3$ impedance matrix, an approximation widely used in power flow studies due to its computational efficiency. However, this assumption is only valid under ideal grounding conditions (i.e.\ multi-grounded neutral), which are not representative of \hlc[cyan!30]{TT networks as used in Belgium}. Moreover, because the Kron reduction is irreversible, it eliminates important information regarding the neutral current. 

Single-phase loads and distributed generation such as rooftop PV systems introduce unequal voltage magnitudes and angles across phases. Consequently, non-zero neutral currents arise. In networks where the neutral conductors are not perfectly grounded, a more detailed modelling approach is thus required, as phase imbalance contributes to neutral currents. Elevated neutral currents can result in significant neutral-point shifting~\cite{Degroote2009}, further exacerbating the voltage imbalance~\cite{Klonari2016}, a matter of particular importance in the context of LCTs.

\subsection{Carson's equations}
\begin{figure}[htbp]
    \centering
    \includegraphics[width=\textwidth]{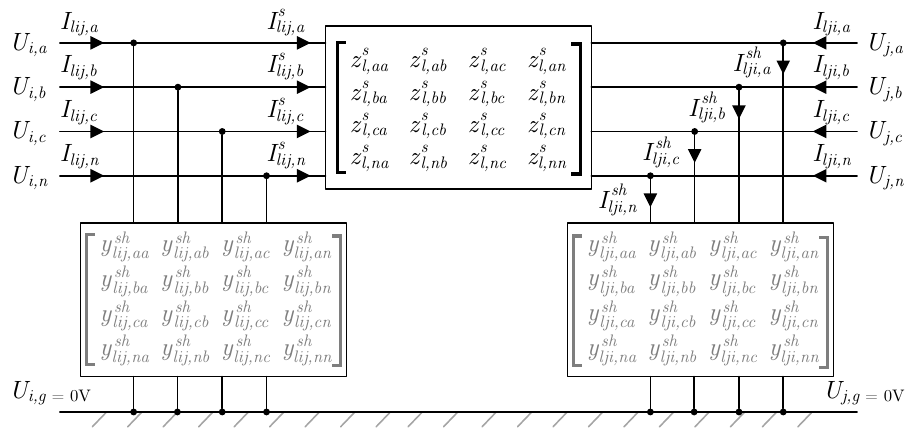}
    \caption[$\pi$-equivalent line model of a three-phase four-wire cable segment.]{$\pi$-equivalent line model of a three-phase four-wire cable segment, based on \cite{Geth2024}, with impedance matrix $\mathbf{Z}^{s}_l$ and a shunt admittance matrix which is divided into two halves, \textcolor{gray}{$\mathbf{Y}^{sh}_{lij}$} and \textcolor{gray}{$\mathbf{Y}^{sh}_{lji}$}, respectively for the sending and receiving ends.}
    \label{fig:4_1}
\end{figure}

Modelling LV networks often relies on the Modified Carson's equations~\cite{Kersting2012}, often without due consideration of the grounding conditions, and thus without ensuring that the boundary conditions required for their accurate application are satisfied. 
Let us consider a three-phase four-wire system, as illustrated in \autoref{fig:4_1}. Each conductor of line $l\,{\in}\,\mathcal{L}$, connecting nodes $i$ and $j$, is modelled using a $\pi$-equivalent representation. This formulation incorporates both the series impedance $\mathbf{Z}^{s}_l$ and the shunt admittance $\mathbf{Y}^{sh}_l$, the latter accounting for the line-to-ground capacitive effects.\\
\\
The per-length impedance $\mathbf{Z}^{s}_l$ for a four-conductor OHL or three-phase four-wire UGC, as shown in \autoref{fig:4_1} with phase set $\phi\,{=}\{a,b,c,n\}$, can be represented as a $4{\times}4$ matrix. Diagonal elements represent the self-impedances of the individual conductors, whilst the off-diagonal elements $i\neq j$ represent the mutual impedances between conductors $i$ and $j$,
\begin{equation}
    \mathbf{Z}^{s}_l = \mathbf{R_l} + \text{j}\mathbf{X_l} = \begin{bmatrix}
        z_{l,aa}^{s} & z_{l,ab}^{s} & z_{l,ac}^{s} & z_{l,an}^{s} \\
        z_{l,ba}^{s} & z_{l,bb}^{s} & z_{l,bc}^{s} & z_{l,bn}^{s} \\
        z_{l,ca}^{s} & z_{l,cb}^{s} & z_{l,cc}^{s} & z_{l,cn}^{s} \\
        z_{l,na}^{s} & z_{l,nb}^{s} & z_{l,nc}^{s} & z_{l,nn}^{s}
    \end{bmatrix}
\end{equation}
and can be partitioned into sub-matrices, with $\mathbf{Z}_{l,ii}^{s}\,{\in}\,\mathbb{C}^{3\times3}$ associated with the three phase conductors, $\mathbf{Z}_{l,in}^{s}\,{\in}\,\mathbb{C}^{3\times1}$ and $\mathbf{Z}_{l,nj}^{s}\,{\in}\,\mathbb{C}^{1\times3}$ denote the column and row vectors of the mutual terms between the phase conductors and the neutral conductor, and $z_{l,nn}^{s}$ is the self-impedance of the neutral conductor:
\begin{equation}
    \mathbf{Z}^{s}_l = \begin{bmatrix}
        \mathbf{Z}_{l,ii}^{s} & \mathbf{Z}_{l,in}^{s} \\
        \mathbf{Z}_{l,nj}^{s} & z_{l,nn}^{s}
    \end{bmatrix}, \qquad\ \text{with}\ \qquad i,j \in \phi \setminus \left\{n\right\}
\end{equation}
According to Kersting~\cite{Kersting2012}, the impedance matrix $\mathbf{Z}^{s}_l$ can be obtained through the Modified Carson's equations, where the self-impedance $z_{l,ii}^{s}$ and mutual impedances $z_{l,ij}^{s}$ can be expressed per-length $[\Omega\,\text{/\,km}]$ for a $50$\,Hz system as follows:
\begin{equation}
    z_{l,ii}^{s} = r_{l,ii} + \text{j} x_{l,ii} \qquad\ \forall i \in \phi
\end{equation}
\begin{equation}
    z_{l,ij}^{s} = r_{l,ij} + \text{j} x_{l,ij} \qquad\ \forall i,j \in \phi, i \neq j
\end{equation}
with $i,j \in \phi=\{a,b,c,n\}$, referring to the different conductors, $r_{l,ii}$ and $x_{l,ii}$ represent the self-resistance and self-reactance of conductor $i$, and are obtained through:
\begin{equation}
    \label{eq:4_1}
    r_{l,ii} = r^{ac}_{i} + 0.04938
\end{equation}
\begin{equation}
    x_{l,ii} = 0.062832 \left(\ln{\frac{1}{GMR_i \cdot k^{c}}+8.0252}\right)
\end{equation}
whereas $r_{l,ij}$ and $x_{l,ij}$ denote the mutual resistance and reactance between conductors $i$ and $j$,
\begin{equation}
    r_{l,ij} = 0.04938
\end{equation}
\begin{equation}
    \label{eq:4_2}
    x_{l,ij} = 0.062832 \left(\ln{\frac{1}{D_{ij} \cdot k^{c}}+8.0252}\right)
\end{equation}
where $r^{ac}_{i}\ [\Omega\,\text{/\,km}]$ is the ac resistance of conductor $i$ (at $50$\,Hz) and is a function of the conductor resistivity $\rho_l$, the conductor cross-sectional area $A_l$, the temperature coefficient $\kappa_l\ [^{\circ}\text{C}^{-1}]$ and the \hlc[yellow!40]{conductor operating} temperature $\mathbf{T}\ [^{\circ}\text{C}]$, \hlc[yellow!40]{which is set to $70\,^{\circ}$C}. The skin (\textcolor{gray}{$k^s$}) and proximity effects (\textcolor{gray}{$k^p$}) are assumed negligible, which is a valid assumption for LV cables with relatively small conductor diameters and short lengths compared to OHL~\cite{Geis-Schroer2021},
\begin{equation}
    \begin{array}{l}
    r^{ac}_{i} = \dfrac{\rho_l}{A_l} \left[1 + \kappa_l (\mathbf{T} - 20)\right] \cdot \textcolor{gray}{\left(1+k^s+k^p \right)}\\
    \\
    \qquad \text{with} \qquad \kappa_l = \begin{cases}
        3.93\, {\times}\!10^{-3} & \text{for Cu} \\
        4.03\, {\times}\!10^{-3} & \text{for Al}
        \end{cases}
    \end{array}
\end{equation}  
Further, $GMR_{i}\,[\text{mm}]$ represents the geometric mean radius of conductor $i$, $D_{ij}\,[\text{mm}]$ the distance between conductors $i$ and $j$, and $k^{c}$ is a conversion constant ($3.28084\,{\ttimes}\!10^{-3}$) to change the unit system. Note that equations \eqref{eq:4_1}--\eqref{eq:4_2} include correction terms, also referred to as Carson's series.

\subsection{Cable geometry determination}
\begin{figure}[htbp]
    \centering
    \includegraphics[width=0.75\textwidth]{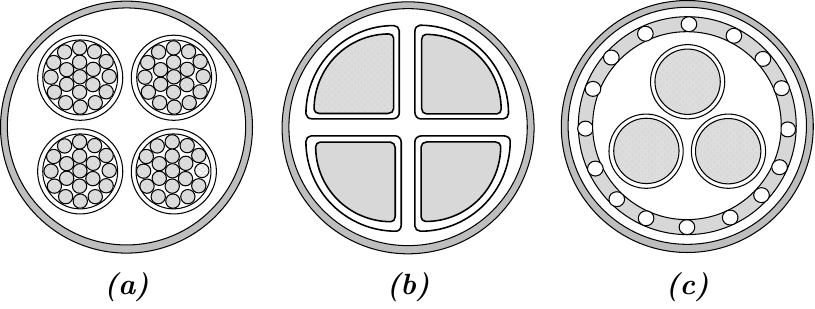}
    \caption[Diverse cable structures and geometries with: (a) stranded round core; (b) solid sector cable; and (c) a cable with concentric neutral.]{Diverse cable structures and geometries with: \textbf{(a)} stranded round core; \textbf{(b)} solid sector cable; and \textbf{(c)} a cable with concentric neutral.}
    \label{fig:4_2}
\end{figure}

A common oversight within the field is the failure to distinguish between different cable geometries, thereby overlooking the fact that the resulting impedance matrix varies accordingly. For example, the geometric mean radius ($GMR$) depends on the structure of the core (i.e.\ solid or stranded), while the geometric mean distance between conductors ($D_{ij}$) is frequently calculated under the assumption of a symmetrical conductor arrangement. This implies equal spacing between all conductor pairs. However, such an assumption is only valid for specific cable geometries e.g.\ a three-core arrangement, where horizontal and vertical spacings are identical. In contrast, a four-core cable exhibits an asymmetrical layout, necessitating a distinction between adjacent and cross-adjacent conductors. Furthermore, the conductor shape must also be considered, whether round or sector-shaped (\autoref{fig:4_2}, a and b).\\
\\
Another aspect which requires attention is the presence or absence of a shield or concentric neutral (\autoref{fig:4_2}, c), as this significantly influences the magnetic flux, and consequently the resulting self- and mutual impedances. Nevertheless, such cable types are less common in LV networks and are more prevalent in HV-systems. As the scope of this work is limited to LV networks, the most common cable types considered are those without shielding or concentric neutral. Accordingly, these latter configurations are not discussed further, but are examined in detail in~\cite{Shafieipour2018, Hafner2015}.

\begin{figure}[htbp]
    \centering
    \includegraphics[width=\textwidth]{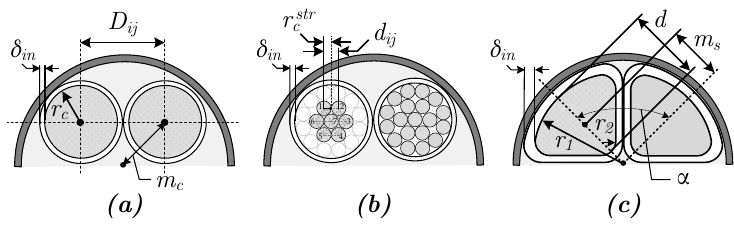}
    \caption[Cross-sectional view of a four-core cable of different geometries, with (a) a solid round cable; (b) a stranded cable; and (c) a sector-shaped cable.]{Cross-sectional view of a four-core cable of different geometries, with \textbf{(a)} a solid round cable; \textbf{(b)} a stranded cable; and \textbf{(c)} a sector-shaped cable.}
    \label{fig:4_3}
\end{figure}

Taking into account the diversity of cable constructions, an alternative method is recommended for estimating $GMR_i$ and $D_{ij}$. For a solid, round conductor structure (as depicted in \autoref{fig:4_3}, a), the geometric mean radius and distance between horizontally or vertically adjacent and cross-adjacent conductors can be expressed as,
\begin{equation}
    GMR_i= e^{-\mu_r/4} \cdot r_c , \qquad\ \text{with}\ \quad r_c = \sqrt{\frac{A_l}{\pi}}
\end{equation}  
Here, $r_c$ denotes the physical radius of the conductor, determined from its cross-sectional area $A_l$ in $[\text{mm²}]$ and $\mu_r$ is the relative permeability of the conductor material, set to unity for both copper and aluminium.\\
\\
In contrast, for a stranded, round conductor (as shown in \autoref{fig:4_3}, b), the strand radius $r_c^{str}$ must be specified. These values vary from one manufacturer to another \textemdash\ primarily for economic reasons \textemdash\ although their permissible limits are defined by the IEC EN 60228~\cite{IEC60228}. For a composite cable with a set of strands $\mathcal{S}$, with cardinality $S=\left|\mathcal{S}\right|$ and distance $d_{ij}$ between them, the equation for the GMR can be written as:
\begin{equation}
    GMR_i^{str}= \sqrt[S]{\prod_{i\in \mathcal{S}} \left( e^{-\mu_r/4} \cdot r_c^{str} \prod_{j\in \mathcal{S}, j\neq i} d_{ij} \right)^{1/S}} 
\end{equation}  
For symmetrically distributed conductors, i.e.\ a two-core or three-core configuration, there are only horizontally or vertically adjacent conductors. In that case, $D_{ij}$ is equal for all the conductors and therefore, Eq. \eqref{eq:4_3} applies:
\begin{equation}
    \label{eq:4_3}
    D_{ij} = 2 \cdot \left(r_c+ \delta_{in}\right)
\end{equation}
where spacing between two horizontal (or vertical) conductors is defined by considering the radius of the conductor core $r_c$ and the insulation thickness $\delta_{in}$. On the other hand, for asymmetrical distributions, e.g.\ four-core configurations, the distance between adjacent and cross-adjacent conductors must be accounted for. Let $D_{ij_X}$ be the distance between cross-adjacent conductors, $m_c$ the distance between the centre of the round cable and the centre point of a conductor in $[\text{mm}]$ (cf. \autoref{fig:4_3}, a),
\begin{equation}
    m_c = D_{ij} \cdot \frac{1}{\sqrt{2}}
\end{equation}
\begin{equation}
    D_{ij_X} = 2 \cdot m_c
\end{equation}
Nevertheless, the structure of a stranded conductor is more complex, as the strands are twisted together, which results in a non-uniform distribution of the magnetic flux, \autoref{fig:4_3}, b. As a result, the mutual coupling effects between conductors can differ from those of a solid conductor, and therefore, the calculation of $D_{ij}$ becomes more intricate: 
\begin{equation}
    D_{ij}^{str}= \left(\prod_{m\in \mathcal{S}_{i}} \prod_{k\in \mathcal{S}_{j}} d_{mk}\right)^{\left(S_i \cdot S_j \right)^{-1}}
\end{equation}
where $m$ and $k$ refer to the strands of conductors $i$ and $j$, respectively, and $d_{mk}$ is the distance between strand $m$ of conductor $i$ and strand $k$ of conductor $j$. In contrast, sector-shaped conductors require particular attention, as demonstrated in \cite{Geis-Schroer2021,Urquhart2015,Jensen2001}. For instance, Geis-Schroer \textit{et al.}~\cite{Geis-Schroer2021} demonstrated that the physical cross-section of sector-shaped conductors can be approximated at $88\%$ of the nominal $A_l$. Moreover, the insulation thickness in LV cables is driven by mechanical strength rather than dielectric considerations~\cite{Desmet2008}. Consequently, the insulation thickness in relation to the conductor cross-section is considerably higher for smaller sections than for larger ones. Based on the above assumption, the geometric mean radius of a sector-shaped conductor is obtained,
\begin{equation}
    GMR_i^{sec} = e^{-\mu_r/4} \sqrt{\frac{0.88 \cdot A_l}{\pi}}
\end{equation}
Let $m_s$ denote the geometric mean radius of the sector-shaped conductor (\autoref{fig:4_3}, c). On the one hand, it depends on the conductors' angle $\alpha$ to the centre. On the other hand, it is a function of the number of cores, i.e.\ three-core or four-core cables, defined by the constant $k^{f}$,
\begin{equation}
    D_{ij}^{sec} = m_s \cdot k^{f} \qquad\ \text{with}\ \quad k^{f} = \begin{cases}
        \sqrt{3} & \text{for three-core cables} \\
        \sqrt{2} & \text{for four-core cables}
    \end{cases}
\end{equation}
Adopting the approach outlined in~\cite{Urquhart2015}, one obtains the geometric mean distance of two conductors by approximating the distance of their rotational axis, $m_s$ as the ``conductor's rotational axis' distance to the rotational axis of the cable'' \cite{Geis-Schroer2021}. Considering this, one describes $m_s$ as,
\begin{equation}
    m_s = r_1 - \frac{d}{2} + \theta
\end{equation}
with $\theta$ representing a correction term to account for the offset due to the insulation thickness:
\begin{equation}
    \theta = \max \left\{ \frac{\delta_{in}}{\sin(\alpha/2)} - r_1+d+r_2 \left( \frac{1}{\sin(\alpha/2)}\right), \quad 0\right\}
\end{equation}
where $r_1$ is the back radius in $[\text{mm}]$, $r_2$ is the corner radius in $[\text{mm}]$, $d$ is the sector depth in $[\text{mm}]$, $\alpha$ is the conductors' angle in $[^{\circ}]$, $\delta_{in}$ the insulation thickness in $[\text{mm}]$ and finally, $\theta$ as offset of the rotational axis in $[\text{mm}]$. Distances for cross-adjacent conductors are given by,
\begin{equation}
    D_{ij_X}^{sec} = 2 \cdot m_s
\end{equation} 

\subsection{Shunt admittance}

Line-to-ground capacitive effects are captured through a shunt admittance matrix $\mathbf{Y}^{sh}_l$, which can be further decomposed into \textcolor{gray}{$\mathbf{Y}^{sh}_{lij}$} and \textcolor{gray}{$\mathbf{Y}^{sh}_{lji}$} for the sending and receiving ends, respectively, as illustrated in \autoref{fig:4_1}. In the context of LVDN modelling, this component is commonly neglected, as the resulting reduction in model accuracy is negligible compared to the contribution of the series impedance~\cite{Banjar-Nahor2019, Geth2022}. At fundamental frequency (i.e.\ $50$\,Hz) the capacitive currents remain small relative to those governed by the series impedance $\mathbf{Z}^{s}_{lij}$, thereby limiting their influence on the voltage profile. Consequently, many impedance modelling approaches often rely solely on the series impedance.

This approximation, however, may not be valid in harmonic studies where higher-order frequencies lead to a more pronounced increase in shunt admittance, amplifying its contribution to voltage deviations~\cite{Busatto2018, Geis-Schroer2021}. The shunt admittance matrix is defined as,
\begin{equation}
    \begin{array}{l}
    \mathbf{Y}^{sh}_{lij} = \text{j}2\pi f \cdot \mathbf{C}^{sh}_{l} = \begin{bmatrix}
        y_{l,aa}^{sh} & y_{l,ab}^{sh} & y_{l,ac}^{sh} & y_{l,an}^{sh} \\
        y_{l,ba}^{sh} & y_{l,bb}^{sh} & y_{l,bc}^{sh} & y_{l,bn}^{sh} \\
        y_{l,ca}^{sh} & y_{l,cb}^{sh} & y_{l,cc}^{sh} & y_{l,cn}^{sh} \\
        y_{l,na}^{sh} & y_{l,nb}^{sh} & y_{l,nc}^{sh} & y_{l,nn}^{sh}
    \end{bmatrix}
    \\
    \\
    \quad\ = \begin{bmatrix}
        \mathbf{Y}^{sh}_{l,ii} & \mathbf{Y}^{sh}_{l,in} \\
        \mathbf{Y}^{sh}_{l,nj} & y_{l,nn}^{sh}
    \end{bmatrix}, \qquad\ \text{with}\ \qquad i,j \in \phi\ \setminus\ \left\{n\right\}
    \end{array}
\end{equation}
where the capacitance matrix $\mathbf{C}^{sh}_l$ is obtained by inverting the potential coefficient matrix,
\begin{equation}
    \mathbf{C}^{sh}_{l} = \mathbf{P}_l^{-1}
\end{equation}
The self-potential coefficients $p_{l,ii}$ and mutual potential coefficients $p_{l,ij}$ \textemdash\ i.e.\ the inverse capacitance formulation are given by~\cite{Tam2025}:
\begin{equation}
    p_{l,ii} = 17.98746 \ln{\left(\frac{S_{ii'}}{r_{c}}\right)}
\end{equation}
\begin{equation}
    p_{l,ij} = 17.98746 \ln{\left(\frac{S_{ij'}}{D_{ij}}\right)}
\end{equation}
where $S_{ii'}$ and $S_{ij'}$ are the distances $[mm]$ from the conductor $i$ to its image, and the distance between conductor $i$ and the image conductor $j$, respectively, whereas $r_c$ is the conductor overall radius without insulation and $D_{ij}$ is the distance between conductors $i$ and $j$.

Given that this work focuses on fundamental-frequency analysis rather than harmonic behaviour, we omit the shunt admittance in the subsequent modelling due to its limited influence under these conditions.

\section{Modelling of distribution networks}
The level of detail retained in the line model depends on whether the network is assumed to operate under imbalanced or balanced conditions. Both modelling approaches originate from Ohm'slaw applied to the three-phase four-wire $\pi$-equivalent line model illustrated in \autoref{fig:4_1}.

\subsection*{Three-phase four-wire impedance modelling}
When load imbalance, asymmetric conductor configurations, or neutral impedance effects must be captured, the full four-wire model is retained. Applying \hlc[pink]{Ohm's law} between nodes $i$ and $j$ yields,
\begin{equation}
    \underbrace{\begin{bmatrix}
        U_{i,a} \\
        U_{i,b} \\
        U_{i,c} \\
        U_{i,n}
    \end{bmatrix}}_{\mathbf{U}_{i}} =
    \underbrace{\begin{bmatrix}
        U_{j,a} \\
        U_{j,b} \\
        U_{j,c} \\
        U_{j,n}
    \end{bmatrix}}_{\mathbf{U}_{j}} +
    \underbrace{\begin{bmatrix}
        z_{l,aa}^{s} & z_{l,ab}^{s} & z_{l,ac}^{s} & z_{l,an}^{s} \\
        z_{l,ba}^{s} & z_{l,bb}^{s} & z_{l,bc}^{s} & z_{l,bn}^{s} \\
        z_{l,ca}^{s} & z_{l,cb}^{s} & z_{l,cc}^{s} & z_{l,cn}^{s} \\
        z_{l,na}^{s} & z_{l,nb}^{s} & z_{l,nc}^{s} & z_{l,nn}^{s}
    \end{bmatrix}}_{\mathbf{Z}^{s}_l}
    \underbrace{\begin{bmatrix}
        I_{lij,a} \\
        I_{lij,b} \\
        I_{lij,c} \\
        I_{lij,n}
    \end{bmatrix}}_{\mathbf{I}_{lij}}
\end{equation}

In partitioned form, this becomes:
\begin{equation}
    \label{eq:4_4}
    \begin{bmatrix}
        \mathbf{U}_{i}\\
        U_{i,n}
    \end{bmatrix} =
    \begin{bmatrix}
        \mathbf{U}_{j}\\
        U_{j,n}
    \end{bmatrix} +
    \begin{bmatrix}
        \mathbf{Z}_{l,ii}^{s} & \mathbf{Z}_{l,in}^{s} \\
        \mathbf{Z}_{l,nj}^{s} & z_{l,nn}^{s}
    \end{bmatrix}
    \begin{bmatrix}
        \mathbf{I}_{lij}\\
        I_{lij,n}
    \end{bmatrix}
\end{equation}
where $i,j\in \phi$ and $i,j\neq n$. This four-wire formulation explicitly tracks the neutral voltage $U_{i,n}$ and neutral current $I_{lij,n}$ at every node, making it suitable for unbalanced power flow analyses where neutral displacement is non-negligible. For instance, when single-phase loads or distributed generation are present. However, the increased model complexity can lead to a higher computational burden, especially for large networks. Therefore, assumptions to simplify the network model are commonly applied, albeit these are not always valid~\cite{Ciric2003}.

\subsection*{Approximation I: Kron-reduced impedance modelling}
Under balanced operating conditions, two successive simplifications are commonly applied to reduce the model complexity. However, if the assumption is not valid, these approximations can lead to significant errors in the resulting voltage profiles and power flow solutions. The first simplification (Kron reduction) assumes that the neutral conductor is perfectly grounded at every point along the feeder, i.e.\ multi-grounded neutral, such that $\mathbf{U}_{i,n}, \mathbf{U}_{j,n} = 0$. Under this hypothesis, we substitute the neutral voltage entries from Eq.~\eqref{eq:4_4}, yielding,
\begin{equation}
    \label{eq:4_5}
    \begin{bmatrix}
        \mathbf{U}_{i}\\
        0
    \end{bmatrix} =
    \begin{bmatrix}
        \mathbf{U}_{j}\\
        0
    \end{bmatrix} +
    \begin{bmatrix}
        \mathbf{Z}_{l,ii}^{s} & \mathbf{Z}_{l,in}^{s} \\
        \mathbf{Z}_{l,nj}^{s} & z_{l,nn}^{s}
    \end{bmatrix}
    \begin{bmatrix}
        \mathbf{I}_{lij}\\
        I_{lij,n}
    \end{bmatrix}
\end{equation}
in which $z_{l,nn}^{s}$ is a complex scalar. Solving for the neutral current gives:
\begin{equation}
    I_{lij,n} = - \left(z_{l,nn}^{s}\right)^{-1} \mathbf{Z}_{l,nj}^{s}\, \mathbf{I}_{lij}
\end{equation}
Hence, the voltage drop between nodes $i$ and $j$ is governed by:
\begin{equation}
    \mathbf{U}_{j} = \mathbf{U}_{i} - \left(\mathbf{Z}_{l,ii}^{s} - \mathbf{Z}_{l,in}^{s} \left(z_{l,nn}^{s}\right)^{-1} \mathbf{Z}_{l,nj}^{s}\right) \mathbf{I}_{lij}
\end{equation}
and the Kron-reduced $3{\times}3$ impedance matrix ($\mathbf{Z}^{kr}_l$) is defined as:
\begin{equation}
    \label{eq:4_6}
    \mathbf{Z}^{kr}_l = \mathbf{Z}_{l,ii}^{s} - \mathbf{Z}_{l,in}^{s} \left(z_{l,nn}^{s}\right)^{-1} \mathbf{Z}_{l,nj}^{s}
\end{equation}
By eliminating the neutral entries, Kron reduction retains inter-phase coupling through the off-diagonal entries.

\subsection*{Approximation II: Sequence impedance modelling}
A further approximation, which yields a sequence impedance matrix, applies when the line is assumed to be transposed and the loads balanced, such that the $3{\times}3$ Kron-reduced impedance matrix becomes circulant. Under these conditions, the matrix $\mathbf{Z}^{kr}_{l}$ can be decoupled into the symmetrical components via the Fortescue transformation $\mathcal{A}$:
\begin{equation}
    \mathcal{A} = \begin{bmatrix}
        1 & 1 & 1 \\
        1 & a^2 & a \\
        1 & a & a^2 
    \end{bmatrix}, \qquad\ \text{with}\ \quad a = e^{\text{j}2\pi/3}
\end{equation}
\begin{equation}
    \mathbf{Z}^{seq}_{l} = \mathcal{A}^{-1}\ \mathbf{Z}^{kr}_{l}\ \mathcal{A}
    \\
    \\
    \quad\ = \begin{bmatrix}
        z_{l,00} & 0 & 0 \\
        0 & z_{l,11} & 0 \\
        0 & 0 & z_{l,22}
    \end{bmatrix}
\end{equation}
with the diagonal entries $z_{l,00}$, $z_{l,11}$ and $z_{l,22}$ representing the zero-, positive- and negative-sequence impedances of the line, respectively. Further, it is commonly assumed that the line is perfectly transposed, implying equal self-impedances among all phases and equal mutual impedances between all conductor pairs. Under this assumption, the off-diagonal elements equal zero. \hlc[yellow!40]{Nonetheless, this assumption does not hold for LVDNs, since LV cables are untransposed and exhibit an asymmetrical conductor arrangement. Therefore, the impedance matrix is not circulant. Discarding the non-zero off-diagonal entries leads to additional discrepancies compared to the four-wire model.}

\section{Evaluation of the various approximations}\label{sec:4_Eval_Approx}
\subsection{Impedance modelling of distribution cables}
\begin{figure}[htbp]
    \centering
    \includegraphics[width=\textwidth]{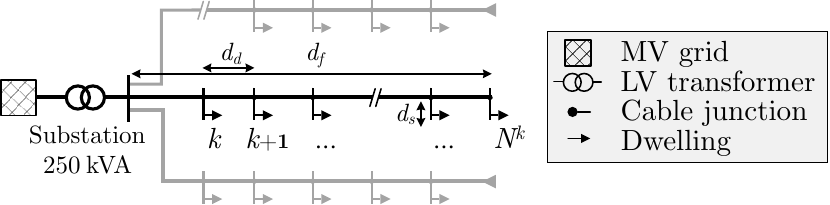}
    \caption[Graphical representation of the network under study, with in black the considered $40$-bus feeder.]{Graphical representation of the network under study, with in \textbf{black} the considered $40$-bus feeder.}
    \label{fig:4_4}
\end{figure}

The validity of the aforementioned approximations is contingent upon the specific characteristics of the distribution network under consideration. In this case, the focus is to study the influence of the different levels of impedance modelling of the distribution cable. To illustrate this, let us consider a realistic three-phase four-wire LVDN depicted in~\autoref{fig:4_4}. The studied case is limited to the impact of single-phase dwellings with distributed generation (i.e.\ rooftop PV), which restrict the scope of the numerical validation to worst-case scenarios in terms of potential phase imbalance. On the other hand, due to this restriction, the maximum authorised installed apparent power for single-phase inverters is specified at $5$\,kVA according to the Synergrid C10/11 directive~\cite{synergrid}. 

Realistic consumption profiles were obtained through the DSO Fluvius, where a selection procedure was performed to set a lower annual consumption limit to $1000$\,kWh\,/\,y, whereas the upper-bound limit was set to $5000$\,kWh\,/\,y, in order to cover both small and medium-sized dwellings per the Eurostat classification~\cite{Claeys2019}. \hlc[yellow!40]{Solar yield profiles are generated for each dwelling using the Python library} {\small\texttt{pvlib}}~\cite{pvlib2023}, \hlc[yellow!40]{including inverter losses, with the PV system sized to the dwelling's annual consumption (i.e.\ a $1{:}1$ ratio).} Let $\mathcal{N}$ be the set of the studied network's nodes, where $k \in \mathcal{N}$ represents a single-phase dwelling, and $\mathcal{N}^k \subseteq \mathcal{N}$ the subset of load buses. The phase voltage at node $k$ is denoted $U_{k_i}$, $\forall k \in \mathcal{N}^k$, $i\in \phi \setminus \left\{n\right\}$ (cf.~\autoref{fig:4_4}). Further, service cables are compliant with DSO practice and are represented by EXVB $4$x$16$\,mm². Since the distribution cable is the focus of this investigation, various cable cross-sections are considered ranging from $50-240$\,mm², along with distinct cable geometries. A summary of the input parameters is provided in~\autoref{tab:4_1}.

\begin{table}[htbp]
	\begin{threeparttable}
		\caption{Overview of the 40-bus test feeder input parameters.}
		\label{tab:4_1}
        \footnotesize%
		\begin{tabular*}{\linewidth}{@{}lp{0.65\linewidth}@{}}
			\toprule
			\textbf{Description}        & \textbf{Values} \\
			\midrule
            \rowcolor{gray!10}
			\textbf{Grid parameters}    & \\
            Transformer rating $\left(S^T\right)$ & $250$\,kVA \\
            Supply voltage              & $3{\times}400$\,V+N \\
            Distribution cable          & EAXeVB/AH Eca ($0.6/1$\,kV) \\
                                        & $4{\times}\, \left\{50, 70, 95, 120, 150, 240\right\}$\,mm² \\
            Service cable               & EXVB Eca (0.6/1\,kV) $4{\times}16$\,mm² \\
            Feeder length $\left(d_{f}\right)$ & $400$\,m \\
            Distance between dwellings $\left(d_{d}\right)$ & $20$\,m \\
            \rowcolor{gray!10}
			\textbf{Dwelling parameters}    & \\
            Number of dwellings $\left(N_k\right)$ & 20 \\
            Length service cable $\left(d_{s}\right)$ & $\left[8,\dots,12\right]$\,m \\
            Annual consumption          & $\left[1000\dots,5000\right]$\,kWh\,/\,y \\
            PV penetration rate         & $100\%$ \\
			\bottomrule
		\end{tabular*}
        \begin{tablenotes}
		\item $\left\{a,b\right\}$ denotes a continuous uniform distribution between $a$ and $b$.
		\item $\left[a,b\right]$ denotes a discrete uniform distribution between $a$ and $b$.
		\end{tablenotes}
	\end{threeparttable}
\end{table}

\begin{figure}[htbp]
    \centering
    \includegraphics[width=0.8\textwidth]{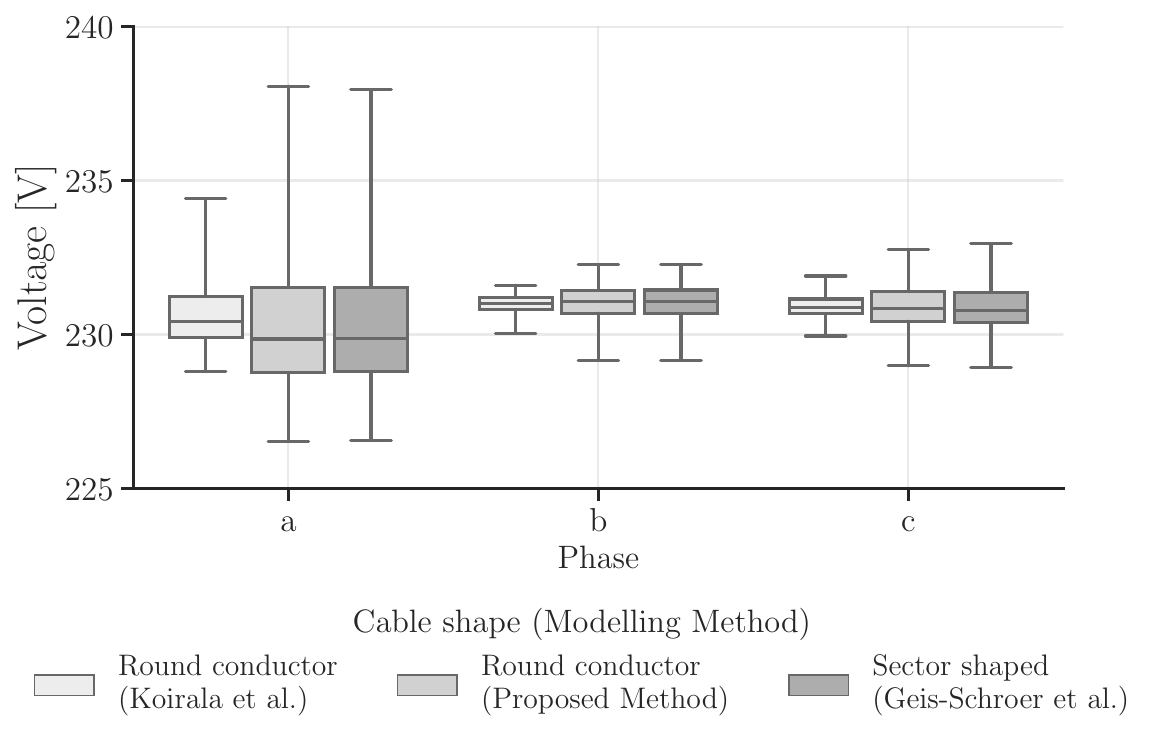}
    \caption{Comparison of the resulting node voltages for a $70$\,mm² cable, under different cable modelling approaches. Whiskers denote the $5^\text{th}$ and $95^\text{th}$ percentiles.}
    \label{fig:4_5}
\end{figure}

\begin{figure}[htbp]
    \centering
    \includegraphics[width=\textwidth]{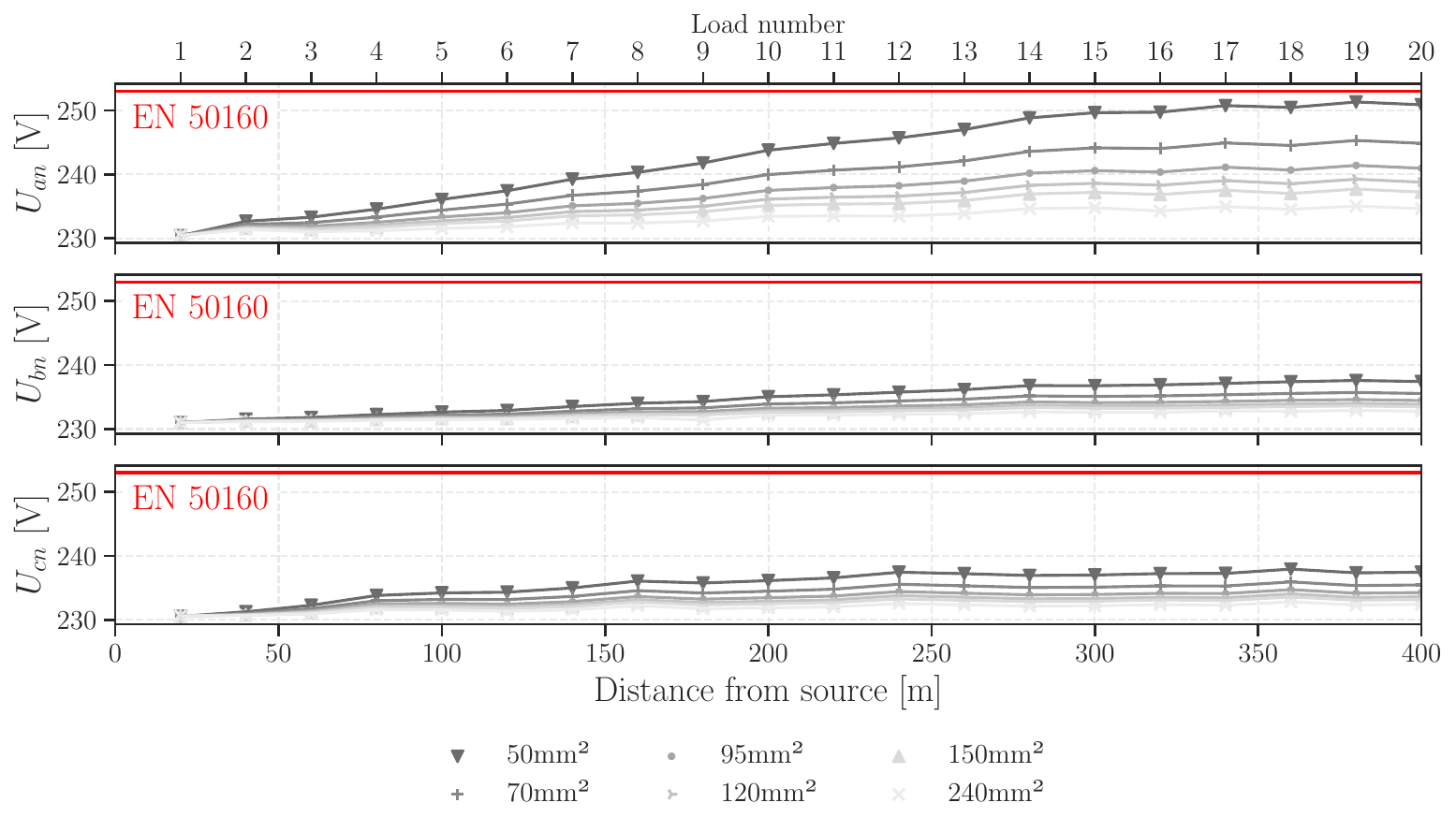}
    \caption{Per-phase voltage profile for the studied 40-bus distribution feeder with $N_k=20$, for various distribution cable settings.}
    \label{fig:4_6}
\end{figure}

A first observation concerns the discrepancy between the Modified Carson equations employed by Koirala \textit{et al.}~\cite{Koirala2019} and the adapted equations~\eqref{eq:4_1}--\eqref{eq:4_2} derived for European LV networks. Although the core contribution of Ref.~\cite{Koirala2019} introduces a reduction method that accounts for neutral conductor effects, the authors applied the Modified Carson equations without the appropriate unit conversion of Carson's series, without consideration of the geometric mean radius, and without inclusion of the insulation thickness \textemdash\ an oversight that frequently appears in the literature and renders fundamentally different impedance values. Consider a $4{\times}70$\,mm² (Al) round cable with dc resistance $r^{dc}\!=\!0.443$\,[$\Omega$\,/\,km]. According to~\cite{Koirala2019}, the centre-to-centre spacing between adjacent conductors is $9.44$\,mm, which is equal to the conductor's diameter and the insulation thickness is omitted. The resulting series impedance values are
\begin{equation*}
    \begin{array}{l}
        z^{s}_{l,ii} = 0.5022 + \text{j} 0.9125 \\
        z^{s}_{l,ij} = 0.0592 + \text{j} 0.8602
    \end{array}
\end{equation*}
where cross-adjacent impedances are considered equal to the horizontally and vertically adjacent ones. In comparison, Eqs.~\eqref{eq:4_1}--\eqref{eq:4_2} yields
\begin{equation*}
    \begin{array}{l}
        z^{s}_{l,ii} = 0.5816 + \text{j} 0.7818 \\
        z^{s}_{l,ij} = 0.0493 + \text{j} 0.7062 \\
        z^{s}_{l,ijx} = 0.0493 + \text{j} 0.6845
    \end{array}
\end{equation*}
and mirror strongly the impedances obtained for sector-shaped conductors:
\begin{equation*}
    \begin{array}{l}
        z^{s}_{l,ii} = 0.5816 + \text{j} 0.7858 \\
        z^{s}_{l,ij} = 0.0493 + \text{j} 0.6985 \\
        z^{s}_{l,ijx} = 0.0493 + \text{j} 0.6767
    \end{array}
\end{equation*}
Consequently, the resulting load flow calculations yield systematically biased results under these conditions. A comparative evaluation of the different formulations was therefore conducted on the 40-bus test feeder, illustrated in~\autoref{fig:4_5}, further confirming the observed discrepancy. The quasi-static time-series power flow across the feeder of \autoref{fig:4_4} is solved by a backward-forward sweep (BFS) method, which is well-suited to radial distribution networks and its full formulation is provided in \autoref{app:A_BFS}. 
\\
Analysis of the voltage profiles in~\autoref{fig:4_6}, obtained with the proposed cable modelling approach indicates that the voltage rise caused by the PV systems is strongly influenced by $R$. Smaller cross-sections exhibit higher resistance, resulting in more pronounced voltage rise. As demonstrated in~\autoref{fig:4_5}, adopting incorrect modelling assumptions may introduce a blind spot in identifying network weaknesses, thereby obscuring critical grid stresses. In particular, with respect to the EN\,50160, the $50$\,mm² cable configuration approaches the statutory voltage limit. Hence, under an inaccurate modelling approach, this potential violation would remain undetected.\\

\begin{figure}[htbp]
    \centering
    \includegraphics[width=\textwidth]{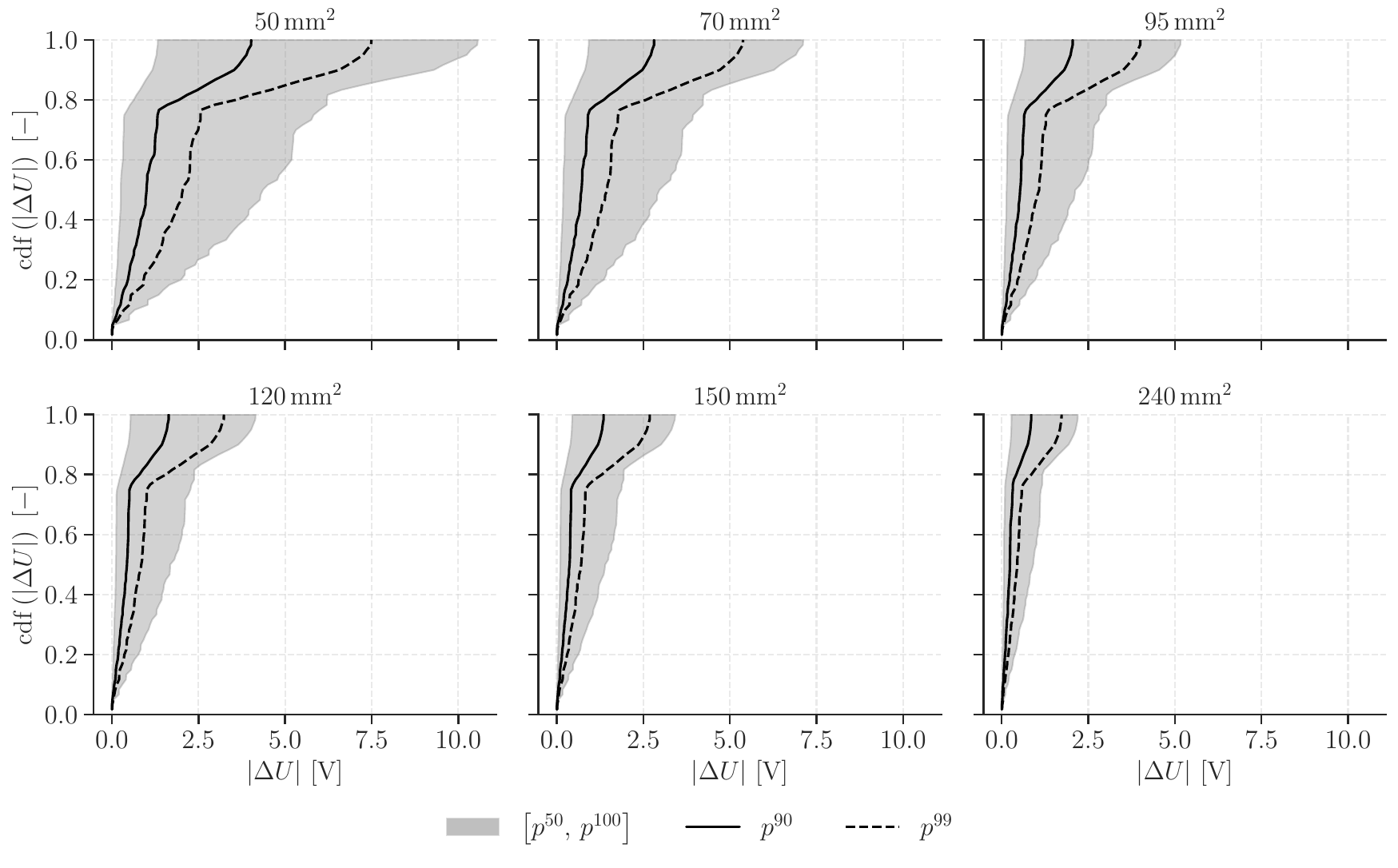}
    \caption{Cumulative distribution function $\textrm{cdf}(|\cdot|)$ of the absolute voltage difference $|\Delta U|$ for cable cross-sections ranging from $50$ to $240$\,mm².}
    \label{fig:4_7}
\end{figure}

To quantify the voltage discrepancy introduced by the impedance formulation of Koirala et al.~\cite{Koirala2019} relative to the proposed approach, \autoref{fig:4_7} presents the empirical cumulative distribution function $\textrm{cdf}(|\Delta U|)$ of the absolute nodal voltage difference $|\Delta U|$, evaluated across all nodes and time steps of the simulation of the $40$-bus LVDN. The $90^\text{th}$ ($p^{90}$) and $99^\text{th}$ ($p^{99}$) percentile bounds, are indicated by solid and dashed lines, respectively, whilst the shaded region spans the $50$--$90$ inter-percentile range, capturing the variability across the ensemble of operating conditions. The elbows observed in the distributions correspond to periods of peak solar irradiance, during which PV active power injection is maximised and the voltage sensitivity to active power, $\Delta U{/}\Delta P$ is the greatest. Under these conditions, impedance modelling inaccuracies are amplified. 

Results demonstrate that for smaller cross-sections the divergence becomes particularly pronounced, with the proposed method predicting nodal voltage rise of up to $10$\,V relative to~\cite{Koirala2019}. The resulting systematic discrepancy (cf. $\left[p^{50},\,p^{90}\right]$) is sufficiently large to mask proximity to the EN\,50160 statutory voltage limit. As conductor cross-section increases, the network impedance decreases and the associated voltage sensitivity $\Delta U{/}\Delta P$ diminishes accordingly. This explains the progressive concentration of the $\textrm{cdf}$ towards zero for cross-sections of $120$\,mm² and greater. From an operational perspective, the systematic underestimation of nodal voltage rise carries non-trivial consequences, e.g.\ voltage violations that occur in the field may remain undetected in simulation, potentially triggering unintended PV inverter disconnections, or compromising the performance of battery energy storage systems whose control strategies rely on systematically biased voltage estimates.

\subsection{Influence of the R/X ratio on voltage fluctuations}
The progressive attenuation of the voltage discrepancy with increasing conductor cross-section, observed in~\autoref{fig:4_7}, \hlc[pink]{is governed primarily by the conductor resistance.} As listed in~\autoref{tab:rx_values_cables}, the self-reactance varies only marginally across cross-sections, whereas the self-resistance scales inversely with the cross-section. For the LV cables considered, a variation in the $R/X$\,ratio, further denoted as $\lambda$, is therefore effectively a variation in $R$. The ratio $\lambda$ is nonetheless retained, as it determines the relative voltage sensitivity to active and reactive power. To characterise this dependency analytically and independently of the previously considered network topology, the phase-domain impedance matrices are derived for three-phase four-wire UGC featuring both solid round and sector-shaped arrangements (as shown in~\autoref{fig:4_3}, a and b), with conductor cross-sections $A_{l}\in\left\{10, 50, 150\right\}$\,mm². These cables span $\lambda\approx0.4$ ($4{\times}150$\,mm², $\lambda_{0.4}$) to $\lambda\approx2.7$ ($4{\times}10$\,mm², $\lambda_{2.7}$), thereby enabling a systematic assessment of the influence of cable impedance characteristics on voltage sensitivity.
\begin{table}[htbp]
	\begin{threeparttable}
		\caption{Impedance values for various common cable types.}
		\label{tab:rx_values_cables}
        \footnotesize%
		\begin{tabular*}{\linewidth}{@{\extracolsep{\fill}}c c c c | c c c c@{}}
			\toprule
			\multicolumn{4}{c}{\textbf{R [\(\Omega\)/km]}} & \multicolumn{4}{c}{\textbf{X [\(\Omega\)/km]}} \\
			\midrule
            \rowcolor{gray!10}\multicolumn{8}{l}{\textbf{EXVB Eca (0.6/1\,kV) 4\(\times\)\,10\,mm² (Cu, RE)}} \\
            2.2389 & 0.0493 & 0.0493 & 0.0493 & 0.8429 & 0.7629 & 0.7411 & 0.7629 \\
            0.0493 & 2.2389 & 0.0493 & 0.0493 & 0.7629 & 0.8429 & 0.7629 & 0.7411 \\
            0.0493 & 0.0493 & 2.2389 & 0.0493 & 0.7411 & 0.7629 & 0.8429 & 0.7629 \\
            0.0493 & 0.0493 & 0.0493 & 2.2389 & 0.7629 & 0.7411 & 0.7629 & 0.8429 \\
            \rowcolor{gray!10}\multicolumn{8}{l}{\textbf{EAXeVB Eca/AH (0.6/1\,kV) 4\(\times\)\,50mm² (Al, RE)}} \\
            0.8195 & 0.0493 & 0.0493 & 0.0493 & 0.7924 & 0.7191 & 0.6973 & 0.7191 \\
            0.0493 & 0.8195 & 0.0493 & 0.0493 & 0.7191 & 0.7924 & 0.7191 & 0.6973 \\
            0.0493 & 0.0493 & 0.8195 & 0.0493 & 0.6973 & 0.7191 & 0.7924 & 0.7191 \\
            0.0493 & 0.0493 & 0.0493 & 0.8195 & 0.7191 & 0.6973 & 0.7191 & 0.7924 \\
            \rowcolor{gray!10}\multicolumn{8}{l}{\textbf{EAXeVB Eca/AH (0.6/1\,kV) 4\(\times\)\,150mm² (Al, SE)}} \\
            0.2969 & 0.0493 & 0.0493 & 0.0493 & 0.7619 & 0.6840 & 0.6623 & 0.6840 \\
            0.0493 & 0.2969 & 0.0493 & 0.0493 & 0.6840 & 0.7619 & 0.6840 & 0.6623 \\
            0.0493 & 0.0493 & 0.2969 & 0.0493 & 0.6623 & 0.6840 & 0.7619 & 0.6840 \\
            0.0493 & 0.0493 & 0.0493 & 0.2969 & 0.6840 & 0.6623 & 0.6840 & 0.7619 \\
			\bottomrule
		\end{tabular*}
        \end{threeparttable}
\end{table}

\begin{figure}[htbp]
    \centering
    \includegraphics[width=\textwidth]{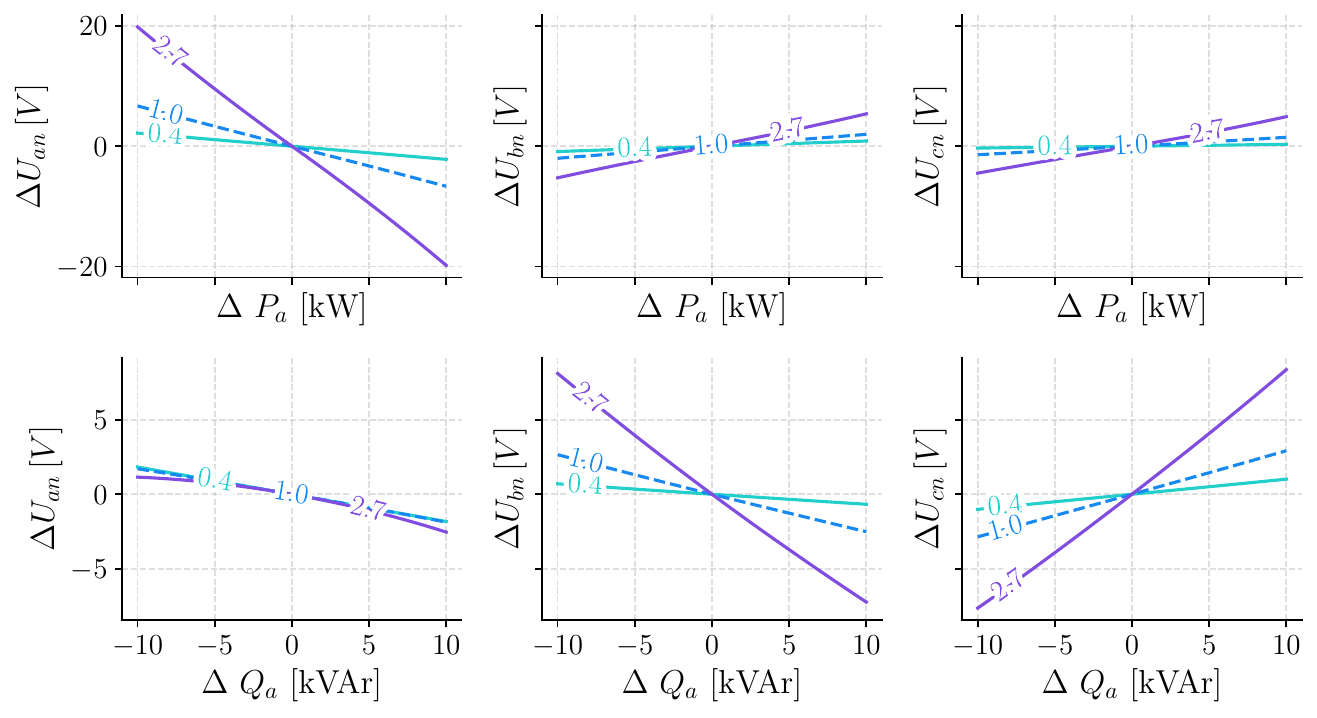}
    \caption{Comparison of voltage responses obtained for varying $\lambda$ values ($\lambda_{0.4}$, $\lambda_{1.0}$, and $\lambda_{2.7}$).}
    \label{fig:4_8}
\end{figure}

Let us consider a prosumer connected to an infinite bus with balanced phase-to-neutral voltages $U^{ext}_{in}=230$\,V. For each $A_{l}\in\left\{10, 50, 150\right\}$\,mm², the grid connection is represented by a cable section of length $0.1$\,km. Independent single-phase active and reactive power sweep are imposed on phase $a$, with $\Delta{P_a} \in \left[-10,10\right]$\,kW, $\Delta{Q_a} \in \left[-10,10\right]$\,kVAr, respectively. For the given self- and mutual impedances elements, as listed in~\autoref{tab:rx_values_cables}, we obtain the following voltage responses as illustrated in~\autoref{fig:4_8}.
\hlc[pink]{Omitting the explicit neutral conductor eliminates the coupling between phases through the neutral-point voltage shift,} whilst neglecting the off-diagonal elements of the line-impedance matrix implicitly assumes that power injections on one phase do not influence the phase-to-neutral voltages of the remaining phases. Results demonstrate that this assumption does not hold. In particular, a $\Delta P_a = 10$\,kW on phase $a$ induces a measurable voltage deviation of $\pm 5$\,V in $U_{bn}$ and $U_{cn}$ for the most resistive cable ($\lambda_{2.7}$), thereby confirming the presence of inter-phase coupling driven by the return current in the neutral. Furthermore, the reactive power sweep $\Delta Q_a$ yields an even larger voltage response on the non-injected phases. Consequently, retaining only the diagonal impedance terms may lead to inaccurate voltage predictions, especially in networks with pronounced phase asymmetry or substantial reactive power exchange.

\subsection{Kron reduction and Sequence impedance modelling}

\begin{figure}[htbp]
    \centering
    \begin{subfigure}[t]{0.49\textwidth}
        \centering
        \includegraphics[width=\linewidth]{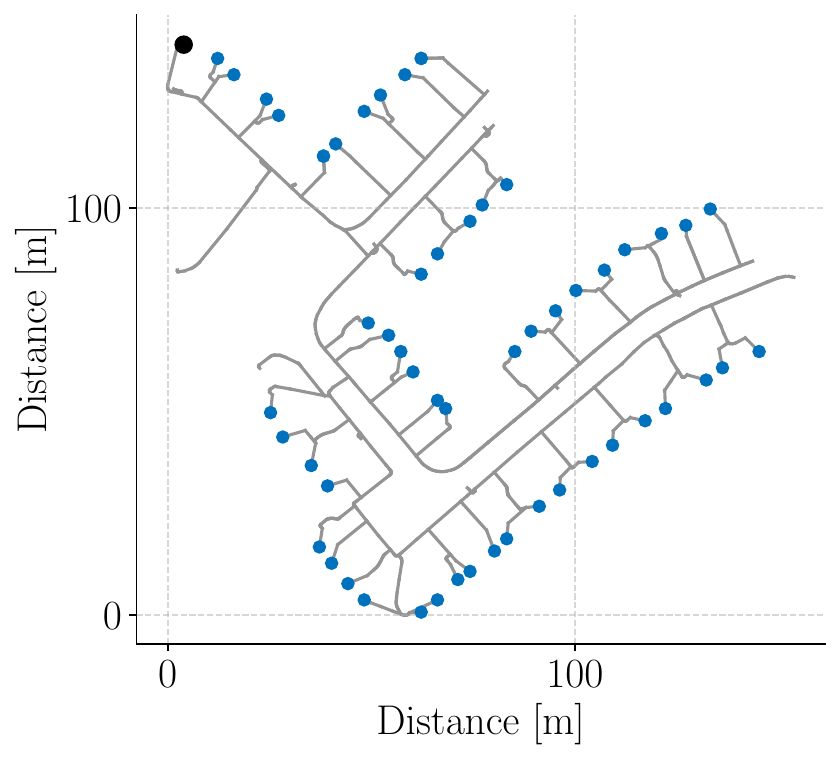}
        \caption{Ntwk.\,IEEE\,EULV.}
    \end{subfigure}%
    ~
    \begin{subfigure}[t]{0.49\textwidth}
        \centering
        \includegraphics[width=\linewidth]{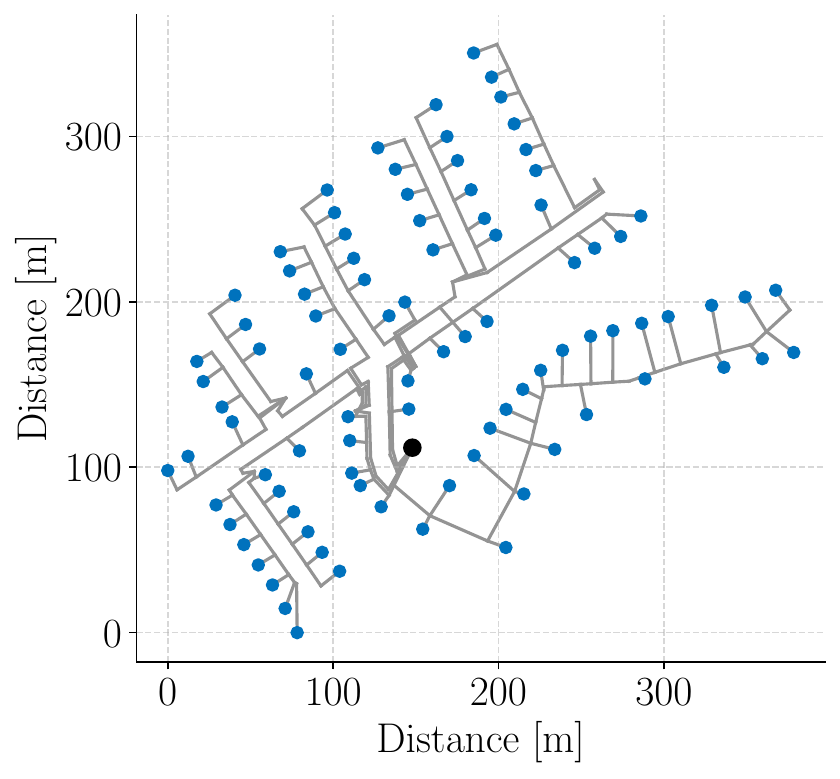}
        \caption{Ntwk.\,Fluv.\,Ckt-1.}
    \end{subfigure}
    ~
    \begin{subfigure}[t]{0.54\textwidth}
        \centering
        \includegraphics[width=\linewidth]{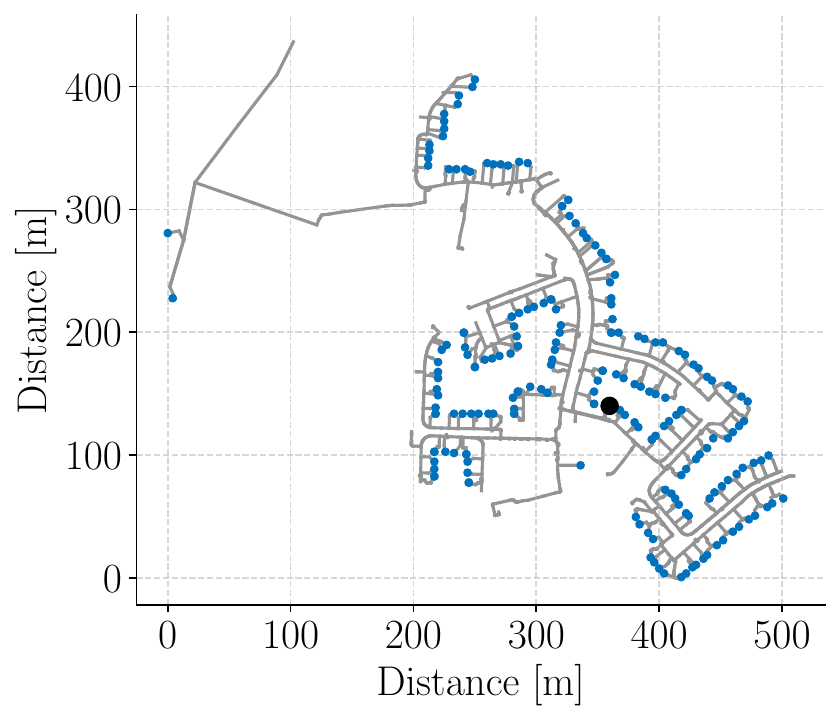}
        \caption{Ntwk.\,ENWL\,1.}
    \end{subfigure}
    \caption{Single-line diagrams of the considered LVDNs. Black dots denote substations and blue dots the load buses.}
    \label{fig:4_9}
\end{figure}

Three representative networks are considered to assess the influence of the approximation levels discussed, i.e.: Ntwk.\,IEEE\,EULV, Ntwk.\,Fluv.\,Ckt-1, and Ntwk.\,ENWL 1, shown in \autoref{fig:4_9}. These networks differ in size, number of feeders and loads, average and maximum feeder length ($d_{f}^{\mathrm{avg}}$ and $d_{f}^{\max}$), $R/X$\,ratio ($\lambda$), and transformer rating ($S_T$), characteristics that govern modelling complexity and computational burden. As noted in \autoref{chap:chapter_1}, the default multi-grounded neutrals of Ntwk.\,IEEE\,EULV and Ntwk.\,ENWL\,1 are replaced by a single grounding point at the substation transformer.

Simulations were conducted using annual load profiles with a 15-minute resolution ($\left\lvert\mathcal{T}\right\rvert=35040$) from DSO Fluvius, as described in \autoref{tab:4_1}. To accentuate the differences arising from the impedance approximations, EV profiles were additionally included to induce voltage drops exceeding the statutory limits (i.e.~$U_{k,t} < 0.9\,\mathrm{p.u.}$). It should be noted, however, that the temporal resolution of the dataset exceeds the $10$\,min r.m.s.\ averaging window upon which the EN\,50160 is based; voltage violations therefore constitute de facto instances of non-compliance, and the actual situation in practice may be more severe. Nevertheless, as these simulations are intended solely to demonstrate the influence of impedance approximations on power flow results, this approach remains valid.

\begin{figure}[htbp]
    \begin{subfigure}{\textwidth}
        \centering
        \includegraphics[scale=0.4]{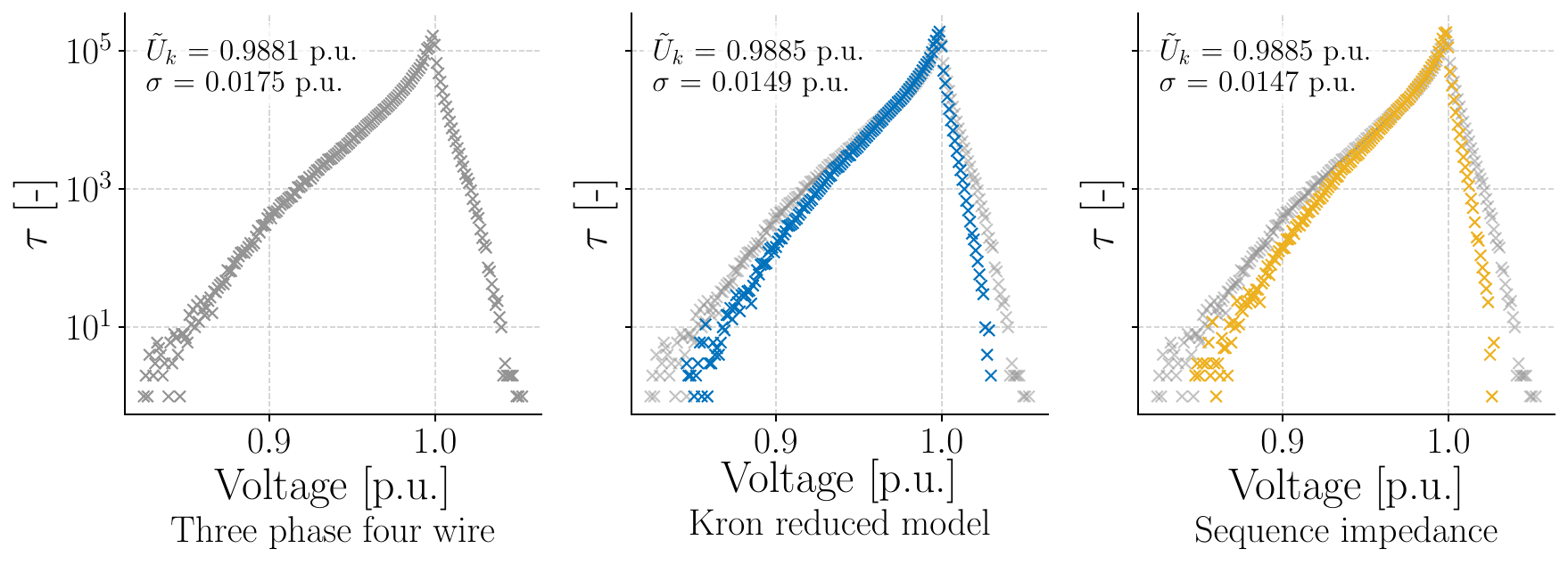}
        \caption{Ntwk.\,IEEE\,EULV.}
        \label{subfig:4_10a}
    \end{subfigure}
    \begin{subfigure}{\textwidth}
        \centering
        \includegraphics[scale=0.4]{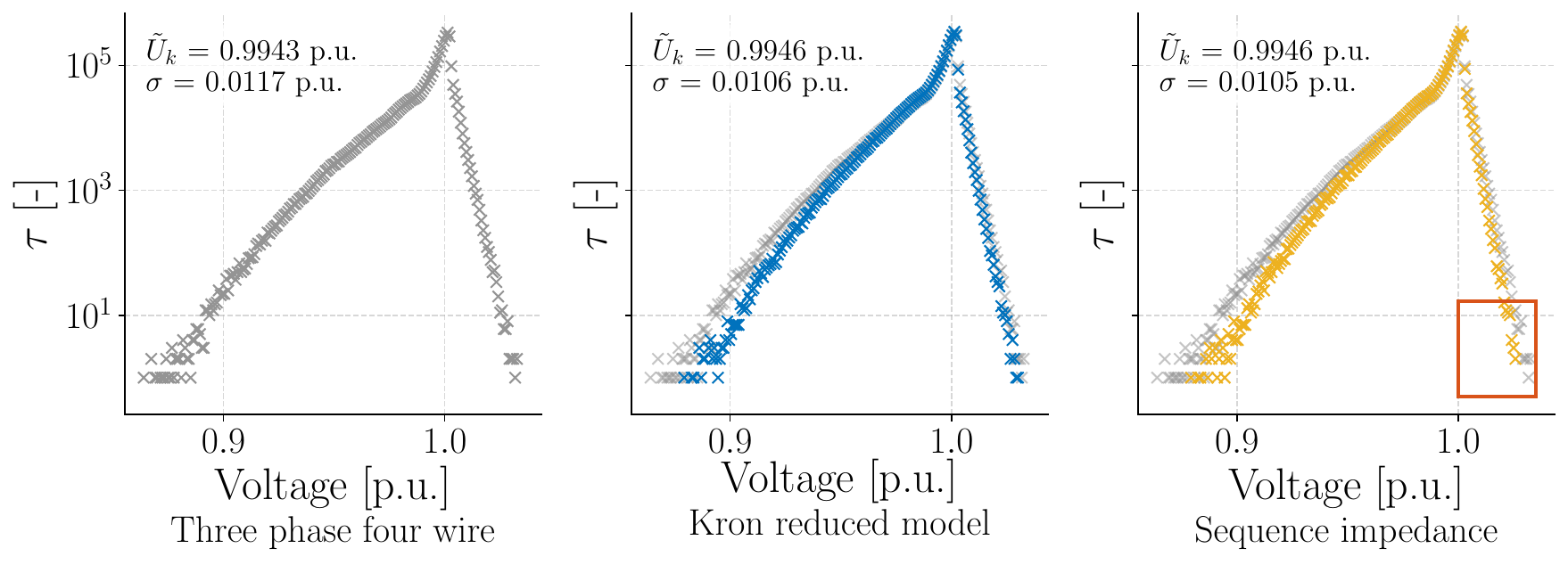}
        \caption{Ntwk.\,Fluv.\,Ckt-1.}
        \label{subfig:4_10b}
    \end{subfigure}
    \begin{subfigure}{\textwidth}
        \centering
        \includegraphics[scale=0.4]{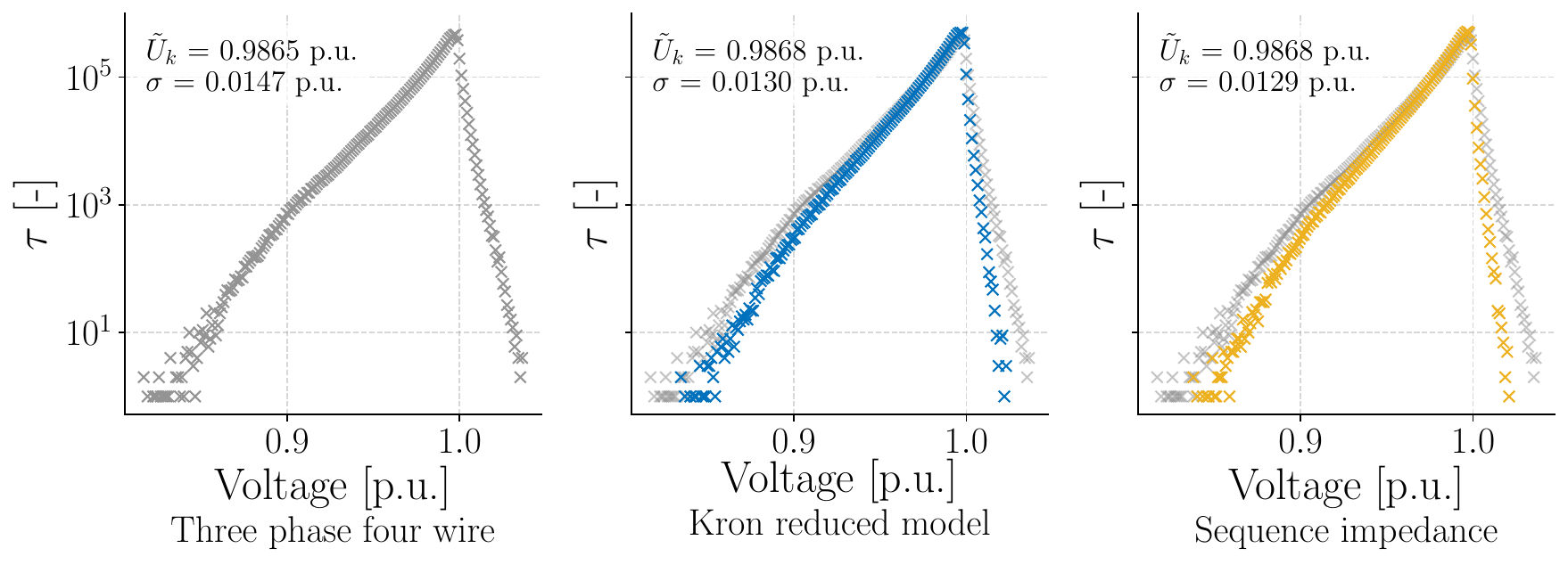}
        \caption{Ntwk.\,ENWL\,1.}
        \label{subfig:4_10c}
    \end{subfigure}
    \caption{Load-bus voltage occurrence distributions under varying impedance modelling approximation levels, across three representative LVDNs.}
    \label{fig:4_10}
\end{figure}

\autoref{fig:4_10} presents load-bus voltage occurrence distributions under three impedance modelling levels: (i) the three-phase four-wire reference, (ii) the Kron-reduced three-wire model, and (iii) the sequence impedance model, evaluated across the three networks illustrated in \autoref{fig:4_9}. Here, $\tilde{U}_k\,\forall k\in \mathcal{N}^k $ denotes the mean load-bus voltage and $\sigma$ the standard deviation per model; grey markers in the Kron-reduced and sequence impedance panels reproduce the four-wire reference distribution, to allow for direct comparison. Across all three networks, $\tilde{U}_k$ remains consistent between models, whereas marginal differences in $\sigma$ are observed under the approximate modelling methods. Whilst this tendency suggests that the simplified models preserve the bulk voltage behaviour adequately, examination of the distribution tails (cf.~$\sigma$) reveals a more consequential limitation: both simplified models fail to reproduce the voltage excursions present in the four-wire reference \textemdash\ precisely the conditions of greatest concern to network planners, as these govern statutory voltage compliance. To illustrate this point, consider the $\sigma$ values from Ntwk.\,IEEE\,EULV, Fig.~\ref{subfig:4_10a}, where the $\sigma=0.0175\,\mathrm{p.u.}$ corresponds to a $4.20$\,V deviation, compared to $3.58$\,V and $3.53$\,V for the Kron-reduced and sequence impedance approximation, respectively, demonstrating the `pulling effect' towards the mean. This tendency is further illustrated in the Ntwk.\,Fluv.\,Ckt-1 case (Fig.~\ref{subfig:4_10b}), where this effect is more nuanced owing to the smaller number of nodes. Nonetheless, the sequence impedance model also omits the upper extremes as highlighted by the red box. Consequently, the Kron-reduced and sequence impedance models underestimate the phase voltage imbalance severity and the frequency of under- and overvoltage occurrences ($v^{-}$, $v^{+}$). A summary of the mean, $\min$ and $\max$ voltages in per unit are given in \autoref{tab:volt_comparison}.

\begin{table}[htbp]
	\begin{threeparttable}
		\caption{Resulting mean, $\min$ and $\max$ voltages for the studied use cases.}
		\label{tab:volt_comparison}
        \footnotesize%
		\begin{tabular*}{\linewidth}{@{}p{0.3\linewidth}p{0.2\linewidth}p{0.2\linewidth}p{0.2\linewidth}@{}}
			\toprule
             & \textbf{3-phase 4-wire} & \textbf{Kron reduction} & \textbf{Seq.\ impedance} \\
            \rowcolor{gray!10}\multicolumn{4}{l}{\textbf{Ntwk.\,IEEE\,EULV}} \\
            $\tilde{U}_k\,\mathrm{[p.u.]}$ & 0.9881 & 0.9885 & 0.9885 \\
            $\left(U_{k}^{\min},\,U_{k}^{\max}\right)\,\mathrm{[p.u.]}$ & (0.8238, 1.0532) & (0.8466, 1.0296) & (0.8478, 1.0278) \\
            \rowcolor{gray!10}\multicolumn{4}{l}{\textbf{Ntwk.\,Fluv.\,Ckt-1}} \\
            $\tilde{U}_k\,\mathrm{[p.u.]}$ & 0.9943 & 0.9946 & 0.9946 \\
            $\left(U_{k}^{\min},\,U_{k}^{\max}\right)\,\mathrm{[p.u.]}$ & (0.8636, 1.0331) & (0.8794, 1.0301) & (0.8795, 1.0261) \\
            \rowcolor{gray!10}\multicolumn{4}{l}{\textbf{Ntwk.\,ENWL\,1}} \\
            $\tilde{U}_k\,\mathrm{[p.u.]}$ & 0.9865 & 0.9868 & 0.9868 \\
            $\left(U_{k}^{\min},\,U_{k}^{\max}\right)\,\mathrm{[p.u.]}$ & (0.8163, 1.0369) & (0.8348, 1.0236) & (0.8381, 1.0204) \\
			\bottomrule
		\end{tabular*}
        \end{threeparttable}
\end{table}

Yet, the loss of accuracy is counterbalanced by a reduction in computational burden relative to three-phase four-wire models. In case of Ntwk.\,ENWL\,1, with $\mathcal{N}=3145$, a speedup of $\ttimes\!1.08$ is achieved through the Kron reduction, and a speedup of $\ttimes\!1.14$ with the sequence impedance approximation. \autoref{tab:runtime_comparison} summarises for the three use cases, the resulting runtime and total non-compliance occurrences ($v^{\mathrm{tot}}$) across the different modelling approximations. 
\begin{table}[htbp]
	\begin{threeparttable}
		\caption{Runtime and non-compliance comparison under varying impedance modelling approximation levels.}
		\label{tab:runtime_comparison}
        \footnotesize%
		\begin{tabular*}{\linewidth}{@{}lp{0.07\linewidth}p{0.085\linewidth}p{0.08\linewidth}p{0.085\linewidth}p{0.08\linewidth}p{0.085\linewidth}p{0.08\linewidth}@{}}
			\toprule
            \rowcolor{gray!10} & & \multicolumn{2}{l}{\textbf{3-phase 4-wire}} & \multicolumn{2}{l}{\textbf{Kron reduction}} & \multicolumn{2}{l}{\textbf{Seq. impedance}} \\
            \textbf{Network} & \textbf{Nodes} & \textbf{Runtime $(\ttimes\!10^{3}\,s)$} & $v^{\mathrm{tot}}$ $[-]$ & \textbf{Runtime $(\ttimes\!10^{3}\,s)$} & $v^{\mathrm{tot}}$ $[-]$ & \textbf{Runtime $(\ttimes\!10^{3}\,s)$} & $v^{\mathrm{tot}}$ $[-]$ \\
			\midrule
            Ntwk.\,IEEE\,EULV    & 906 & 0.885 & 252 & 0.844 & 47 & 0.845 & 42\\
            Ntwk.\,Fluv.\,Ckt-1  & 242 & 2.711 & 225 & 1.630 & 50 & 1.614 & 50 \\
            Ntwk.\,ENWL\,1      & 3145 & 8.110 & 226 & 7.500 & 60 & 7.103 & 47 \\
			\bottomrule
		\end{tabular*}
        \end{threeparttable}
\end{table}
The trade-off therefore lies in reduced modelling complexity, rendering these approximations appropriate in circumstances where distributional tail fidelity is not a primary constraint.

\section{Conclusion}
This chapter has examined the theoretical foundations and practical implications of impedance modelling in European LVDNs \hlc[cyan!30]{with TT earthing systems, paying} particular attention to the validity of the approximations commonly encountered in the literature. 

Regarding cable geometry, the correct application of the Modified Carson's equations for round versus sector-shaped conductors produces only marginal differences in computed impedance parameters. By contrast, the use of erroneous formulations of the Modified Carson's equations in resistive cables ($\lambda \gtrsim 1$), yields nodal voltage differences of up to $10\,\mathrm{V}$ relative to the correctly parameterised model. Under such conditions, a network operating in proximity to the statutory voltage limit may appear compliant in simulation whilst exhibiting genuine violations in the field, thereby constituting a non-trivial operational blind spot. These impedance inaccuracies are governed primarily by $\lambda$; cables of smaller cross-section ($A_l \leq 50\,\mathrm{mm}^2$) exhibit the greatest susceptibility, whilst the discrepancy diminishes progressively for conductors of $120\,\mathrm{mm}^2$ and above, where the network impedance is sufficiently low to attenuate the voltage sensitivity.

A second conclusion concerns the omission of the off-diagonal elements of the series impedance matrix, which implicitly assumes that power injections on one phase do not influence the phase-to-neutral voltages of the remaining phases. Numerical experiments demonstrated that this assumption does not hold, particularly for cables with pronounced phase asymmetry or significant reactive power exchange. A single-phase active power injection is shown to induce measurable voltage deviations on the non-injected phases, a consequence of the return current flowing through the neutral conductor and the associated inter-phase magnetic coupling; thereby establishing the necessity of retaining the full three-phase four-wire impedance matrix in unbalanced load flow analyses.

Finally, a comparative evaluation demonstrated that whilst approximation methods reproduce the bulk voltage behaviour adequately, they systematically underestimate the severity and frequency of the voltage excursions. This manifests as a pull towards the mean, causing simplified models to substantially undercount instances of voltage non-compliance. This is evidenced by the most pronounced case (Ntwk.\,IEEE\,EULV), where the reference model identified $252$ voltage violation events across the simulation horizon, compared with $47$ and $42$ for the Kron-reduced and sequence impedance formulations, respectively. The marginal computational gain afforded by these simplifications does not justify the associated loss in accuracy.

Taken together, these findings establish that the full three-phase four-wire impedance model constitutes the necessary modelling basis for rigorous assessment of LCT impacts in LVDNs. By systematically reviewing the prevalent impedance modelling approaches and quantifying the accuracy penalties associated with common approximations, this chapter directly addresses the modelling uncertainty identified as a gap in the literature, thereby delivering \textbf{Contr.\,3}. This framework is consequently adopted as the methodological foundation for the analyses presented in the subsequent chapters.

%% file: Chapters/chapter_5.tex

\chapter{Hosting capacity and the influence of LCTs on voltage quality}\label{chap:chapter_5}
\chaptermark{Hosting capacity and the influence of LCTs on voltage quality}
\setlength{\epigraphrule}{0pt}
\setlength{\epigraphwidth}{0.75\textwidth}
\epigraph{\flushright\textit{``For a successful technology, reality must take precedence \\over public relations, for nature cannot be fooled.''}}{\textemdash\ Richard P. Feynman}

\vspace{-2mm}

\section{Introduction}
The accelerating deployment of low-carbon technologies is reshaping the operating conditions of LVDNs in ways that conventional planning frameworks, calibrated for near-passive, balanced consumer loads, were not designed to anticipate. As established in \autoref{chap:chapter_2}, DSOs across Europe are increasingly confronted with voltage quality deterioration \textemdash\ overvoltage driven by rooftop PV being the most widely reported phenomenon \textemdash\ and the tools available to quantify how much additional LCT capacity the grid can safely absorb remain largely deterministic and conservative. Estimating the available headroom for heterogeneous, imbalanced LV feeders with temporally and spatially variable load and generation is a non-trivial problem. Nonetheless, hosting capacity analysis remains the primary tool for quantifying the grid stability impact of LCT deployment, and comprises deterministic and probabilistic (stochastic) approaches. 

Whilst the former has been widely adopted by utilities, as described in \autoref{chap:chapter_3}, growing SM data availability now enables a shift towards probabilistic methods that replace conservative worst-case assumptions with distributions grounded in measured behaviour. Although HC is commonly defined as the maximum LCT penetration an LVDN can accommodate within its operational conformity region, its spatio-temporal character calls for a more precise definition. Throughout this work, the HC is therefore defined as a spatio-temporal limit on the additional load or injection a grid can sustain at a given location and time horizon. This definition bridges the penetration-level assessments of this chapter and the operational mechanisms explored in \autoref{chap:chapter_6} to maximise HC utilisation. The remainder of this chapter details the two prevalent HC assessment approaches found in the literature.

\section{Deterministic hosting capacity}
\subsection{Definition and formulation}
Regarding hosting capacity, LCT deployment is optimally allocated near the start of the feeder, where both the voltage drop and the line impedance (reflected by $\lambda$) are minimal, i.e.\ the point of smallest voltage sensitivity. When the LCT locations are known in advance, this analysis involves no stochastic element, so the resulting HC is unique~\cite{Deakin2019}. Therefore, in its deterministic formulation, the HC is reduced to a single, worst-case value. In that case, one defines it as the maximum ratio of dwellings having an LCT to the total number of dwellings such that all operational constraints remain satisfied, assuming each LCT size is identical~\cite{Koirala2022}.

Yet, if the LCT locations are unknown, a conservative assumption is adopted whereby every household connected to the studied network is assumed to install an LCT, comprising either an electric vehicle, a photovoltaic system, or a combination of both. Furthermore, all installed LCTs are assumed to possess identical rated capacities, such that the connected capacity is uniformly scaled by a penetration factor $\epsilon \in [0,1]$. Consequently, $\epsilon^{(\cdot)}=0$ represents the base operating condition with no (additional) LCT capacity, whilst $\epsilon^{(\cdot)}=1$ corresponds to all households connecting the full rated LCT capacity.

The resulting network operating point is obtained by solving the power flow mapping $h(\cdot)$,
\begin{equation}
    \mathbf{x}(\epsilon)=h\left(P^{\mathrm{LCT}}(\epsilon),P_k\right)
\end{equation}
where $P^{\mathrm{LCT}}$ is an auxiliary variable denoting the LCTs' rated power; $P_k$ denotes the fixed (peak) demand assigned to each load bus, collected in $\mathbf{P}\!\in\!\mathbb{R}^{N_k}$; and $\mathbf{x}{(\cdot)}$ contains the resulting network state variables. In particular, let $\mathbf{U}\!\in\!\mathbb{R}^{N_k}$ denote the vector of voltage magnitudes at all load buses and $U_k$ the voltage magnitude at bus $k\in\mathcal{N}^{k}$, which is subject to
\begin{equation}
    \label{eq_5:volt_limits}
    U_{-} \leq U_{k}\!\left(\epsilon\right) \leq U_{+}, \qquad \forall k \in \mathcal{N}^k
\end{equation}
Let $\mathcal{G}$ denote the collection of operational constraints functions, comprising the voltage limits from Eq.~\ref{eq_5:volt_limits}, together with the voltage unbalance factor (VUF); the line and transformer overloading indices, bounded by the thermally tolerable threshold; and the neutral current $I_n$ seen through the feeder head. Collecting these limits into the operational constraint set $\mathcal{G}\!\left(\epsilon,\,\mathbf{P}\right)\leq 0$, we define the deterministic HC over the feasible set ($\mathcal{F}$) of penetration factors,
\begin{equation}
    \mathcal{F} = \left\{ \epsilon \in [0,1] : \mathcal{G}\!\left(\epsilon,\,\mathbf{P}\right) \leq 0 \right\},
\end{equation}
as the largest admissible penetration factor for which no operational constraint is violated. The deterministic hosting capacity is then expressed by
\begin{equation}
    \Lambda^{\det} = \max_{\epsilon\in\mathcal{F}} \epsilon.
\end{equation}
In practice, $\Lambda^{\det}$ is obtained by evaluating $\mathcal{G}\!\left(\epsilon,\,\mathbf{P}\right)\leq 0$ for successive values of $\epsilon$, thereby providing a deterministic assessment of the network's capability to accommodate uniformly distributed LCT capacity. Changing the assumed fixed power profile ($P_k$), the LCT location, or phase assignment may shift $\Lambda^{\det}$ substantially. However, the underlying premise of worst-case scenarios, operating in a concurrent and fully loaded manner, systematically understates the true HC. This renders it an inadequate foundation for planning decisions in contexts characterised by elevated uncertainty.

\subsection{Numerical example}
Prior to presenting the results of the case study, the assumptions underlying the deterministic HC analysis are detailed hereafter. The analysis is performed on Ntwk.\,Fluv.\,Ckt-1. For this deterministic case we assume that the network supplies $N_k=91$ single-phase dwellings. Each load bus $k$ is assigned a fixed power value ($P_k$) based on the peak demand of the daily load profile randomly assigned to that bus. This is justified by the fact that no correlated smart meter data or metadata on the dwellings' maximum demand were available for the network under study. As such, rather than employing a complete time-varying profile, a single steady-state snapshot power flow suffices to capture the worst-case operating condition. Nonetheless, it should be noted that this assumption implicitly corresponds to a coincidence factor of $1$, which overestimates the HC relative to the more conservative estimates that DSOs typically adopt for planning purposes. Further, to compensate for the voltage drop at the end of the feeders (mainly under winter loading conditions), the tap setting of the MV/LV transformer is set to $1.04$\,p.u. (non-default), which is common practice~\cite{Edmunds2021}. However, the rise of DERs brings this setting under scrutiny, as it may exacerbate overvoltage issues during periods of high PV generation.

\begin{figure}[htbp]
    \centering
    \begin{subfigure}[t]{\textwidth} 
        \centering
        \includegraphics[width=0.6\linewidth]{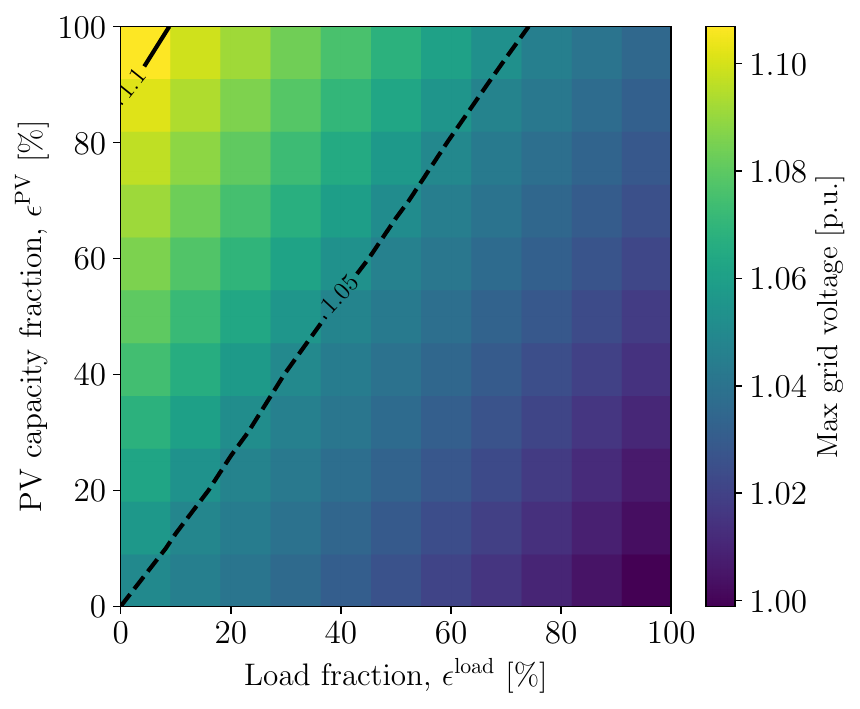}
        \caption{Analysis of maximum voltage magnitudes due to PV system growth.}
        \label{subfig:5_1a}
    \end{subfigure}
    ~
    \begin{subfigure}[t]{\textwidth} 
        \centering
        \includegraphics[width=0.6\linewidth]{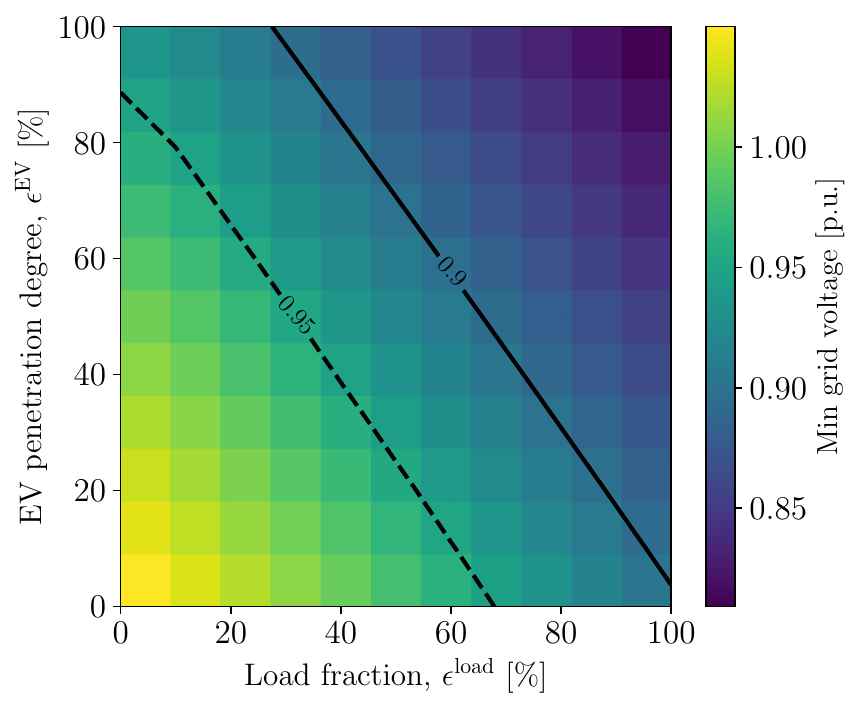}
        \caption{Analysis of minimum voltage magnitudes due to EV charger growth.}
        \label{subfig:5_1b}
    \end{subfigure}
    \caption{Analysis of $\Lambda^{\det}$ on Ntwk. Fluv. Ckt-1, isolines indicate the $\pm5\%$ and $\pm10\%$ limits.}
    \label{fig:5_1}
\end{figure}

For this case study, every dwelling is further equipped with a single-phase PV inverter system limited to $S^{\mathrm{PV}}=5$\,kVA \textemdash\ as imposed by the Synergrid regulation for single-phase delivery points \textemdash\ and a single-phase EV charger rated at $P_\mathrm{ch}=7.4$\,kW, both co-located with the residential load demand. In order to isolate the two phenomena of interest, i.e.\ $\Lambda^{\det,\mathrm{PV}}$ and $\Lambda^{\det,\mathrm{EV}}$, each technology is assessed independently of the other and the corresponding results are plotted in \autoref{fig:5_1}.

On the x-axis, the fraction of the peak demand $\epsilon^{\mathrm{load}}$ applied to every load bus is given, whilst the y-axis represents the fraction of LCT rated capacity $\epsilon^{\mathrm{PV}}$ (Fig.~\ref{subfig:5_1a}) and $\epsilon^{\mathrm{EV}}$ (Fig.~\ref{subfig:5_1b}), respectively. Isolines are displayed on the penetration plane to highlight, for each combination $\langle \epsilon^{\mathrm{load}},\epsilon^{\mathrm{PV}}\rangle$ or $\langle \epsilon^{\mathrm{load}},\epsilon^{\mathrm{EV}}\rangle$, the point at which the network first violates the statutory voltage limits according to EN\,$50160$ (solid lines). 

Notably, because the load and LCT power are both scaled in direct proportion to their respective penetration factors, the resulting voltage magnitudes vary near-linearly across the $\langle\epsilon^{\mathrm{load}},\epsilon^{\mathrm{PV}}\rangle$ and $\langle\epsilon^{\mathrm{load}},\epsilon^{\mathrm{EV}}\rangle$ planes; accordingly, the isolines in \autoref{fig:5_1} are well approximated by straight lines rather than curves. This linear scaling with $\epsilon$ is a defining strength of the deterministic formulation, as it implies that $\Lambda^{\det}$ could, in principle, be recovered from a small number of power flow evaluations rather than an exhaustive sweep over $\mathcal{F}$. In practice, however, DSOs tend to keep voltages within tighter, more conservative limits of $1.05$\,p.u.\ and $0.95$\,p.u., denoted by the dashed isolines. This is done not merely to avoid unplanned reinforcements, but to preserve an operational margin \hlc[pink]{against uncertainties not captured in the planning model, such as voltage variations on the upstream network and uncertainty in load and LCT behaviour. This margin, however, comes at the cost of a lower HC.}

\begin{figure}[htbp]
    \centering
    \begin{subfigure}[t]{\textwidth} 
        \centering
        \includegraphics[width=0.6\linewidth]{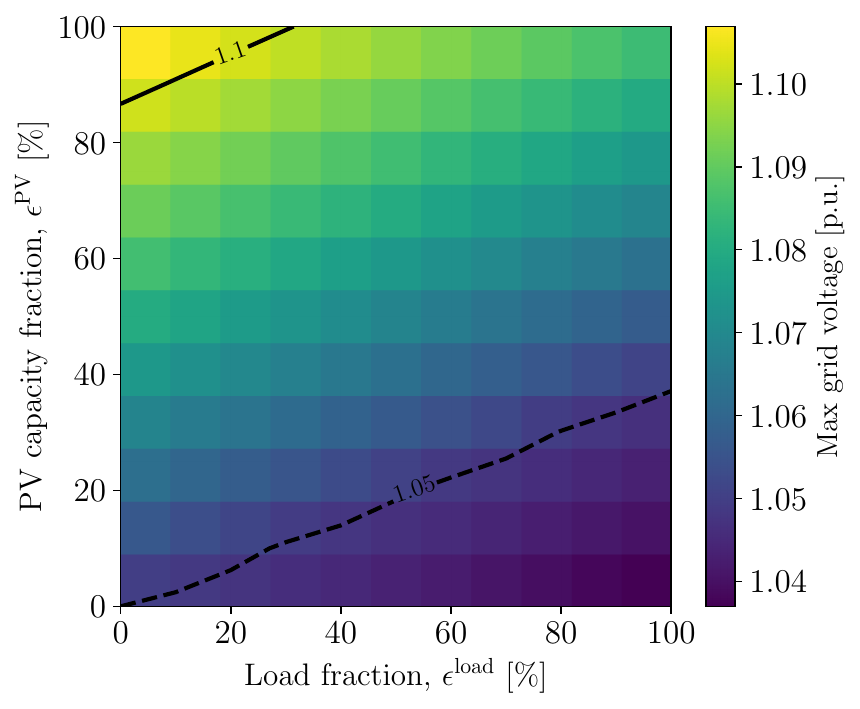}
        \caption{Analysis of maximum voltage magnitudes due to PV system growth.}
        \label{subfig:5_2a}
    \end{subfigure}
    ~
    \begin{subfigure}[t]{\textwidth} 
        \centering
        \includegraphics[width=0.6\linewidth]{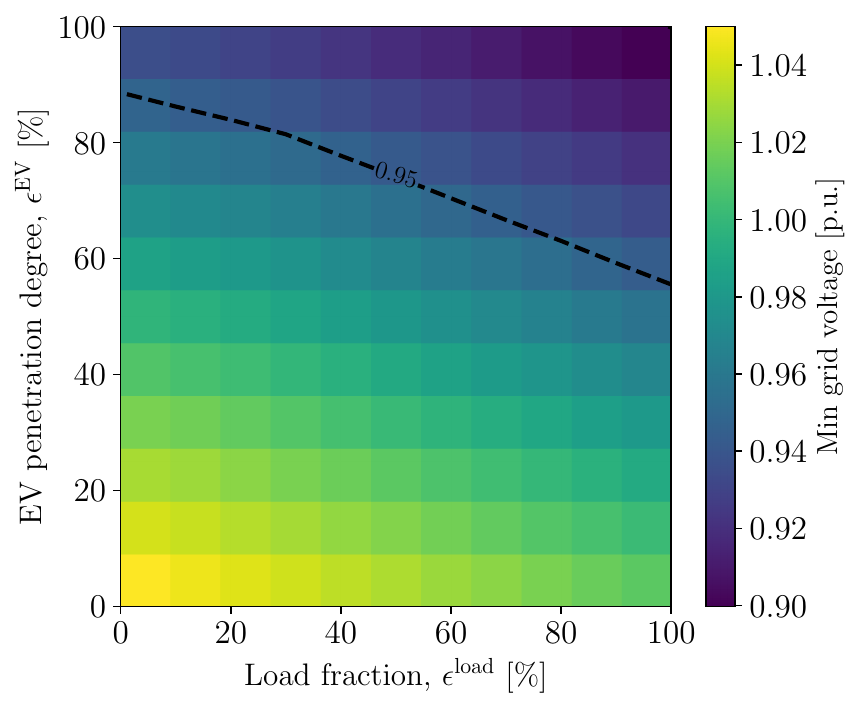}
        \caption{Analysis of minimum voltage magnitudes due to EV charger growth.}
        \label{subfig:5_2b}
    \end{subfigure}
    \caption{Analysis of $\Lambda^{\det}$ on Ntwk.\,Fluv.\,Ckt-1, incorporating a coincidence factor ($=0.3$).}
    \label{fig:5_2}
\end{figure}

If a more realistic (non-unity) coincidence factor is taken into account, both $\Lambda^{\det,\mathrm{PV}}$ and $\Lambda^{\det,\mathrm{EV}}$ shift noticeably, cf.\ \autoref{fig:5_2}. Here, a coincidence factor of $0.3$ is taken into account, derived from the arbitrary allocated daily load profiles. On the one hand, the reduced likelihood of simultaneous peak demands lowers the amount of load available to counteract the PV-induced voltage rise, such that the network accommodates a lower PV penetration before the upper voltage limit is violated (Fig.~\ref{subfig:5_2a}). On the other hand, this same reduction in peak demand affords additional headroom before the lower voltage limit is reached, thereby allowing for a higher penetration of EV charging (Fig.~\ref{subfig:5_2b}).\\

Finally, if the tap setting of the transformer is adjusted, the resulting $\Lambda^{\det}$ would be affected, as it would influence the voltage profile. Consequently, a promising technical approach to optimise the HC in networks with high LCT deployment is to deploy OLTC transformers, which adjust the voltage profile at the substation level. The adjustment can be made to boost the voltage under high load conditions along with EV charging scenarios, whilst the tap setting can be decreased under high DER integration scenarios.
\vfill

\newpage

\section{Probabilistic (or stochastic) hosting capacity}
\subsection{Conceptualisation and formulation}
Because nodal voltage deviations scale with LCT active power output ($\Delta U_k \propto P_k^{\mathrm{LCT}}$), the HC is sensitive to the entire distribution of LCT operating points, not only the rated peak ($P^\mathrm{LCT}$). Probabilistic approaches relax this conservatism by treating LCT location, size, phase allocation, and coincident operation as random variables, thereby producing a distribution of outcomes rather than a single point estimate~\cite{Benzerga2024,Koirala2022}. Such stochastic framing is indispensable given the uncertainty in LCT deployment, especially in a residential context where single-phase connections constitute the majority of customers (such as in the UK), rendering phase allocation a dominant source of variance in voltage and neutral-current outcomes. 

Yet, the stochastic HC framework is agnostic to the specific source of uncertainty, and embeds any combination of random variables. Depending on the intended application, a probability curve for the HC may be pertinent, whereas in other cases a single parameter suffices to express the likelihood of a constraint being violated. For instance, a DSO may be primarily concerned with the number of customers that can be connected without breaching a given grid stability metric, whilst in other contexts, interest lies instead in the power rating at which a violation first arises.

\begin{figure}[htbp]
    \centering
    \includegraphics[width=0.75\textwidth]{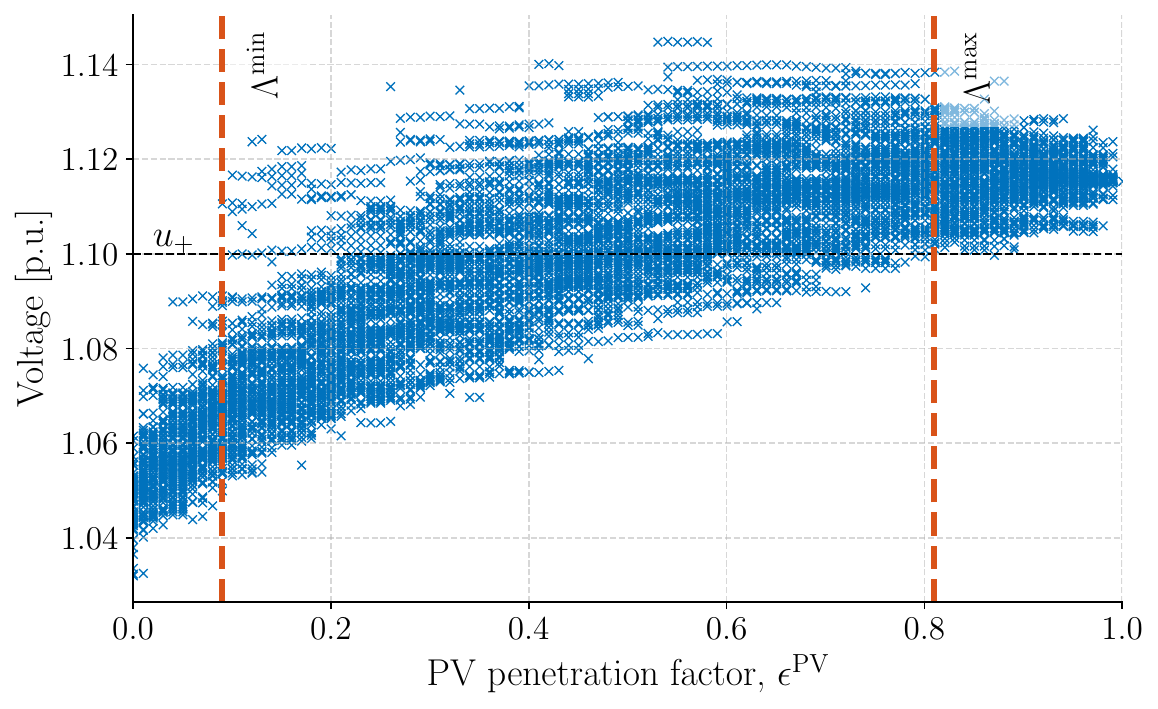}
    \caption{Stochastic HC analysis for the PV-only scenario, $s^{[m]}\mapsto \langle\epsilon^{\textrm{PV}}\rangle$; the horizontal dashed line marks the upper voltage limit $u_+$; and the vertical dashed lines mark the $\min$ and $\max$ HC, $\Lambda^{\min}$ and $\Lambda^{\max}$, respectively.}
    \label{fig:5_3}
\end{figure}

Within this framework, the network configuration for a given penetration level is treated as a random variable. The penetration levels $\langle\epsilon^{\textrm{PV}},\, \epsilon^{\textrm{EV}}\rangle$ are swept parametrically over a predefined discrete grid via a Monte Carlo (MC) framework; at each grid point, $M$ independent realisations are drawn, embedding the time series power flow solver within a stochastic envelope. For each MC simulation $m\in\{1,\ldots,M\}$, a scenario $s^{\left[m\right]}$ is constructed by: (i) randomly assigning load profiles to each individual load bus $k$; (ii) randomly allocating LCTs (i.e.\ an EV or PV system) to a fraction of dwellings (in proportion to $\epsilon$); and (iii) randomly selecting the phase connection for each single-phase LCT. Then, each time series power flow is solved and classified as compliant or non-compliant with the constraint set $\mathcal{G}$. Applying the MC simulation to Ntwk.\,Fluv.\,Ckt-1 renders the scatter plot shown in \autoref{fig:5_3}.

Note that, for illustrative purposes, unlike the general procedure above, the load considered for \autoref{fig:5_3} is held fixed to isolate the effect of PV allocation. For each drawn configuration $s^{[m]}\mapsto \langle\epsilon^{\textrm{PV}}\rangle$, the maximum LCT power rating before the first operational constraint violation emerges is determined across all $M$ realisations. In this example, $\mathcal{G}(\epsilon^{\textrm{PV}})$ is restricted to the overvoltage constraint; the lowest such threshold across all realisations defines the minimum HC, $\Lambda^{\min}$, whilst the maximum conditional value is denoted by $\Lambda^{\max}$. Further, $u_{+}$ denotes the per-timestep voltage magnitude as obtained directly from the $5$-minute quasi-static time series (QSTS) simulation, rather than the $10$-minute r.m.s.\ value mandated for formal compliance assessment.\\

\begin{figure}[htbp]
    \centering
    \includegraphics[width=0.75\textwidth]{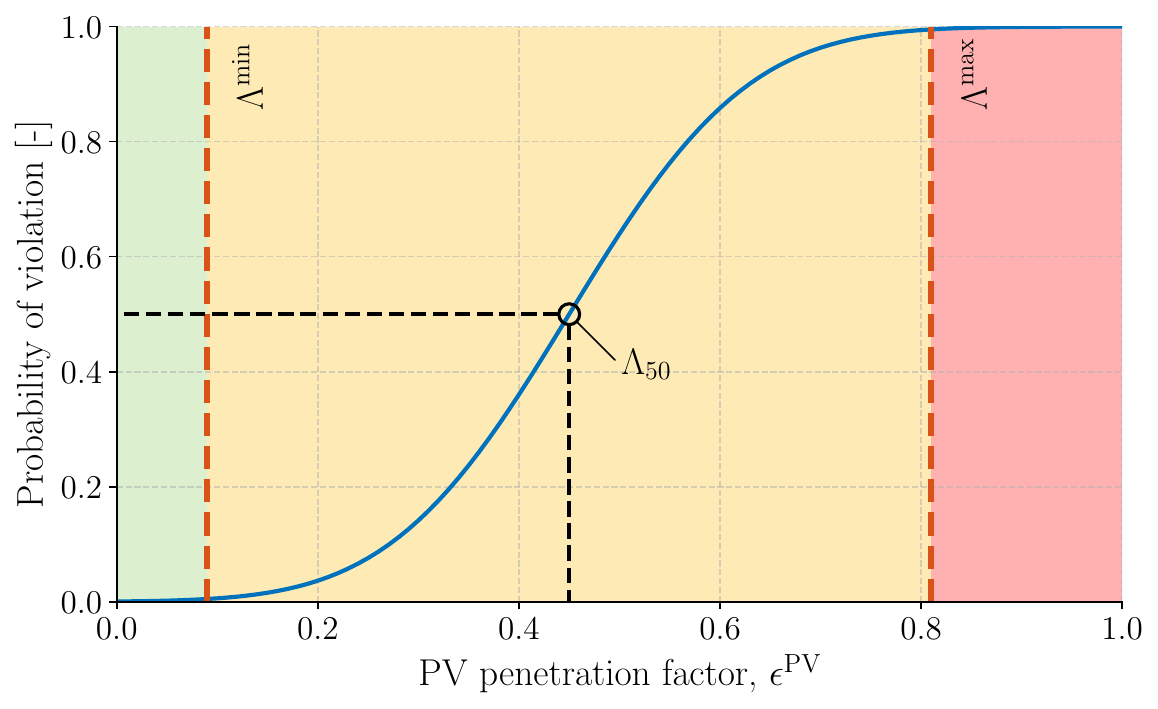}
    \caption[Fitted stochastic hosting capacity curve indicating the likelihood of an overvoltage violation.]{Fitted stochastic hosting capacity curve indicating the likelihood of an overvoltage violation; with the acceptable (green), conditional (yellow) and unacceptable (red) zones. $\Lambda_{50}$ denotes the penetration level at which the violation probability exceeds $50\%$.}
    \label{fig:5_4}
\end{figure}

The likelihood of the network exhibiting at least one violation for a given penetration level ($\epsilon$), can then be expressed as the fraction of non-compliant realisations,
\begin{equation}
    \mathbf{Pr}\!\left(\epsilon\right)
    = \frac{1}{M} \sum_{m=1}^{M}
    \mathbb{1}\!\left[
        \mathcal{G}\!\left(\epsilon, s^{\left[m\right]}\right) > 0
    \right]
\end{equation}
where $\mathbb{1}$ is the indicator function, equal to $1$ if its argument is true and $0$ otherwise; $\mathcal{G}(\cdot) > 0$ denotes that at least one constraint is violated under configuration $s^{[m]}$ at the prescribed penetration levels. Plotting $\mathbf{Pr}$ against the penetration level yields an HC curve as introduced by Deakin \textit{et al.}~\cite{Deakin2019}, which maps the full range of penetration levels to their associated risk of non-compliance. From this curve, a stochastic HC percentile $\Lambda_p$ defines the minimum penetration level $\epsilon$ that results in a given violation,
\begin{equation}
    \Lambda_p = \inf\left\{\epsilon \geq 0
        \colon \mathbf{Pr}\!\left(\epsilon\right) > p/100
    \right\}
\end{equation}
Evaluating $\Lambda_p$ across the full range $p\in[0,100]$ yields the complete stochastic HC curve shown in \autoref{fig:5_4}. Bounded by the minimum and maximum penetration levels $\Lambda^{\min}$ and $\Lambda^{\max}$ (cf.\ \autoref{fig:5_3}), \hlc[green!30]{the curve translates directly into three operational zones for DSOs: (i) an \textit{acceptable} zone, $\epsilon<\Lambda^{\min}$, where no LCT allocation results in a violation; (ii) a \textit{conditional} zone, $\Lambda^{\min}\leq\epsilon\leq\Lambda^{\max}$, where compliance depends on which end-users adopt an LCT, and connection requests warrant further assessment; and (iii) an \textit{unacceptable} zone, $\epsilon>\Lambda^{\max}$, where a violation is certain irrespective of the allocation, such that network reinforcement or active management is required.}

Generally, the entire curve is of interest, since: \hlc[pink]{(i) when evaluated per constraint type, it reveals which constraint becomes binding first; (ii) its slope reveals the penetration range over which the violation probability increases most rapidly; and (iii) it places the deterministic HC within a full risk profile}~\cite{Deakin2019bis}. Arguably, low $\Lambda_p$-values are the most pertinent, as they afford greater LVDN utilisation than the deterministic case while incurring only a low probability of violation, i.e.\ low risk. Hence, DSOs targeting $\Lambda_p$-values below $\Lambda_{10}$ obtain a conservative bound suited to long-term capacity planning, at a correspondingly low risk of violations. The stochastic HC curve thus replaces the single deterministic threshold with a complete risk profile, enabling informed trade-offs between LCT uptake ambitions and constraint compliance probability. 

\section{Monte Carlo setup}
To evaluate the stochastic HC, we implement this framework as a QSTS Monte Carlo simulation. For each MC iteration $m\in\{1,\ldots,M\}$, the following random variables are independently sampled: (i) the set of load buses at which the LCT is installed, drawn uniformly from $\mathcal{N}^k$ to achieve the target penetration rates $\langle\epsilon^\mathrm{PV}, \epsilon^\mathrm{EV}\rangle$; (ii) the phase $\phi_{k}\in\left\{a,b,c\right\}$ to which each single-phase LCT is connected (bound to $\phi_{k}^{\mathrm{LCT}}=\phi_{k}$ for single-phase dwellings); and (iii) for PV systems and EV chargers, the inverter rating and peak charging power, respectively. For each sampled configuration, a daily QSTS power flow is solved at a $5$-minute resolution. The power flow solution is then evaluated against the constraint set $\mathcal{G}$ to determine compliance. In the following, the generation of the load, PV, and EV profiles is described in detail.

\subsection{Load profiles}
As described in \autoref{chap:chapter_2}, \autoref{tab:2_3_SM_rollout}, most DSOs retrieve smart meter readings on a daily basis at a $15$-minute resolution, as do the load profiles used in \autoref{sec:4_Eval_Approx}. However, evaluating the operational stability of the LVDN \textemdash\ particularly the voltage-based metrics \textemdash\ requires higher temporal resolution. At quarter-hourly resolution, instantaneous dynamics such as an instance of overvoltage caused by solar PV injection are effectively smoothed out. Consequently, overvoltage events detected on a $15$-minute basis would already constitute a de facto violation of grid codes, which mandate compliance based on a $10$-minute r.m.s.\ value. For this reason, synthetically generated load profiles are employed in the forthcoming simulations and chapters.

These profiles are generated using the open-source {\small\texttt{CREST}} demand model~\cite{Richardson2010}, which produces $1$-minute resolution daily time series for residential dwellings. Each profile represents a stochastically derived household of one to five occupants, incorporating a probabilistic allocation of domestic appliances, which are driven by an occupancy-based activity pattern. The profiles assume all-electric space heating and include monthly irradiance-driven lighting demand. Although {\small\texttt{CREST}} is calibrated to UK residential statistics, this does not compromise the validity of the analysis. The objective here is not a one-to-one reproduction of Belgian household demand, but rather to quantify the structural influence of LCT integration on grid stability metrics across a realistic envelope of residential behaviour. The temporal dynamics captured by the model: being occupancy-driven appliance use; morning/evening demand peaks; are broadly representative of north-west European residential patterns. 

\begin{figure}[htbp]
    \centering
    \includegraphics[width=\textwidth]{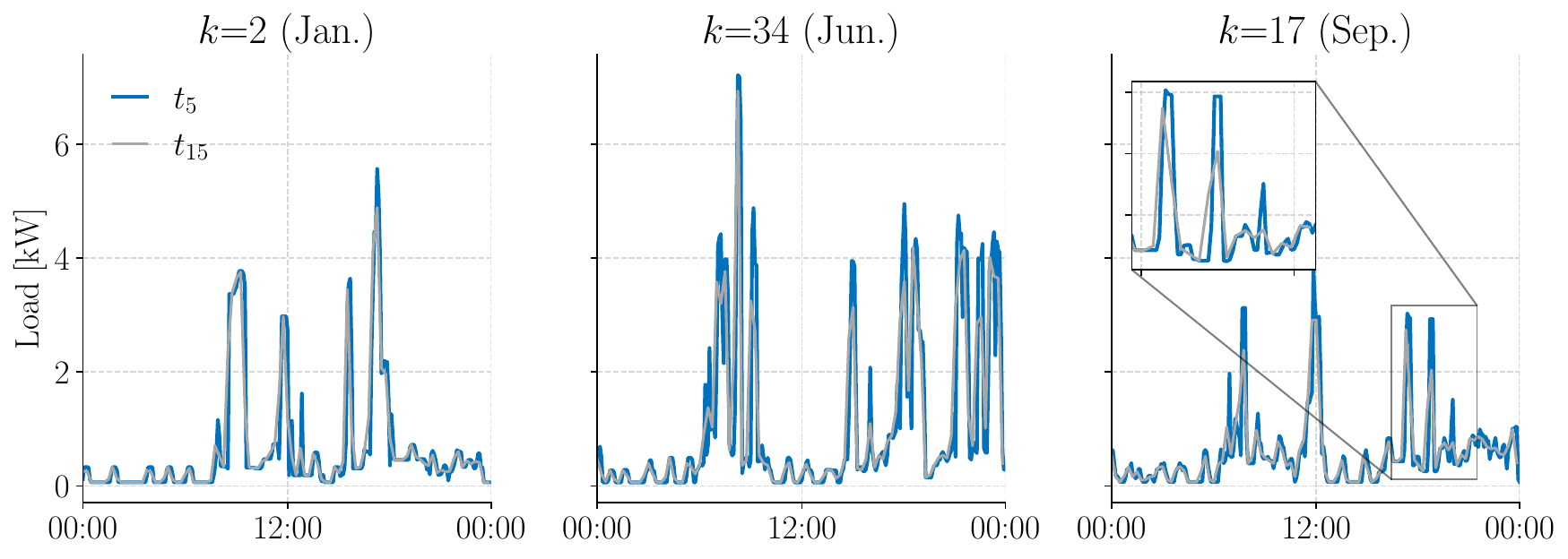}
    \caption{Illustrative example of the obtained load profiles for $k=\left\{2,34,17\right\}$; with $t_5$ and $t_{15}$ the 5- and 15-minute resolution, respectively.}
    \label{fig:5_5}
\end{figure}

Finally, the resulting profiles were resampled to a $5$-minute resolution ($t_5$) to balance computational tractability with the temporal resolution required for grid compliance assessment per EN\,$50160$. Further, the choice of daily rather than weekly or yearly profiles is motivated by the Monte Carlo framework used for the simulations, in which daily profiles are assigned randomly to dwellings at a power factor of 0.95 (lagging); hence, enabling exploration of the full range of possible outcomes. Allocating yearly profiles, by contrast, includes a risk of underestimating peak demand (due to simultaneity) or would be computationally intensive. Therefore, to account for seasonal variation, the set of synthetic load profiles ($N_{\mathrm{SLP}}=600$) was generated per calendar month, from which the MC setup samples at random. \autoref{fig:5_5} illustrates three profiles for January, June, and September. The inset of the right panel accentuates the effect of temporal resolution, showing how $15$-minute ($t_{15}$) averaging flattens the demand around the evening peak, thereby highlighting the need for high-resolution profiles.

\subsection{Solar yield data}
\begin{figure}[htbp]
    \centering
    \includegraphics[width=\textwidth]{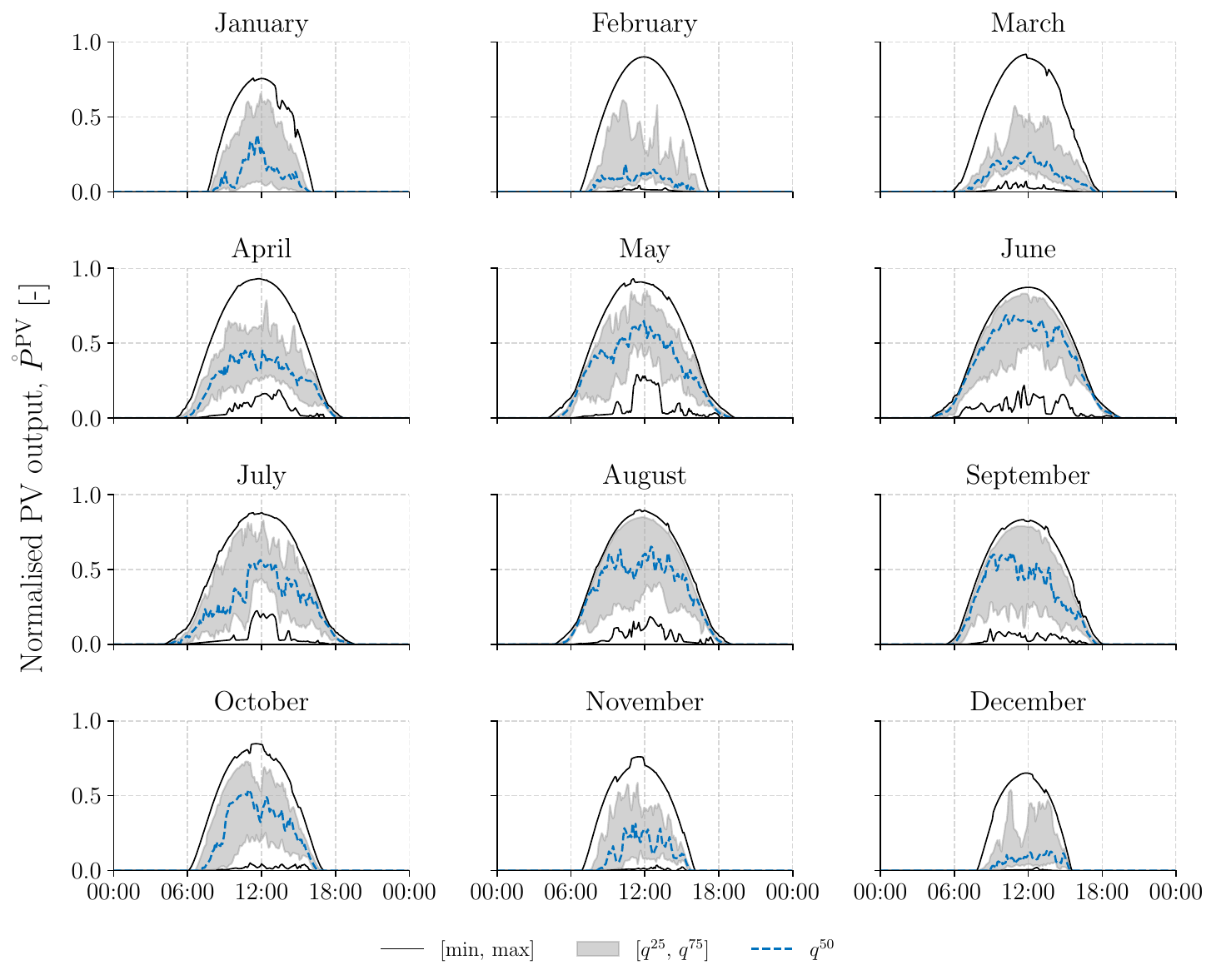}
    \caption{Monthly representation of the generated PV profiles, with: grey shaded area: $25$--$75$ IQR-range; black solid line: $\left[\min,\max\right]$-range; and blue dashed line: the median.}
    \label{fig:5_6}
\end{figure}

Meteorological input data are obtained from the Copernicus Atmosphere Monitoring Service for Radiation (CAMS-Rad), retrieved via the Solar Radiation Data (SoDa) platform~\cite{SoDa-platform} at a $1$-minute resolution. The data correspond to a site in West Flanders, Belgium (latitude: 50.83°\,N, longitude: 3.27°\,E, altitude: 25\,m above sea level). To obtain a consistent $5$-minutely sampled time series, the data are resampled by averaging consecutive groups of five 1-minute values, which is an appropriate approach for irradiance. Following the method proposed in~\cite{Azaioud2020}, the AC power output of the PV system is determined by first computing the solar irradiance on a tilted plane via the Hay \& Davies transposition model~\cite{HayDavies1980, HayDaviespvlib}, and subsequently simulating the corresponding AC power output for a south-oriented PV system (azimuth 180° and tilt 35°) using the {\small{\texttt{pvlib}}} library. The module selected is the Advent Solar Ventura 215 (mono-Si, $215\,\text{W}_p$) from the Sandia module database, whilst the inverter is the ABB MICRO-0.25-I-OUTD-US-208 from the CEC inverter database. The resulting PV yield is normalised ($\mathring{P}^{\mathrm{PV}} \in \left[0,1\right]$) to allow scaling based on the considered use case and PV generators are considered to have a unity power factor. The distribution of daily PV yields ($N_{\mathrm{PV}}=600$) is shown in \autoref{fig:5_6}, with the $\left[\min,\max\right]$-range depicted as a solid black line, the $25$--$75$ interquartile range shaded in grey, and the dashed line indicating the median.

As already mentioned, within this thesis, PV systems allocated to single-phase dwellings are subject to an inverter limit of $5$\,kVA, whilst for three-phase dwellings the limit is set to $10$\,kVA. Notwithstanding this regulatory limit, the installed PV capacity may surpass the $5$- or $10$\,kVA threshold, with $7$\,kWp or $12$\,kWp installations being common in the Belgian context. This oversizing is largely a legacy of the remuneration scheme (cf.\ green certificates), which incentivised owners to size their PV installation according to the available roof surface rather than the annual load demand (which would in most cases also be an overestimation in terms of self-consumption), \hlc[pink]{with the unintended consequences of} pronounced feed-in peaks.

\clearpage

\subsection{Electric vehicle data}
\begin{figure}[htbp]
    \centering
    \begin{subfigure}[t]{\textwidth}
        \centering
        \includegraphics[width=\linewidth]{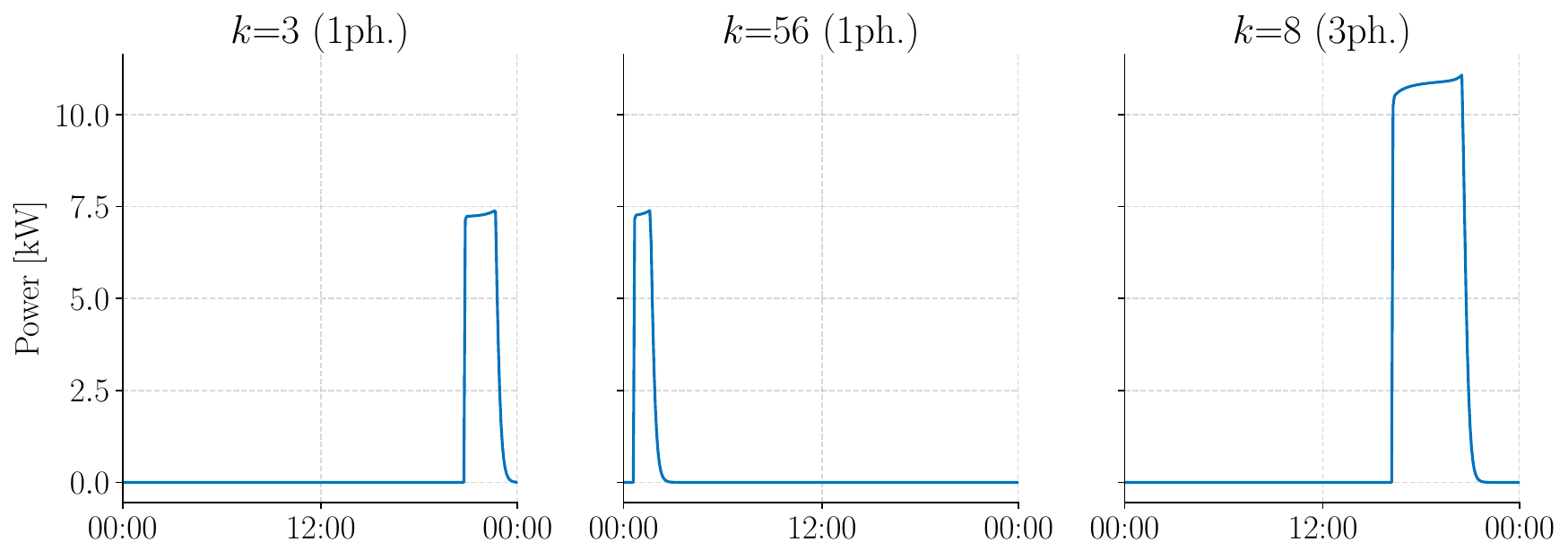}
        \caption{Sample EV charging profiles for loads $k \in \left\{3, 56, 8\right\}$.}
        \label{subfig:5_7a}
    \end{subfigure}
    ~
    \begin{subfigure}[t]{0.49\textwidth} 
        \centering
        \includegraphics[width=0.9\linewidth]{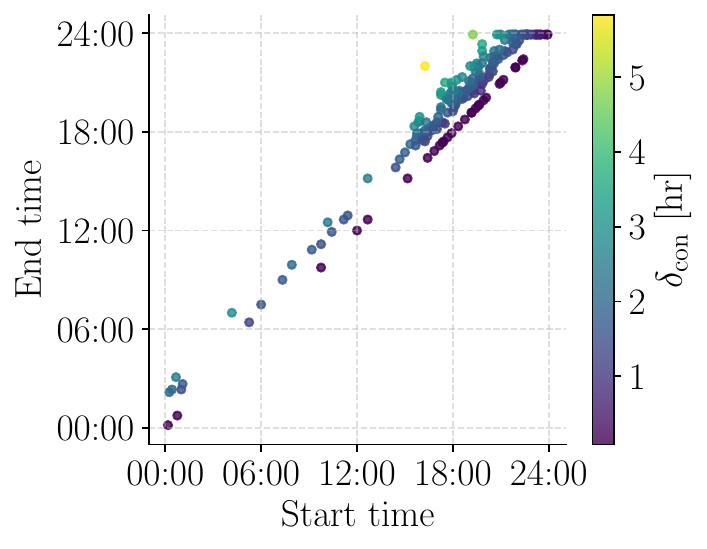}
        \caption{Daily charging duration ($N_{\mathrm{EV}}\!=\!200$).}
        \label{subfig:5_7b}
    \end{subfigure}%
    \hfill
    \begin{subfigure}[t]{0.49\textwidth}
        \centering
        \includegraphics[width=.97\linewidth]{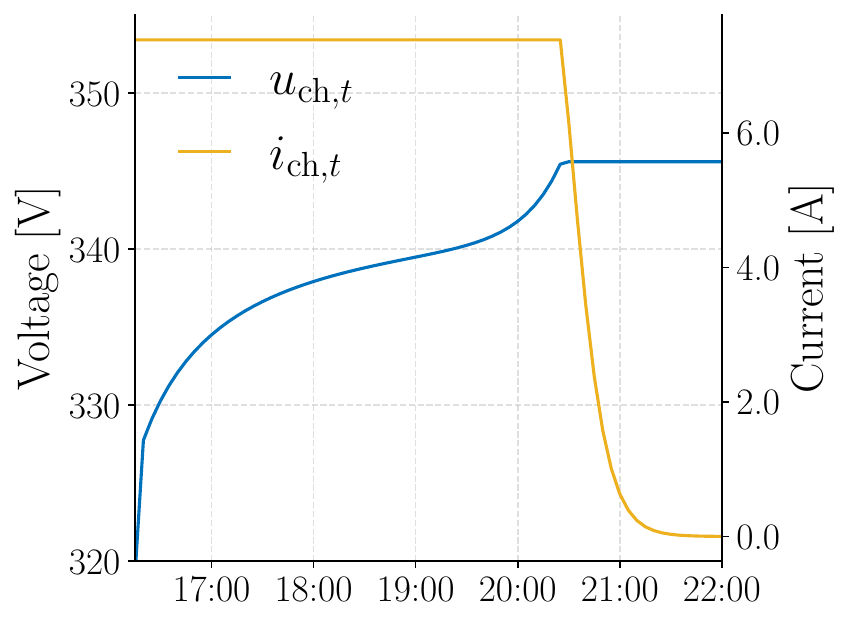}
        \caption{Illustrative CC-CV charging curve.}
        \label{subfig:5_7c}
    \end{subfigure}
    \caption{Representative EV charging profiles and session characteristics.}
    \label{fig:5_7}
\end{figure}

Realistic EV charging profiles are generated from real-world arrival and departure times obtained from ElaadNL~\cite{ElaadNL}. As the scope of this study is limited to residential LVDNs, the probability densities for residential charging are extracted, with separate distributions defined for weekdays and weekend days. Arrival times are sampled at $15$-minute resolution and subsequently upsampled to the $5$-minute simulation resolution, yielding $t=\left\{1,\ldots,288\right\}$ time steps per day. A dynamic charging model is employed to avoid overcharging degradation, comprising a constant current (CC) stage followed by a constant voltage (CV) stage, in accordance with the approach presented in \cite{Pelletier2017}. A detailed derivation of the charging profiles is provided in~\cite{Cleenwerck2023}, in which the battery parameters are based on a Nissan Leaf with a capacity of $60$\,kWh. To account for variability, the battery capacity is varied uniformly by $\pm20\%$ across profiles. A distinction is further made between single-phase and three-phase chargers, with the former restricted to $7.4$\,kW and the latter reaching $11$\,kW. The cases considered exclude smart charging; only uncoordinated charging is modelled, with arrival times drawn from the aforementioned distributions. Hence, constituting a worst-case assumption from a grid-impact perspective. According to~\cite{Quiros-Tortos2015}, trials revealed that EV charging can be modelled with a $0.98$ power factor (lagging). \autoref{fig:5_7} presents the resulting EV charging profiles ($N_{\mathrm{EV}}=200$) for two single-phase chargers and one three-phase charger (Fig.~\ref{subfig:5_7a}); the distribution of daily charging sessions as a function of arrival and departure time (Fig.~\ref{subfig:5_7b}), where the colour palette indicates the connection duration, $\delta_\mathrm{con}$; and an illustrative CC-CV charging curve (Fig.~\ref{subfig:5_7c}). First, a session spanning two days (i.e.\ where the charging starts on day $d-1$ or ends on day $d+1$) only accounts for the fraction of the session falling within day $d$. \hlc[PhD-purple!20]{Second, within this chapter, an EV penetration of $100$\% is defined as two EVs charging at the same delivery point.} To this end, in its current version, since the daily EV charging profile generator does not support multi-session modelling, an EV adoption of $\langle\epsilon^\mathrm{EV}>50\%\rangle$ will draw from two separate charging profiles.

\section{Case studies}
To investigate the influence of probabilistic HC, the QSTS power flow simulations are performed on the five networks considered within this dissertation, provided in \autoref{tab:studiedNetworks}. A comparative table is provided hereafter, highlighting the main differences that characterise these networks. All simulations follow the MC framework described previously. To facilitate comparison, no distinction is made between the pool of load, PV, or EV charging profiles drawn for each network. It is nonetheless important to note that the regulation governing the statutory voltage limits differs between the considered Belgian and UK circuits. Where EN\,$50160$ applies for the Belgian LVDNs (i.e.\ a lower limit of $0.90$\,p.u.), the UK networks are subject to a more stringent lower bound of $0.94$\,p.u.\ as mandated by the ESQCR\footnote{\textbf{ESQCR:} the Electricity Safety, Quality and Continuity Regulations 2002 (Part VII, Section 27) dictates that voltage cannot deviate by more than $-6$\% or $+10$\%.}~\cite{esqcr2002}.

Nonetheless, the voltage at the secondary of the transformer for the UK networks is boosted to $416$\,V or $420$\,V, i.e.\ approximately $1.04$\,p.u., whereas for Ntwk.\,Fluv.\,Ckt-1 and Ckt-2 a secondary voltage of $400$\,V prevails. These differences directly impact the interpretation of the resulting figures, as Ntwk.\,ENWL\,1, Ntwk.\,IEEE\,EULV and Ntwk.\,UKPN start from a smaller voltage headroom to the upper statutory limit, rendering them inherently more vulnerable in a scenario with high PV adoption ($s^{[m]} \mapsto \langle\epsilon^\mathrm{PV} > 20\%\rangle$), whilst the Belgian circuits are, by the same token $s^{[m]}: f(\epsilon^{\mathrm{PV}})$, comparatively more exposed to undervoltage under EV charging, as confirmed hereafter.

\begin{figure}[htbp]
    \centering
    \includegraphics[width=0.6\textwidth]{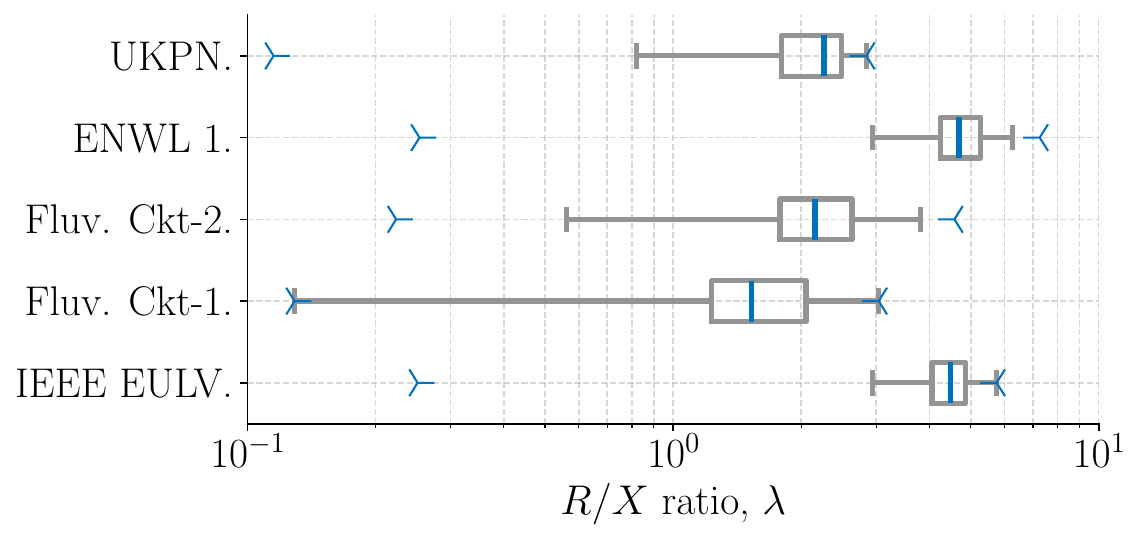}
    \caption{Comparison of $\lambda$ for the different networks.}
    \label{fig:5_8}
\end{figure}

Further, the cable cross-sections and lengths differ substantially between networks, as reflected by the spread of the per-line resistance-to-reactance ratio, $\lambda$, shown in \autoref{fig:5_8}. The two Belgian circuits are characterised by a comparable median $\lambda\approx1.5$--$2$, albeit with Ntwk.\,Fluv.\,Ckt-1 spanning the widest overall range of the five networks (from $\lambda\approx0.1$ near the substation to beyond $3$ towards the feeder ends). Ntwk.\,ENWL\,1 and its derived sub-feeder, Ntwk.\,IEEE\,EULV, by contrast, exhibit a markedly higher and narrower interquartile range centred around $\lambda\approx4.7$, indicative of long, resistively-dominated cables typical of UK-style radial LV feeders. Ultimately, the smallest network (Ntwk.\,UKPN) displays similarities with the Belgian grids, consistent with its short, thick-conductor topology.

A summary of the grid characterisation is provided in \autoref{tab:ntwk_comparison}. As already discussed, the benchmark models from the UK all have a higher secondary voltage at the substation (cf.\ $U^\mathrm{ref}_{\mathrm{sec}}=416$\,V or $420$\,V) as well as a consistently higher transformer rating ($S_T^{rated}$), ranging from $500$ to $800$\,kVA against $250$\,kVA for the Belgian networks. Further, an interesting difference between the networks is the ratio of single-phase dwellings, $\phi_{\mathrm{1ph}}$, in which the Fluv.\ circuits include three-phase dwellings; these dwellings are consequently allocated an $11$\,kW EV charger and a $10$\,kVA PV inverter. Combined with their comparatively small transformer rating and amongst the highest short-circuit voltage of all considered cases ($u_{cc}=4.00$). Therefore, the Fluvius circuits (Ckt-1.\ and Ckt-2.) are expected to be the most exposed networks in terms of transformer (thermal) overload, as is confirmed in the following.

Since the majority of the generated EV profiles resulted in connection times $\delta_{\mathrm{con}}>2$\,hours, the resulting charging demand is likely to coincide with the existing residential demand peak, which ultimately translates into a thermal overload \textemdash\ i.e.\ transformer or line, depending on the grid specifications. 
It is worth highlighting that $\langle\epsilon^\mathrm{EV}>100\%\rangle$, retained here as a stress test for comparability, assumes two EV profiles allocated to the same dwelling. \hlc[PhD-purple!20]{In the Belgian context this could lead to unrealistic scenarios. For instance,} in case of a coincident event where two EVs charge during a period of peak demand, the peak load could reach $20.0$\,kW, whilst the maximum import capacity is restricted to $13.8$\,kW for a single-phase dwelling or $17.3$\,kW for a three-phase dwelling. In contrast, the import capacity of UK delivery points ranges between $13.8$ and $23.0$\,kW, affording comparatively more headroom before the contractual capacity itself becomes binding.
\begin{table}[htbp]
	\begin{threeparttable}
		\caption{Specifications of the considered networks' transformers and the ratio of single-phase dwellings.}
		\label{tab:ntwk_comparison}
        \footnotesize%
		\begin{tabular*}{\linewidth}{@{}lp{0.075\linewidth}p{0.08\linewidth}p{0.075\linewidth}p{0.07\linewidth}p{0.07\linewidth}p{0.07\linewidth}p{0.07\linewidth}@{}}
			\toprule
            \textbf{Case} & \textbf{$S_T^{rated}$} & \textbf{$U^\mathrm{ref}_{\mathrm{prim}}$} & \textbf{$U^\mathrm{ref}_{\mathrm{sec}}$} & \textbf{config.} & \textbf{$u_{cc}$} & \textbf{no. loads} & \textbf{perc. $\phi_{\mathrm{1ph}}$} \\
			\midrule
            Ntwk.\,IEEE EULV                        & $800$\,kVA   & $11.0$\,kV  & $416$\,V    & Dyn   & 1.00\% & 55 & 100\% \\
            \rowcolor{gray!10}Ntwk.\,Fluv.\,Ckt-1    & $250$\,kVA   & $10.5$\,kV  & $400$\,V    & Dyn   & 4.00\% & 91 & 71\% \\
            Ntwk.\,Fluv.\,Ckt-2                      & $250$\,kVA   & $10.5$\,kV  & $400$\,V    & Dyn   & 4.00\% & 113 & 67\% \\
            \rowcolor{gray!10}Ntwk.\,ENWL\,1         & $800$\,kVA   & $11.0$\,kV  & $416$\,V    & Dyn   & 1.00\% & 200 & 100\% \\
            Ntwk.\,UKPN                        & $500$\,kVA   & $11.0$\,kV  & $420$\,V    & Dyn   & 4.57\% & 40 & 100\% \\
			\bottomrule
		\end{tabular*}
        \end{threeparttable}
\end{table}

\subsection{Probabilistic PV hosting capacity}
\begin{figure}[htbp]
    \centering
    \begin{subfigure}[t]{\textwidth}
        \centering
        \includegraphics[width=0.6\linewidth]{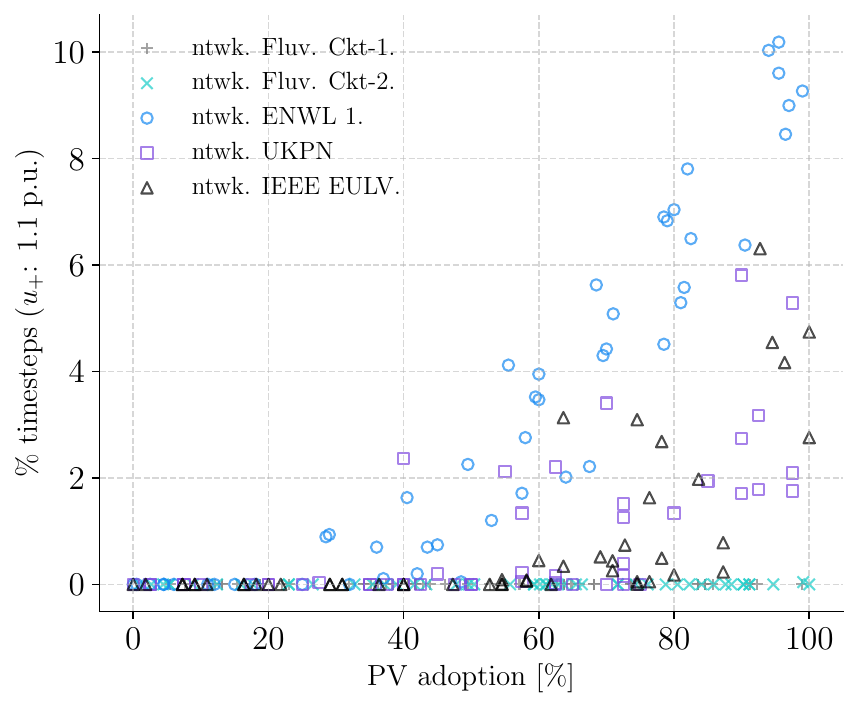}
        \caption{Probabilistic PV HC for the different networks.}
        \label{subfig:5_9a}
    \end{subfigure}
    ~
    \begin{subfigure}[t]{\textwidth}
        \centering
        \includegraphics[width=0.6\linewidth]{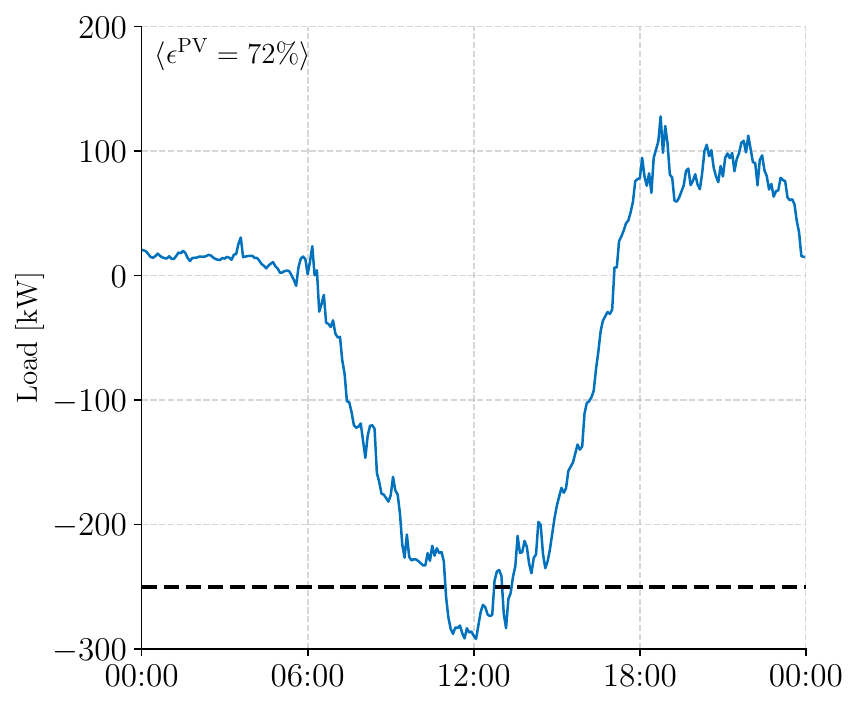}
        \caption{Profile of a sunny day with high PV penetration.}
        \label{subfig:5_9b}
    \end{subfigure}
    \caption{PV hosting capacity for the different networks.}
    \label{fig:5_9}
\end{figure}

In what follows, the results of the stochastic PV system allocation are presented and analysed for each of the five networks. \autoref{subfig:5_9a} reports, for each MC draw (with $\{s^{[m]}\}_{m=1}^{M}\leftarrow M\!=\!50$), the fraction of $5$-minute timesteps during which the upper voltage limit ($u_+=1.10$\,p.u.) is exceeded, as a function of the PV adoption rate. The ranking of network vulnerability closely follows the voltage-headroom argument introduced above. Ntwk.\,ENWL\,1 is by far the most exposed: violations first emerge from $\langle\epsilon^{\mathrm{PV}}\rangle\!\approx\!30\%$ onward and escalate steeply beyond $\langle\epsilon^{\mathrm{PV}}\rangle\!\approx\!60\%$, reaching up to $10\%$ of all daily timesteps in violation as PV adoption approaches $100\%$.

Ntwk.\,IEEE\,EULV and Ntwk.\,UKPN display a qualitatively similar, but considerably more moderate, upward trend, plateauing around $4$--$5\%$ of violated timesteps, at full adoption. The two Belgian networks remain virtually unaffected across the entire penetration range. This is consistent with the unboosted $400$\,V secondary substation voltage in conjunction with the oversized cable cross-sections, which affords substantially more headroom to $U_+$ before PV-induced voltage rise becomes critical.

Notably, Ntwk.\,ENWL\,1 and Ntwk.\,IEEE\,EULV share a comparable $\lambda$ (cf.\ \autoref{fig:5_8}) and both operate at the same boosted secondary voltage, yet the former is markedly more vulnerable. Given that Ntwk.\,IEEE\,EULV is in fact a sub-feeder extracted from Ntwk.\,ENWL\,1, this discrepancy is attributable to network size rather than per-unit impedance: with $200$ load buses spread over a wider geographical coverage (cf.\ \autoref{tab:studiedNetworks} and~\ref{tab:ntwk_comparison}), Ntwk.\,ENWL\,1 accumulates considerably more feeder length between the substation and its most remote nodes, so that a larger share of stochastic PV allocations end up concentrated far from the source, where the voltage sensitivity to injected active power is highest.

\begin{figure}[htbp]
    \centering
    \begin{subfigure}[t]{\textwidth}
        \centering
        \includegraphics[width=0.6\linewidth]{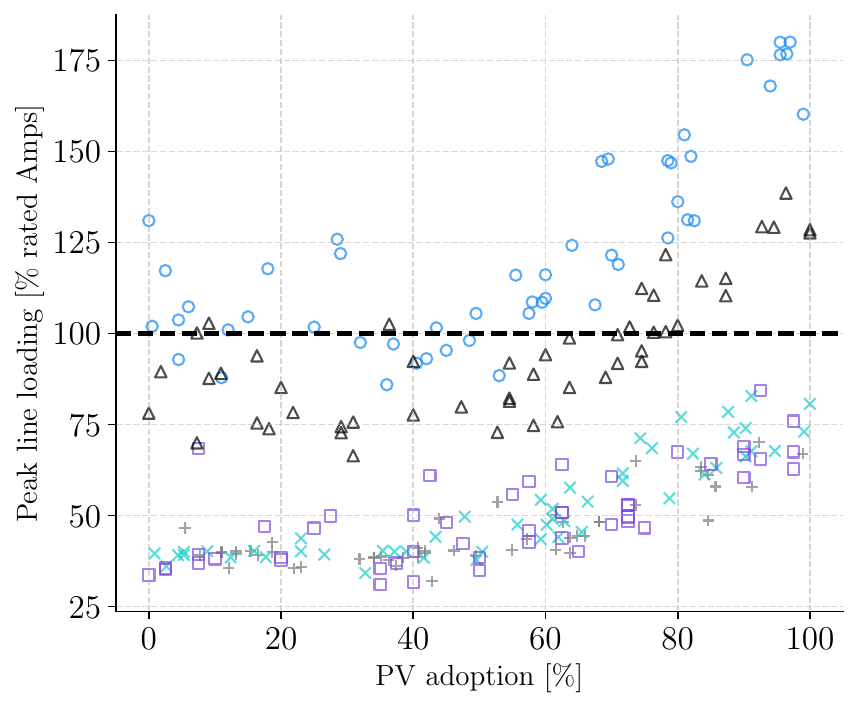}
        \caption{Thermal violations (line overloading).}
        \label{subfig:5_10a}
    \end{subfigure}
    ~
    \begin{subfigure}[t]{\textwidth}
        \centering
        \includegraphics[width=0.6\linewidth]{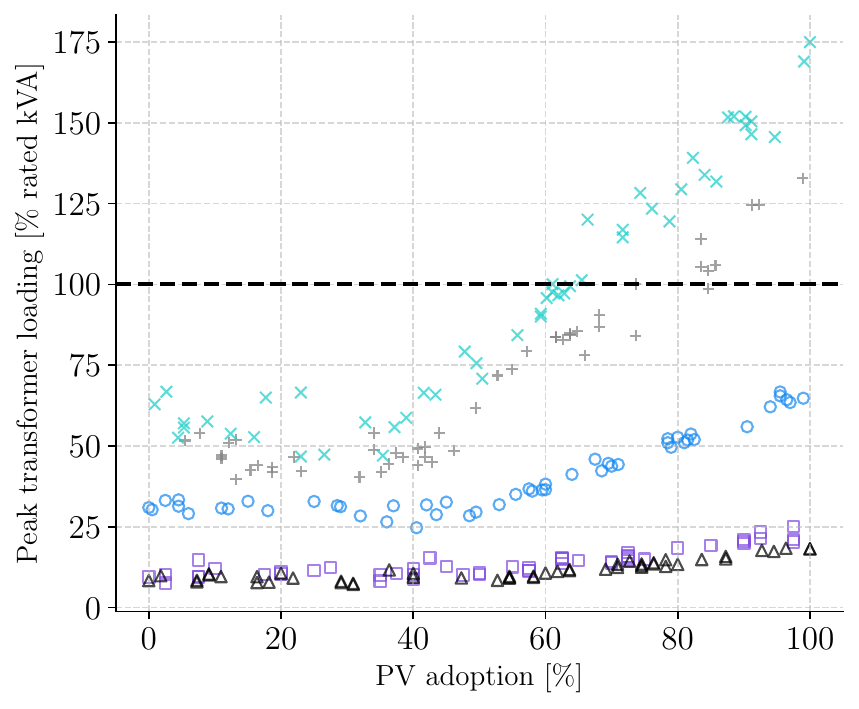}
        \caption{Thermal violations (transformer overload).}
        \label{subfig:5_10b}
    \end{subfigure}
    \caption{PV hosting capacity for the different networks with focus on thermal violations.}
    \label{fig:5_10}
\end{figure}

\autoref{subfig:5_9b} illustrates a representative daily net demand profile at high PV adoption $\left(\langle\epsilon^{\mathrm{PV}}\rangle\!=\!72\%\right)$ for Ntwk.\,Fluv.\,Ckt-2, the network subsequently shown to be most exposed to PV-induced transformer overload (cf.\ \autoref{subfig:5_10b}). The profile transitions from a modest overnight import of around $20$\,kW to a pronounced reverse power flow of nearly $300$\,kW, sustained over several hours around the noon hour \textemdash\ exceeding the network's $250$\,kVA transformer rating (dashed line). Since the transformer overload limit is expressed in kVA (thus, considering a power factor of unity), the actual overload is more severe. Unlike a residential demand peak, which is diversified across dwellings and therefore rarely coincident, the solar resource is common to every PV installation on the feeder/network, so that most systems reach peak export within the same narrow time window. This lack of diversity in the underlying resource, rather than the PV penetration rate alone, is what renders the resulting transformer overload prolonged over multiple time horizons, rather than a brief transient.

Beyond voltage quality, PV integration also stresses the thermal ratings of the network's lines and transformer, as shown in \autoref{fig:5_10}, recast here in terms of the line and transformer overloading indices, $l^{OL}$ and $T^{OL}$ respectively. Similar to the voltage limit $u_+$ in \autoref{subfig:5_9a}, the thermal violations are also visualised by the prevailing simulation interval ($5$-minutely sampled QSTS), whilst the violations are reported on an hourly-averaged $l^{OL}$ or bi-hourly-averaged $T^{OL}$ formally used in \autoref{chap:chapter_3}; the figures should therefore be read as indicative illustration of the temporal peaks occurring on a daily basis. For the line loading (\autoref{subfig:5_10a}), Ntwk.\,ENWL\,1 is again the most exposed, with several realisations already approaching or exceeding the rated ampacity at low PV adoption \textemdash\ a consequence of baseline demand alone in the most heavily loaded MC draws \textemdash\ and climbing to peak loadings of up to $175\%$ of the rated current for $\langle\epsilon^{\mathrm{PV}}\rangle\mapsto100\%$. Ntwk.\,IEEE\,EULV follows a similar, slightly delayed trend, whilst the remaining circuits do not cross the thermal limit at full adoption. The line loading of the other considered networks remains essentially flat and well below its rating across the entire penetration range, indicating that the lines are comfortably sized relative to the connected PV capacity.

The transformer loading (\autoref{subfig:5_10b}) reveals an almost inverted picture. Ntwk.\,Fluv.\,Ckt-2 is by a wide margin the most exposed, crossing the transformer rating already from $\langle\epsilon^{\mathrm{PV}}\rangle\!\approx\!60\%$ and reaching peak loadings above $150\%$ at full adoption \textemdash\ consistent with the profile of \autoref{subfig:5_9b}, which shows sustaining an overload for consecutive hours around noon. Benchmarking against the empirical withstand curves for oil-immersed $250$--$630$\,kVA transformers in \autoref{fig:3_transformerOverload} demonstrates that the overload magnitude and duration observed here lie well outside the safe operating region, which would result in a congested substation as well as transformer loss of life. Ntwk.\,Fluv.\,Ckt-1 follows the same trend, but with a delayed onset, only approaching its rated capacity beyond $\langle\epsilon^{\mathrm{PV}}\rangle\!\approx\!80\%$. Since the thermal overload remains below $150$\%, the consequences are less severe in that case. 

The three UK networks, by contrast, retain ample thermal headroom at the transformer throughout, peaking at $65\%$ (Ntwk.\,ENWL\,1) or below $25\%$ (Ntwk.\,UKPN and Ntwk.\,IEEE\,EULV) of rated capacity even at full PV adoption. This confirms the expectation raised alongside \autoref{tab:ntwk_comparison}: the comparatively small $250$\,kVA transformers serving the Fluv.\ circuits, shared among a larger number of loads and a sizeable fraction of three-phase dwellings with $10$\,kVA inverters, constitute the binding thermal constraint for these networks, whereas for the UK networks it is instead the line rating (Ntwk.\,ENWL\,1, Ntwk.\,IEEE\,EULV) or the voltage limit that dominates. Taken together, \autoref{subfig:5_9a} and \autoref{fig:5_10} demonstrate that no single constraint governs PV HC across all networks: the binding limit \textemdash\ overvoltage, line overload, or transformer overload \textemdash\ is network-specific, stressing the need to evaluate the complete constraint set $\mathcal{G}$ rather than voltage compliance alone.
\hfill
\newpage

\subsection{Probabilistic EV hosting capacity}
\begin{figure}[htbp]
    \centering
    \begin{subfigure}[t]{\textwidth}
        \centering
        \includegraphics[width=0.6\linewidth]{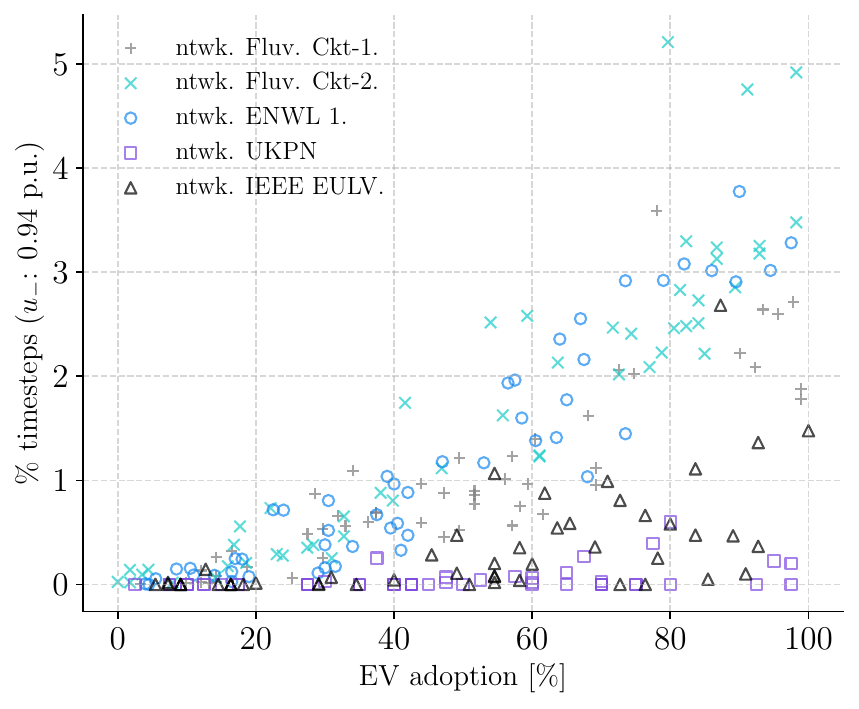}
        \caption{Probabilistic EV HC for the different networks.}
        \label{subfig:5_11a}
    \end{subfigure}
    ~
    \begin{subfigure}[t]{\textwidth}
        \centering
        \includegraphics[width=0.6\linewidth]{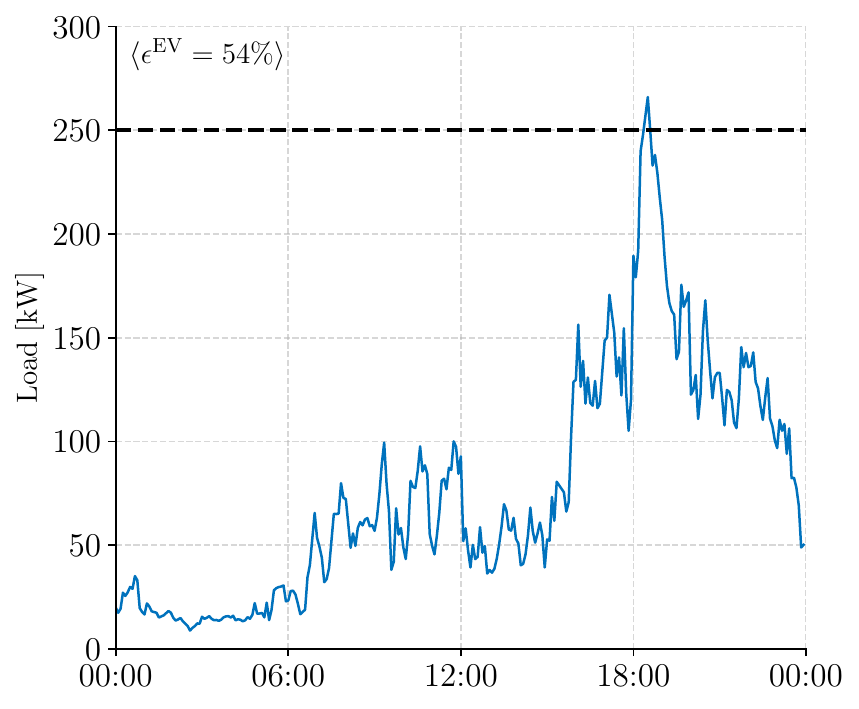}
        \caption{Profile of a weekday with high EV penetration.}
        \label{subfig:5_11b}
    \end{subfigure}
    \caption{EV hosting capacity for the different networks.}
    \label{fig:5_11}
\end{figure}

The results presented subsequently are obtained for the stochastic EV charger allocation, with again $\{s^{[m]}\}_{m=1}^{M}\leftarrow M\!=\!50$. Crucially, to enable a direct comparison of the resulting voltage deviations across networks, \autoref{subfig:5_11a} fixes the $5$-minutely voltage limit ($u_{-}$) at $0.94$\,p.u., i.e.\ $216$\,V, for all networks. This adjustment only affects the illustration of the Belgian networks' response to EV adoption; the statutory $0.90$\,p.u.\ limit remains in force for the formal $10$-minute r.m.s.\ compliance assessment.

\autoref{subfig:5_11a} shows the fraction of timesteps in undervoltage as a function of EV adoption $\langle\epsilon^{\mathrm{EV}}\rangle\!\mapsto\!0$--$100\%$. To this end, the percentage of $5$-minutely sampled solutions is evaluated against the threshold ($u_-\triangleq0.94$\,p.u. $U_{k,t} < u_-\ \forall k\in\mathcal{N}^k, t\in\mathcal{T}$) adopted for this comparison. The ranking of vulnerability differs markedly from the PV case. Ntwk.\,Fluv.\,Ckt-2 is now the most exposed, reaching up to $>\!5\%$ of violated timesteps around $\langle\epsilon^{\mathrm{EV}}\rangle\!\approx\!80\%$, followed closely by Ntwk.\,ENWL\,1 and Ntwk.\,Fluv.\,Ckt-1, both plateauing around $3\%$ at high adoption. Ntwk.\,IEEE\,EULV remains comparatively contained, below $\pm1.5\%$ throughout, whilst Ntwk.\,UKPN is essentially unaffected by undervoltage. Again, this reversal relative to the PV ranking is consistent with the network characterisation: Ntwk.\,UKPN combines a boosted $420$\,V secondary with a $500$\,kVA transformer serving only $40$ loads, affording generous per-dwelling headroom to $u_-$, whereas the Fluv.\,Ckt-1.\ and Ckt-2.\ circuits operate at $400$\,V, leaving comparatively low margin prior to the lower voltage bound being reached. Especially under simultaneous EV charging scenarios. The latter is also evident from Fig.~\ref{subfig:5_11a}, where two markers denote a significant spread in violation occurrences at $100\%$ EV adoption. However, if we expose the Belgian networks to their respective statutory limits, $0.90$\,p.u., then the figure becomes more nuanced, with significantly fewer violations emerging.

Fig.~\ref{subfig:5_11b} illustrates a representative daily aggregated demand profile at an EV adoption of $\langle\epsilon^{\mathrm{EV}}\rangle=54\%$, for Ntwk.\,Fluv.\,Ckt-2. Overnight demand remains modest, at $\pm25$\,kW, and rises only gradually through the day, but a sharp evening peak emerges from $18$:$00$ onward, reaching a small overload condition (relative to the $250$\,kVA rating, dashed line). Unlike the PV-driven overload of Fig.~\ref{subfig:5_9b}, which is a multi-hour excursion governed by a resource common to every installation, the EV-driven overload illustrated here is a short, pulse-like excursion tied to the clustering of charging-session start times shortly after occupants arrive home (cf.\ \autoref{subfig:5_7b}). Such short-duration overload places this event closer to its tolerable-duration envelope ($30$--$50$min, depending on its preload condition $\gamma_T^{\mathrm{init}}$) than the PV case, so that its thermal severity is far more sensitive to the pre-load conditions. This peak nonetheless directly coincides with the pre-existing residential demand peak and therefore may result in severe overloads depending on the charging duration.

\begin{figure}[htbp]
    \centering
    \begin{subfigure}[t]{\textwidth}
        \centering
        \includegraphics[width=0.6\linewidth]{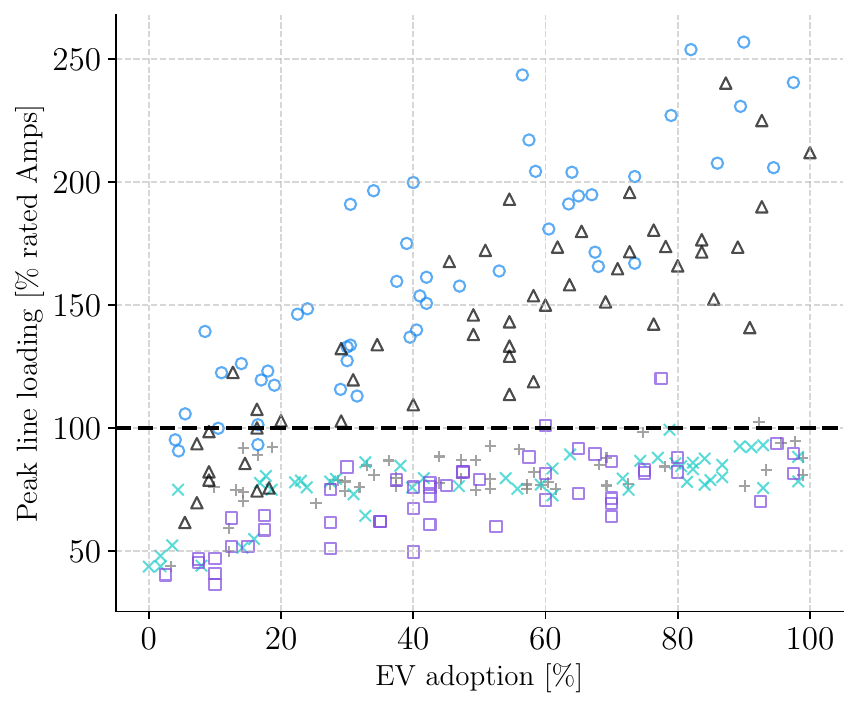}
        \caption{Thermal violations (line overloading).}
        \label{subfig:5_12a}
    \end{subfigure}
    ~
    \begin{subfigure}[t]{\textwidth}
        \centering
        \includegraphics[width=0.6\linewidth]{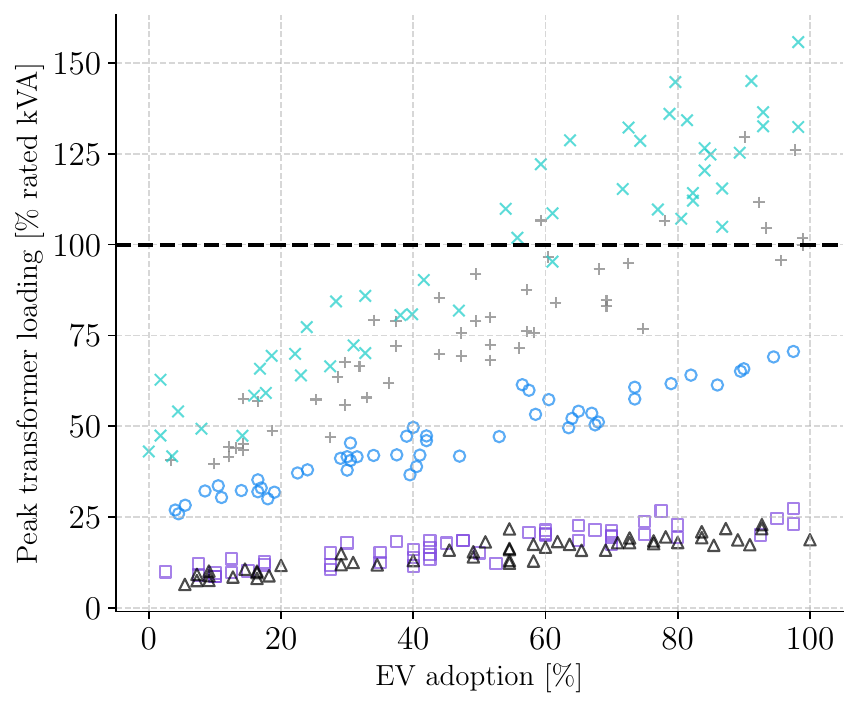}
        \caption{Thermal violations (transformer overload).}
        \label{subfig:5_12b}
    \end{subfigure}
    \caption{EV hosting capacity for the different networks with focus on thermal violations.}
    \label{fig:5_12}
\end{figure}

The thermal implications of EV adoption, shown in \autoref{fig:5_12}, largely mirror the line loading pattern observed under PV adoption, albeit with an earlier onset. For line loading (\autoref{subfig:5_12a}), Ntwk.\,ENWL\,1 and Ntwk.\,IEEE\,EULV are now overloaded from low adoption rates (bearing in mind that a 100\% adoption signifies two EV chargers per dwelling). Therefore, it can be concluded that not only does the cable sizing play a role, but also the allocated load profiles may be oversized compared to the loads that would be present. Furthermore, it should also be noted that for these networks, EV assessments traditionally were conducted with a $3$\,kW charging rate~\cite{Navarro-Espinosa2015}. Ntwk.\,UKPN crosses the threshold only from $\langle\epsilon^{\mathrm{EV}}\rangle\!\approx\!60\%$ onwards. In contrast, both Fluv.\ circuits remain close to, but consistently below, the threshold across the entire adoption range (with the exception of one iteration), confirming that unlike the UK feeders, their lines are not the binding thermal constraint under EV charging.

The transformer loading (\autoref{subfig:5_12b}) mirrors the PV-driven pattern of \autoref{subfig:5_10b}: Ntwk.\,Fluv.\,Ckt-2 is again the most exposed, violating the limit from $\langle\epsilon^{\mathrm{EV}}\rangle\!\approx\!55$--$60\%$ and peaking near $150\%$, followed by Ntwk.\,Fluv.\,Ckt-1, which approaches its rated capacity for similar adoption levels, but less severely. Again, the three UK networks retain considerable headroom, with Ntwk.\,ENWL\,1 peaking at $70\%$ and Ntwk.\,UKPN and Ntwk.\,IEEE\,EULV both remaining below $25\%$ of rated capacity even at full EV adoption. Consequently, irrespective of whether the LCT under consideration is PV or EV \textemdash\ i.e.\ irrespective of the direction of power flow \textemdash\ the transformer consistently constitutes the binding thermal constraint for the studied Belgian circuits, whilst the UK networks are instead limited by their lines (Ntwk.\,ENWL\,1, Ntwk.\,IEEE\,EULV) or by voltage quality. This persistent asymmetry illustrates that the binding constraint is primarily a function of network design \textemdash\ notably the transformer-to-load ratio and cable sizing \textemdash\ rather than of the LCT technology being integrated.

\section{Conclusion}
Deterministic HC estimations answer the question \textit{`at what penetration level does the network \hlc[pink]{reach its operational limits} under a representative worst-case scenario?'}, condensing grid adequacy into a single maximum penetration level. Whilst this heuristic method is computationally inexpensive and easy to communicate, it cannot capture the genuine diversity of LCT deployment and operation, which forms an important factor governing the violation risk actually faced by a network. The probabilistic approach detailed in this chapter addresses this shortcoming by propagating this diversity through a Monte Carlo, quasi-static time-series framework, yielding a distribution of outcomes that better reflects real-world conditions and enabling more informed decision-making regarding grid planning and operation. It thereby reframes the underlying question as \textit{`what is the likelihood of the network exhibiting violations as the penetration of LCTs increases?'}, explicitly accounting for the uncertainties associated with LCT deployment and operation, and affording DSOs a means of balancing the accommodation of LCTs with the maintenance of voltage quality and overall network stability. Further, this likelihood can be expressed through an HC curve, which, depending on the network characteristics, reflects a more or less progressive trend towards grid stability violations.

Applying this framework across the five networks considered in this dissertation revealed pronounced, network-specific trends governing HC risk (as shown in Fig.~\ref{fig:5_9}--\ref{fig:5_12} for $50$ iterations). The transformer-to-load ratio, in conjunction with the per-line resistance-to-reactance ratio, $\lambda$ (\autoref{fig:5_8}), emerged as the single most important factor: the two Fluv.\ circuits (Ckt-1.\ and Ckt-2.), served by a comparatively small $250$\,kVA transformer, were consistently the most vulnerable to transformer overload, irrespective of whether PV export or EV charging drove the violation. The three UK networks, by contrast, retain ample thermal headroom at the transformer, but Ntwk.\,ENWL\,1 and its EULV sub-feeder, both characterised by long, resistively-dominated feeders, are instead limited by line overloading and overvoltage, whilst the compact Ntwk.\,UKPN remains comparatively stable across nearly all constraints. This persistent asymmetry demonstrates that the binding constraint is primarily a function of network design rather than of the LCT technology being integrated. A further conclusion emerging from these MC-based simulations concerns the spread at which LCT adoption gives rise to violations: depending on the stochastic allocation of EV chargers or PV systems, markedly different outcomes emerge for a nominally identical penetration level. This spread indicates the necessity of probabilistic HC curves for risk assessment and mitigation, since deterministic approaches cannot capture this variance. Consequently, they tend towards a high overestimation of the associated violation risk and a corresponding underestimation of the true HC. Conversely, the probabilistic outcomes furnish DSOs with significant, actionable insight into the genuine impact of LCTs. It should also be remarked that the adopted EV allocation intensifies this picture relative to PV for a nominally similar penetration level, since $\langle\epsilon^\mathrm{PV}\rangle \neq \langle\epsilon^\mathrm{EV}\rangle$: where $\langle\epsilon^\mathrm{EV}\rangle=100\%$ reflects a scenario in which every dwelling is equipped with two EV chargers, introducing a non-negligible probability of coincident charging, whereas $\langle\epsilon^\mathrm{PV}\rangle=100\%$ denotes only a single PV installation per dwelling.

A caveat is warranted in interpreting these results. Although several of the figures presented convey a comparatively negative image of LCT integration, it should be recalled that the underlying synthetic load profiles exhibit a high variance in the domestic end-user devices being activated, and superimpose a daily peak that does not necessarily reflect actual customer behaviour. \hlc[green!30]{Peak demand is therefore representative of a worst-case scenario, whereas customers are, in practice, increasingly incentivised to avoid the simultaneous use of appliances so as to reduce their individual peak demand, such that the genuine HC of the networks studied may be somewhat understated. Moreover, the MC framework samples where LCTs are allocated, but not how customer behaviour will evolve as their adoption matures, e.g.\ through changing occupancy patterns, smart or managed EV charging, or tariff structures \textemdash\ such as the capacity tariff in force for the Belgian networks \textemdash\ an interaction that is often overlooked in HC studies. Such shifts may move the HC curve in either direction: peak-shaving incentives tend to raise the HC, whilst price-responsive devices reacting to the same tariff signal may synchronise and create new coincident peaks, thereby lowering it. An HC curve should hence be read as an estimate conditional on the assumed behaviour, rather than as a fixed planning threshold. For network development, this argues for periodically re-evaluating the HC curves against measured SM data} (cf.~\autoref{chap:chapter_3})\hlc[green!30]{, and for pairing long-term decisions with no-regret and additional back-up measures that can be deployed should the observed behaviour diverge from the planning assumptions.} Finally, a complete assessment of the HC is provided in \autoref{app:B_MCsimu}, with the number of iterations set to $M=500$.

Several of the aforementioned risks can nonetheless be mitigated through the technical toolkit already available to DSOs, among which are cable overlay or grid reinforcement, manual rephasing, OLTCs, and STATCOMs. Whilst these tools offer major advantages in terms of hosting capacity improvement, they are also prone to slow integration: conventional grid reinforcement, for instance, requires urban permits and can disrupt local shops and homeowners through street excavation. The versatility of LCTs, however, introduces a further challenge to network stability, namely phase imbalance, which such conventional reinforcement measures only partly address. The following chapter therefore introduces a heuristic method that exploits the intra-day variation caused by LCTs, and advocates a dynamic approach as a mitigation measure, that does not require such capital-intensive investments: the concept of dynamic phase balancing.

Taken together, the deterministic and probabilistic HC analyses presented in this chapter substantiate \textbf{Obj.\,1}, by quantifying the impact of LCTs on LVDNs in both a qualitative and a probabilistic manner and by identifying transformer rating, network topology, and $\lambda$ as the key factors governing grid stability degradation. In doing so, this chapter also establishes the empirical case for \textbf{Contr.\,4}, whose customer-level mitigation strategy is developed and validated in \autoref{chap:chapter_6}. 

%% file: Chapters/chapter_6.tex

\chapter{Dynamic phase balancing for grid stability improvement}\label{chap:chapter_6}
\chaptermark{Dynamic phase balancing for grid stability improvement}
\setlength{\epigraphrule}{0pt}
\setlength{\epigraphwidth}{0.75\textwidth}
\epigraph{\flushright\textit{``Instead of constantly adapting to change,\\why not change to be adaptive?''}}{\textemdash\ Frederick E. Emery}

\vspace{-2mm}

\section{Introduction}
Previous chapters established that increasing LCT penetration drives voltage- and thermal-limit violations in LVDNs. Furthermore, phase imbalance has been identified as a commonly overlooked grid stability metric which conventional, magnitude-oriented reinforcements only partially address. Building directly on these findings, this chapter conceptualises dynamic phase balancing as an operational alternative. This alternative involves redistribution of the load demand across phases in near-real time, as opposed to the reinforcement of the feeder(s). In this regard, the contribution of this chapter is twofold. Firstly, the customer-level phase switching problem is formalised (referred to as individual phase switching or `IPS'), with the aim of minimising the neutral current subject to voltage and switching effort constraints, and quantifying the achievable neutral current and imbalance reduction on two benchmark networks. Secondly, the potential of a data-driven alternative is discussed for circumstances in which accurate network models are unavailable.

\section{Concept of phase balancing}\label{sec:6_concept}
At present, utilities commonly mitigate imbalance in LVDNs through manual re-phasing, whereby identified end-users are reassigned to a different phase. While manual phase swapping may achieve a more homogeneous load distribution, it constitutes a temporary gain which does not account for the time-varying nature of LCT-driven demand and/or generation. Moreover, this method requires on-site work and system interruptions. Traditional grid reinforcement, e.g.\ cable overlay (CO), primarily addresses thermal constraints and voltage magnitude compliance. Hence, these capital investments increase feeder ampacity and reduce the network impedance, but do not resolve phase imbalance. Consequently, reinforcements may alleviate energy losses and under- and overvoltage in some cases, yet they leave voltage imbalance and transformer phase loading largely unchanged which can cause over-fluxing of transformer limbs. Given the regulatory pressure on DSOs to deliver net-zero integration at minimal cost, there is growing emphasis on operational solutions that enhance utilisation of the existing assets at lower cost than traditional grid reinforcements. In parallel, a range of technical and optimisation-based methods for imbalance mitigation has been proposed in literature~\cite{Taye2026, Shahnia2014}, out of which dynamic phase balancing emerged as a promising alternative. By leveraging real-time measurements and automated switching, dynamic approaches redistribute phase loading in response to prevailing network conditions.

\section{Formulation of the phase balancing method}\label{sec:6_formulation}
In contrast to the range of alternative techniques to which utility companies have recourse (such as OLTCs or grid reinforcements), the proposed phase balancing method at customer level (i.e.\ IPS) relies on a local optimisation. This bottom-up approach therefore has its performance bounded by the allocation of the so-called phase switching devices, whilst alternative solutions mainly address grid stability at an aggregated level. A phase switching device is only economically justified for the dwellings that contribute most to the network's neutral current imbalance, so the candidate set is not the whole single-phase population, but rather a fixed subset of $\mathcal{C}\subseteq\mathcal{N}^k$ end-users, with cardinality $N_{\mathrm{cand}}$. Each switchable end-user $k \in \mathcal{C}$ is ranked by a cumulative impact score $\psi_{k}$, Eq.~\eqref{eq:6_1}, accumulated over the time steps where the substation neutral current $I_{n,t}^{\mathrm{sub}}$ exceeds a current threshold $I_{\mathrm{th}}$. The candidate search follows an initialisation power flow that extracts interfering end-users that contribute significantly to phase imbalance, i.e.\ locations where LCTs are most likely to be present. Let $\mathcal{N}^{k}\subseteq\mathcal{N}$ denote the set of load buses, with $k\in \mathcal{N}^{k}$ indexing an individual load bus. For each time step $t \in \mathcal{T}$, whenever the neutral current at the substation ($I_{n,t}^{\mathrm{sub}}$) exceeds the current threshold ($I_{\mathrm{th}}$), the cumulative impact score ($\psi_k$) is computed,
\begin{equation}
    \label{eq:6_1}
    \psi_k = \sum_{t\,:\, I_{n,t}^{\mathrm{sub}} > I_{\mathrm{th}}} I_{k,t} \cdot \left| I_{\phi_k,t}^{\mathrm{sub}} - \tilde{I}{_{\phi,t}^{\mathrm{sub}}} \right| \cdot I_{n,t}^{\mathrm{sub}} \qquad \forall k \in \mathcal{N}^{k}
\end{equation}
where $I_{k,t}$ denotes the load bus' phase current, $I_{\phi_k,t}^{\mathrm{sub}}$ the total current on phase $\phi_k$ to which end-user $k$ is connected, and $\tilde{I}{_{\phi,t}^{\mathrm{sub}}}$ the mean current across the three phases ($\phi \in \{a,b,c\}$). The candidate set $\mathcal{C} \subseteq \mathcal{N}^{k}$ with cardinality $N_\mathrm{cand}$ is then selected as:
\begin{equation}
    \label{eq:6_2}
    \begin{aligned}
        \mathcal{C} &= \operatorname*{argmax}_{\mathcal{C}\subseteq \mathcal{N}^{k}} \sum_{k \in \mathcal{C}} \psi_k \\[4pt]
        &\text{s.t.} \quad |\mathcal{C}| = N_\mathrm{cand}
    \end{aligned}
\end{equation}
The impact score favours end-users drawing a significant current on a phase that deviates strongly from the mean, at the moments the neutral conductor is genuinely stressed. The $N_{\mathrm{cand}}$ highest-ranked end-users form the fixed physical candidate set, which remains unaltered across both the reference case and phase balancing scenarios, ensuring the comparison isolates the effect of the switching logic rather than that of the hardware placement.

Since no per-phase active power readings $P_{k,t}$ are provided (cf.\ \autoref{fig:2_PerPhaseData}), the present work assumes symmetric distribution of a load profile (power measurements) across the three phases for three-phase dwellings. To this end, physically, each candidate $k\in\mathcal{C}$ is considered a single-phase service connection, i.e.\ $\mathcal{C}\subseteq\mathcal{N}^{1\phi}$. Re-phasing a candidate amounts to re-terminating its service connection (together with any co-located EV charger and/or PV inverter, sharing that connection) and, consequently, migrating it onto a different phase conductor. Accordingly, service cables must be three-phase four-wire. The intervention is thus strictly local: it alters the phase $\phi_{k}$ of end-user $k$, while leaving its electrical position along the feeder and its power exchange $P_{k,t}$ unaffected. Crucially, if the present work were to be extended to three-phase dwellings, the phase sequence rotation must remain unaffected. However, as previously outlined, within the present work, phase balancing is restricted to single-phase end-users since load profiles allocated to three-phase dwellings are spread among the three phases. Proceeding from this assumption, a phase rotation by means of phase swapping would not alter the phase imbalance. 

Control follows a one-step decision-action delay, whereby actions selected at time step $t$ are enforced at $t{+}1$, reflecting the actuation latency of a physical device. At each time step $t\in\mathcal{T}$, a power flow solution provides a network state against which phase reassignments are evaluated. A phase reassignment is considered valid only if it optimises the following objective function: Eq.~\eqref{eq:6_3} subject to the triggering condition given in Eq.~\eqref{eq:6_4} below, whilst the optimal target phase reassignment $\vect{\Phi}^{\star}_{t}$ is queued to be applied at $t{+}1$. The primary objective is to minimise the neutral current $I_{n,t}^{\mathrm{sub}}$, while also considering voltage excursions and phase switching as constraints that must be satisfied.

Let $\vect{\Phi}_t=\left\{\phi_{k,t}\right\}_{k\in\mathcal{C}}$ denote the joint phase assignment of the candidate set and $\vect{\Phi}^{0}_t$ the phase assignment presently in effect. Consistent with \autoref{chap:chapter_5}, the network state follows from the power flow mapping function, $h(\cdot)$, here parametrised by the phase assignment rather than by a penetration factor, such that the point of common coupling (PCC) neutral current $I_{n,t}^{\mathrm{sub}}$ and the nodal phase voltages $U_{{k_i},t}$ are not independent variables but the deterministic image of $\vect{\Phi}_t$ under $h(\cdot)$.
\begin{align}
    \vect{\Phi}^{\star}_{t}
        & = \operatorname*{argmin}_{\vect{\Phi}_{t}} \Big\{\mathring{I}_{n,t}^{\mathrm{sub}}\!\left(\vect{\Phi}_{t}\right) \notag\\
        & \qquad\ + \; w_{v} \sum_{k \in \mathcal{N}^{k}} \sum_{i \in \phi\setminus\left\{n\right\}}
          \left(\max\left\{0,\ \mathcal{G}_{{k_i},t}\right\}\right)^{2} \notag\\
        & \qquad\ + \; w_{s} \sum_{k \in \mathcal{C}} \mathbb{1}\!\left[\phi_{k,t} \neq \phi^{0}_{k,t}\right]\Big\}
        \label{eq:6_3}\\[8pt]
    \text{s.t.} \quad
        & \mathbf{x}_{t}\!\left(\vect{\Phi}_{t}\right) = h\!\left(\vect{\Phi}_{t},\, S_t\right)
        \notag\\[4pt]
        & \mathcal{G}_{{k_i},t} = \max\left\{U_{{k_i},t} - u_{+},\ u_{-} - U_{{k_i},t}\right\},  & \quad \forall k{\in}\mathcal{N}^{k},\ i{\in}\phi\setminus\left\{n\right\}
        \notag\\[4pt]
        & \phi_{k,t} \in \{a,b,c\}, & \forall k \in \mathcal{C}
        \notag\\[4pt]
        & \phi_{k,t} = \phi^{0}_{k,t}, & \forall k \in \mathcal{N}^{k} \setminus \mathcal{C}
        \notag
\end{align}
in which $\phi_{k,t} \in \{a,b,c\},\,\forall k \in \mathcal{C}$ denotes the phase to which dwelling $k$ from the candidate set $\mathcal{C}\subseteq\mathcal{N}^k$ should be connected at time step $t$. The objective function trades off three terms, (i) the first is the PCC neutral current, constituting the imbalance signal the phase balancing device is intended to suppress; then (ii) the second is a squared-hinge penalty on the operational constraint set $\mathcal{G}$, in which $\mathcal{G}_{{k_i},t}$ returns the signed deviation of the phase voltage $U_{{k_i},t}$ from the tolerable band. As such, $\mathcal{G}_{{k_i},t}\leq 0$ indicates conformity, and the squared part penalises the magnitude of any excursion, whilst $w_{v}$ represents a weight factor to penalise voltage violations. Hence, it is implemented as a soft constraint with voltage bands set to $u_{-}=0.94$\,p.u.\ and $u_{+}=1.06$\,p.u.\ in order to discourage voltage excursions from occurring due to a phase reassignment. Finally, (iii) $w_{s}$ is a switching weight counting the candidates displaced from their prevailing phase. The latter is enforced to penalise unnecessary switching, thereby preventing the phase reassignment from affecting the device's lifetime and potentially generating hysteresis. Thus, the overall objective restricts phase balancing activations to those providing substantial phase-imbalance mitigation, avoiding phase swaps that yield only marginal gains. 
Finally, $h(\cdot)$ embeds the power flow, with $S_{t}=\{S_{k,t}\}_{k\in\mathcal{N}^{k}}$ the nodal power exchanges and $\mathbf{x}_{t}$ the resulting network state; the phase assignment enters $h(\cdot)$ as a parameter, and is the sole degree of freedom, since $S_{t}$ is exogenous to the controller. Constraints confine the decision to the pre-selected candidate set and hold the non-switchable load buses at their as-built phase.

\begin{figure}[htbp]
    \centering
	\includegraphics[width=0.75\textwidth]{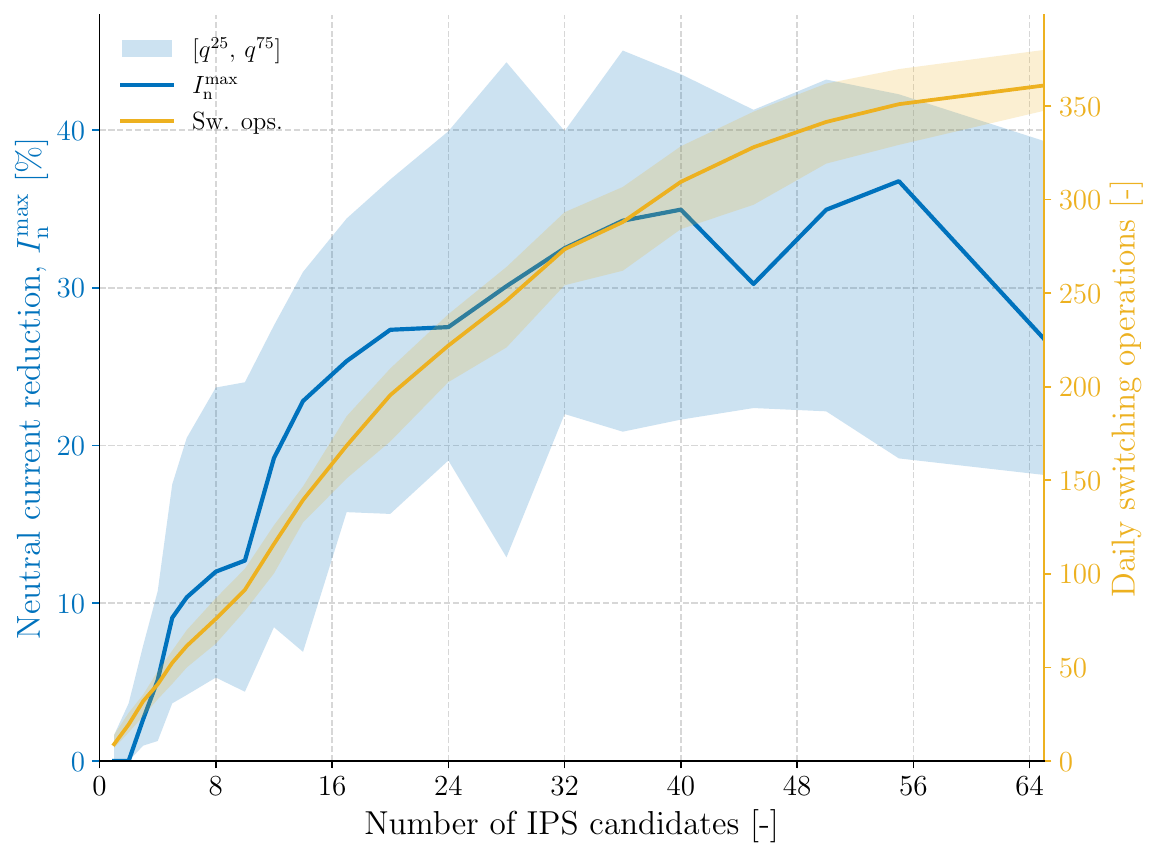}
	\caption{Evaluation of the number of candidates $N_\mathrm{cand}$ against the neutral current reduction $I_{n,t}^{\mathrm{sub}}$ and the daily switching operations. ($M=50$).}
    \label{fig:6_candidates}
\end{figure}

The switching~\eqref{eq:6_3} is invoked only when the prevailing assignment is itself stressed or non-conforming,
\begin{equation}
    \label{eq:6_4}
    I_{n,t}^{\mathrm{sub}}\!\left(\vect{\Phi}^{0}_{t}\right) > I_{\mathrm{th}}
    \quad \vee \quad
    \exists\ \left(k,i\right) \ :\ \mathcal{G}_{{k_i},t}\!\left(\vect{\Phi}^{0}_{t}\right) > 0
\end{equation}
and $\vect{\Phi}^{\star}_{t}=\vect{\Phi}^{0}_{t}$ otherwise, in which case no switching command is issued. Opting for a fixed candidate set makes an exhaustive per-time-step search over $3^{N_{\mathrm{cand}}}$ candidate assignments computationally tractable. As an illustrative example, consider the case of $s^{[m]}\mapsto\langle\epsilon^{\mathrm{EV}}\rangle=50\%$ for the Ntwk.\,Fluv.\,Ckt-2, shown in \autoref{fig:6_candidates}. As \autoref{fig:6_candidates} illustrates, enlarging the candidate set improves the attainable overall neutral current reduction, since a larger $N_{\mathrm{cand}}$ grants the controller additional degrees of freedom to redistribute the phase loading. This gain is, however, subject to diminishing returns, whereas the computational cost of the aforementioned exhaustive per-time-step search grows exponentially, as it scales with $3^{N_{\mathrm{cand}}}$. For this time-series case, the marginal reduction of $I_{n,t}^{\mathrm{sub}}$ levels off beyond $N_{\mathrm{cand}}\!\approx\!5$. This observation should not, however, be generalised to the HC: as \autoref{sec:6_prob_HC} shows, the HC gain only saturates at around $N_{\mathrm{cand}}=20$ for EVs and continues to increase with every additional device for PV, while the switching effort grows considerably slower than the number of devices. Note also that the figure reports the overall (time-averaged) neutral current reduction; a small candidate set can nonetheless still achieve a high instantaneous reduction, as the results that follow demonstrate. The exponential cost of the exhaustive search, together with the hardware cost of a dedicated phase switching device per candidate, therefore motivates the choice $N_{\mathrm{cand}}=5$ for the time-series analyses that follow, as it captures the majority of the attainable neutral current reduction in this setting. Larger candidate sets are revisited in \autoref{sec:6_prob_HC}, where the exhaustive search is replaced by a greedy one.
\vfill

\section{Numerical examples}
\subsection{Neutral current reduction and switching effort}
\begin{figure}[htbp]
    \centering
	\includegraphics[width=0.8\textwidth]{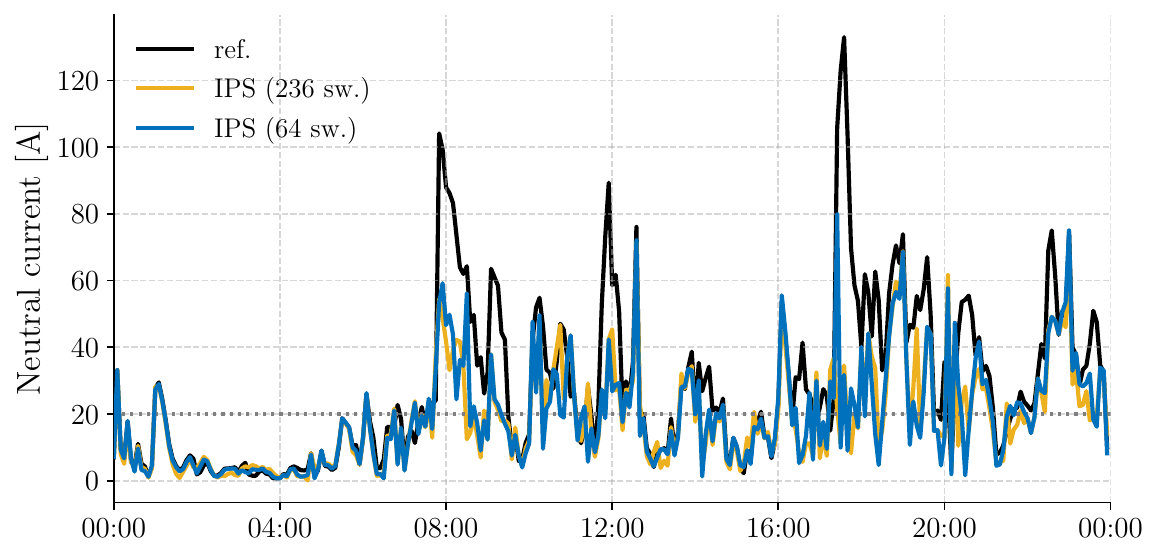}
	\caption[Max.\ neutral current at the substation for Ntwk.\,Fluv.\,Ckt-1, with the reference case; the unconstrained; and constrained IPS.]{Max.\ neutral current at the substation for Ntwk.\,Fluv.\,Ckt-1, with the reference case (black); the unconstrained IPS (yellow); and constrained IPS (blue) with its corresponding threshold, $I_{\mathrm{th}}$ (dotted line).}
    \label{fig:6_1}
\end{figure}

This section applies the phase balancing formulation of \autoref{sec:6_formulation} to the two benchmark feeders Ntwk.\ Fluv.\ Ckt-1.\ and Ckt-2., under an EV adoption scenario $\langle\epsilon^{\mathrm{EV}}\rangle$, with $N_{\mathrm{cand}}=5$ and threshold $I_{\mathrm{th}}=20$\,A, comparing the unconstrained and constrained IPS variants. Although not considered further, the unconstrained dynamic phase switching is plotted to illustrate the potential reduction achievable were the switching device not subject to switching constraints, yielding an overall greater reduction of the neutral current at substation level, \autoref{tab:6_1_Comparison}. However, owing to its unlimited switching behaviour, such operations may drive the system towards a suboptimum, which, as the load pattern evolves, can in turn cause a higher phase imbalance at a subsequent time step. By contrast, the applied (constrained) IPS approach results in a mean neutral current at the substation of the same order as that obtained for the unconstrained case. For Ntwk.\ Fluv.\ Ckt-1., cf.\ \autoref{fig:6_1}, the maximum neutral current is reduced by $46\%$ and $40\%$ for the unconstrained and constrained approaches, respectively, while the corresponding difference in switching operations amounts to a factor of $3.7$, i.e.\ an approximate $70\%$ reduction for the constrained approach. The trade-off, therefore, lies between the total number of switching operations and the achievable neutral current reduction. Consequently, the marginal gains of an unconstrained approach do not compensate for the impact on the device's lifetime, nor for the potential oscillation that a high number of switching operations would introduce.

\begin{figure}[htbp]
    \centering
	\includegraphics[width=0.8\textwidth]{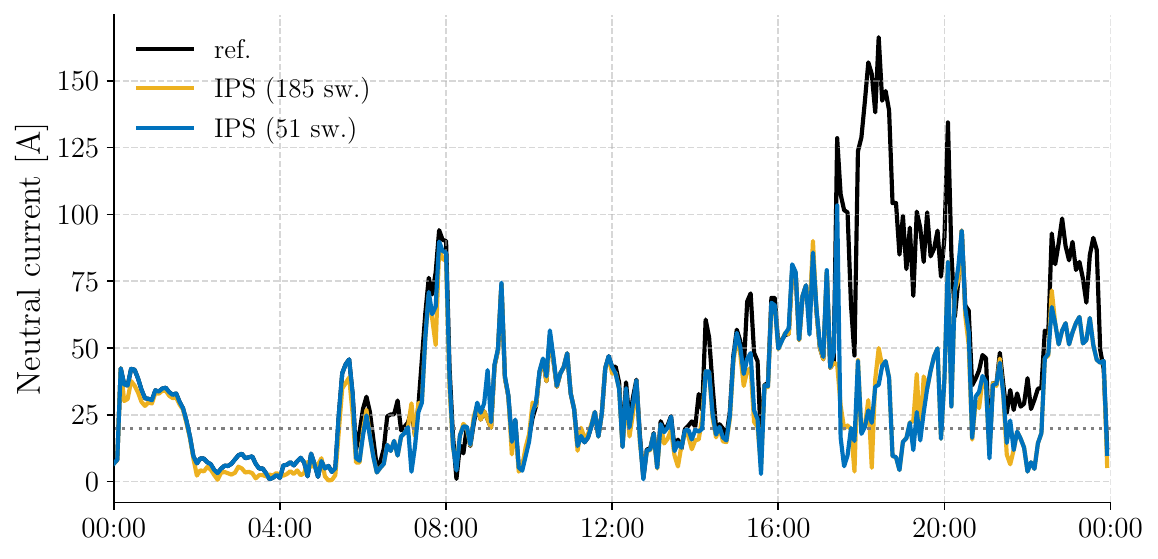}
	\caption{Max.\ neutral current at the substation for Ntwk.\,Fluv.\,Ckt-2.}
    \label{fig:6_2}
\end{figure}

Similarly, the results for Ntwk.\,Fluv.\,Ckt-2 (\autoref{fig:6_2}) display the same trend, with the maximum neutral current reduced by $44\%$ for the unconstrained approach compared with $38\%$ for the constrained approach, while the corresponding reduction in switching operations again amounts to approximately $70\%$. \autoref{tab:6_1_Comparison} gives an overview of the resulting gains for both networks.

Accordingly, in terms of voltage assessment, two metrics are considered: the average unbalance factor ($\mathrm{AUF}$) across all load buses and the maximum voltage unbalance factor $\mathrm{VUF}$. The $\mathrm{AUF}$ is computed as the deviation between the extremities of the phase-to-neutral voltages, relative to the average voltage at each load bus $k$:
\begin{equation}
    \label{eq:6_auf}
    \mathrm{AUF} = \frac{1}{|\mathcal{N}^{k}|} \frac{1}{|\mathcal{T}|} \sum_{k \in \mathcal{N}^{k}}  \sum_{t \in \mathcal{T}}\frac{\left(U_{k,t}^{\max}-U_{k,t}^{\min}\right)}{U_{k,t}^{\mathrm{avg}}} \cdot 100\%
\end{equation}
whilst the maximum voltage unbalance factor is defined as the substation's ratio between the negative-sequence and the positive-sequence voltage at timestep $t$,
\begin{equation}
    \label{eq:6_vuf}
    \mathrm{VUF} = \max_{t \in \mathcal{T}} \frac{|U^{\mathrm{sub}}_{\mathrm{neg},t}|}{|U^{\mathrm{sub}}_{\mathrm{pos},t}|} \cdot 100\%
\end{equation}
Finally, the total losses are computed as the sum of the active power losses across all lines in the network,
\begin{equation}
    \label{eq:6_losses}
    E^{\mathrm{loss}} = \sum_{t \in \mathcal{T}} \sum_{l \in \mathcal{L}} P_{l,t}^{\mathrm{loss}}  \cdot \Delta t
\end{equation}
where $P_l^{\mathrm{loss}}$ denotes the active power losses in line $l$ at time step $t$.

\begin{table}[htbp]
	\begin{threeparttable}
		\caption{Resulting neutral current reduction for Ntwk.\,Fluv.\,Ckt-1 and Ckt-2, considering both the unconstrained and the constrained IPS approach.}
		\label{tab:6_1_Comparison}
        \footnotesize%
		\begin{tabular*}{\linewidth}{@{}p{0.21\linewidth}p{0.09\linewidth}p{0.11\linewidth}p{0.11\linewidth}p{0.075\linewidth}p{0.075\linewidth}p{0.12\linewidth}@{}}
			\toprule
            & \textbf{Sw.\ ops.} & $I^\mathrm{sub,\max}_{n}$ & $\tilde{I}^\mathrm{sub}_{n}$ & $\mathrm{AUF}$ & $\mathrm{VUF}$ & $E^{\mathrm{loss}}$ \\
			\midrule
            \rowcolor{gray!10}\multicolumn{7}{l}{\textbf{Ntwk.\,Fluv.\,Ckt-1}} \\
            Reference               & [--]    & $132.97$\,A & $27.81$\,A & $3.32$\% & $0.57$\% & $17.31$\,kWh \\
            IPS (unconstrained)     & $236$   & $71.47$\,A  & $18.75$\,A & $3.27$\% & $0.31$\% & $17.20$\,kWh \\
            IPS (constrained)       & $64$    & $79.84$\,A  & $19.06$\,A & $3.26$\% & $0.34$\% & $17.15$\,kWh \\
            \rowcolor{gray!10}\multicolumn{7}{l}{\textbf{Ntwk.\,Fluv.\,Ckt-2}} \\
            Reference               & [--]    & $166.28$\,A & $42.29$\,A & $4.08$\% & $0.73$\% & $22.51$\,kWh \\
            IPS (unconstrained)     & $185$   & $93.92$\,A  & $28.27$\,A & $3.78$\% & $0.39$\% & $21.60$\,kWh \\
            IPS (constrained)       & $51$    & $103.33$\,A & $29.38$\,A & $3.77$\% & $0.46$\% & $21.37$\,kWh \\
			\bottomrule
		\end{tabular*}
        \end{threeparttable}
\end{table}

\begin{figure}[H]
    \centering
	\includegraphics[width=0.6\textwidth]{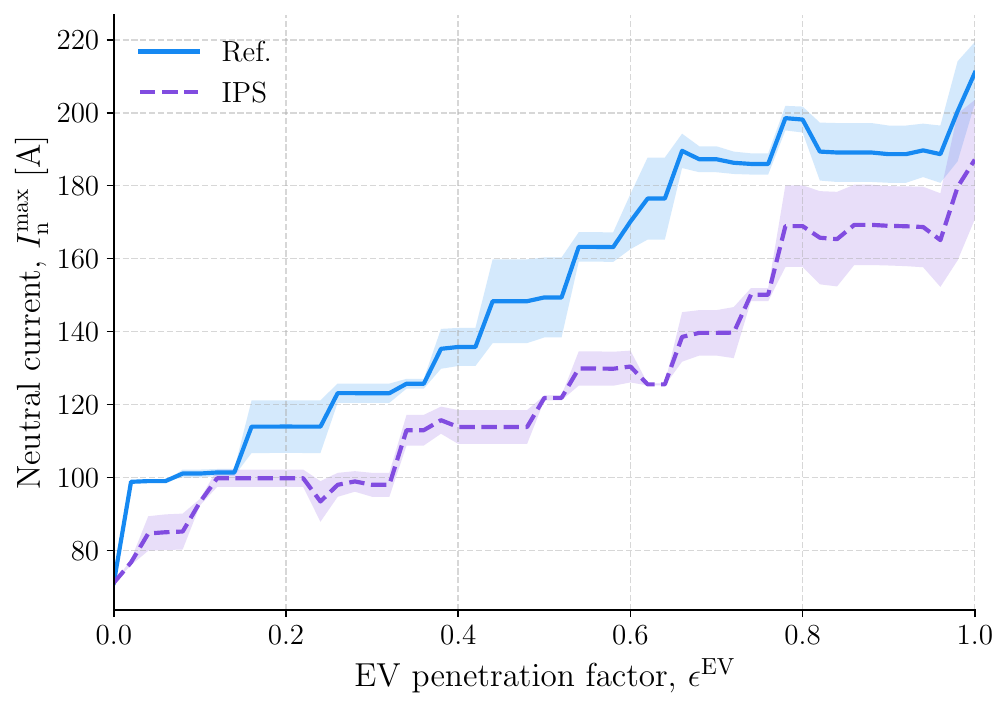}
	\caption{Sample result of the max.\ neutral current for the reference case (solid line) versus the phase balancing approach (dotted line) on Ntwk.\,Fluv.\,Ckt-2 for an EV adoption, $\langle\epsilon^{\mathrm{EV}}\rangle\!\mapsto\!0$--$100\%$.}
	\label{fig:6_3}
\end{figure}

To exemplify the potential neutral current reduction across a stochastic allocation of EVs, let us consider Ntwk.\,Fluv.\,Ckt-2, where an MC simulation is performed for $\langle\epsilon^{\mathrm{EV}}\rangle\!\mapsto\!0$--$100\%$; the resulting neutral current improvement is shown in \autoref{fig:6_3}. Due to the stochastic nature of the allocation, the resulting gains vary strongly depending on the EV placement. Nevertheless, a clear linear trend validates the effectiveness of the dynamic phase balancing (even for a restricted candidate set, i.e.\ $N_{\mathrm{cand}}=5$).

\subsection[Impact on probabilistic hosting capacity]{\texorpdfstring{\hlc[yellow!40]{Impact on probabilistic hosting capacity}}{Impact on probabilistic hosting capacity}}\label{sec:6_prob_HC}
The numerical examples above quantify the benefit of IPS for a single LCT allocation. To assess whether this benefit translates into additional HC, the probabilistic HC framework of \autoref{chap:chapter_5} is repeated with the phase balancing controller of \autoref{sec:6_formulation} acting on every snapshot. The assessment again considers Ntwk.\,Fluv.\,Ckt-1 and Ckt-2, comprising $91$ and $113$ delivery points, of which $65$ and $76$ are single-phase, respectively (cf.\ \autoref{tab:ntwk_comparison}). For each MC draw, $\{s^{[m]}\}_{m=1}^{M}\leftarrow M\!=\!500$, a random order of end-users is drawn and the penetration level is swept from none up to full adoption, $\langle\epsilon^{\text{LCT}}\rangle\!\mapsto\!0$--$100\%$. Similar to \autoref{fig:5_3}, each LCT operates at its rated power, whilst all dwellings draw an identical, fixed load to isolate the effect of the LCT allocation. The reference case and the IPS case share the same random draws, such that any separation between the resulting stochastic HC curves is attributable to dynamic phase balancing alone. In line with \autoref{chap:chapter_5}, both LCT are assessed independently, i.e.\ each scenario considers a single LCT type without co-adoption of the other: the PV scenario is evaluated against the upper voltage limit $u_{+}$, and the EV scenario against the lower voltage limit $u_{-}$.

Compared with the time-series setting of the previous section, two adjustments are made: (i) since the LCT allocation is itself the random variable, the candidate set can no longer be ranked a priori through Eq.~\eqref{eq:6_1}; instead, the phase switching devices are assumed to be deployed together with the LCT, i.e.\ the first $N_{\mathrm{cand}}$ single-phase adopters of each MC draw are equipped with a device; and (ii) the adoption sweep replaces the time axis \textemdash\ the phase assignment is carried over from one adoption level to the next, such that the switching penalty $w_{s}$ remains meaningful, and is reset to its as-built configuration at the start of each MC iteration. Given that $N_{\mathrm{cand}}$ extends up to all single-phase end-users, the exhaustive search over $3^{N_{\mathrm{cand}}}$ assignments is replaced by a greedy search.

\begin{figure}[H]
    \centering
    \begin{subfigure}[t]{\textwidth}
        \centering
        \includegraphics[width=0.6\linewidth]{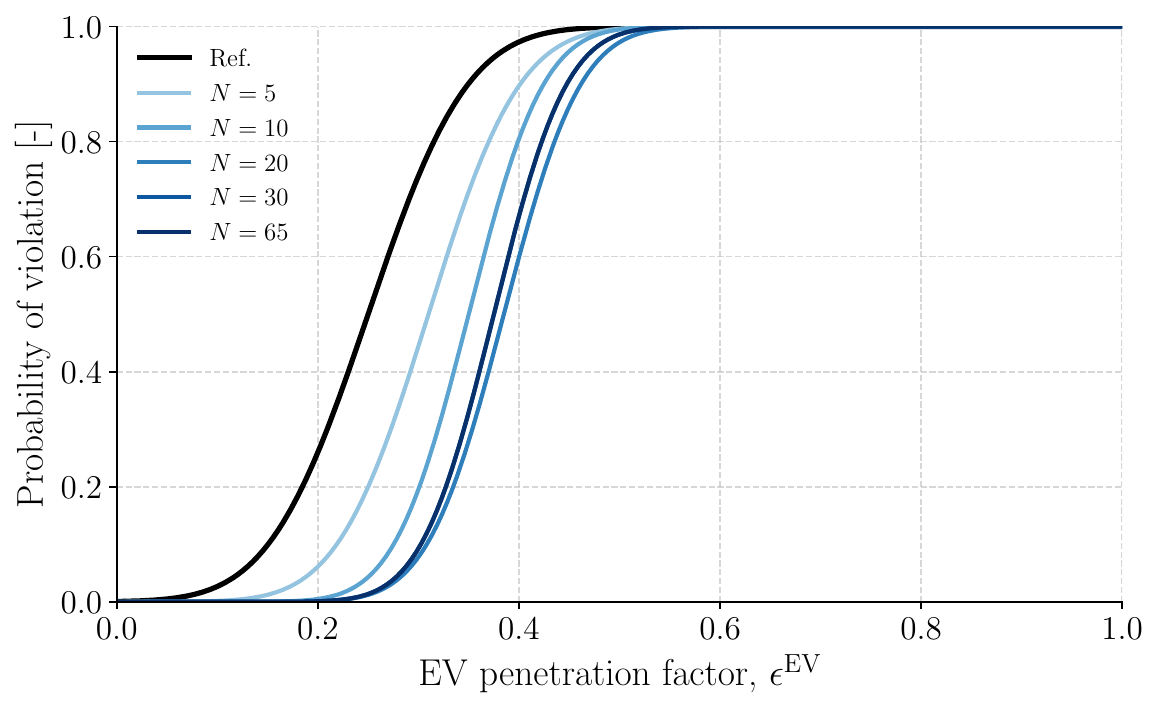}
        \caption{Fitted curves for Ntwk.\,Fluv.\,Ckt-1.}
        \label{fig:6_ProbHC_ckt1_ev}
    \end{subfigure}
    ~
    \begin{subfigure}[t]{\textwidth}
        \centering
        \includegraphics[width=0.6\linewidth]{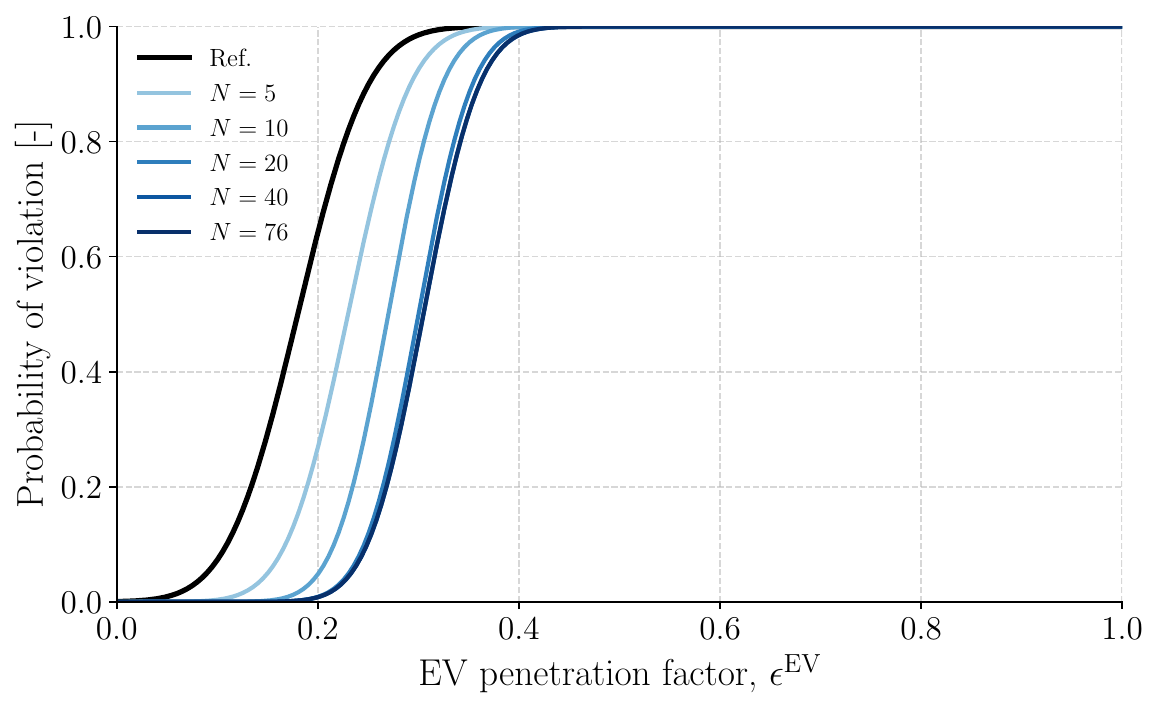}
        \caption{Fitted curves for Ntwk.\,Fluv.\,Ckt-2.}
        \label{fig:6_ProbHC_ckt2_ev}
    \end{subfigure}
    \caption[Influence of dynamic phase balancing on the HC curves for the $\langle\epsilon^{\mathrm{EV}}\rangle\!\mapsto\!0$--$100\%$ sweep.]{Probabilistic HC curve for the $\langle\epsilon^{\mathrm{EV}}\rangle\!\mapsto\!0$--$100\%$ sweep. The reference case (\textbf{black}) is compared with dynamic phase balancing for different numbers of candidate devices $N_{\mathrm{cand}}$, denoted by $N$ in the legend.}
    \label{fig:6_ProbHC_EV}
\end{figure}

For the EV scenario, \autoref{fig:6_ProbHC_EV} shows that phase balancing shifts the HC curve towards higher penetration levels, whilst its slope steepens only moderately. With only $N_{\mathrm{cand}}=5$ devices, $\Lambda_{50}$ increases from $25\%$ to $31\%$ for Ntwk.\,Fluv.\,Ckt-1 and from $18\%$ to $23\%$ for Ntwk.\,Fluv.\,Ckt-2 (cf.\ \autoref{tab:6_ProbHC_ckt1} and~\ref{tab:6_ProbHC_ckt2}). This shift, however, saturates beyond $N_{\mathrm{cand}}=20$, where the curves coincide at $\Lambda_{50}\!\approx\!38\%$ (Ckt-1) and $\Lambda_{50}\!\approx\!31\%$ (Ckt-2). At this point, the feeder is effectively balanced, and the remaining undervoltages originate from the aggregate loading \textemdash\ which phase switching cannot alleviate. Accordingly, the spread between $\Lambda_{0}$ and $\Lambda_{100}$ narrows only from $48$ to $35$\%pt.\ (Ckt-1) and from $34$ to $27$\%pt.\ (Ckt-2): IPS delays the onset of violations. In both networks, a violation becomes certain beyond $\langle\epsilon^{\mathrm{EV}}\rangle\!\approx\!45\%$, irrespective of the number of devices.

\begin{figure}[htbp]
    \centering
    \begin{subfigure}[t]{\textwidth}
        \centering
        \includegraphics[width=0.6\linewidth]{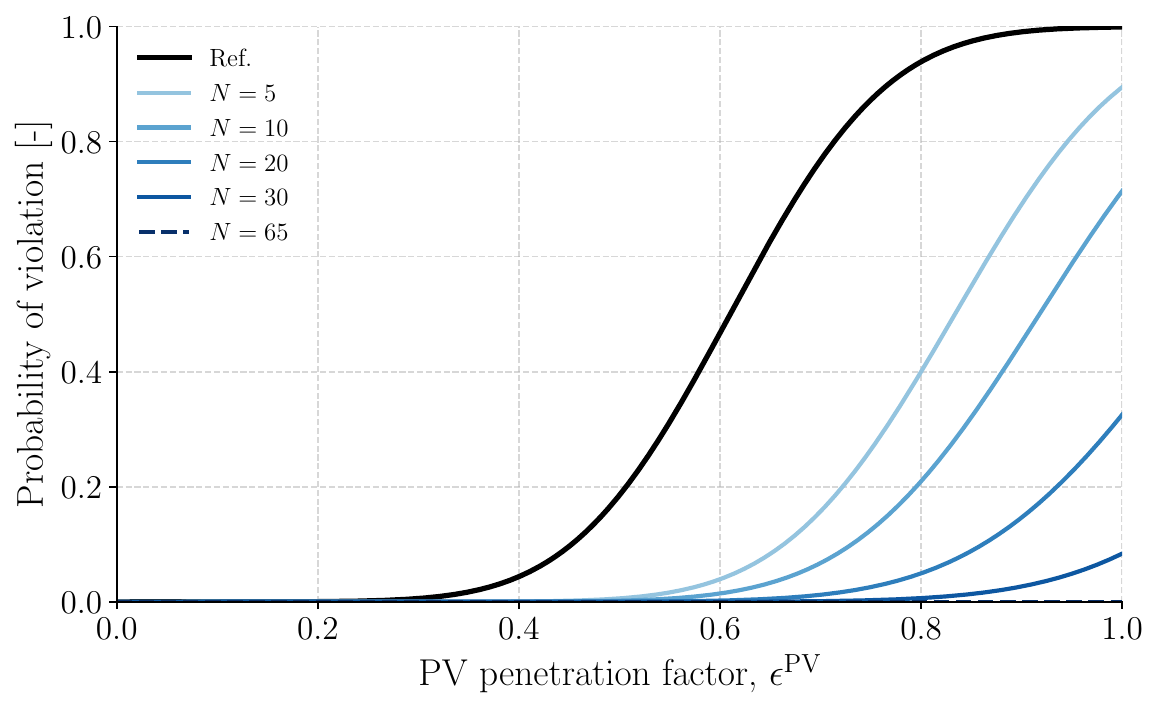}
        \caption{Fitted curves for Ntwk.\,Fluv.\,Ckt-1.}
        \label{fig:6_ProbHC_ckt1_pv}
    \end{subfigure}
    ~
    \begin{subfigure}[t]{\textwidth}
        \centering
        \includegraphics[width=0.6\linewidth]{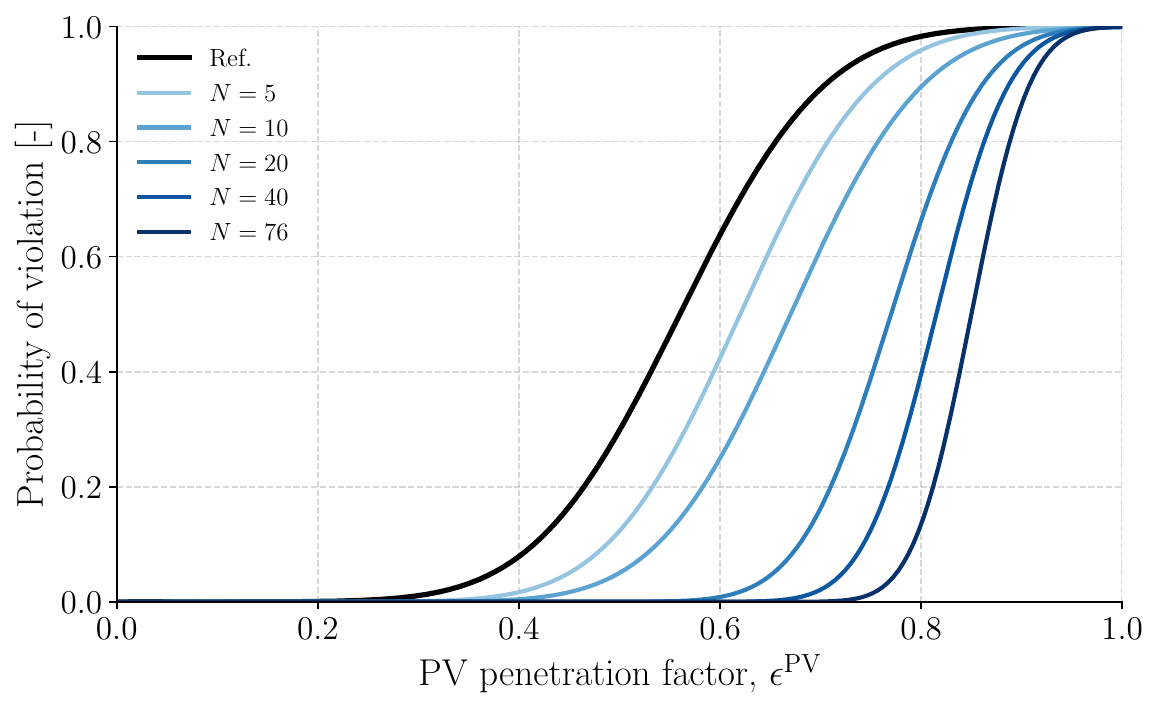}
        \caption{Fitted curves for Ntwk.\,Fluv.\,Ckt-2.}
        \label{fig:6_ProbHC_ckt2_pv}
    \end{subfigure}
    \caption[Influence of dynamic phase balancing on the HC curves for the $\langle\epsilon^{\mathrm{PV}}\rangle\!\mapsto\!0$--$100\%$ sweep.]{Probabilistic HC curve for the $\langle\epsilon^{\mathrm{PV}}\rangle\!\mapsto\!0$--$100\%$ sweep. The reference case (\textbf{black}) is compared with dynamic phase balancing for different numbers of candidate devices $N_{\mathrm{cand}}$, denoted by $N$ in the legend. Note that the dashed line for $N_{\mathrm{cand}}=65$ in (a) coincides with the horizontal axis, as no overvoltage is recorded in any iteration.}
    \label{fig:6_ProbHC_PV}
\end{figure}

In the PV scenario, individual phase balancing not only shifts the HC curve but also alters its slope (\autoref{fig:6_ProbHC_PV}), whereby the shift is considerably larger than for EVs (which can be attributed to the lower power ratings). For Ntwk.\,Fluv.\,Ckt-1 (see \autoref{fig:6_ProbHC_ckt1_pv}), five devices already shift $\Lambda_{50}$ from $61\%$ to $83\%$ (i.e. a $22$\% point increase), whilst for Ntwk.\,Fluv.\,Ckt-2 (\autoref{fig:6_ProbHC_ckt2_pv}), $\Lambda_{50}$ increases progressively from $56\%$ in the reference case to $62\%$, for $N_{\mathrm{cand}}=5$.

Notably, the HC curves also steepen as $N_{\mathrm{cand}}$ increases. Recalling that the slope reveals the penetration range over which the violation probability increases most rapidly (cf.\ \autoref{chap:chapter_5}), the spread between $\Lambda_{0}$ and $\Lambda_{100}$ for Ckt-2.\ narrows from $70$\%pt.\ in the reference case to $29$\%pt.\ for $N_{\mathrm{cand}}=76$. Without IPS, the HC curve depends strongly on which end-users adopt PV and on their phase connection, whilst dynamic phase balancing effectively removes this dependence, so that the outcome is predominantly determined by the number of PV adopters rather than their allocation. Hence, the HC becomes not only higher but also more predictable \textemdash\ a relevant property for DSOs targeting low $\Lambda_p$-values for long-term capacity planning. Nevertheless, a violation remains certain at full adoption for $N_{\mathrm{cand}}\!\geq\!20$ ($\Lambda_{100}\!=\!100\%$), indicating that Ntwk.\,Fluv.\,Ckt-2 is ultimately bounded by its balanced voltage rise.

For Ntwk.\,Fluv.\,Ckt-1, the shift is such that most of the HC curve lies beyond full adoption, i.e.\ $\Lambda_{50}\!>\!100\%$ for $N_{\mathrm{cand}}\!\geq\!20$ (extrapolated, cf.\ \autoref{tab:6_ProbHC_ckt1}). The probability of an overvoltage at full adoption decreases from certainty in the reference case to $90\%$, $72\%$, $33\%$ and $8\%$ for $N_{\mathrm{cand}}=5$, $10$, $20$ and $30$, respectively. With every single-phase adopter equipped ($N_{\mathrm{cand}}=65$), no overvoltage is recorded in any MC draw. Hence, in contrast to Ntwk.\,Fluv.\,Ckt-2, the overvoltages on this feeder are driven by phase imbalance rather than by the aggregate reverse power flow.

\begin{figure}[htbp]
    \centering
	\includegraphics[width=0.6\textwidth]{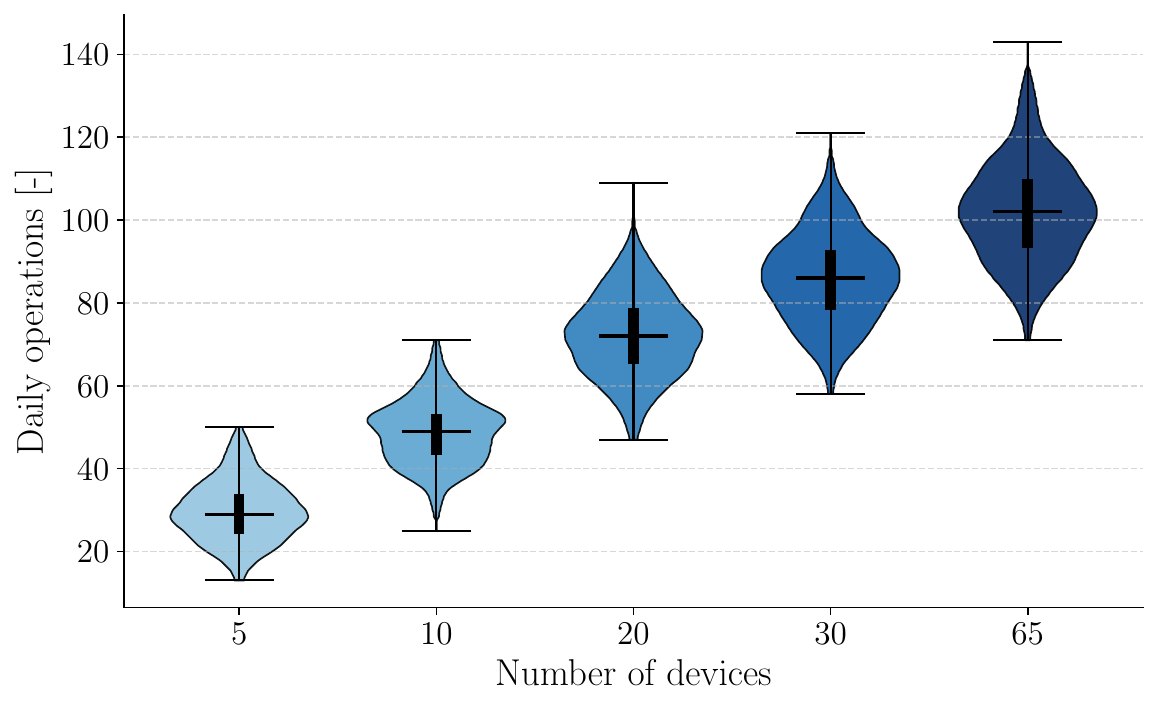}
	\caption[Distribution of switching operations for the $\langle\epsilon^{\mathrm{PV}}\rangle\!\mapsto\!0$--$100\%$ sweep.]{Distribution of the switching operations per MC iteration against the number of candidate devices, $N_{\mathrm{cand}}$, for the $\langle\epsilon^{\mathrm{PV}}\rangle\!\mapsto\!0$--$100\%$ sweep on Ntwk.\,Fluv.\,Ckt-1: $\{s^{[m]}\}_{m=1}^{M}$, with $M\!=\!500$. Line: median; thick bar: interquartile range; whiskers: $\min$ and $\max$.}
	\label{fig:6_ProbHC_ckt1_pv_no_ops}
\end{figure}

The corresponding switching effort, for the PV scenario on Ntwk.\,Fluv.\,Ckt-1, is shown in \autoref{fig:6_ProbHC_ckt1_pv_no_ops}. The median number of switching operations per iteration, accumulated over the entire adoption sweep, increases from $29$ for $N_{\mathrm{cand}}=5$ to $102$ for $N_{\mathrm{cand}}=65$. The effort thus grows considerably slower than the number of devices: a thirteenfold increase in devices results in a three-and-a-half-fold increase in operations, i.e.\ from approximately six to fewer than two operations per device. \autoref{tab:6_ProbHC_ckt1} and \autoref{tab:6_ProbHC_ckt2} summarise the $\min$, $\max$ and $50$\% violation probability levels, switching operations and computation time for both scenarios on Ntwk.\,Fluv.\,Ckt-1 and Ckt-2, respectively. 

Notwithstanding these gains, the proposed approach relies on dedicated switching hardware at the point of connection. Alternatively, the phase selection policy could be embedded within the LCT's inverter or charger. Such inverter-based balancing would not only avoid an additional device, but would also allocate the responsibility for resolving the imbalance more equitably, namely to the LCT owners. This, however, presupposes a three-phase connection, as only then can the LCT itself redistribute its power across the phases; for single-phase dwellings, a dedicated switching device remains indispensable.

\begin{figure}[htbp]
    \centering
    \begin{subfigure}[t]{\textwidth}
        \centering
        \includegraphics[width=0.6\linewidth]{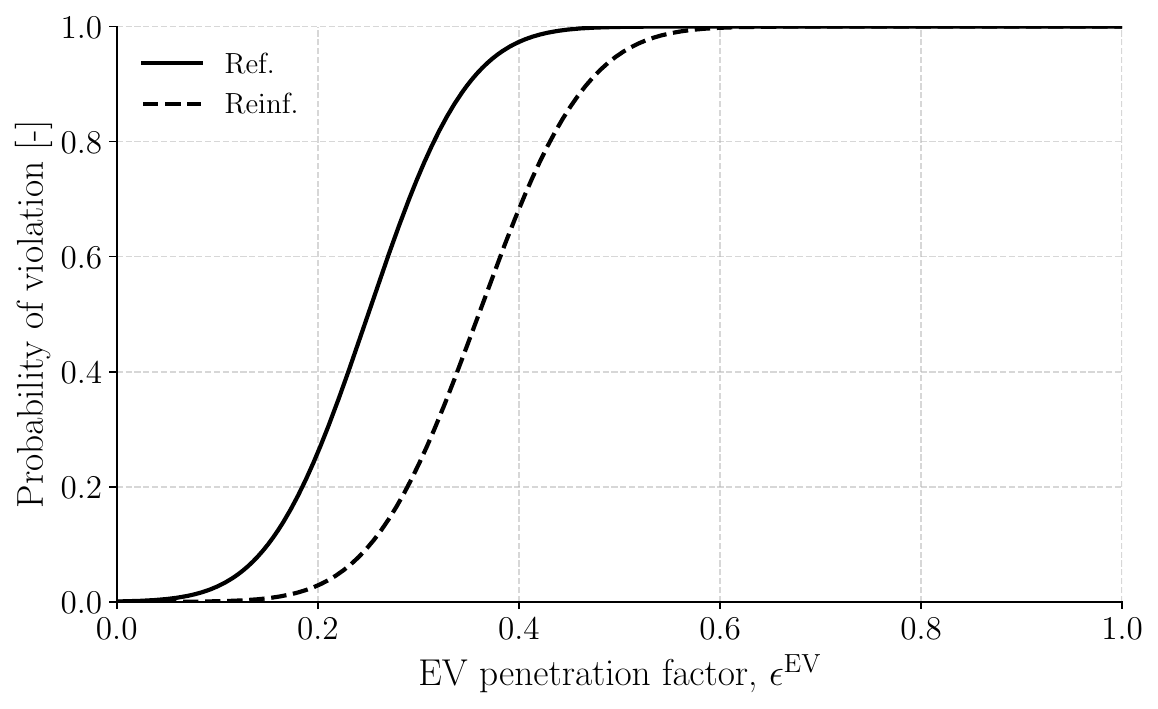}
        \caption{Ntwk.\,Fluv.\,Ckt-1.}
        \label{fig:6_reinf_ckt1_ev}
    \end{subfigure}
    ~
    \begin{subfigure}[t]{\textwidth}
        \centering
        \includegraphics[width=0.6\linewidth]{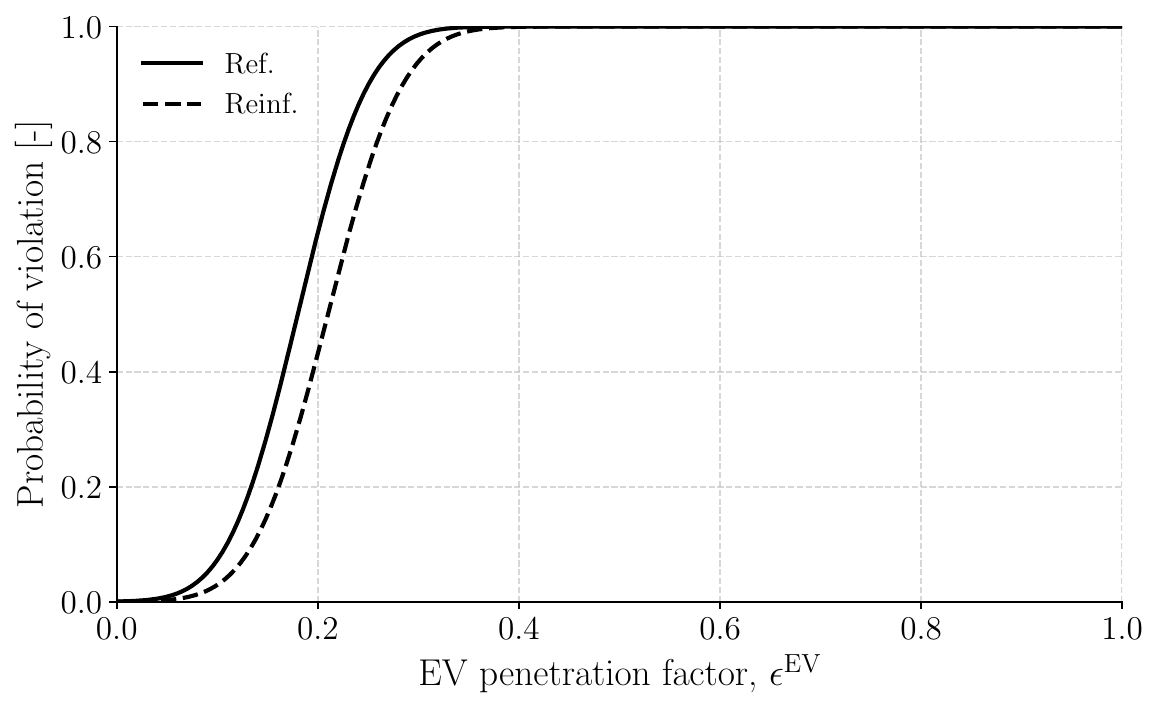}
        \caption{Ntwk.\,Fluv.\,Ckt-2.}
        \label{fig:6_reinf_ckt2_ev}
    \end{subfigure}
    \caption[Influence of grid reinforcement on the HC curves for the $\langle\epsilon^{\mathrm{EV}}\rangle\!\mapsto\!0$--$100\%$ sweep.]{Probabilistic HC curve for the $\langle\epsilon^{\mathrm{EV}}\rangle\!\mapsto\!0$--$100\%$ sweep. The reference case (\textbf{black}) is compared with the reinforced case (dashed line).}
    \label{fig:6_ProbHC_reinf}
\end{figure}

To put the gains into perspective, the effect of a conventional grid reinforcement is examined. To this end, the $4{\times}95$\,mm² aluminium distribution cables of Ntwk.\,Fluv.\,Ckt-1 and Ckt-2 are replaced by $4{\times}150$\,mm² cables, covering about $64\%$ and $36\%$ of the cable length, respectively. In the PV scenario, this reinforcement removes the risk of overvoltage entirely, as no violation is recorded in any MC draw on either network. For the EV scenario, by contrast, the gain is limited (\autoref{fig:6_ProbHC_reinf}), as only part of the feeder is reinforced while the higher-rated EV chargers load it more heavily. For Ntwk.\,Fluv.\,Ckt-1 (\autoref{fig:6_reinf_ckt1_ev}), $\Lambda_{50}$ increases from $25\%$ to $36\%$ ($+11$\%pt.), comparable to ten IPS devices ($+10$\%pt.), yet below the $+14$\%pt.\ attained with twenty (cf.\ \autoref{tab:6_ProbHC_ckt1}). 

For Ntwk.\,Fluv.\,Ckt-2 (\autoref{fig:6_reinf_ckt2_ev}), where a smaller share of the cable length is reinforced, $\Lambda_{50}$ increases only from $18\%$ to $21\%$ ($+3$\%pt.), which falls short of the $+5$\%pt.\ already obtained with five IPS devices (cf.\ \autoref{tab:6_ProbHC_ckt2}). It should be noted, however, that the remaining cable sections are left unaltered, since replacing every cable would be extremely labour-intensive in practice. The reinforcement considered here should therefore be regarded as indicative rather than as a realistic reinforcement plan, the design of which ought to be evaluated by the DSO's grid planners, accounting for e.g.\ the age and condition of the existing cables, the excavation costs and the anticipated load growth.

Taken together, these results confirm that a restricted candidate set captures a substantial share of the attainable gain, in line with the diminishing returns observed in \autoref{fig:6_candidates}, yet the appropriate number of devices depends on the limiting phenomenon. For demand-driven undervoltage the benefit is exhausted at around $20$ devices, whereas for generation-driven overvoltage each additional device continues to defer the onset of violations. For the considered circuits, and compared with a partial cable reinforcement, a limited number of devices attains a similar (Ckt-1) or even larger (Ckt-2) gain for EVs, whereas for PV the reinforcement removes overvoltages altogether, which IPS only achieves on Ckt-1 and with every single-phase adopter equipped. Phase balancing therefore constitutes an effective means of increasing the PV hosting capacity, while for EV integration it defers, but does not remove, the need for complementary measures. 

\begin{table}[htbp]
	\centering
	\begin{threeparttable}
		\caption[Probabilistic HC of Ntwk.\,Fluv.\,Ckt-1 for an increasing number of candidate devices and grid reinforcement.]{Probabilistic HC of Ntwk.\,Fluv.\,Ckt-1 for various $N_{\mathrm{cand}}$; the reinforced case is shown in \textcolor{gray}{grey}.}
		\label{tab:6_ProbHC_ckt1}
		\footnotesize
        \begin{tabular*}{\linewidth}{@{}p{0.13\linewidth}p{0.12\linewidth}p{0.1\linewidth}p{0.085\linewidth}p{0.115\linewidth}p{0.12\linewidth}p{0.12\linewidth}@{}}
			\toprule
			$N_{\mathrm{cand}}$ & \textbf{Sw.\ ops.} & $\Lambda_{0}$ & $\Lambda_{50}$ & $\Lambda_{100}$ & $\Delta\Lambda_{50}$ & \textbf{Runtime} $(\ttimes\!10^{3}\,s)$ \\
			\midrule
            \rowcolor{gray!10}\multicolumn{7}{l}{\textbf{PV adoption}} \\
			{[--]} (Ref.) & [--] & $23$\% & $61$\% & $99$\% & [--] & $0.37$ \\
			$5$  & $14\,866$ & $44$\% & $83$\% & $>100$\% & $+22$\%pt & $2.76$ \\
			$10$ & $24\,332$ & $51$\% & $92$\% & $>100$\% & $+31$\%pt & $4.91$ \\
			$20$ & $36\,122$ & $60$\% & $107$\% & $>100$\% & $+47$\%pt & $9.34$ \\
			$30$ & $42\,951$ & $73$\% & $124$\% & $>100$\% & $+64$\%pt & $13.65$ \\
			$65$ & $50\,910$ & $>100$\% & --\tnote{$^\dagger$} & $>100$\% & --\tnote{$^\dagger$} & $21.46$ \\
			\midrule
			\rowcolor{gray!10}\multicolumn{7}{l}{\textbf{EV adoption}} \\
			{[--]} (Ref.) & [--] & $1$\% & $25$\% & $49$\% & [--] & $0.62$ \\
			$5$  & $14\,313$ & $9$\%  & $31$\% & $53$\% & $+6$\%pt  & $3.16$ \\
			$10$ & $24\,774$ & $17$\% & $35$\% & $53$\% & $+10$\%pt & $6.25$ \\
			$20$ & $28\,879$ & $20$\% & $39$\% & $57$\% & $+14$\%pt & $10.07$ \\
			$30$ & $46\,844$ & $20$\% & $38$\% & $55$\% & $+13$\%pt & $16.19$ \\
			$65$ & $54\,730$ & $20$\% & $38$\% & $55$\% & $+13$\%pt & $20.77$ \\
			\textcolor{gray}{[--] (Reinf.)} & {\textcolor{gray}{[--]}} & \textcolor{gray}{\textit{$10$\%}} & \textcolor{gray}{\textit{$36$\%}} & \textcolor{gray}{\textit{$62$\%}} & \textcolor{gray}{$+11$\%pt}  & \textcolor{gray}{$0.62$} \\
			\bottomrule
		\end{tabular*}
		\begin{tablenotes}\footnotesize
			\item Values $>100\%$ are extrapolated from the fitted curve; $\Delta\Lambda_{50}$ is relative to the Ref.\ case.
			\item[$^\dagger$] No overvoltage is recorded in any iteration.
		\end{tablenotes}
	\end{threeparttable}
\end{table}

\begin{table}[htbp]
	\centering
	\begin{threeparttable}
		\caption[Probabilistic HC of Ntwk.\,Fluv.\,Ckt-2 for an increasing number of candidate devices and grid reinforcement.]{Probabilistic HC of Ntwk.\,Fluv.\,Ckt-2 for various $N_{\mathrm{cand}}$; the reinforced case is shown in \textcolor{gray}{grey}.}
		\label{tab:6_ProbHC_ckt2}
		\footnotesize
		\begin{tabular*}{\linewidth}{@{}p{0.13\linewidth}p{0.12\linewidth}p{0.1\linewidth}p{0.085\linewidth}p{0.115\linewidth}p{0.12\linewidth}p{0.12\linewidth}@{}}
			\toprule
			$N_{\mathrm{cand}}$ & \textbf{Sw.\ ops.} & $\Lambda_{0}$ & $\Lambda_{50}$ & $\Lambda_{100}$ & $\Delta\Lambda_{50}$ & \textbf{Runtime} $(\ttimes\!10^{3}\,s)$ \\
			\midrule
			\rowcolor{gray!10}\multicolumn{7}{l}{\textbf{PV adoption}} \\
			{[--]} (Ref.) & [--] & $21$\% & $56$\% & $91$\% & [--] & $0.38$ \\
			$5$  & $14\,423$ & $30$\% & $62$\% & $94$\%  & $+6$\%pt  & $4.90$ \\
			$10$ & $25\,801$ & $35$\% & $67$\% & $99$\%  & $+11$\%pt & $10.27$ \\
			$20$ & $41\,898$ & $55$\% & $77$\% & $100$\% & $+21$\%pt & $15.05$ \\
			$40$ & $59\,217$ & $64$\% & $82$\% & $>100$\% & $+26$\%pt & $26.54$ \\
			$76$ & $67\,469$ & $71$\% & $85$\% & $>100$\% & $+29$\%pt & $63.11$ \\
			\midrule
			\rowcolor{gray!10}\multicolumn{7}{l}{\textbf{EV adoption}} \\
			{[--]} (Ref.) & [--] & $1$\% & $18$\% & $35$\% & [--] & $0.57$ \\
			$5$  & $14\,684$ & $8$\%  & $23$\% & $38$\% & $+5$\%pt  & $4.77$ \\
			$10$ & $26\,277$ & $14$\% & $27$\% & $40$\% & $+9$\%pt  & $9.31$ \\
			$20$ & $42\,871$ & $17$\% & $30$\% & $43$\% & $+12$\%pt & $21.42$ \\
			$40$ & $57\,481$ & $17$\% & $31$\% & $44$\% & $+13$\%pt & $37.67$ \\
			$76$ & $63\,104$ & $17$\% & $31$\% & $44$\% & $+13$\%pt & $46.35$ \\
			\textcolor{gray}{[--] (Reinf.)} & \textcolor{gray}{[--]} & \textcolor{gray}{\textit{$3$\%}} & \textcolor{gray}{\textit{$21$\%}} & \textcolor{gray}{\textit{$39$\%}} & \textcolor{gray}{$+3$\%pt}  & \textcolor{gray}{$0.61$} \\
			\bottomrule
		\end{tabular*}
	\end{threeparttable}
\end{table}
\clearpage

\section{Smart meter-based rebalancing}\label{sec:6_smart_meter}
\begin{figure}[htbp]
    \centering
	\includegraphics[width=0.6\textwidth]{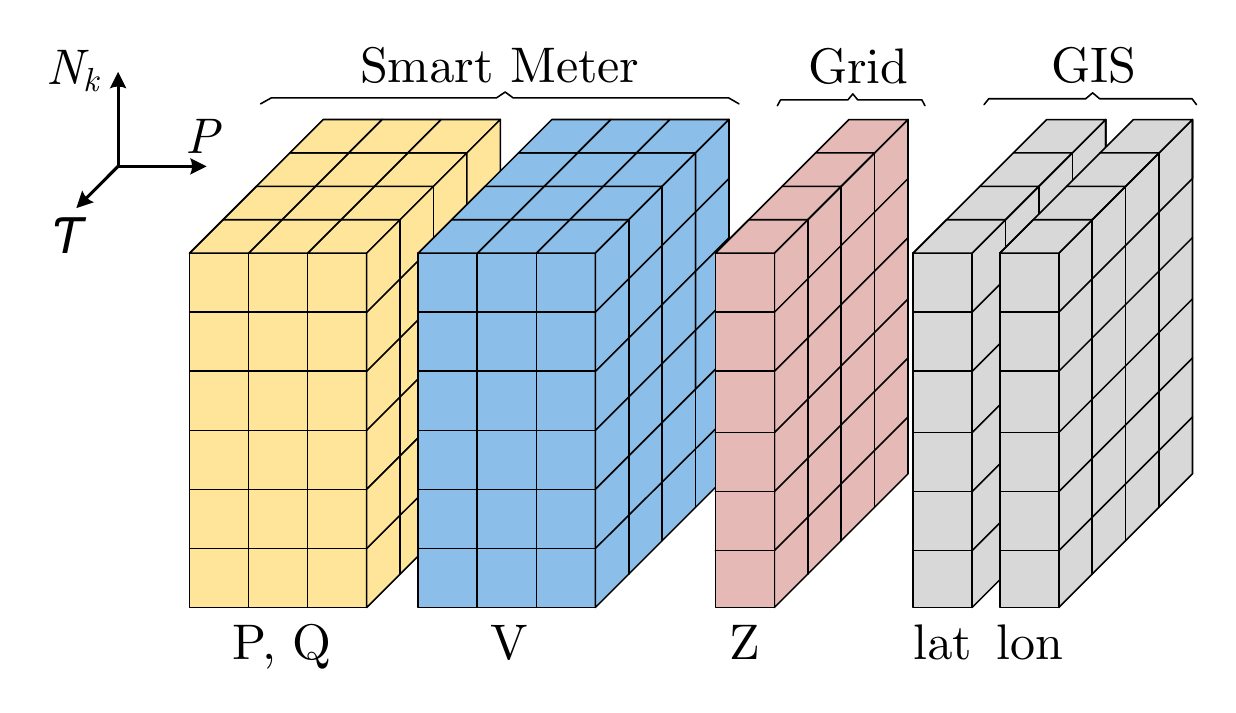}
	\caption[Illustrative representation of the datasets used by utilities.]{Illustrative representation of the datasets used by utilities: nodal data provided by SMs (left), grid impedance (centre) and GIS data (right).}
	\label{fig:6_4}
\end{figure}

Accurate hosting capacity analysis or location-based assessment of the network's vulnerability relies on different data sources, ranging from GIS-based information (including cable impedance models) to time-dependent features such as consumption patterns as shown in \autoref{fig:6_4}. Network operators, however, commonly lack accurate GIS information~\cite{Guzman2018}, or even accurate impedance models for their networks~\cite{ran2015}, meaning such models are not always reliable. Alongside the digitalisation of the energy sector, discussed in \autoref{chap:chapter_2}, AMI and SMs increasingly offer the opportunity to monitor end-users' interaction with the network. This opens new perspectives for DSOs, who can consequently identify the available HC of their networks in near-real time~\cite{wong2017}. In the absence of detailed network models, the question arises whether operational data (i.e.\ SM data) could be leveraged to provide a proxy for the phase balancing approach. This is exactly what this section addresses by presenting a proof-of-concept approach to mitigating neutral current imbalance (which is correlated to voltage imbalance).
\\
 To achieve this, an approximation is introduced to emulate a phase reassignment by simulating power transfer to a neighbouring dwelling. Although existing research covers data-driven methodologies to identify and/or reconstruct grid topology, few studies have applied these techniques to dynamic phase balancing. In what comes next, a concise approach is therefore proposed that reduces phase imbalance by re-phasing dwellings through correlation and regression models applied to SM data. This approximation is then benchmarked on Ntwk.\,Fluv.\,Ckt-1 for scenarios with EVs, i.e.\ $s^{[m]}\mapsto \langle\epsilon^{\mathrm{EV}}\rangle\in\{25,50,75,100\}\%$, showcasing its effectiveness in relieving neutral current imbalance and voltage congestion. In essence, this section examines whether the IPS can be operated from SM data alone, in the absence of a grid model.

The outcome of this section was first presented at the 2023 IEEE ISGT Europe Conference~\cite{Cleenwerck2023bis}: \textit{\textcolor{gray}{R. Cleenwerck, et al. ``Smart Meter-Based Re-Phasing for Voltage Imbalance Enhancement Through Topology Reconstruction'', 2023 IEEE PES Innovative Smart Grid Technologies Europe (ISGT Europe), Grenoble, France, 23-26 Oct 2023, pp. 1-5.}}
The subsequent paragraphs are adaptations of this paper, whilst the methodology has since been extended to align with the formulation of \autoref{sec:6_concept}, i.e.\ the $5$-minute resolution, the candidate search, the triggering condition of Eq.~\eqref{eq:6_4}, and additionally, an intraday switching schedule subject to a switching penalty.

\subsection{Methodology}
A ranking-based phase reassignment heuristic is presented to reduce voltage imbalance and thereby, increase the probabilistic HC ($\Lambda_p$) of an LVDN. The proposed methodology is threefold, (i) first the network topology is reconstructed using a hierarchical agglomerative clustering algorithm to identify feeders, whilst phase connectivity is obtained from the signed voltage sensitivities; (ii) second, regression models are trained to forecast the influence of LCTs, hence flagging instances of over- and/or undervoltage; lastly (iii) based on the aforementioned, a greedy heuristic ranks dwellings by their marginal contribution to the forecast voltage excursions and to the phase imbalance, equips the $N_{\mathrm{cand}}$ highest-ranked dwellings with an IPS, and derives for each device an intraday switching schedule that minimises a data-driven counterpart of Eq.~\eqref{eq:6_3}. Within this section, the term `phase swap' denotes the elementary operation of reassigning a single dwelling to another phase, whilst `re-phasing' refers to the overall procedure. The objective is to evaluate the feasibility of a data-driven reassigning method.

To analyse the influence of LCTs on a radial LVDN, let us introduce the branch flow model Eq.~\eqref{eq:6_bf1}--\eqref{eq:6_bf3} with $P_{k,t}$ and $Q_{k,t}$ denoting the active and reactive power exchange at load bus $k\in\mathcal{N}^k$ and time step $t\in\mathcal{T}$. By virtue of the radial topology, each load bus $k$ is fed from a unique upstream (parent) bus $i$ through the line $(i,k)\in\mathcal{L}$, whilst $\mathcal{D}_{k}\subseteq\mathcal{N}^{k}$ collects the load buses immediately downstream of $k$. Throughout, a single bus subscript denotes a nodal quantity and a bus-pair subscript a branch quantity, i.e.\ $P_{k,t}$ is the power exchanged at bus $k$, whereas $P_{ik,t}$ is the power flowing from bus $i$ to bus $k$. The branch flow equations are then defined as~\cite{Farivar2013}:
\begin{equation}
    \label{eq:6_bf1}
    P_{k,t} = P_{ik,t} - r_{ik}\,\ell_{ik,t} - \sum_{j \in \mathcal{D}_{k}} P_{kj,t}, \qquad \forall k \in \mathcal{N}^{k},\ t \in \mathcal{T}
\end{equation}
\begin{equation}
    \label{eq:6_bf2}
    Q_{k,t} = Q_{ik,t} - x_{ik}\,\ell_{ik,t} - \sum_{j \in \mathcal{D}_{k}} Q_{kj,t}, \qquad \forall k \in \mathcal{N}^{k},\ t \in \mathcal{T}
\end{equation}
\begin{equation}
    \label{eq:6_bf3}
    U_{k,t}^{2} = U_{i,t}^{2} - 2\left(r_{ik} P_{ik,t} + x_{ik} Q_{ik,t}\right) + \left(r_{ik}^{2}+x_{ik}^{2}\right)\ell_{ik,t}, \qquad \forall k \in \mathcal{N}^{k},\ t \in \mathcal{T}
\end{equation}
with $r_{ik}$ and $x_{ik}$ the resistance and reactance of line $(i,k)$, and $\ell_{ik,t}$ the squared current magnitude of that line at time step $t$; $P_{ik,t}$ and $Q_{ik,t}$ denote the active and reactive power flowing from bus $i$ to bus $k$, respectively. However, if the network parameters ($r_{ik}, x_{ik}$) are unknown, this method cannot be applied. Alternatively, this is achieved using operational data (limited to nodal voltage and power values).

Eq.~\eqref{eq:6_bf3} forms the basis of the data-driven model developed hereafter. In LVDNs, the loss term $\left(r_{ik}^{2}+x_{ik}^{2}\right)\ell_{ik,t}$ is small relative to the voltage drop across the line; neglecting it yields the linearised branch flow (LinDistFlow) relaxation, under which the squared nodal voltage becomes an affine function of the nodal active and reactive power exchanges. This affinity justifies reducing the model to a multiple regression problem in which the composite sensitivity of the voltage at bus $k$ to the power exchange at every other load bus is derived from SM data. Since the profiles of neighbouring dwellings are strongly collinear, an L2-regularised (Ridge) regression is adopted, which stabilises the coefficients that are subsequently interpreted for the topology reconstruction. Accordingly, a multivariable Ridge regression is fitted per load bus and takes the form
\begin{equation}
    \label{eq:6_linreg}
    \begin{aligned}
        \hat{U}_{k,t} &= \alpha_{k,0} + \sum_{j \in \mathcal{N}^k} \boldsymbol{\alpha}_{k,j}^{\intercal}\,\mathring{\boldsymbol{w}}_{j,t} + e_{k,t}, \qquad \forall k \in \mathcal{N}^k,\ t \in \mathcal{T}\\[4pt]
        &\text{with} \quad \mathring{\boldsymbol{w}}_{j,t}= \left[\mathring{P}_{j,t},\ \mathring{Q}_{j,t}\right]^{\intercal} \in \mathbb{R}^{2}
    \end{aligned}
\end{equation}
in which $\hat{U}_{k,t}$ denotes the predicted voltage at dwelling $k$, time step $t$, approximating the measured (dependent) variable $U_{k,t}$. Let $\alpha_{k,0}\in\mathbb{R}$ be the intercept term of the model fitted for bus $k$; $\boldsymbol{\alpha}_{k,j}\in\mathbb{R}^{2}$ the regression coefficients weighting the influence of bus $j$ on bus $k$; $e_{k,t}$ the error term; and $\mathring{\boldsymbol{w}}_{j,t}$ the feature vector comprising the independent variables $\mathring{P}_{j,t}$ and $\mathring{Q}_{j,t}$. Note that a separate model is trained for every load bus $k$, whose regressors span all load buses $j\in\mathcal{N}^{k}$; collecting the resulting coefficients row-wise yields a sensitivity matrix $\boldsymbol{A}\in\mathbb{R}^{N_k \times 2N_k}$, with $N_k = \left\lvert\mathcal{N}^{k}\right\rvert$, which acts as the data-driven surrogate for the (unknown) impedance matrix. Prior to fitting, all independent variables are normalised such that $\{\mathring{P}_{k,t}, \mathring{Q}_{k,t}\} \in [0,1]$.

The training horizon consists of one representative day per month at a $5$-minute resolution, i.e.\ $12\times288$ samples per dwelling, emulating a year of SM recordings. To avoid overfitting, $K$-fold cross-validation is applied and the models are evaluated by quantifying the root mean square error (RMSE) on the held-out folds. Let $\hat{U}_{k,t}$ be the predicted voltage for dwelling $k$ and $U_{k,t}$ the corresponding true value at time step $t$. The accuracy of the model fitted for a single load bus $k$, assessed over $\left\lvert\mathcal{T}\right\rvert$ observations, is then given by
\begin{equation}
    \label{eq:6_rmse_k}
    \mathrm{RMSE}_{k} = \sqrt{\frac{1}{\left\lvert\mathcal{T}\right\rvert}\sum_{t \in \mathcal{T}}\left(\hat{U}_{k,t} - U_{k,t}\right)^{2}}, \qquad \forall k \in \mathcal{N}^{k}
\end{equation}

\subsection*{Feeder partitioning problem}
First, unstructured smart meter data must be partitioned into clusters, with each cluster representing a distinct feeder. In this work, the SM data is considered to originate from the same substation. By virtue of this, electrically neighbouring dwellings are considered to be strongly correlated, whilst dwellings connected to the same phase on a different feeder, will exhibit a deterioration in voltage pattern due to the increase in line impedance. To achieve this partitioning, we adopt the method proposed by Zaragoza \textit{et al.}~\cite{Zaragoza2021} which introduces a hierarchical clustering algorithm. Groups of dwellings are recursively clustered according to their pairwise distance. This iterative process excludes dwellings that cause a correlation deterioration and groups the remaining dwellings into a set of clusters $\mathcal{K}$. Given a SM dataset containing power and the corresponding voltage profile of each dwelling (i.e.\ here a SM coverage of 100\% is anticipated), let $\mathbf{X}\in\mathbb{R}^{N_k \times N_k}$ denote the Pearson correlation matrix of the nodal voltages. Its entries are defined, for any pair of load buses $i,j\in\mathcal{N}^{k}$ with $i \neq j$, as:
\begin{equation}
\label{eq:6_pearson}
X_{ij} = \mathbf{corr}\!\left(U_{i}, U_{j}\right) = \frac{\displaystyle\sum_{t\in\mathcal{T}}\left(U_{i,t} - \tilde{U}_{i}\right)\left(U_{j,t} - \tilde{U}_{j}\right)}{\sqrt{\displaystyle\sum_{t\in\mathcal{T}}\left(U_{i,t} - \tilde{U}_{i}\right)^{2}}\ \sqrt{\displaystyle\sum_{t\in\mathcal{T}}\left(U_{j,t} - \tilde{U}_{j}\right)^{2}}}
\end{equation}
in which $\tilde{U}_{i}$ and $\tilde{U}_{j}$ denote the mean voltage of load buses $i$ and $j$ over the horizon $\mathcal{T}$, such that the correlation $X_{ij}\in[-1,1]$, whilst $X_{ii}=1$ by construction. Accordingly, the number of clusters can be retrieved and be used as a hyperparameter. The correlation matrix is subsequently converted into a distance matrix $\mathbf{D}\in\mathbb{R}^{N_k \times N_k}$, whose entries follow element-wise as:
\begin{equation}
\label{eq:6_distance}
d_{ij} = 1 - X_{ij}, \qquad \forall i,j \in \mathcal{N}^{k}
\end{equation}
so that $d_{ij}\in[0,2]$, with $d_{ij}=0$ for perfectly correlated voltage profiles. This correlation distance is retained for the candidate selection within the re-phasing heuristic further on, whilst the partitioning itself operates on an analogous distance derived from the sensitivity matrix $\boldsymbol{A}$ of Eq.~\eqref{eq:6_linreg}. As the operational dataset used here retains active power only, the feature vector reduces to a single regressor per bus (cf.\ the validation framework below), so that $\boldsymbol{A}$ collapses to the square $N_k\times N_k$ form and its symmetric part $\boldsymbol{S}=1/2 \cdot\left(\boldsymbol{A}+\boldsymbol{A}^{\intercal}\right)$, which enforces $S_{ij}=S_{ji}$, is well-defined. The feeder distance then follows as $d^{\mathrm{feed}}_{ij} = \max_{i',j'}\lvert S_{i'j'}\rvert - \lvert S_{ij}\rvert$, such that strongly mutually sensitive dwellings lie close together, irrespective of the phase to which they are connected. A distance metric between two clusters $g,h\in\mathcal{K}$ is then applied, based on the average linkage between them. The distances between every possible pair of load buses $(i,j)$, with $i\in\mathcal{K}_{g}$ and $j\in\mathcal{K}_{h}$, are computed, such that the hierarchical clustering based on average linkage yields:
\begin{equation}
\label{eq:6_linkage}
\xi_{gh} = \frac{1}{N_{g}\,N_{h}} \sum_{i \in \mathcal{K}_{g}} \sum_{j \in \mathcal{K}_{h}} d^{\mathrm{feed}}_{ij}, \qquad \forall g,h \in \mathcal{K}
\end{equation}
where $\mathcal{K}_{g},\mathcal{K}_{h}\subseteq\mathcal{N}^{k}$ are the sets of load buses belonging to clusters $g$ and $h$, respectively; and $N_{g}=\lvert\mathcal{K}_{g}\rvert$ and $N_{h}=\lvert\mathcal{K}_{h}\rvert$ are their cardinalities. Initially, each load bus forms its own cluster (bottom-up approach); at each iteration, the pair of clusters with minimum distance $\xi_{gh}$ is merged into a new cluster $\mathcal{K}_{m} = \mathcal{K}_{g} \cup \mathcal{K}_{h}$, until all load buses fall into a single cluster. Let $\mathcal{K}$ denote the resulting set of clusters.

The resulting partition is assessed against the true feeder assignment through a permutation-matched accuracy, whereby the anonymous cluster labels are optimally assigned to the physical feeders, complemented by the adjusted Rand index. 

\subsection*{Phase identification}
Similarly, the sensitivity matrix provides a suitable means of discerning phase connections~\cite{Olivier2018}. A power exchange reduces the voltage of dwellings on the same phase, whilst raising that of dwellings on the other phases through the shared neutral conductor; the sign of the mutual sensitivity thus separates the phases. Accordingly, a second hierarchical clustering, now on the signed distance $d^{\phi}_{ij} = S_{ij} - \min_{i',j'} S_{i'j'}$, is applied within each cluster $\mathcal{K}_{g}$, partitioning its single-phase dwellings into three phase groups. Note that the identified groups are anonymous: the method recovers which dwellings share a phase, not the physical phase label ($a$, $b$ or $c$) itself \textemdash\ a limitation without consequence for the re-phasing heuristic, which only requires relative phase membership. It should be noted, however, that the accuracy of the feeder partitioning and phase identification can be affected by factors such as missing data or unmetered loads, synchronisation between smart meters and/or AMI, the sample resolution, or line losses across the grid~\cite{Watson2016} which are all excluded from this proof-of-concept.

\subsection*{Identification of violating dwellings}
Once the grid topology is reconstructed and the phase connections are re-established, we adopt the voltage forecasting approach defined from Eq.~\eqref{eq:6_linreg} to identify the SM where grid violations are observed, by superimposing LCT profiles (e.g.\ PV generation or EV charging profiles) on top of the load profiles. The operational constraints are those introduced in \autoref{chap:chapter_5}, here restricted to the voltage band and evaluated on the forecast voltage $\hat{U}_{k,t}$, such that $\mathcal{G}_{k,t}\!\left(s^{[m]}\right) \leq 0$ indicates compliance at load bus $k$ and time step $t$ under scenario $s^{[m]}$. To hedge against the surrogate error, the voltage band ($u_{-}$, $u_{+}$) is tightened by a forecast-uncertainty margin on either side, sized to the cross-validated RMSE of Eq.~\eqref{eq:6_rmse_k}. The instantaneous violations (at the $5$-minute resolution) entering the heuristic are counted against this tightened band, such that a schedule accepted on the forecast remains compliant under the true voltages. The number of violations across the network for a given scenario, can be expressed as:
\begin{equation}
\label{eq:6_violation_tot}
v^{\mathrm{tot}}\!\left(s^{[m]}\right) = \sum_{k \in \mathcal{N}^{k}} \sum_{t \in \mathcal{T}} \mathbb{1}\!\left[\mathcal{G}_{k,t}\!\left(s^{[m]}\right) > 0\right]
\end{equation}
where $v^{\mathrm{tot}}$ aggregates both the under- and overvoltage occurrences ($u_{-},\ u_{+}$).

\subsection*{Re-phasing heuristic}
To mitigate voltage violations, the objective is defined as the minimisation of Eq.~\eqref{eq:6_violation_tot}, achieved by transferring the power profile from one dwelling to a neighbouring dwelling connected to a different phase ($\phi{\in}\left\{a,b,c\right\}$) within their respective cluster ($\mathcal{K}_{g}$). In analogy with Eq.~\eqref{eq:6_4}, a phase swap is only considered when its feeder-head neutral current exceeds $I_{\mathrm{th}}$, or when a violation is forecast within it. Since an exhaustive enumeration of all phase permutations within a cluster scales as $3^{N_{g}}$, and is therefore intractable, a greedy, ranking-based heuristic is adopted instead. 

First, the marginal contribution of each dwelling $k$ to the violations observed within its cluster is quantified through a leave-one-out sensitivity, obtained by setting its net power to zero and re-evaluating the number of remaining violations,
\begin{equation}
\label{eq:6_marginal}
\Delta v_{k}\!\left(s^{[m]}\right) = \max\left\{0,\ v^{0}_{g} - v^{\neg k}_{g}\right\}, \qquad \forall k \in \mathcal{K}_{g}
\end{equation}
where $v^{0}_{g}$ denotes the baseline number of violations within cluster $g$, and $v^{\neg k}_{g}$ the number of violations obtained once the power pattern of dwelling $k$ is nullified. Since nullifying dwelling $k$ may itself induce violations elsewhere, e.g.~through the neutral-point shift on the other phases, the difference is clipped at zero, such that $\Delta v_{k}\geq 0$ holds by construction and dwellings mitigating rather than causing violations do not contribute to the ranking. The most interfering dwelling is the one exhibiting the largest value. This score is the data-driven counterpart of the cumulative impact score $\psi_{k}$ of Eq.~\eqref{eq:6_1}, which is instead derived from a model-based power flow; here, $\psi_{k}$ is likewise evaluated through the neutral current proxy $\check{I}^{\,g}_{n,t}$, and its cluster-normalised value $\mathring{\psi}_{k}\in[0,1]$ supplements the ranking. Sorting the dwellings of all triggered clusters by $\Delta v_{k} + \mathring{\psi}_{k}$ in descending order therefore yields the ordered set $\mathcal{I}$ of re-phasing targets.

The $N_{\mathrm{cand}}$ highest-ranked dwellings $k^{\star}\in\mathcal{I}$ are subsequently equipped with an IPS. For each $k^{\star}$, the candidate set
\begin{equation}
\label{eq:6_candidates}
\mathcal{C}_{g}\!\left(k^{\star}\right) = \left\{\, c \in \mathcal{K}_{g} \cap \mathcal{N}^{1\phi} \ :\ \phi_{c} \neq \phi_{k^{\star}} \,\right\} \ \subseteq\ \mathcal{N}^{k}
\end{equation}
collects the dwellings eligible to receive the power profile of $k^{\star}$, from which one partner is selected per foreign phase group. In order to be eligible, the candidate must be within the same cluster $\mathcal{K}_{g}$; single-phase, i.e.\ $c \in \mathcal{N}^{1\phi}$, with $\mathcal{N}^{1\phi}\subseteq\mathcal{N}^{k}$; and connected to a phase other than that of $k^{\star}$. Among these, the electrically closest candidate is favoured, which is quantified by the correlation distance $d_{k^{\star}c}$, complemented by the $\min$-$\max$ normalised feeder distance $\mathring{d}^{\,\mathrm{feed}}_{k^{\star}c}\in[0,1]$ to preclude pairing dwellings at opposite ends of the feeder:
\begin{equation}
\label{eq:6_argmin}
c^{\star} = \operatorname*{argmin}_{c\,\in\,\mathcal{C}_{g}(k^{\star})} \ d_{k^{\star}c} + w_{f}\cdot\mathring{d}^{\,\mathrm{feed}}_{k^{\star}c}
\end{equation}
A remark on the implementation of the swap is warranted here. The regression of Eq.~\eqref{eq:6_linreg} maps nodal power exchanges onto nodal voltages, and does not carry the phase connection as an explicit feature; a change of $\phi_{k^{\star}}$ can therefore not be evaluated directly by the surrogate model. Instead, the phase swap is emulated by transferring the power profile of $k^{\star}$ onto the candidate $c^{\star}$ such that $\mathring{\boldsymbol{w}}_{c^{\star}} \gets \mathring{\boldsymbol{w}}_{c^{\star}} + \mathring{\boldsymbol{w}}_{k^{\star}}$ and $\mathring{\boldsymbol{w}}_{k^{\star}} \gets \boldsymbol{0}$.\\
It should be emphasised that this proxy alters both the phase and the electrical position of the load, whereas a physical re-phasing alters the phase alone. The predicted voltage relief is consequently optimistic whenever $c^{\star}$ is located closer to the PCC than $k^{\star}$; this position bias is penalised through $w_{f}$, both in the candidate selection of Eq.~\eqref{eq:6_argmin} and in the schedule cost below.

Rather than committing a single static swap, the intraday schedule of each device is derived by minimising the data-driven counterpart of Eq.~\eqref{eq:6_3}: the forecast violation count on the margin-tightened band takes the place of the squared-hinge penalty, the mean neutral current proxy (weighted by $w_{I_n}$) of $I_{n,t}^{\mathrm{sub}}$, and the switching penalty $w_{s}$ is here accounted for per switching operation; additionally, a foreign phase carries the cost $w_{f}\cdot\mathring{d}^{\,\mathrm{feed}}_{k^{\star}c^{\star}}$. As the device offers at most three positions, the optimal schedule is computed exactly through dynamic programming over the time steps, whereby a device whose schedule never leaves its home phase is discarded. An overview of the complete procedure is given in \autoref{alg:6_1}.
\begin{algorithm}
	\caption{Greedy re-phasing heuristic}
	\label{alg:6_1}
	\begin{algorithmic}[1]
		\Require $\mathring{\boldsymbol{w}}_{k,t}$, $\forall k\in\mathcal{N}^{k},\, t\in\mathcal{T}$; clusters $\mathcal{K}$; phase groups; $N_{\mathrm{cand}}$, $I_{\mathrm{th}}$, $w_{s}$, $w_{I_n}$, $w_{f}$
		\Ensure Device schedules $\left\{\phi_{k^{\star}\!,t}\right\}$
		\\ \textit{Trigger and grid-wide ranking}:
		\For{each cluster $\mathcal{K}_{g}\in\mathcal{K}$}
		\State Calculate the neutral current proxy $\check{I}^{\,g}_{n,t}$ and baseline $v^{0}_{g}(s^{[m]})$
		\If{$\check{I}^{\,g}_{n,t} \leq I_{\mathrm{th}}\ \forall t$ \textbf{and} $v^{0}_{g}(s^{[m]}) = 0$}
		\State \textbf{continue} \Comment{cluster not triggered, Eq.~\eqref{eq:6_4}}
		\EndIf
		\For{each load bus $k \in \mathcal{K}_{g}$}
        \State Nullify the net power of $k$ and recompute the violations
		\State $\mathring{\boldsymbol{w}}_{k}^{\mathrm{tmp}} \gets \mathring{\boldsymbol{w}}_{k}$; \quad $\mathring{\boldsymbol{w}}_{k} \gets \boldsymbol{0}$
		\State $\Delta v_{k}(s^{[m]}) \gets$ $\max\{0,\ v^{0}_{g}(s^{[m]}) - v^{\neg k}_{g}(s^{[m]})\}$, Eq.~\eqref{eq:6_marginal}; \quad calculate $\mathring{\psi}_{k}$
		\State $\mathring{\boldsymbol{w}}_{k} \gets \mathring{\boldsymbol{w}}_{k}^{\mathrm{tmp}}$ \Comment{restore net power}
		\EndFor
		\EndFor
		\State $\mathcal{I} \gets$ dwellings of all triggered clusters, sorted by $\Delta v_{k} + \mathring{\psi}_{k}$ in descending order
		\\ \textit{Device placement and scheduling}:
		\For{$k^{\star} \in \mathcal{I}$, \textbf{until} $\left\lvert k^{\star}\right\rvert=N_{\mathrm{cand}}$}
		\State $c^{\star}_{p} \gets$ partner per foreign phase group $p$, Eq.~\eqref{eq:6_argmin}
		\If{no eligible partner exists}
		\State \textbf{continue} \Comment{no candidate on this subfeeder}
		\EndIf
		\State Calculate the per-time-step cost of the home position
		\For{each foreign phase group $p$}
		\State Try transfer profile $k^{\star}$ onto its partner $c^{\star}_{p}$ \Comment{trial swap}
		\State Evaluate and store the per-time-step cost of position $p$
		\State Undo transfer \Comment{restore}
		\EndFor
		\State $\left\{\phi_{k^{\star}\!,t}\right\} \gets$ schedule minimising the counterpart of Eq.~\eqref{eq:6_3} \Comment{dynamic programming}
		\If{the schedule leaves the home phase}
		\State Commit: transfer $\mathring{\boldsymbol{w}}_{k^{\star}\!,t}$ to $c^{\star}_{p}$ for the scheduled time steps \Comment{swaps compound}
		\EndIf
		\EndFor
	\end{algorithmic}
\end{algorithm}

Note that a committed schedule is retained before the next-ranked dwelling is evaluated, so that the successive devices compound: each is assessed against the surrogate state left by its predecessors, rather than against the original baseline. By construction, a switching operation is thereby only scheduled where the violation and neutral current relief outweighs its penalty $w_{s}$, i.e.\ every switching operation pays for itself.

\subsection{Validation framework}
The validation of the data-driven approach was conducted on Ntwk.\,Fluv.\,Ckt-1, using the $5$-minutely sampled data of the preceding chapters. Note that the data set only contained active power measurements and consequently, the feature vector reduces to $\mathring{\boldsymbol{w}}_{j,t} = \left[\mathring{P}_{j,t}\right] \in \mathbb{R}^{1}$. Consistent with \autoref{sec:6_concept}, the parameters are set to $N_{\mathrm{cand}}=5$, $I_{\mathrm{th}}=20$\,A (here applied to the proxy $\check{I}^{\,g}_{n,t}$). Furthermore, as the operational data is not linked to the studied network, voltage recordings were extracted from an initial power flow using the provided SM measurements and the network model in {\normalsize{\texttt{OpenDSS}}}, allowing a fair comparison of the LVDN's behaviour. The model considers the substation to be supplied via a single infinite source, therefore MV-lines are omitted. Further, active power measurements are aggregated, regardless of whether the dwelling is single- or three-phase. Thus, all three-phase loads are assumed balanced, whereas voltages are extracted per-phase.
\begin{figure}[htbp]
    \centering
    \includegraphics[width=0.8\textwidth]{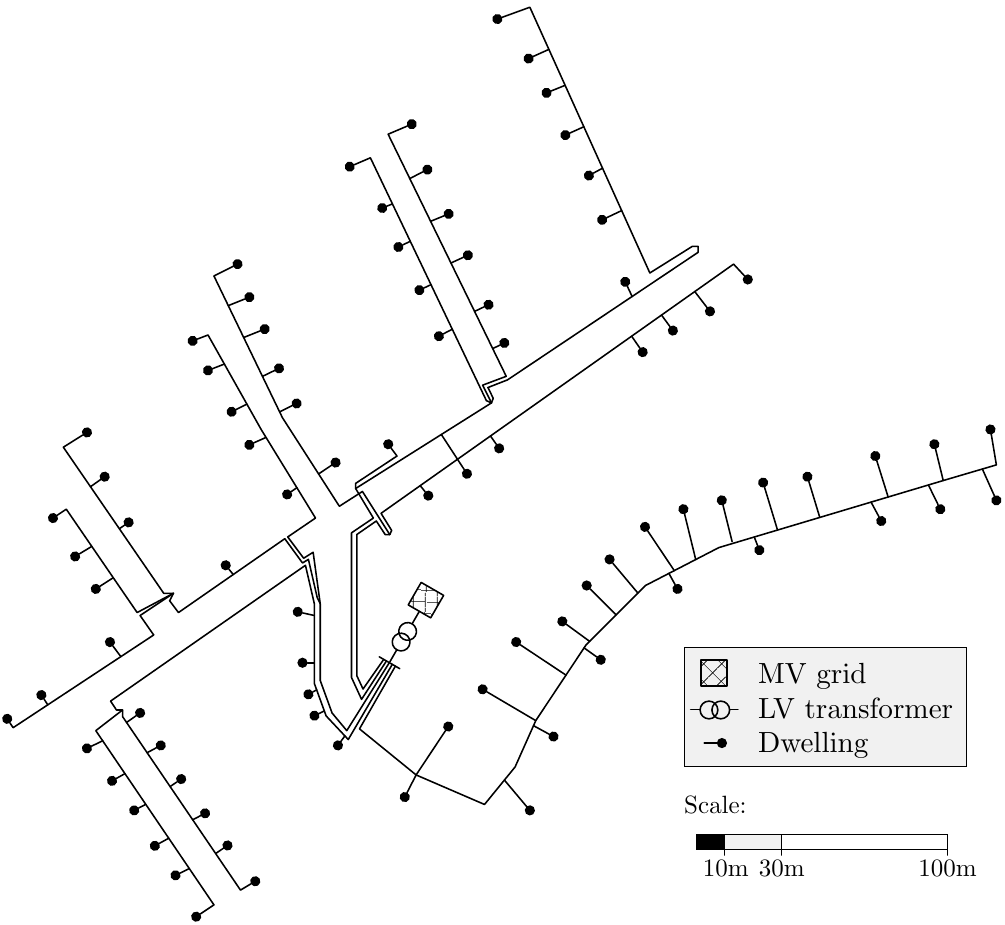}
	\caption{Topology of the Ntwk.\,Fluv.\,Ckt-1, consisting of five feeders.}
	\label{fig:6_5}
\end{figure}
Using the sensitivity-based feeder distance $d^{\mathrm{feed}}_{ij}$, with the number of clusters as a hyperparameter, five distinct clusters are derived for the studied case, matching the real feeders of \autoref{fig:6_5} exactly; the subsequent phase identification likewise recovers the phase membership of all single-phase dwellings. The fitted surrogate attains a cross-validated accuracy of $\mathrm{RMSE}_{k}=0.64$\,V on average ($1.16$\,V at worst). Note that the device schedules derived hereafter rely exclusively on this surrogate; their physical effect is subsequently validated by replaying the schedules as time-varying phase re-assignments in {\normalsize{\texttt{OpenDSS}}}, from which all reported metrics are obtained.
\vfill

\subsection*{Congestion forecast and device scheduling}
\begin{figure}[htbp]
    \centering
    \includegraphics[width=0.75\textwidth]{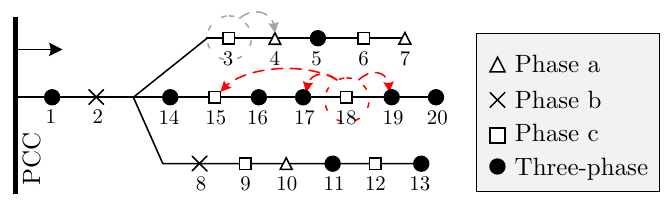}
	\caption{Two potential phase swaps are depicted, where the first option (red) fails to meet the criteria, while the second alternative (grey) corresponds to the qualified phase swap.}
	\label{fig:6_6}
\end{figure}

\begin{figure}[htbp]
    \centering
    \includegraphics[width=0.75\textwidth]{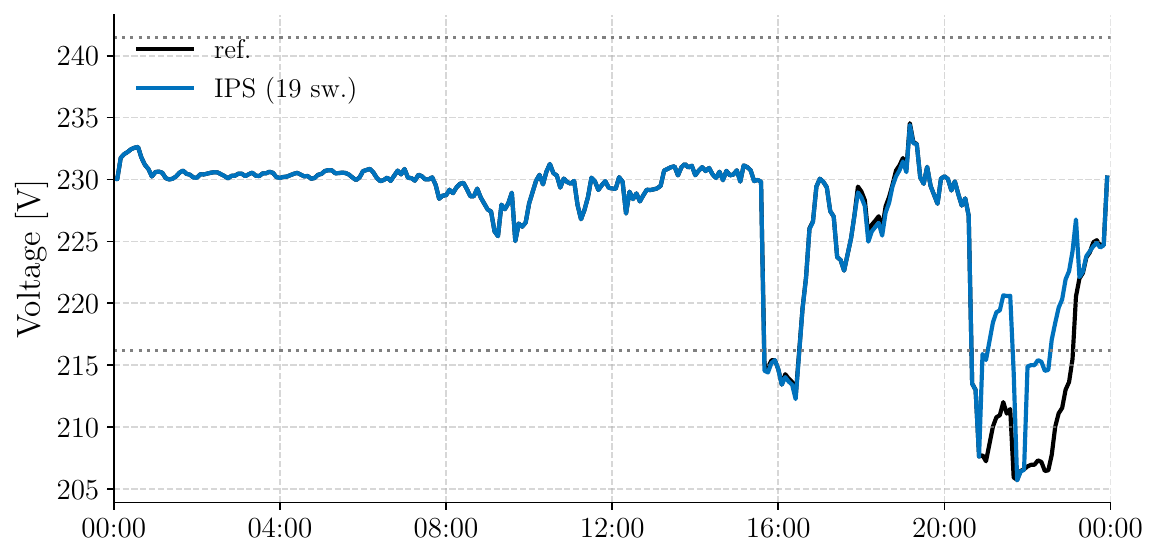}
	\caption{Voltage profile at the most vulnerable load bus, for the ref.\ case (black) and the data-driven IPS (blue), at $\langle\epsilon^{\mathrm{EV}}\rangle=100\%$.}
	\label{fig:6_7}
\end{figure}

To demonstrate the effectiveness of the re-phasing heuristic, the EV adoption is swept over $s^{[m]}:\ \langle\epsilon^{\mathrm{EV}}\rangle\in\{25,50,75,100\}\%$, with EV charging profiles superimposed on the adopters' load profiles. The surrogate forecast tracks the {\normalsize{\texttt{OpenDSS}}} reference with an RMSE growing from $0.84$\,V at $25\%$ to $1.40$\,V at $100\%$ EV adoption, as the scenarios move further away from the training domain. Before turning to the results, \autoref{fig:6_6} illustrates the eligibility constraint of Eq.~\eqref{eq:6_candidates}: the electrically closest option (red) fails the criteria (here a three-phase end-user, excluded from the candidate set) such that the qualified partner (grey), located further along the subfeeder, emulates the foreign phase instead. Where no eligible partner exists within a phase group, that device position is simply unavailable.
For the $100\%$ scenario, $19$ switching operations are monitored. Validated in {\normalsize{\texttt{OpenDSS}}}, the schedules reduce the total number of violations by $30\%$; the maximum neutral current at the substation by $25\%$; and the maximum VUF from $1.33\%$ to $1.04\%$. \autoref{fig:6_7} depicts the voltage at the most vulnerable load bus, where the evening EV charging peak drives a sustained undervoltage; the scheduled interventions lift the profile back towards the permissible band.
\begin{figure}[htbp]
    \centering
    \includegraphics[width=0.75\textwidth]{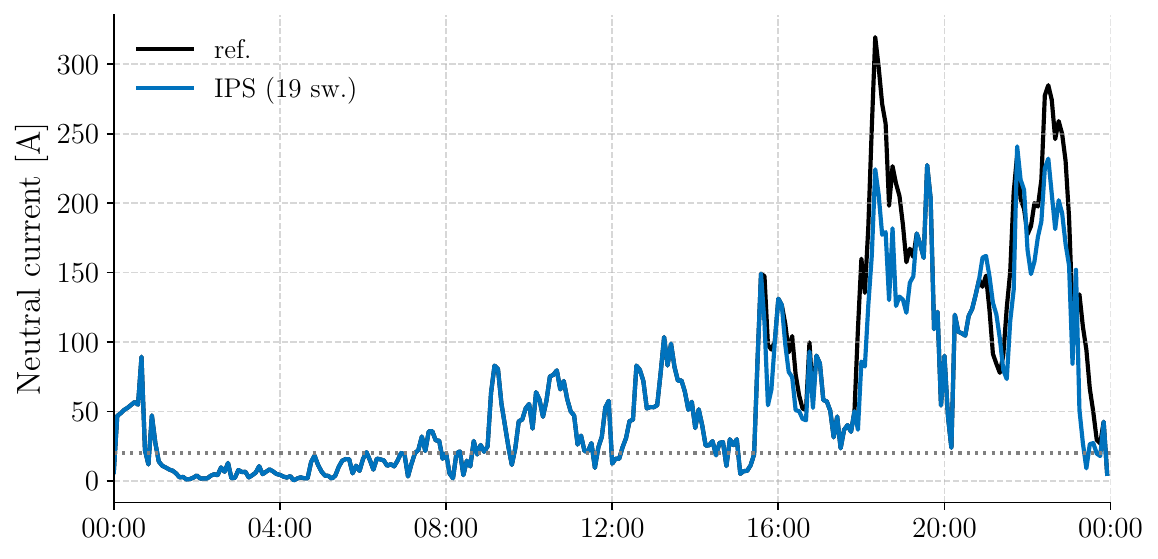}
	\caption{Neutral current at the substation, for the ref.\ case (black) and the data-driven IPS (blue), at $\langle\epsilon^{\mathrm{EV}}\rangle=100\%$, with the threshold $I_{\mathrm{th}}$ (dotted line).}
	\label{fig:6_8}
\end{figure}\\

\begin{figure}[htbp]
    \centering
    \includegraphics[width=0.75\textwidth]{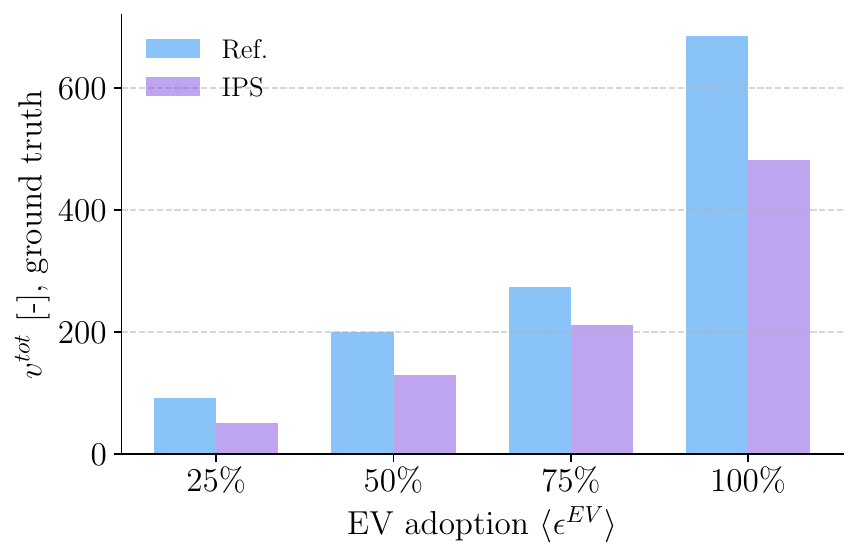}
	\caption[Count of the instantaneous voltage violations ($u_{-}$), for the ref.\ case and the data-driven IPS.]{Count of the instantaneous voltage violations ($u_{-}$), for the ref.\ case and the data-driven IPS. For validation purposes, $v^{\mathrm{tot}}$ is obtained through {\normalsize{\texttt{OpenDSS}}}.}
	\label{fig:6_9}
\end{figure}

The corresponding relief of the substation neutral current is shown in \autoref{fig:6_8}, with the switching activity concentrating in the intervals where the reference trace exceeds $I_{\mathrm{th}}$, in analogy with Eq.~\eqref{eq:6_4}. Finally, \autoref{fig:6_9} gives an overview of the observed number of violations, $v^{\mathrm{tot}}$, before (ref.) and after implementation of the re-phasing heuristic (IPS). At lower adoption levels the same trend holds, albeit with a smaller effort: two to three devices and $8$--$10$ switching operations reduce $v^{\mathrm{tot}}$ by $23$--$45\%$, although the substation neutral current peak remains largely unaffected there, as the schedules are dominated by the violation term rather than by the neutral current proxy.

\subsection{Discussion}
This section presented a proof-of-concept approach to address voltage violations in LVDNs through a smart meter-driven re-phasing heuristic. The proposed methodology combines a data-driven framework to reconstruct the network topology with forecasting techniques to determine the composition of each feeder and identify the interfering dwellings. The resulting solution reduces the total number of voltage violations across the grid, $v^{\mathrm{tot}}$, by deriving intraday switching schedules for the identified dwellings. The case study demonstrated that the approach effectively mitigates voltage congestion within the network and increases the hosting capacity $\Lambda_p$, suggesting that it could offer an economically feasible alternative to voltage imbalance mitigation by reducing the need for grid reinforcements. The robustness of the methodology, particularly in cases where not all smart meter data is available, remains subject to further investigation.

Beyond its standalone merit, the framework developed here supplies the missing data-driven layer for the customer-level mitigation strategy. As set out in \autoref{sec:6_concept}, the allocation of the IPS devices relies on a cumulative impact score $\psi_{k}$, cf.~\eqref{eq:6_1}, which in the absence of smart meter data must be computed from a $24$-hour baseline power flow and therefore yields a sub-optimal candidate set $\mathcal{C}$. The marginal contribution $\Delta v_{k}$ of~\eqref{eq:6_marginal} is precisely the smart meter-based counterpart of that score: both rank the end-users by their individual contribution to the network's imbalance, but $\Delta v_{k}$ is derived from measured behaviour across the full horizon $\mathcal{T}$, rather than from a single representative day. The topology reconstruction and phase identification steps presented above are, in turn, what render such a score computable at all, since the DSO is otherwise unaware of the phase to which each smart meter ID is connected. Taken together, the model-based IPS of \autoref{sec:6_concept} and the data-driven variant of this section thus constitute two implementations of the same trigger--rank--schedule logic, distinguished only by whether the network state is obtained from a power flow model or forecast from smart meter data.

\section{Conclusions}
This chapter formalised the online switching problem solved by the dynamic balancing devices introduced in \autoref{sec:6_concept}, whilst \autoref{sec:6_smart_meter} demonstrated that the same logic can be operated from smart meter data alone, in the absence of an explicit network model. The architecture selects at each control instant the phase permutation that minimises a measure of phase asymmetry, subject to the switching constraints imposed by its hardware. The formulation of this optimisation problem, together with the allocation of the devices across the network, was presented in this chapter, whilst the resulting performance is benchmarked against a conventional cable overlay and a feeder-level alternative in \autoref{chap:chapter_7}.

%% file: Chapters/chapter_7.tex

\chapter{Benchmarking against feeder-level balancing} \label{chap:chapter_7}
\chaptermark{Benchmarking}
\setlength{\epigraphrule}{0pt}
\setlength{\epigraphwidth}{0.6\textwidth}
\epigraph{\flushright\textit{``Why, sir, there is every probability that you will soon be able to tax it!''}}{\textemdash\ Michael Faraday}

\vspace{-2mm}

\section{Introduction}
This chapter extends the framework established in \autoref{chap:chapter_6}, by presenting a comparative assessment of two mitigation strategies: the individual phase switching system (at dwelling level) developed in the previous chapter, against a phase switch system at the LV feeder. The results presented hereafter are based on the following publication, presented during the 2026 CIRED workshop~\cite{Cleenwerck2026bis}: \textit{\textcolor{gray}{R. Cleenwerck, et al. ``Dynamic phase balancing for voltage quality improvement in LV networks: Field trial results'', CIRED 2026 Brussels Workshop, Brussels, Belgium, 9-10 Jun 2026, pp. 1-5.}}\\
R\'{e}my Cleenwerck is the lead author and wrote this paper with input and feedback from the co-authors. Martin Caton (Low Carbon Electric Ltd.) and Peter Lang (UK Power Networks), in particular, contributed to the \hlc[cyan!30]{patented} feeder-level phase switch system, providing the preliminary work and field trial data.

\section{Phase switching devices}
Within this assessment, two dynamic phase balancing architectures are considered, first (i) the phase balancing approach discussed in the previous chapter, which is further denoted as an individual phase switching (IPS) device since it is located at customer level and secondly, (ii) a feeder-level phase switch system (PSS). Both differ in approach, control architecture and operational flexibility. 

\begin{figure}[htbp]
    \centering
    \includegraphics[width=0.65\textwidth]{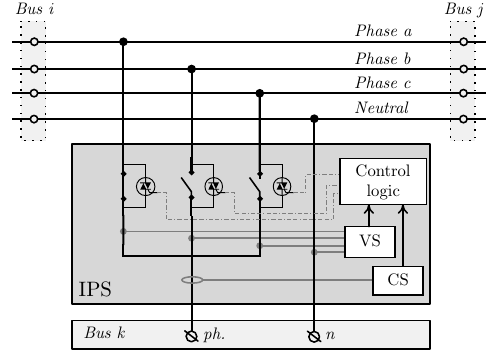}
    \caption[Conceptual representation of the individual phase switching (IPS) device; with VS and CS denoting voltage and current sensors, respectively.]{Conceptual representation of the individual phase switching (IPS) device; with \textbf{VS} and \textbf{CS} denoting voltage and current sensors, respectively.}
    \label{fig:7_1}
\end{figure}

On the one hand, the IPS device can be represented as three single-pole relays, each paralleled by a \hlc[cyan!30]{triac} module, as shown in~\autoref{fig:7_1}, illustration based on~\cite{Kharrazi2021}. \hlc[cyan!30]{The relays carry the steady-state current, whereas the triacs only bridge the break-before-make transfer between phases. It should be noted, however, that the power-electronic design is outside the scope of this research}\footnote{\hlc[cyan!30]{A physical device would also require e.g.\ protection against spurious triggering of the triacs (snubbers, reactors, fuses); and tolerance of the phase jump by converter-interfaced equipment.}}. In contrast to the PSS, the IPS device would operate at the customer interface and could be installed in close proximity of an SM, thereby utilising its local voltage and current measurements. Concurrently, this directly brings the weakness of such a system forward\hlc[cyan!30]{: as multiple IPS devices may be located on the same feeder or within the same LVDN, their switching actions require coordination to prevent excessive or oscillatory switching. Such coordination can either be centralised, i.e.\ at feeder- or substation-level; or decentralised (autonomous)} \cite{Mahmud2016}\hlc[cyan!30]{, whereby each device acts upon its local measurements, but with staggered settings, e.g.~deadbands and/or time delays.}
\clearpage

\begin{figure}[htbp]
    \centering
    \includegraphics[width=0.9\textwidth]{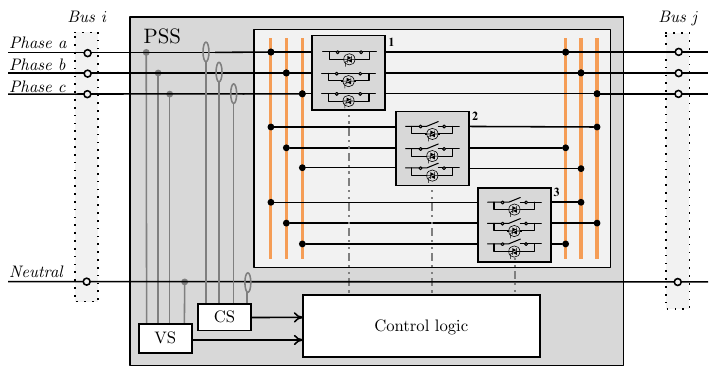}
    \caption[Principle of the phase switch system (PSS); with VS and CS denoting voltage and current sensors, respectively.]{Principle of the phase switch system (PSS); with \textbf{VS} and \textbf{CS} denoting voltage and current sensors, respectively.}
    \label{fig:7_2}
\end{figure}

On the other hand, phase balancing could also be performed at feeder level, which is exactly the principle behind the PSS, cf.~\autoref{fig:7_2}, which consists of a cabinet at feeder level and rebalances the phases of the LV mains. Accordingly, the device operates online by rotating the phase sequence of the LV feeder which supplies all downstream customers simultaneously. In its steady-state configuration, the PSS operates in one of three discrete switch positions, each defined by the closure of a dedicated three-pole contactor while the remaining two three-pole contactors remain open. Each switch position corresponds to a distinct permutation of the three phases supplied to the downstream LV mains. To enable rapid and low-disturbance transitions between configurations, power electronics are connected in parallel with the contactor poles, ensuring continuity of current flow during a phase rotation event. The PSS uses measurements metered in the cabinet and at the outgoing LV feeder at the substation. The embedded control logic determines the optimal phase permutation that minimises phase current asymmetry at feeder level.

\section{Assessment of the different solutions}\label{sec:7_benchmark}
\subsection{Description of the considered use case}
\begin{figure}[H]
    \centering
    \includegraphics[width=\textwidth]{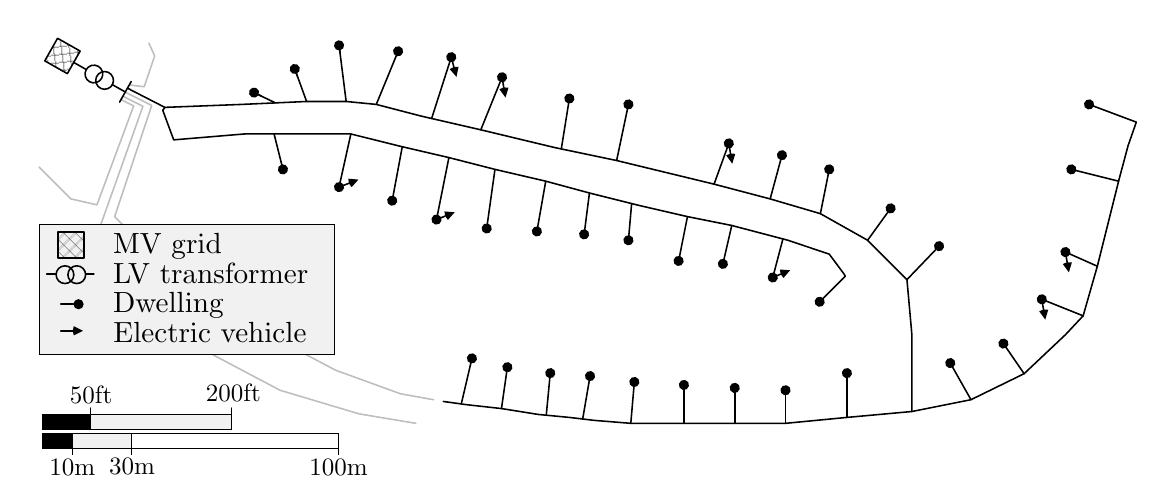}
    \caption{Topology of the UK Power Networks LVDN (Ntwk.\,UKPN) with the actual dwellings incorporating electric vehicles.}
    \label{fig:7_3}
\end{figure}

To benchmark the dynamic rebalancing solutions, three strategies are investigated with the aim to mitigate voltage imbalance: the IPS approach at customer level; the PSS at feeder level; and a grid reinforcement strategy, i.e.\ cable overlay (CO). For the comparative assessment of the different scenarios, we consider the Ntwk.\,UKPN (cf.~\autoref{fig:7_3}) since it was part of the initial in-field trials of the PSS~\cite{Caton2024}. The network is modelled in {\normalsize{\texttt{OpenDSS}}} through the python extension {\small{\texttt{DSS-Python v$0.15.7$}}}, where the substation is assumed to be supplied by a single infinite source and MV-lines are therefore omitted from the model. The studied network represents a typical UK low-voltage residential distribution system supplied by a $500$\,kVA distribution transformer ($11/0.433$\,kV, Delta-Wye configuration with tap setting: $1{\colon}0.972$), whilst the substation LV busbar is connected to five outgoing feeders supplying a total of $138$ customers. The highlighted feeder, consisting of $40$ single-phase households, is the subject of the analysis to compare the different rebalancing approaches. Among these $40$ households, $16$ are connected to ph.\ a; $9$ to ph.\ b; and $15$ to ph.\ c, resulting in an initially imbalanced phase allocation. This feeder features a radial topology encompassing distribution cables of conductor type $0.12$\,in² copper $4$-core PILCSTA (equivalent to $70$\,mm²) and service cables of conductor type $0.0225$\,in² copper $2$-core PILCSTA (equivalent to $16$\,mm²) connecting individual households to the mains cable in the walkway. \hlc[pink]{Whereas the manufacturer reports sequence impedances} (cf.~\autoref{tab:7_1})\hlc[pink]{, all cables are modelled as three-phase four-wire, with impedance matrices selected to best approximate the tabulated positive-sequence values, cf.\ the inverse Carson's equations problem} \cite{Tam2025}.
To allow fair comparison between the studied strategies, service cables are modelled as three-phase four-wire cables instead of two-cored cables, such that phase balancing at customer level (cf.\ IPS approach) is achievable. For the CO strategy, an aluminium four-core waveform cable of $300$\,mm² is envisaged, in order to minimise voltage drops along the line.

\begin{table}[htbp]
	\begin{threeparttable}
		\caption{Impedances of the used cables in the UKPN.\ network model.}
		\label{tab:7_1}
        \footnotesize%
		\begin{tabular*}{\linewidth}{@{}p{0.4\linewidth}p{0.15\linewidth}p{0.15\linewidth}p{0.2\linewidth}@{}}
			\toprule
             & \multicolumn{2}{c}{\textbf{Pos.\ and neg.\ sequence$^\ast$}} & \\
			\textbf{Cable type}     & \textbf{$R$ [\(\Omega\)/km]}   & \textbf{$X$ [\(\Omega\)/km]} & \textbf{Ampacity [A]}\\
			\midrule
            $2$c (Cu) $16$\,mm² (PILCSTA)   & 1.260 & 0.0860 & 100 \\
            $4$c (Cu) $70$\,mm² (PILCSTA)   & 0.220 & 0.0850 & 395 \\
            $4$c (Al) $300$\,mm² (XLPE)     & 0.126 & 0.0725 & 430 \\
            \bottomrule
		\end{tabular*}
        \begin{tablenotes}
		\item $^\ast$ The presented impedance values are derived from Northern Powergrid `IMP/001/013 - Code of Practice for Underground Cable Ratings and Parameters v$4.0$', May 2021.
		\end{tablenotes}
	\end{threeparttable}
\end{table}

As no SM data was available for the studied LVDN, the synthetic load profiles and EV profiles from \autoref{chap:chapter_5} are employed. Based on the information provided by the local DSO (UK Power Networks), the considered load profiles (obtained from the {\small{\texttt{CREST}}} demand model) were scaled with a factor $1.5$, ensuring that individual peak and aggregated patterns correspond to typical values found in the field. Finally, as the studied case is subject to single-phase dwellings only, the appended EV charging profiles are constrained to $7.4$\,kW.

\subsection{Allocation of the mitigation strategies}\label{sec:7_allocation}
The PSS was strategically installed at a practical location that, although not the exact midpoint due to field constraints (e.g.\ street accessibility or pavement space), serves as an effective midpoint for phase balancing. As discussed in \autoref{sec:6_concept}, the locations of the IPS devices could be determined through a candidate search. Note, however, that for the case study presented hereafter this formalism is ultimately bypassed in favour of a deliberate allocation, as motivated and detailed below.

In the absence of smart meter data, the impact scores are computed based on a $24$-hour baseline simulation. Consequently, the resulting candidate set $\mathcal{C}$ does not accurately reflect the customers with the highest individual scores $\psi_k$, leading to a sub-optimal IPS allocation. With the availability of historical smart meter data, the candidate selection could be significantly refined~\cite{Cleenwerck2023bis} since end-user behaviour would show a recurring pattern. Additionally, a limitation of the IPS is its localised effect; being installed at the end-user's premises, it can only mitigate voltage quality-related issues if the respective end-user exhibits a high demand profile. Rebalancing the phase of an end-user with a marginal base load would not yield any benefit.

\begin{figure}[htbp]
    \centering
    \includegraphics[width=\textwidth]{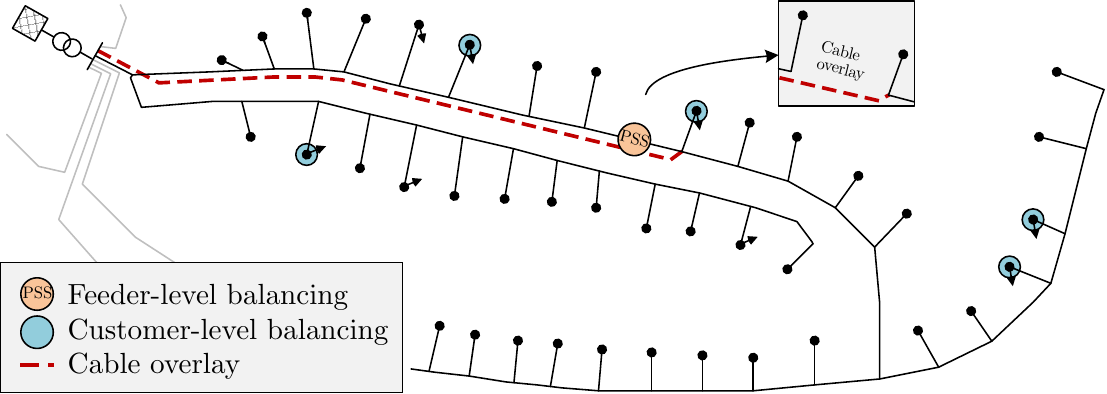}
    \caption[Implementation of the mitigation strategies, with locations of the CO; the PSS; and the IPS for the Ntwk.\,UKPN.]{Implementation of the mitigation strategies, illustrating the location of the CO; the PSS; and the IPS (indicative) for the UKPN study case.}
    \label{fig:7_4}
\end{figure}

Nevertheless, as this chapter's scope is to demonstrate the potential benefits of installing such devices to mitigate voltage imbalance and reduce voltage violations overall, the allocation of devices is done deliberately. Therefore, for $N_\mathrm{cand}=5$, the IPS devices are assumed to be located at end-users with EVs. Finally, in case of underground LV feeders, CO is traditionally the most applied feeder reinforcement approach despite it having significant implications on society.  In order to compare the effectiveness of CO with dynamic balancing, we assume the CO to be established at the PSS location. Additionally, reinforcing the grid by means of a cable overlay at the midpoint allows the new cable segment to serve approximately the same number of consumers as the existing upstream section, which matches the PSS intervention. The selected locations for the PSS, IPS devices and the connection point of the CO \textemdash\ as implemented in the simulation framework \textemdash\ are presented in~\autoref{fig:7_4}. 

\subsection{Numerical results}
To evaluate the effectiveness of each strategy, we rely on the following evaluation metrics: (i) the max neutral current measured at the feeder head (i.e.\ substation); (ii) the average unbalance factor (AUF) across all the load buses; (iii) the total losses ($L^\mathrm{tot}$); and finally (iv) occurrences of overvoltage and undervoltage. The latter are determined by,
\begin{equation}
    \label{eq:7_5}
    \begin{aligned}
        v^{+} = \sum_{k \in \mathcal{N}^{k}} \sum_{t \in \mathcal{T}} \mathbb{1}\left[U_{k,t} > U_{+}\right], \\
        v^{-} = \sum_{k \in \mathcal{N}^{k}} \sum_{t \in \mathcal{T}} \mathbb{1}\left[U_{k,t} < U_{-}\right]
    \end{aligned}
\end{equation}
where $v^{+}$ denotes the cumulative sum of instances where the voltage at any load bus $k$ violates the upper limit $U_{+} = 1.1$\,p.u.; similarly, $v^{-}$ denotes the cumulative sum of instances where the voltage falls below the lower limit $U_{-} = 0.9$\,p.u.; and $\mathbb{1}\!\left[\cdot\right]$ is the indicator function, equal to $1$ if its argument is true and $0$ otherwise.

\begin{figure}[htbp]
    \centering
    \includegraphics[width=0.8\textwidth]{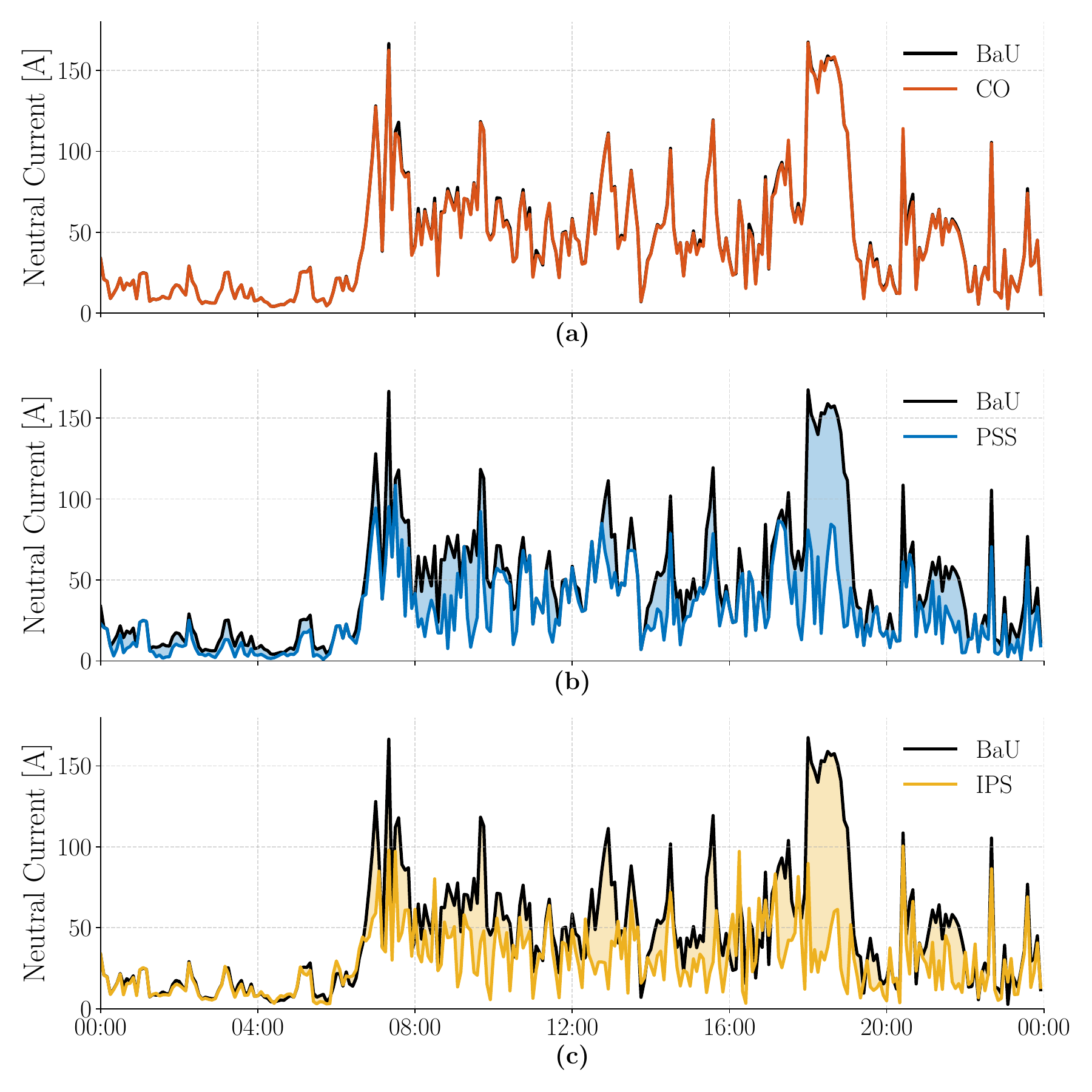}
    \caption[Illustrative example of the neutral current in the reference (BaU) case, compared against: (a) CO; (b) PSS; and (c) IPS.]{Illustrative example of the neutral current in the reference (BaU) case, compared against: \textbf{(a)} CO; \textbf{(b)} PSS; and \textbf{(c)} IPS \textendash\ with optimal allocation of the IPS devices and unconstrained switching operations.}
    \label{fig:7_5}
\end{figure}

\autoref{fig:7_5} illustrates the performance of each strategy under optimal IPS allocation, i.e.\ IPS devices installed at end-users equipped with LCTs. Here, the business-as-usual (BaU) case exhibits a max. neutral current of $157.4$\,A. This was not reduced with the CO, while the dynamic balancing devices further reduced it to $101.2$\,A (PSS) and $104.2$\,A (IPS), validating their effectiveness.

\begin{figure}[H]
    \centering
    \includegraphics[width=0.8\textwidth]{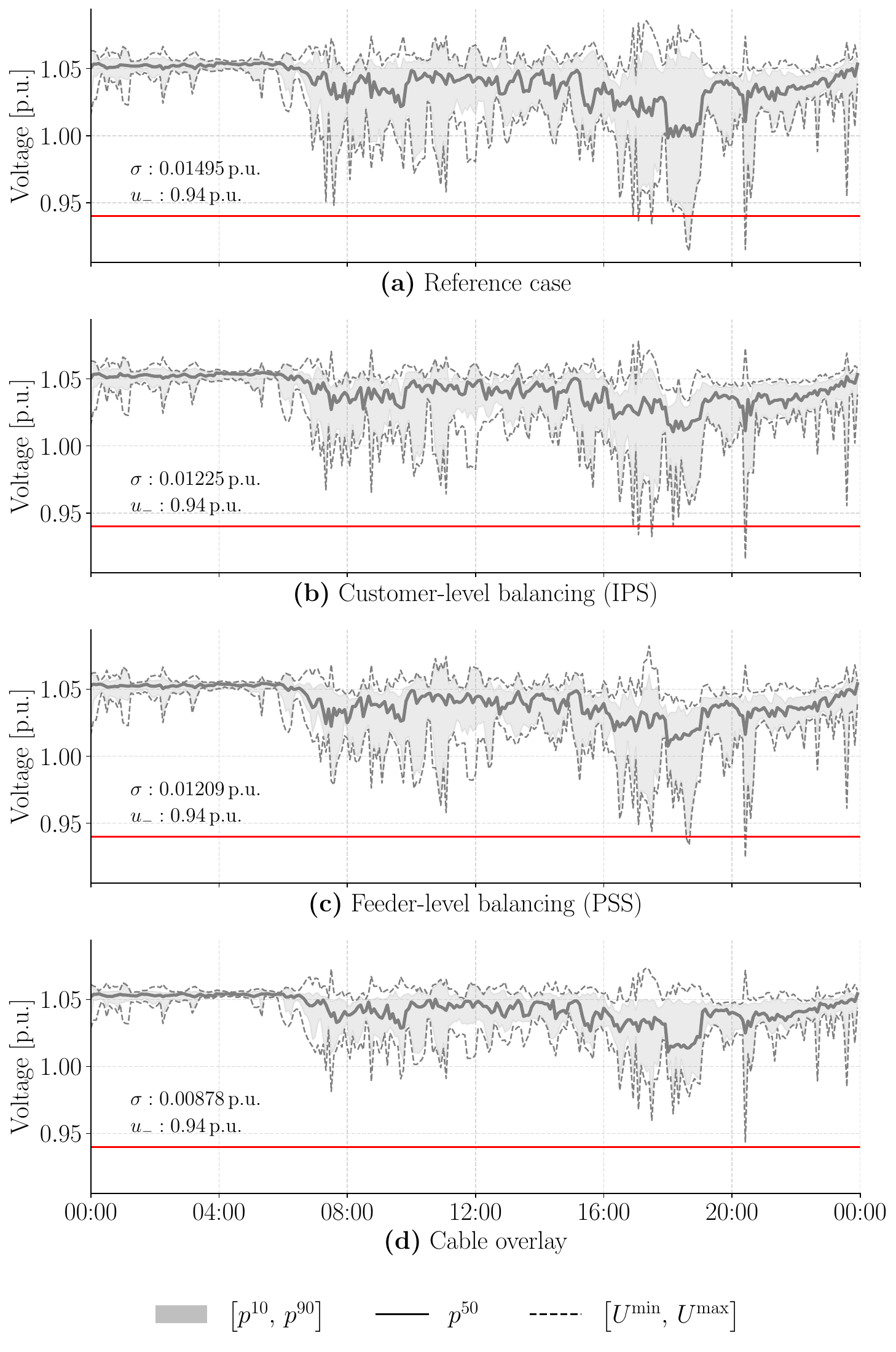}
    \caption{Resulting daily voltage profiles across all end-users in the (a) reference, (b) IPS; (c) PSS; and (d) CO scenarios.}
    \label{fig:7_6}
\end{figure}

\autoref{fig:7_6} presents the daily phase-to-neutral voltage envelopes across all load buses for the four considered scenarios. Here the solid line represent the median voltage $p^{50}$; the shaded band the inter-percentile range $\left[p^{10}, p^{90}\right]$; and finally, the dashed lines the min-max band. The BaU scenario (a) is characterised by the widest min-max band along with a persistently large inter-phase spread throughout the day ($\sigma=0.01495$\,p.u.). The IPS scenario (b) and PSS scenario (c) both tighten the shaded band noticeably relative to BaU, cf.\ $\sigma=0.01225$\,p.u. and $0.01209$\,p.u. respectively, indicating that dynamic balancing redistributes loading more evenly across phases and thereby compresses the inter-customer voltage spread. However, extreme demand events at individual end-users continue to manifest noticeable voltage drops, surpassing the tolerable limit of $0.94$\,p.u. Cable overlay (d) raises the mean profile by reducing the feeder impedance, which is noticeable through the upward shift of the inter-percentile range by several volts. Yet, the phase imbalance (cf.~\autoref{fig:7_5}) remained identical to the BaU. \hlc[pink]{As expected, since CO reduces the line impedance without altering the phase allocation, it addresses voltage magnitude but leaves the underlying current imbalance unresolved.} 
Taken together, these results suggest that dynamic balancing strategies are superior to CO for \hlc[cyan!30]{current imbalance mitigation}, yet none of the dynamic strategies fully eliminates short-duration undervoltage ($v^{-}$) excursions driven by coincident EV charging, pointing to the need for complementary voltage regulation or stricter demand coordination in EV adoption scenarios.

\begin{figure}[htbp]
    \centering
    \includegraphics[width=1\textwidth]{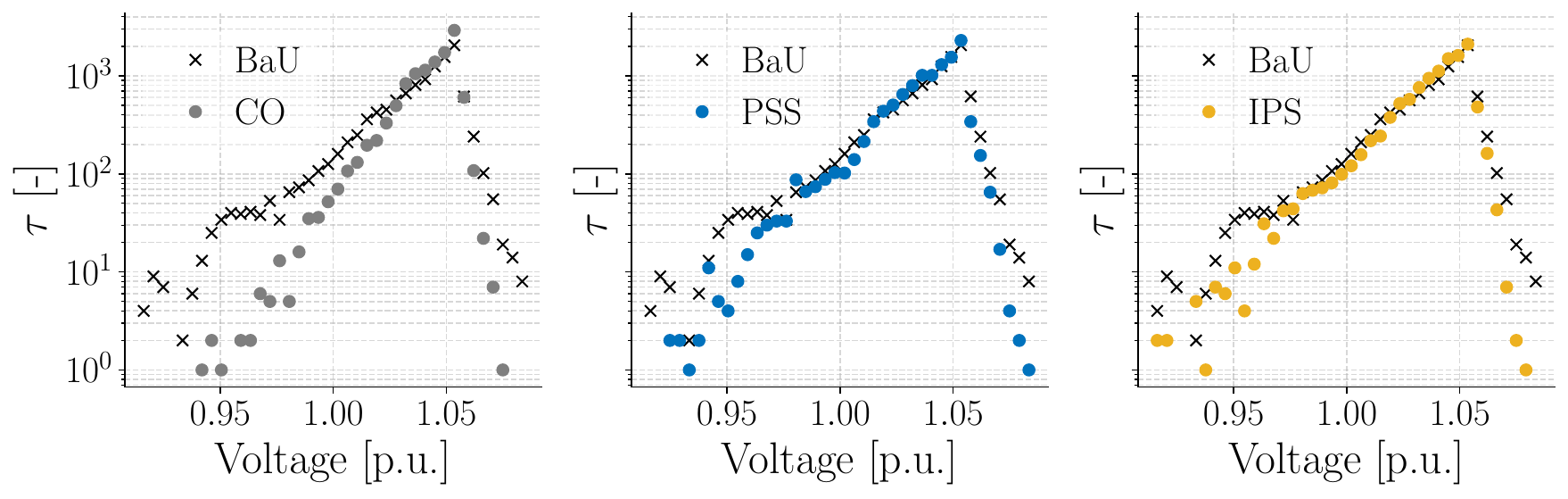}
    \caption{Distribution of the voltage levels across all the load buses.}
    \label{fig:7_7}
\end{figure}

The voltage profiles from \autoref{fig:7_6} are further characterised in \autoref{fig:7_7} as an empirical frequency distribution $\tau(u)$. These distributions are plotted on a logarithmic scale to resolve both the bulk behaviour and the low-frequency tails. Under the reference case, occurrences are broadly spread with a pronounced tail towards the lower voltage values, $<1$\,p.u. Cable overlay eliminates this tail and concentrates occurrences tightly around the nominal voltage $U^{\text{nom}}$, confirming that the impedance reduction achieved by the cable overlay is highly effective at mitigating voltage drops. In contrast, dynamic phase balancing strategies partially reduce the lower voltage range relative to the ref.\ case, but do not fully eliminate it. In particular, the IPS scenario (bounded by $N_\mathrm{cand}=5$) is constrained in terms of this capability, since the lower voltages do still occur. Therefore, it can be concluded that phase redistribution reduces the imbalance-driven component of voltage drop, yet cannot compensate for the large symmetric voltage excursions caused by high coincident load demand and/or DER injection.

One should note that the simulation results display a significantly higher neutral current than was measured in the trial (cf.\ \autoref{sec:7_field_trials}). This may be due to inaccurate phase-connection information used to build the network model. 
To better assess the performance of the different strategies, an MC analysis was conducted considering four EV penetration scenarios, namely: $s^{[m]} \mapsto \langle\epsilon^{\mathrm{EV}}=x\rangle, x\in\{20, 50, 75, 100\}$\%; with $x=20\%$ corresponding to the ref.\ case; and for this analysis an adoption of $100\%$ results in $1$ EV per household (unlike the definition of \autoref{chap:chapter_5}). For each MC iteration, a random load profile and random EV profile (based on the EV allocation) is allocated to the dwellings, whilst the spatial allocation of the EVs from the ref.\ case (i.e.\ 20\%) remains unchanged across the different EV adoptions. Observations revealed an overall improvement of the neutral current by using the IPS or PSS, which is also reflected in the AUF for the reference case. However, with increasing EV penetrations and a limited number of IPS devices (i.e.\ $N_\mathrm{cand}=5$ in this work), the PSS outperforms the IPS approach, since the IPS can only switch one household at a time.

\section{Field trials}\label{sec:7_field_trials}
\begin{figure}[htbp]
    \centering
    \includegraphics[width=0.78\textwidth]{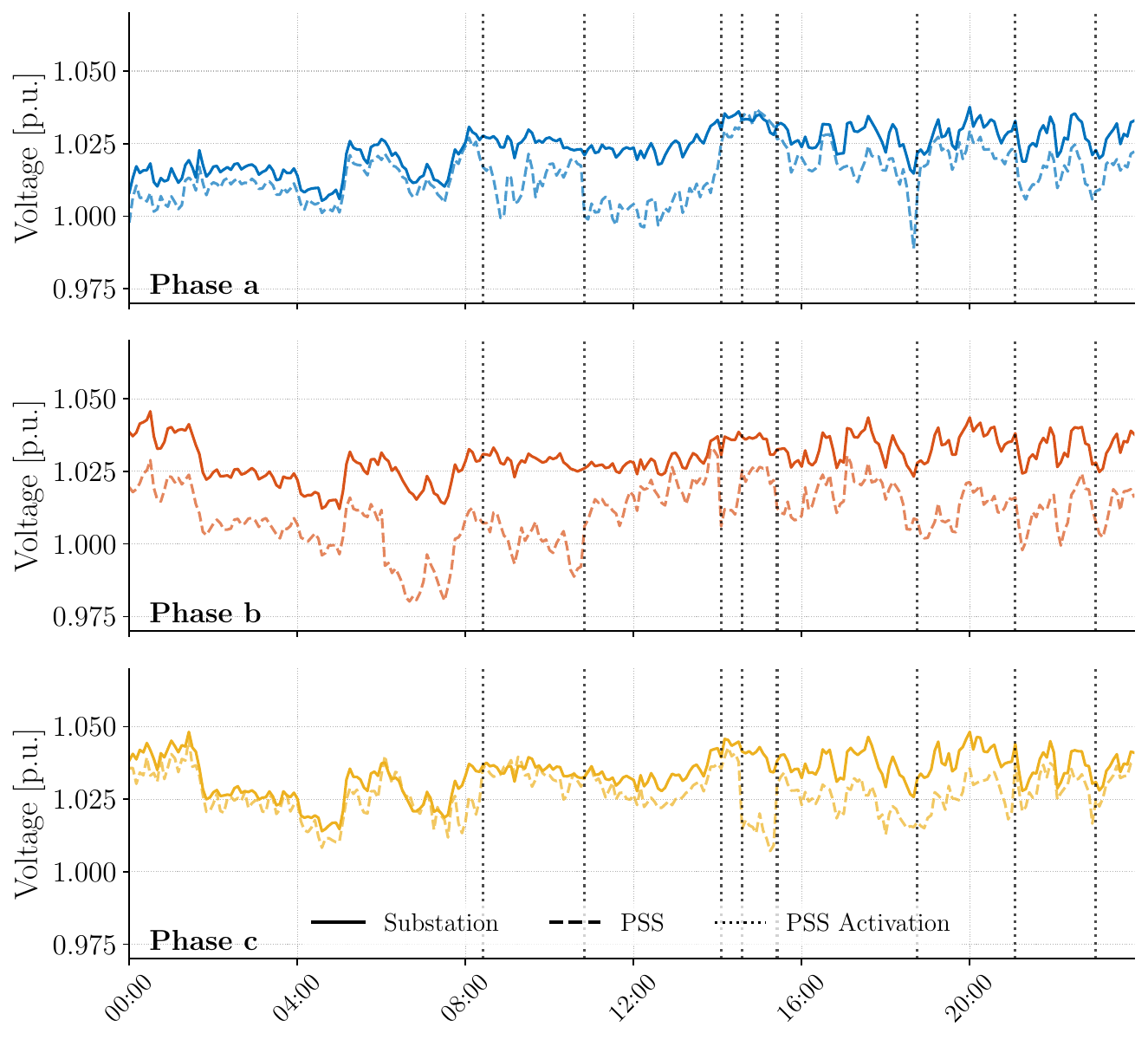}
    \caption{Per-phase field voltage measurements with PSS switching operations, March $21^\mathrm{st}$.}
    \label{fig:7_8}
\end{figure}

Field trials of the PSS were conducted on the UK Power Networks (UKPN) LVDN (Ntwk.\,UKPN). The UKPN trial measured voltage only at the substation and PSS cabinet, neither of which is expected to be a bottleneck for voltage capacity. \autoref{fig:7_8} displays the voltages measured at the substation (solid line) and at the PSS (dotted line). A total of $8$ switching operations occurred that day (vertical dotted line), reducing the neutral current and demonstrating that manual re-phasing would be impractical. The phase c PSS cabinet voltage shown in \autoref{fig:7_8} exceeds the corresponding substation voltage for a short period at approximately 06:00, indicating the presence of local generation on the feeder that was not identified during the site survey. As no PV installations were identified, the timing suggests this may be attributable to micro-CHP. The trial did not have access to customer node voltage measurements at weak feeder nodes, which are typically located farthest from the substation.

Since the LV main's fuse and thermal rating are governed by the single highest-loaded phase rather than by the mean phase loading, the trial's impact on HC can be quantified as the aggregate current headroom ($\Lambda^\mathrm{I}$) recovered across the three phases, relative to the pre-intervention binding phase peak:
\begin{equation}
    \label{eq:7_6}
        \Lambda^\mathrm{I} = \sum_{\phi} \left( I^{\max}_{\phi} - I_{\phi,t_p}^{\mathrm{on}} \right), \qquad t_p = \operatorname*{argmax}_{t} \max_{\phi} I_{\phi,t}^{\mathrm{off}}
\end{equation}
in which $t_p$ is the time of peak demand, and $I_{\phi,t}^{\mathrm{off}}$ and $I_{\phi,t}^{\mathrm{on}}$ are the LV mains phase currents with the PSS deactivated and activated, respectively. The maximum phase current at $t_p$ is defined as,
\begin{equation}
    I^{\max}_{\phi} = \max_{\phi} I_{\phi,t_p}^{\mathrm{off}}
\end{equation}
Applying this metric over the seven-day trial period, the PSS was found to increase the current hosting capacity ($\Lambda^{\mathrm{I}}$) by $202$\,A on average~\cite{Caton2024}.

\begin{figure}[H]
    \centering
    \includegraphics[width=0.78\textwidth]{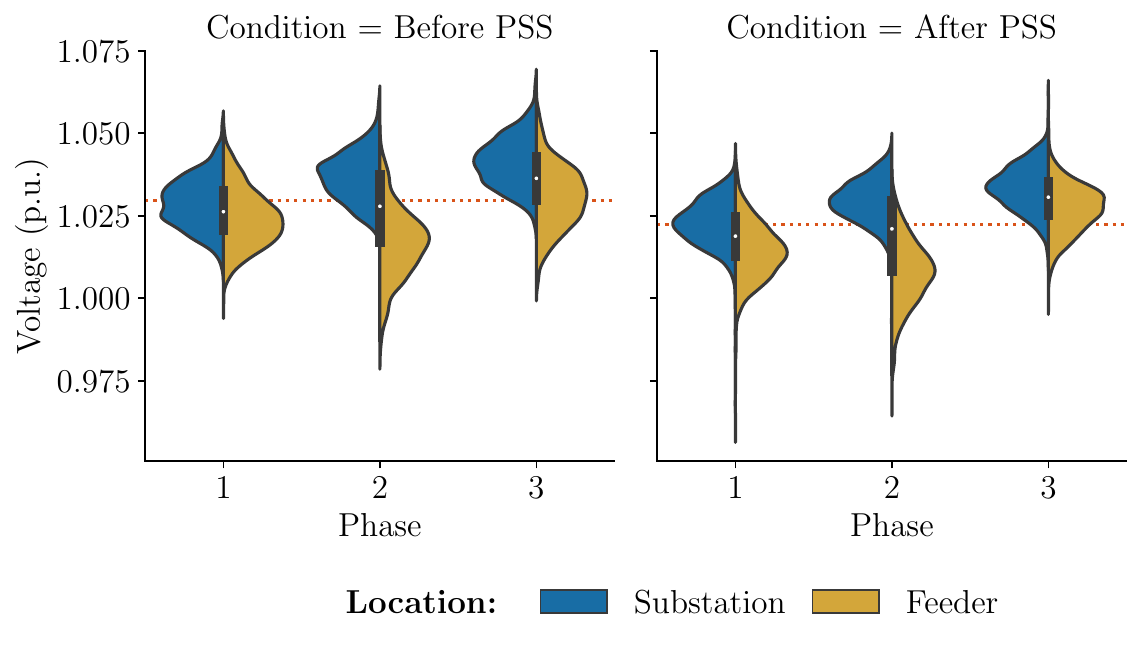}
    \caption{Violin plots of the phase-to-neutral voltages at the substation (blue); and PSS (yellow) for the week before (left) and after (right) activation of the PSS; the red dotted line shows the mean.}
    \label{fig:7_9}
\end{figure}

In terms of voltage quality specifically, however, it is not possible to quantify the real-world PSS impact on voltage capacity in the same manner. Nonetheless, voltages from the substation and PSS cabinet for the trial period are shown in \autoref{fig:7_9}. The left panel provides the per-phase voltages at the substation and the PSS cabinet for the week before activation, and the right panel for the week the PSS was active. Voltages at these locations exhibited a smaller distribution spread when the PSS was active, while also showing some outliers.

As with any before/after field comparison, this narrowing could in principle be confounded by differing weather or demand conditions between the two weeks; however, \cite{Caton2024} reports comparable conditions for the corresponding trial period (no rainfall in either week, with average daily temperatures of $10\,^{\circ}\mathrm{C}$ and $11\,^{\circ}\mathrm{C}$, respectively), lending confidence that the observed reduction in spread is attributable to the PSS itself rather than to exogenous factors.

To reconcile technical suitability with practical constraints, the field trial conducted desktop and physical site assessments, which included spatial considerations, pedestrian access, vehicular access and impact on customer homes and businesses. Following the site confirmation, installation, network connection and commissioning of the PSS were completed within one day, without interrupting customer supply. The trial proved that the PSS is completely within the DSO's operational control and that it can be installed on the network faster than conventional grid reinforcement such as a cable overlay, without interrupting electricity supplies or requiring any customer participation.

\section{Conclusions}
This chapter benchmarked two dynamic phase balancing technologies; i.e.\ the individual phase switching (IPS) at customer level and a feeder-level phase switch system (PSS), against each other and against a conventional cable overlay (CO), on the Ntwk.\,UKPN which hosted the PSS field trial reported in \autoref{sec:7_field_trials}.

First, the simulation results (\autoref{sec:7_benchmark}) showed that, relative to the business-as-usual case ($157.4$\,A maximum neutral current), only the dynamic balancing strategies reduced the neutral current substantially, to $104.2$\,A or $101.2$\,A (for the IPS and PSS respectively), whilst the cable overlay left the neutral current unaffected. Both dynamic phase balancing approaches also compressed the inter-phase voltage spread relative to the reference case, whilst the CO merely raised the mean voltage without addressing imbalance, confirming that voltage magnitude and phase imbalance are governed by distinct, largely independent mechanisms. Neither dynamic strategy, however, eliminated short-duration undervoltage excursions driven by coincident EV charging, indicating that phase balancing complements, rather than substitutes for, voltage regulation. Under increasing EV adoption, the PSS consistently outperformed the IPS, which is attributable to both the constrained IPS deployment ($N_\mathrm{cand}=5$) and a fundamental limitation of the customer-level switching that by construction, only rebalances one dwelling. Therefore, its effectiveness relies on the dwelling's consumption in order to be impactful, whilst the PSS rebalances the entire \hlc[pink]{feeder section downstream} simultaneously. This candidate-count constraint constitutes the principal limitation of the IPS assessment presented in this chapter.

Second, field trials conducted on this same feeder validate the simulation findings: the PSS was found to increase the (current) HC and to reduce system losses, consistent in direction with the neutral-current and loss reductions obtained in simulation, albeit at a different magnitude. This discrepancy can be attributed to uncertainty in the phase-connection records underlying the network model as well as the allocated synthetic load profiles. Beyond its electrical performance, the trial further demonstrated that the PSS can be sited, installed, and commissioned within a single day and entirely within the DSO's own operational control, without interrupting customer supply \textemdash\ in marked contrast to the excavation, permitting, and disruption associated with a conventional cable overlay.

Taken together, these findings substantiate \textbf{Contr.\,4} by benchmarking the model-based, customer-level phase switching approach developed in \autoref{chap:chapter_6} against an independently operated feeder-level alternative and a conventional reinforcement baseline. Moreover, the simulated benefits were cross-validated against field-measured evidence from an operational LVDN. The main limitation of this assessment is the absence of a multi-device sensitivity analysis identified as future work. Furthermore, up-to-date on-site measurements should also be included in order to further fine-tune the developed models.

%% file: Chapters/chapter_8.tex

\chapter{Conclusions and Future Research} \label{chap:chapter_8}
\chaptermark{Conclusions and perspectives}
\setlength{\epigraphrule}{0pt}
\setlength{\epigraphwidth}{0.75\textwidth}
\epigraph{\flushright\textit{``The very foundation of science is to keep the door open to doubt. Precisely because we keep questioning everything, $[\ldots]$ we are always ready to improve our knowledge.''}}{\textemdash\ Carlo Rovelli}

\vspace{-2mm}

\section{General conclusions}

This dissertation set out to investigate methods that allow low-carbon technologies to be connected to low-voltage distribution networks with the aim of identifying and quantifying the technical potential to defer or avoid grid reinforcement. \hlc[orange!40]{This was formulated as the research question: \textit{to what extent can dynamic phase balancing of single-phase customers raise the hosting capacity of low-voltage networks to accommodate more low-carbon technologies, and thereby defer grid reinforcement?}} Two objectives were pursued (cf.\ \autoref{sec:1_rq_obj}):
\begin{itemize}
    \item \textbf{Objective 1.:} Review and quantify, probabilistically and on real networks, how low-carbon technologies degrade voltage quality and/or thermal limits, and establish which modelling fidelity and which network factors govern the outcome.
    \item \textbf{Objective 2.:} Quantify the hosting capacity gain obtained by customer-level phase switching, how it scales with the number of devices and the selection of the end-users equipped, and to what extent it allows existing grid assets to be used better and reinforcement to be deferred.
\end{itemize}

\subsection{Conclusion of the research objectives}
\textbf{Objective 1} has been addressed through a European survey including 48 DSOs (Chapters~\ref{chap:chapter_2}–\ref{chap:chapter_3}; \textbf{Contr.\,1} and \textbf{Contr.\,2}). The empirical evidence established that overvoltage is today the most widely reported power-quality concern. Related to this, the survey did not support the expectation that the share of single-phase connections, on its own, predicts voltage imbalance, whilst network design and service area dominate. Further, the survey revealed a persistent gap that separates academic assumptions found in the state-of-the-art from DSO practice. Chapter~\ref{chap:chapter_4} then showed that this impact cannot be assessed reliably without a full three-phase four-wire impedance model: the Kron-reduced and sequence models pull the voltage distribution towards its mean and, therefore, undercount statutory violations by a factor of 4--6 (e.g.\ from $252$ violations to $47$ and $42$, respectively for Ntwk.\,IEEE\,EULV), whilst erroneous Carson formulations misplace nodal voltages by up to $10$\,V in resistive cables. Chapter~\ref{chap:chapter_5} quantified the resulting headroom probabilistically and produced the study's central planning insight: the binding constraint is a property of the network, not of the technology, and deterministic (worst-case) scenarios systematically overstate the risk and understate the true HC that a probabilistic view exposes (\textbf{Contr.\,3}).

Then, \textbf{Objective 2} explored the potential of dynamic phase balancing (\textbf{Contr.\,4}). To this end, Chapter~\ref{chap:chapter_6} formalised customer-level phase switching and demonstrated, on two benchmark LVDNs, that the (peak) neutral current at the substation can be reduced by $40\%$ under a constrained switching policy. An unconstrained policy only yields marginal additional imbalance gains, whilst the constrained policy requires roughly $70\%$ fewer switching operations. The marginal gain of unrestricted switching does not justify its impact on device lifetime. \hlc[yellow!40]{Crucially, the probabilistic HC curves of cf.}\ \autoref{sec:6_prob_HC} \hlc[yellow!40]{confirm that this benefit translates into a higher and more predictable hosting capacity. For PV, dynamic phase balancing both shifts the curve towards higher penetration levels} ($\Lambda_{50}$ from $61\%$ to $83\%$ with only five devices on Ntwk.\,Fluv.\,Ckt-1) \hlc[yellow!40]{and steepens it, so that the violation probability no longer depends on which end-users adopt PV and on which phase, which lowers the planning risk for DSOs. For EVs, the gain saturates at around twenty devices, as the residual undervoltage stems from the aggregate loading. Dynamic phase balancing can thus defer (Ckt-2, EV) or even avoid (Ckt-1, PV) grid reinforcement.}

Besides the model-driven customer-level phase switching approach, a proof-of-concept of a data-driven approach also reduced the number of voltage violations for the considered scenario, albeit with an optimistic bias inherent to the power-transfer proxy. Finally, Chapter~\ref{chap:chapter_7} benchmarked the customer-level device against a feeder-level phase switch system and compared both dynamic approaches with traditional grid reinforcements (i.e.\ cable overlay) on the Ntwk.\,UKPN, demonstrating that both dynamic strategies reduced the maximum neutral current by a third (from $157.4$\,A to $101$--$104$\,A), while conventional grid reinforcement approaches left the imbalance unchanged. \hlc[cyan!30]{The field trial of the feeder-level system confirmed the direction of the simulated gains. Note that it did not include the customer-level device, which was assessed by simulation only.}

Taken together, \hlc[yellow!40]{these results answer the research question: dynamic phase balancing of single-phase customers raises the hosting capacity of LVDNs to a considerable, yet conditional, extent. Where an asymmetric voltage drop is the binding constraint, as for PV on Ntwk.\,Fluv.\,Ckt-1, a handful of devices moves the median hosting capacity and thereby avoids reinforcement within the studied range. Where the constraint stems from aggregate loading, as for clustered EV charging, the gain saturates and reinforcement is only deferred.} Dynamic phase balancing is therefore a technically viable means of unlocking latent hosting capacity through better use of existing grid assets, and a credible complement to, rather than a substitute for, conventional reinforcement. Nonetheless, its value is conditional: it is effective precisely where imbalance emerges, i.e.\ where an asymmetric voltage drop is the binding constraint. Neither dynamic strategy eliminated the short, coincident undervoltage excursions caused by clustered EV charging, which points to voltage regulation (or demand response) as the complementary partner.

\section{Recommendations and Future Work}
While the preceding chapters demonstrate that dynamic phase balancing is a technically viable strategy to mitigate voltage and neutral current imbalance in LVDNs, several research tracks were identified as subjects for future work.

\subsection[Reducing the computational burden]{Reducing the computational burden of the switching optimisation}
The primary limitation, and consequently the foremost track for future work, concerns the computational burden of the switching optimisation. The candidate ranking and switching formulation of \autoref{chap:chapter_6} requires the network state to be re-evaluated, at every control instant, for each candidate phase assignment through an exhaustive, unbalanced three-phase power flow solution. Whilst the method guarantees an optimal phase re-assignment for a selected number of candidates, the exhaustive search scales as $3^{N_{\mathrm{cand}}}$ and becomes prohibitive as the number of candidates increases. A linearised approach could substantially reduce this computational burden by approximating the neutral current and voltage terms. The resulting surrogate should, however, be systematically benchmarked against the exhaustive unbalanced three-phase power flow solution adopted throughout this thesis, so as to quantify the trade-off between computational speed-up and the accuracy loss incurred by the linearisation, particularly under high LCT penetration where the network operates closer to its voltage and thermal limits.

\subsection[Techno-economic and socio-economic assessment]{Techno-economic assessment and socio-economic benefits}
The outcomes of the study demonstrated the technical capabilities of dynamic phase balancing, but do not position it against the business-as-usual reinforcement practice of distribution system operators in network planning. A techno-economic assessment is therefore recommended, mapping the technical feasibility demonstrated in this thesis against business-as-usual solutions employed by DSOs, so as to reveal in which context (cf.\ urban planning) the proposed phase balancing approach can be envisaged. A relevant aspect within this assessment is the time horizon over which such a solution can be deployed, and over what duration it delivers benefit. Compared to conventional reinforcements, such as cable overlays (or network expansions) that are buried and operational for more than 40 years, or transformers supplying customers for more than 60 years, the proposed technology's lifetime instead relies on the cumulative number of daily switching operations, with direct implications for asset depreciation, replacement cycles and the resulting levelised cost of the solution. This shift also reshapes the cost structure of the intervention itself: whereas conventional reinforcement is dominated by an upfront CAPEX against comparatively low OPEX over its multi-decade lifetime, the phase switching device trades a lower CAPEX for a recurring OPEX tied to monitoring, maintenance and the earlier replacement implied by its usage-dependent lifetime. A full techno-economic assessment should therefore decompose and compare these CAPEX and OPEX components explicitly, rather than reporting a single levelised cost figure, so as to reveal under which switching-frequency regimes the proposed solution remains economically competitive with reinforcement. 

Beyond this cost comparison, socio-economic benefits also merit consideration: unlike cable overlays, deployment requires no street excavation, and therefore no attendant disruption to traffic and/or business access, and any resulting cost savings could help temper future network tariffs. A related fairness question also arises, since the voltage and imbalance issues being mitigated are disproportionately caused by a subset of customers, namely LCT owners, while the cost of the phase switching infrastructure, and the tariff relief it may enable, is typically socialised across the entire customer base; a distributional study is therefore warranted to assess whether such cost allocation is equitable.

\hlc[cyan!30]{Alternatively, this fairness concern could be addressed differently. Whereas the individual phase switching device of constitutes a network-side retrofit, the imbalance it mitigates is, to a large extent introduced by the LCT themselves. Future work should therefore also investigate whether phase balancing can instead be embedded within the power electronic interface of the LCT, i.e.~the PV inverter or EV charger. At three-phase dwellings, such inverter could select the phase to which it is connected, or asymmetrically distribute, its injection or consumption across the phases in response to local measurements, thereby rendering a dedicated device redundant. Moreover, it would shift the responsibility for resolving the imbalance, and its associated cost.} \hlc[green!30]{Two limitations, however, merit investigation: (i) the concept is inherently restricted to three-phase connections, such that single-phase dwellings (behind-the-meter) would still rely on the IPS; and (ii) the uncoordinated actions of numerous LCT, each responding to local measurements, may give rise to oscillatory behaviour. Beyond the technical aspects, its realisation would hinge on amendments to grid connection codes, which typically constrain the permissible phase asymmetry of inverter-connected installations, and on policy measures incentivising such functionality.}

\subsection{Coupling phase balancing with market-based flexibility}
This thesis deliberately omitted non-technical solutions such as market-based demand response (whether implicit or explicit flexibility), focusing instead on a purely network-side, technical mitigation strategy that could remain in the DSO's operational control. Future work should investigate whether greater benefits can be achieved by combining the dynamic phase balancing approach of \autoref{chap:chapter_6} with market-based steering of flexible demand, e.g.\ by having market signals handle slower, forecastable imbalance while phase balancing responds to the residual, faster-varying imbalance. Conversely, such coordination could also be examined for its potential to reduce the switching frequency, and hence the wear, of the phase switching devices themselves. Perhaps, the proposed approach could itself be offered as a flexible service to the market, e.g.\ by allowing the DSO to switch phases in response to a market signal, thereby monetising its operational flexibility. The resulting revenue stream could help offset the OPEX of the device and improve its techno-economic viability.

\subsection{From power transfer proxies to phase re-assignments}
Beyond the model-based formulation of \autoref{chap:chapter_6}, this research also explored a purely data-driven, smart meter-based rebalancing heuristic, in which the absence of an explicit phase feature in the underlying regression model precluded a direct evaluation of a phase change. As a workaround, the phase swap was instead emulated by transferring the power profile of the interfering dwelling onto its electrically nearest neighbour on the target phase \textemdash\ a proxy that is subject to a distance penalty \textemdash\ and consequently yields an optimistic estimate of the resulting voltage relief. Future work should extend this data-driven approach to evaluate a genuine, physical phase re-assignment, consistent with the formulation adopted for the individual phase switching device in \autoref{sec:6_concept}, thereby removing the power transfer proxy and its associated bias. Because such an extension requires the phase connection, and ideally the full per-phase network state, to be reliably observable from smart meter data alone, its robustness could be crucially improved by coupling the approach to a distribution system state estimator. The latter could provide a principled, measurement-consistent estimate of the per-phase voltages and currents and degrade more gracefully under partial smart meter coverage or missing data. Relatedly, the underlying voltage forecast was not the primary objective pursued in this research and was, therefore, not optimised as such; improving it, e.g.\ by exploiting the enhanced observability afforded by state estimation, is expected to yield a further, compounding improvement in the reliability of the rebalancing decisions derived from it.

\section{Closing remarks}
This dissertation opened with a simple premise: grid reinforcement is labour- and capital-intensive, slow to deploy, and can be disruptive to the affected communities. The preceding chapters have demonstrated that dynamic phase balancing can offer a technically viable means of deferring or avoiding network reinforcements, by unlocking latent hosting capacity in the existing infrastructure (whether OHL or UGC), rather than relying solely on additional capacity. Yet, this premise invites a broader consideration  of the resources required to deliver such flexibility. Grid expansion increases the demand for materials such as copper, while mining carries substantial environmental and, in part, societal consequences.

To put it in Robert Friedland's words, \textit{``Based on world ecological and environmental problems, every single solution drives you to copper \textendash\ solar power, wind power, electric cars, you name it''}. With a projected supply deficit of 25\% by 2035~\cite{IEA2026}, pressure on copper (and/or aluminium) supply may intensify, while the environmental consequences of extracting them are substantial. As the economist Ed Conway notes, \textit{``$[\ldots]$ copper mining results in the disturbance of considerably more of planet's surface than the production of any other metal \textendash\ even though there is so much less of the end product''}~\cite{Conway2023}. Deferring a (copper- or aluminium-intensive) cable overlay \hlc[pink]{may thus appear environmentally beneficial. It is, however, not in itself a guarantee of a lower environmental impact, since the} phase balancing device is not free of embodied material either: it also entails extraction, manufacturing, deployment, maintenance and eventual replacement. \hlc[orange!40]{Moreover, where reinforcement is deferred rather than avoided, the devices' footprint adds to, rather than replaces, that of the eventual overlay, such that the net environmental effect depends on the deferral period relative to the devices' usage-dependent lifetime.} Whether these impacts are lower than those associated with the conventional reinforcements is consequently an empirical question, rather than an assumption that can be inferred from the reduction in network expansion alone.

Settling it lies beyond the scope of this dissertation, but a comparative life-cycle assessment (covering the various stages involved) should answer the question of whether phase balancing devices have a lower ecological footprint than the reinforcement they defer or avoid. Consequently, this would allow dynamic phase balancing to be evaluated not only in terms of its technical and economic performance, but also in terms of its environmental impact.

%% file: Chapters/appendix_C.tex
\chapter{DSO questionnaire}\label{app:C_questionnaire}

\providecommand{\cbox}{\ensuremath{\square}\,}
\providecommand{\answerline}[1][0.45\linewidth]{\textcolor{gray}{\rule{#1}{0.4pt}}}
\newlength{\surveylabelwidth}
\settowidth{\surveylabelwidth}{\textbf{No.\ of smart meters installed (or percentage)}}

This appendix reproduces the questionnaire used in~\autoref{chap:chapter_2} and \ref{chap:chapter_3}. The survey was designed and hosted as an online questionnaire on the Qualtrics platform, and the link was distributed by e-mail between March and August 2024. The questions, answer options and accompanying instructions are retained; only the layout has been adapted to the format of this manuscript.

\section*{Introduction}
Thank you very much for your interest in this study which is conducted by R\'{e}my Cleenwerck, under supervision of Prof.\ Jan Desmet from Ghent University and Prof.\ Thierry Coosemans from Vrije Universiteit Brussel. The survey is part of my current Ph.D.\ research and aims to gather comprehensive insights into the state-of-the-art methodologies employed by DSOs, providing a nuanced understanding of their current modus operandi. In addition, our aim is to scrutinise the extent and progress of smart meter rollouts within various EU member states, as well as the usage of the smart meter data.

The survey comprises 17 questions that focus on the \textbf{low-voltage distribution networks}, and takes approximately 5 to max.\ 10 minutes. All information provided in this survey will be treated with the utmost confidentiality. Responses will be aggregated and anonymised to ensure the privacy of individual contributors. The data collected will be used solely for research purposes, adhering to the highest standards of data protection.

If you have any queries or require further clarification, or simply wish to know more about the Ph.D.\ research, please do not hesitate to contact R\'{e}my Cleenwerck: {\small\href{mailto:remy.cleenwerck@ugent.be}{\textit{remy.cleenwerck@ugent.be}}} \quad \textbf{Thank you for your participation!}

\begin{mdframed}[linewidth=1.5,linecolor=lightgray, topline=false,rightline=false,bottomline=false]
    \begin{itemize}[leftmargin=*, labelindent=0pt, topsep=0pt, partopsep=0pt]
        \item[] \small\itshape\color{gray}
        This study collects some of your personal information such as name of employer, location of the company, department within company and e-mail address. The purpose is to cross-validate results during the processing phase and prevent duplicates. After the data cleaning process, all personal data will be anonymised. Finally, all the results are aggregated at national level.

	    Your e-mail address will be used to share the results with you.
    \end{itemize}
\end{mdframed}

\section*{Part I: General information}
\begin{enumerate}[label=\textbf{Q\arabic*.}, leftmargin=*, series=survey]
	\item \textbf{Respondent information}\\[0.5ex]
	\begin{tabularx}{\linewidth}{@{}p{0.45\linewidth}X@{}}
		\textbf{Company name (DSO)}             & \answerline[\linewidth] \\
		\textbf{Location (Country)}             & \answerline[\linewidth] \\
		\textbf{Department}                     & \answerline[\linewidth] \\
		\textbf{Contact information (e-mail)}   & \answerline[\linewidth] \\
	\end{tabularx}

	\item \textbf{What is the coverage of your company (DSO perimeter):}\\[0.5ex]
	\begin{tabularx}{\linewidth}{@{}p{0.45\linewidth}X@{}}
		\textbf{No.\ of LV customers connected}                   & \answerline[\linewidth] \\
		\textbf{No.\ of smart meters installed (or percentage)}   & \answerline[\linewidth] \\
		\textbf{Total cable length [km]}                          & \answerline[\linewidth] \\
		\textbf{Area covered [km\textsuperscript{2}]}             & \answerline[\linewidth] \\
	\end{tabularx}
\end{enumerate}

\section*{Part II: Digitalisation of the low-voltage networks}
\textit{\textcolor{gray}{The following questions are intended to provide a better understanding of the current state of smart meter deployment and its potential. Your detailed responses will enable us to gain a deeper understanding of its potential.}}

\begin{enumerate}[resume*=survey]
	\item \textbf{Within your service area, which type(s) of measurement devices are deployed?} \textit{(Multiple answers possible)}\\[0.5ex]
	\cbox Smart Meters\\
	\cbox PMU (Phasor Measurement Units)\\
	\cbox SCADA (Supervisory Control and Data Acquisition)\\
	\cbox AMI (Automatic Metering Infrastructure)\\
	\cbox Other (Please specify below)\\
	\hspace*{1.2em}\answerline[0.96\linewidth]\\

	\item \textbf{According to the EC Smart Grid Task Force, the different data handling models for smart meters can be summarised in three categories. Which of the following models best illustrates your approach?}\\
	{\footnotesize (More information on the different data handling models can be found in: \textit{EG3 First Year Report: Options on handling Smart Grids Data}.)}\\[0.5ex]
	\textbf{Which of the following models best illustrates your approach?} \textit{(Select an item.)}\\[0.5ex]
	\cbox DSO as market facilitator\\
	\cbox Centralised Data Hub (CDH) model (i.e. third party market facilitator)\\
	\cbox Data Access-Point Manager (DAM) model \\
    \cbox Not applicable

	\item \textbf{What is the granularity (resolution) of the smart meter readings?} \textit{(Choose an item.)}\\[0.5ex]
	\cbox 15min \quad \cbox 30min \quad \cbox 60min \quad \cbox Other \\
	\textit{If you selected ``Other'', please describe here:}\\
	\answerline[\linewidth]

	\item \textbf{How frequent are the measurements collected?} 
    \textit{(Choose an item.)}\\[0.5ex]
	\cbox Real-time (via API) \quad \cbox Daily \quad \cbox Weekly \quad \cbox Monthly \quad \cbox Other\\
	\textit{If you selected ``Other'', please describe here:}\\
	\answerline[\linewidth]

	\item \textbf{Which problems do you encounter during the data gathering process (e.g.\ PLC or telecom congestion, \ldots)?}\\[0.5ex]
	\answerline[\linewidth]
\end{enumerate}

\noindent\textit{\textcolor{gray}{The next few questions relate to the potential of the digitalisation.}}

\begin{enumerate}[resume*=survey]
	\item \textbf{Which of the listed data measurements are you currently collecting from the smart meters?} \textit{(Multiple answers possible)}\\[0.5ex]
	\begin{tabular}{@{}ll@{}}
		\cbox Energy consumed         & \cbox Energy injected \\
		\cbox Active power consumed   & \cbox Active power injected \\
		\cbox Reactive power consumed & \cbox Reactive power injected \\
		\cbox Voltage                 & \cbox Current \\
	\end{tabular}
    \newpage

	\item \textbf{Following up on the previous question, are these values aggregated or per phase?} \textit{(Only one response per row)}\\[0.5ex]
	{\footnotesize
	\begin{tabular}{@{}p{0.3\linewidth}cc@{}}
		\toprule
		                            & \textbf{Per phase} & \textbf{Aggregated} \\
		\midrule
		Active power                & \cbox & \cbox \\
		\rowcolor{gray!10}Reactive power & \cbox & \cbox \\
		Voltage                     & \cbox & \cbox \\
		\rowcolor{gray!10}Current   & \cbox & \cbox \\
		\bottomrule
	\end{tabular}}

	\item \textbf{In which context are you using the smart meter data?} \textit{(Multiple answers possible)}\\[0.5ex]
	\begin{tabular}{@{}ll@{}}
		\cbox Billing purposes      & \cbox Observability \\
		\cbox Flexibility services  & \cbox Theft detection \\
	\end{tabular}\\
	\cbox Machine learning / AI \textit{(specify method and purpose:)}\\
	\hspace*{1.2em}\answerline[0.96\linewidth]\\
	\cbox Other \textit{(specify:)}\\ 
    \hspace*{1.2em}\answerline[0.96\linewidth]\\
\end{enumerate}

\section*{Part III: Stochastic distribution grid exchangers and their impact on the LV networks}
\textit{\textcolor{gray}{The final questions relate to the design of low-voltage distribution networks and how renewable energy sources, electric vehicles and/or heat pumps may affect the latter.}}

\begin{enumerate}[resume*=survey]
	\item \textbf{Indicate the anticipated or achieved completion that your service area has undergone to date, regarding the:} \textit{(Only one response per row)}\\[0.5ex]
	{\footnotesize\setlength{\tabcolsep}{3pt}%
	\begin{tabularx}{\linewidth}{@{}>{\raggedright\arraybackslash}Xccccc@{}}
		\toprule
		                                                    & \textbf{0--20\%} & \textbf{21--40\%} & \textbf{41--60\%} & \textbf{61--80\%} & \textbf{81--100\%} \\
		\midrule
		Smart meter installation                        & \cbox & \cbox & \cbox & \cbox & \cbox \\
		\rowcolor{gray!10}Penetration rate of solar photovoltaic systems & \cbox & \cbox & \cbox & \cbox & \cbox \\
		Penetration rate of wind production             & \cbox & \cbox & \cbox & \cbox & \cbox \\
		\rowcolor{gray!10}Penetration rate of electric vehicles & \cbox & \cbox & \cbox & \cbox & \cbox \\
		Penetration rate of heat pumps                  & \cbox & \cbox & \cbox & \cbox & \cbox \\
		\bottomrule
	\end{tabularx}\\[0.5ex]
	\textsuperscript{*}\,\textit{For smart meters, PV, EVs and heat pumps: percentage in terms of no.\ of grid customers / endpoints.}\\
	\textsuperscript{**}\,\textit{Since wind is most likely connected at MV: percentage in terms of the anticipated max.\ adaptation rate.}}
    \newpage

	\item \textbf{Which kind of grid disturbances do you encounter (cf.\ EN\,50160)?} \textit{(Only one response per row)}\\[0.5ex]
	{\footnotesize\setlength{\tabcolsep}{3pt}%
	\begin{tabularx}{\linewidth}{@{}>{\raggedright\arraybackslash}Xccccc@{}}
		\toprule
		                                & \textbf{\shortstack{Not\\monitored}} & \textbf{Never} & \textbf{Rarely} & \textbf{\shortstack{Occasion-\\ally}} & \textbf{\shortstack{Fre-\\quently}} \\
		\midrule
		Transformer overloading         & \cbox & \cbox & \cbox & \cbox & \cbox \\
		\rowcolor{gray!10}Current congestion & \cbox & \cbox & \cbox & \cbox & \cbox \\
		Overvoltages                    & \cbox & \cbox & \cbox & \cbox & \cbox \\
		\rowcolor{gray!10}Undervoltages & \cbox & \cbox & \cbox & \cbox & \cbox \\
		Voltage unbalance               & \cbox & \cbox & \cbox & \cbox & \cbox \\
		\rowcolor{gray!10}Other \textit{(specify, e.g. harmoncis:)}: \answerline[\linewidth] & \cbox & \cbox & \cbox & \cbox & \cbox \\
		Other 2: \answerline[\linewidth] & \cbox & \cbox & \cbox & \cbox & \cbox \\
		\bottomrule
	\end{tabularx}}

	\item \textbf{What is the approximate ratio between the mono-phased and three-phased (low-voltage) connection point at the end users?}\\[0.5ex]
	Percentage single-phase consumers: \answerline[0.1\linewidth]\,\% \textit{(enter a value between $0$ and $100$\,\%)}

	\item \textbf{Which phase convention for the connectivity at LV end-user side is implemented (if any)? This is important for the phase unbalance.}\\
	{\small\textit{(For instance a rule based on house no., e.g.\ house number 23: 23/3 = 8 with residual value $-1$, which attributes it to phase A.)}}\\[0.5ex]
	\cbox ABC-ABC-ABC-\ldots \quad \cbox ABC-CBA-ABC-\ldots \quad \cbox None of the above\\
	\cbox Rule based, please specify: \answerline[0.58\linewidth]

	\item \textbf{What is the typical method applied during the design of the distribution grids regarding the coincidence factor, e.g.\ Rusck method, Velander's formula, \ldots?}\\[0.5ex]
	\answerline[\linewidth]

	\item \textbf{During the design phase, what precautions/margins do you consider for the integration of RES, EVs or heat pumps? (i.e.\ do these technologies affect the design rules, e.g.\ simultaneity.)}\\[0.5ex]
	\answerline[\linewidth]

	\item \textbf{Do you have any comments, remarks or suggestions?}\\[0.5ex]
	\answerline[\linewidth]
\end{enumerate}

%% file: Chapters/appendix_A.tex
\chapter{Backward--Forward Sweep Power Flow}\label{app:A_BFS}

The quasi-static time-series power flow across the feeder of \autoref{chap:chapter_4} is solved by a backward-forward sweep (BFS) method, well-suited to radial distribution networks. Each time step $t\in \mathcal{T} = \{1,\ldots,T\}$ is treated as an independent steady-state snapshot; the BFS iterates within each snapshot until the maximum nodal voltage correction falls below a prescribed tolerance $\varepsilon$ equal to $10^{-4}$\,V. Therefore, the studied feeder is being modelled as a radial chain of $N_k$ load nodes ($k = \{1,\ldots,N_k\}$, $\forall k\in \mathcal{N}$) connected to the source node $k=0$ via lines $\{l_k\}_{k=1}^{N_k}\, \forall l_k \in \mathcal{L}$, each characterised by its $4{\times}4$ series impedance matrix $\mathbf{Z}^s_{l_k}$. The net complex power injected at node $k$ for timestep $t$ yields,
\begin{equation}
    S_{{k_i},t} = P_{{k_i},t}^{\mathrm{PV}} - P_{{k_i},t} \qquad \forall k \in \mathcal{N}^k, i \in \phi \setminus \{n\}
    \label{eq:Sinj}
\end{equation}
where $P_{{k_i},t}^{\mathrm{PV}}$ and $P_{{k_i},t}$ denote respectively the PV yield and residential load demand of end-user $k$ at time step $t$. Since all dwellings are single-phase connected, only the phase $i \mapsto\, \phi_{k_i} \forall i \in \{a, b, c\}, \forall k \in \mathcal{N}^k$, assigned randomly at initialisation, carries a non-zero injection at each node $k$. The full BFS algorithm is defined in \autoref{alg:BFS}.

\begin{algorithm}[H]
\caption{Three-phase four-wire Backward-Forward Sweep}\label{alg:BFS}
\begin{algorithmic}[1]

\Statex \textbf{Inputs:} $\{\mathbf{Z}^s_{l_k}\}_{k=1}^{N_k}$,\; $\mathbf{U}^\mathrm{ref}$,\; $\{S_{{k_i},t}\}$,\; $\varepsilon$

\State \textbf{Initialisation:}\quad $U_{k_i} \leftarrow U^\mathrm{ref}\!\angle 0°$\; $\forall k = 1,\ldots,N_k$;\quad $\Delta U \leftarrow \infty$

\While{$\Delta U > \varepsilon$}

\State \textbf{Current injection} $(k = N_k,\ldots,1)$:
\[
    I_{k_i} = \left(\frac{S_{{k_i},t}}{\overline{U}_{k_i}}\right)^{\!*}, \quad i \in \phi \setminus \{n\}
\]

\State \textbf{Backward sweep} $(k = N_k,\ldots,1)$,\; $\mathbf{I}_{l_{k}} = \mathbf{0}$:
\[
    I_{l_{k_i}} = I_{k_i} + I_{l_{{k+1}_i}},\qquad
    I_{l_{k_n}} = -\!\sum_{i\,\in\,\phi\setminus\{n\}} I_{l_{k_i}}
\]

\State \textbf{Forward sweep} $(k = 1,\ldots,N_k)$,\; $\mathbf{U}_0 = \mathbf{U}^\mathrm{ref}$:
\[
    \mathbf{U}_k = \mathbf{U}_{k-1} - \mathbf{Z}^s_{l_k}\,\mathbf{I}_{l_k}
\]
\[
    U_{k_i} \leftarrow U_{k_i} - U_{k_n}, \quad i \in \phi \setminus \{n\}
\]

\State \textbf{Error calculation:}\quad
$\Delta U = \displaystyle\max_{k,\,i}\left|U_{{k_i},\mathrm{t}} - U_{{k_i},\mathrm{t-1}}\right|$

\EndWhile
\end{algorithmic}
\end{algorithm}

%% file: Chapters/appendix_B.tex
\chapter{Monte Carlo hosting capacity results}\label{app:B_MCsimu}

\begin{table*}[htbp]
	\begin{threeparttable}
		\captionsetup{list=no}
		\caption{Overview of the resulting violations for $\langle\epsilon^{\mathrm{PV}}\rangle$, with $M=500$.}
        \footnotesize%
		\begin{tabular*}{\linewidth}{@{}p{0.3\linewidth}p{0.27\linewidth}p{0.09\linewidth}p{0.09\linewidth}p{0.09\linewidth}@{}}
			\toprule
            \textbf{Case} & \textbf{Runtime $(\ttimes\!10^{3}\,s)$} & \textbf{$v^{+}$} & \textbf{$l^{OL}$} & \textbf{$T^{OL}$} \\
			\midrule
            Ntwk. Fluv. Ckt-1.                      & 0.362     & 6         & 0         & 76 \\
            \rowcolor{gray!10}Ntwk. Fluv. Ckt-2.    & 0.467     & 197       & 0         & 183 \\
            Ntwk. ENWL 1.                           & 2.995     & 61865     & 202       & 0 \\
            \rowcolor{gray!10}Ntwk. UKPN.           & 0.142     & 3888      & 0         & 0 \\
            Ntwk. IEEE EULV.                        & 0.771     & 7539      & 104       & 0 \\
			\bottomrule
		\end{tabular*}
        \end{threeparttable}
\end{table*}

\begin{table*}[htbp]
	\begin{threeparttable}
		\captionsetup{list=no}
		\caption{Overview of the resulting violations for $\langle\epsilon^{\mathrm{EV}}\rangle$, with $M=500$.}
        \footnotesize%
		\begin{tabular*}{\linewidth}{@{}p{0.3\linewidth}p{0.27\linewidth}p{0.09\linewidth}p{0.09\linewidth}p{0.09\linewidth}@{}}
			\toprule
            \textbf{Case} & \textbf{Runtime $(\ttimes\!10^{3}\,s)$} & \textbf{$v^{-}$} & \textbf{$l^{OL}$} & \textbf{$T^{OL}$} \\
			\midrule
            Ntwk. Fluv. Ckt-1.                      & 0.426     & 2883      & 0         & 0 \\
            \rowcolor{gray!10}Ntwk. Fluv. Ckt-2.    & 0.486     & 6332      & 0         & 39 \\
            Ntwk. ENWL 1.                           & 4.481     & 54094     & 666       & 0 \\
            \rowcolor{gray!10}Ntwk. UKPN.           & 0.168     & 733       & 1         & 0 \\
            Ntwk. IEEE EULV.                        & 1.083     & 3883      & 286       & 0 \\
			\bottomrule
		\end{tabular*}
        \end{threeparttable}
\end{table*}

\begin{figure*}[htbp]
    \centering
    \begin{subfigure}[t]{\textwidth}
        \centering
        \includegraphics[width=0.6\linewidth]{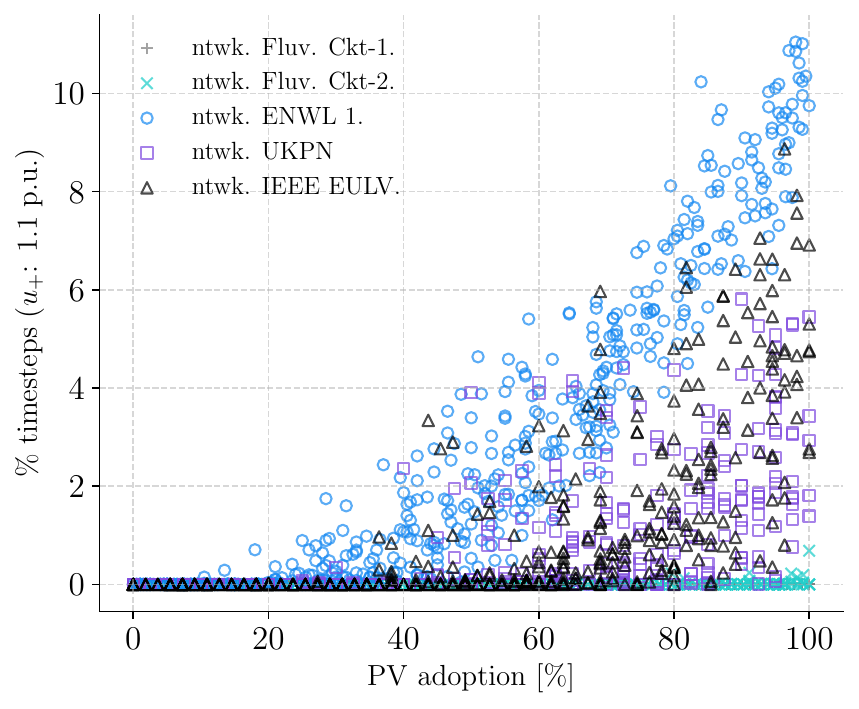}
        \caption{Voltage violation assessment (for $u_{+}\triangleq 1.10$\,p.u.).}
    \end{subfigure}
    ~
    \begin{subfigure}[t]{\textwidth}
        \centering
        \includegraphics[width=0.6\linewidth]{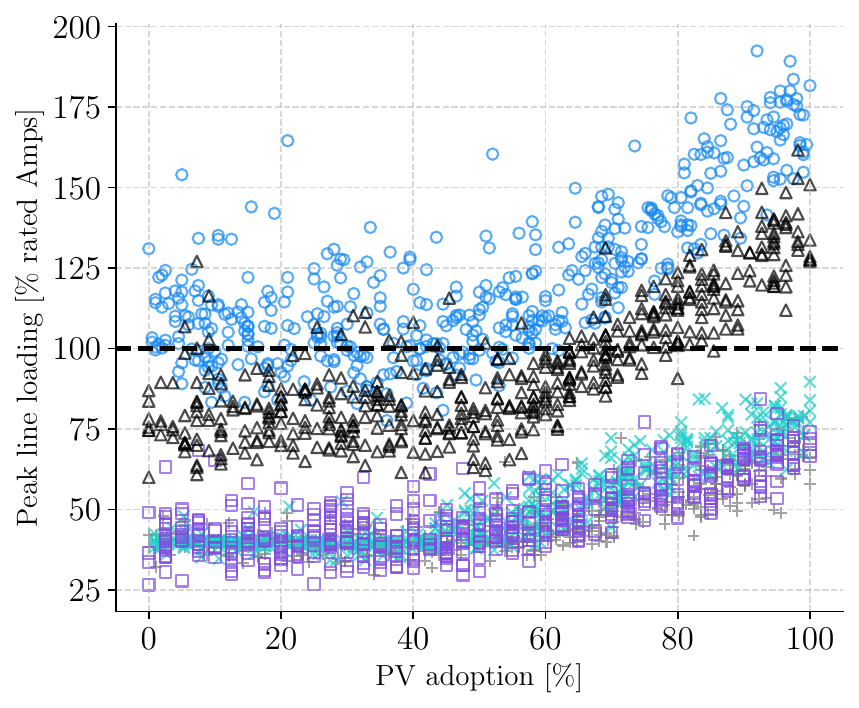}
        \caption{Thermal violation assessment: line overloading.}
    \end{subfigure}
    ~
    \begin{subfigure}[t]{\textwidth}
        \centering
        \includegraphics[width=0.6\linewidth]{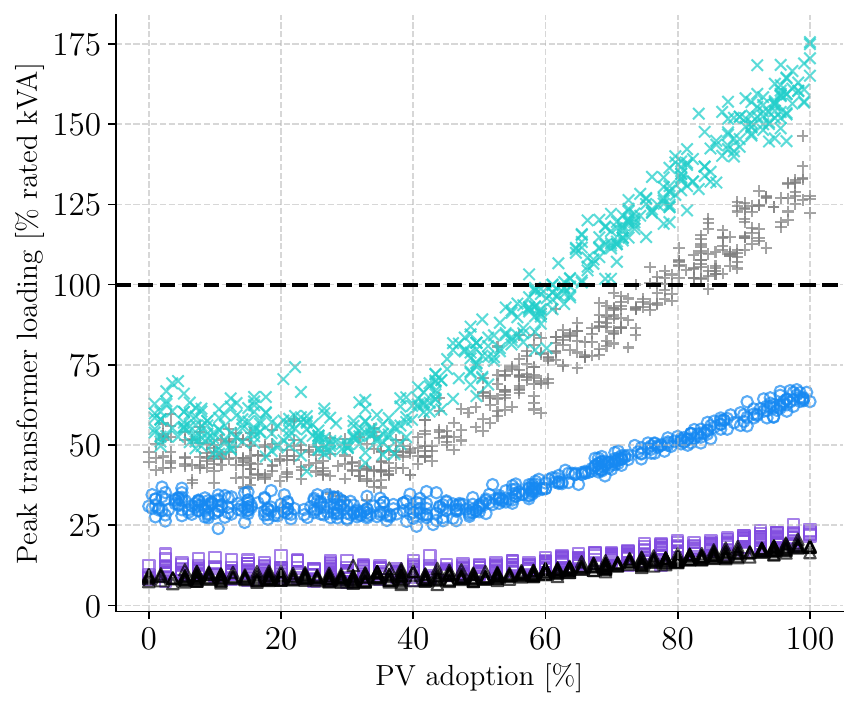}
        \caption{Thermal violation assessment: transformer overloading.}
    \end{subfigure}
    \captionsetup{list=no}
    \caption{PV hosting capacity evaluation: $\{s^{[m]}\}_{m=1}^{M}$, with $M\!=\!500$}
\end{figure*}

\begin{figure*}[htbp]
    \centering
    \begin{subfigure}[t]{\textwidth}
        \centering
        \includegraphics[width=0.6\linewidth]{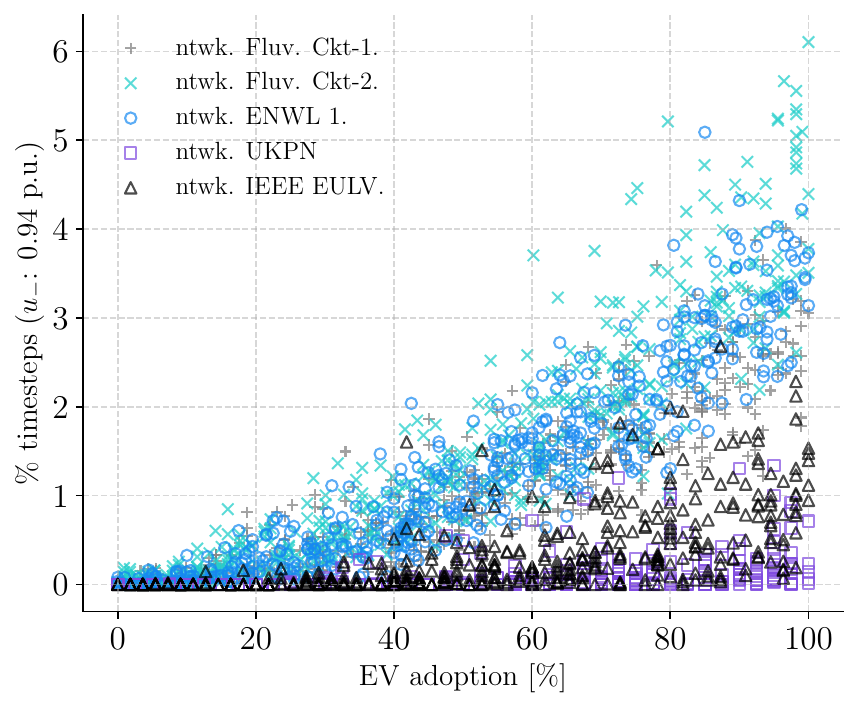}
        \caption{Voltage violation assessment (for $u_{-}\triangleq 0.94$\,p.u.).}
    \end{subfigure}
    ~
    \begin{subfigure}[t]{\textwidth}
        \centering
        \includegraphics[width=0.6\linewidth]{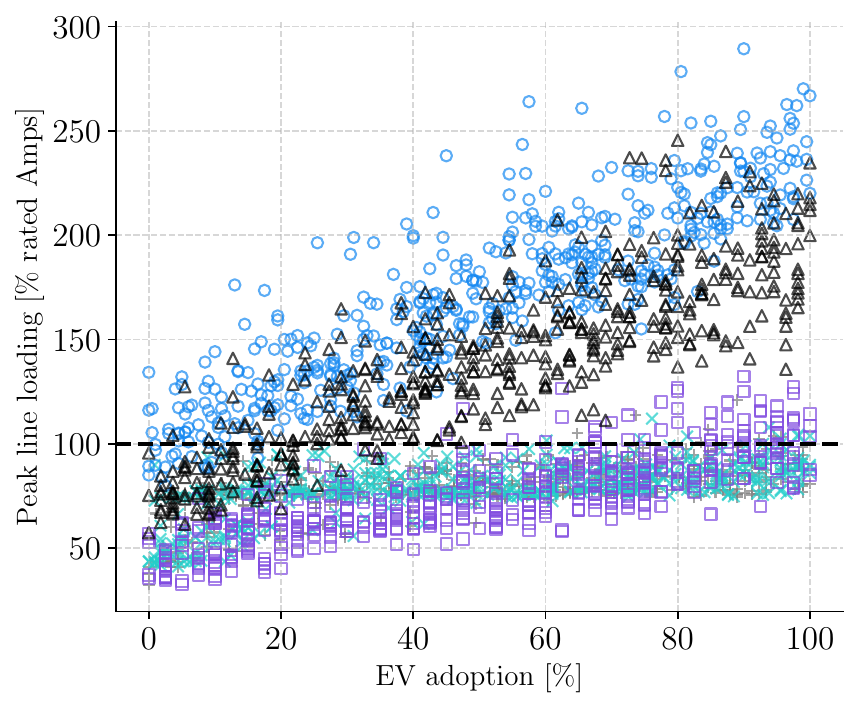}
        \caption{Thermal violation assessment: line overloading.}
    \end{subfigure}
    ~
    \begin{subfigure}[t]{\textwidth}
        \centering
        \includegraphics[width=0.6\linewidth]{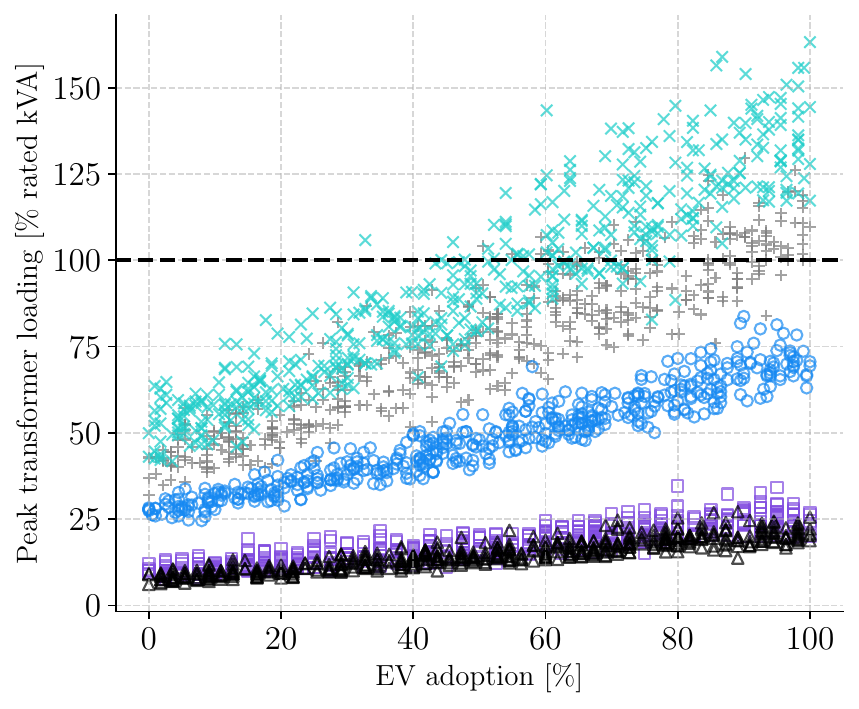}
        \caption{Thermal violation assessment: transformer overloading.}
    \end{subfigure}
    \captionsetup{list=no}
    \caption{EV hosting capacity evaluation: $\{s^{[m]}\}_{m=1}^{M}$, with $M\!=\!500$}
\end{figure*}

%% file: listpapers.tex
\chapter{List of Publications}

\vspace{-10mm}
\setlength{\epigraphrule}{0pt}
\setlength{\epigraphwidth}{0.75\textwidth}
\epigraph{\flushright\textit{Status on the 15th of November, 2026}}

\vspace{-10mm}

\section*{Articles in international journals}

\begin{itemize}

    \item \textbf{R. Cleenwerck}, R. Claeys, T. Coosemans, J. Desmet, ``Distribution networks in transition: A European survey on challenges and opportunities'', \textit{Renewable and Sustainable Energy Reviews}, Vol. 234, 116885, 2026, doi: 10.1016/j.rser.2026.116885

    \item \textbf{R. Cleenwerck}, H. Azaioud, M. Vafaeipour, T. Coosemans, J. Desmet, ``Impact assessment of electric vehicle charging in an AC and DC microgrid: A comparative study'', \textit{Energies}, Vol. 16, No. 7, p. 3205, 2023, doi: 10.3390/en16073205
    
    \item \textbf{R. Cleenwerck}, H. Azaioud, R. Claeys, T. Coosemans, J. Knockaert, J. Desmet, ``An approach to the impedance modelling of low-voltage cables in digital twins'', \textit{Electric Power Systems Research}, Vol. 210, 108075, 2022, doi: 10.1016/j.epsr.2022.108075

    \item R. Claeys, \textbf{R. Cleenwerck}, J. Knockaert, J. Desmet, ``Capturing multiscale temporal dynamics in synthetic residential load profiles through Generative Adversarial Networks (GANs)'', \textit{Applied Energy}, Vol. 360, 122831, 2024, doi: 10.1016/j.apenergy.2024.122831

    \item R. Claeys, \textbf{R. Cleenwerck}, J. Knockaert, J. Desmet, ``Stochastic generation of residential load profiles with realistic variability based on wavelet-decomposed smart meter data'', \textit{Applied Energy}, Vol. 350, 121750, 2023, doi: 10.1016/j.apenergy.2023.121750

    \item R. Claeys, \textbf{R. Cleenwerck}, J. Knockaert, J. Desmet, ``A novel feature set for low-voltage consumers, based on the temporal dependence of consumption and peak demands'', \textit{Energies}, Vol. 14, No. 1, p. 139, 2021, doi: 10.3390/en14010139

\end{itemize}

\section*{Peer reviewed conference proceedings}

\begin{itemize}

    \item \textbf{R. Cleenwerck}, M. Caton, P. Lang, J. Lynch, P. Crossley, J. Desmet, M. Ade-Hall, ``Dynamic Phase Balancing for Voltage Quality Improvement in LV Networks: Field Trial Results'', \textit{CIRED 2026 Brussels Workshop (CIRED 2026),} Brussels, Belgium, 9--10 Jun 2026, pp. 1--5, doi: 10.1049/icp.2026.3679

    \item \textbf{R. Cleenwerck}, J. Ruddick, G. Van Kriekinge, S. Naghdizadegan Jahromi, M.A. Putratama, T. Coosemans, J. Desmet, ``ECOFLEX Project: Leveraging Flexibility From Low-Voltage Assets'', \textit{28th International Conference on Electricity Distribution (CIRED 2025),} Geneve, Switzeland, 16--19 Jun 2025, pp. 1--5, doi: 10.1049/icp.2025.1812

    \item \textbf{R. Cleenwerck}, W. Parys, M.A. Putratama, J. Desmet, T. Coosemans, ``Smart Meter-Based Re-Phasing for Voltage Imbalance Enhancement Through Topology Reconstruction'', \textit{IEEE PES Innovative Smart Grid Technologies Europe (ISGT-EUROPE 2023),} Grenoble, France, 23--26 Oct 2023, pp. 1--5, doi: 10.1109/ISGTEUROPE56780.2023.10407679

    \item \textbf{R. Cleenwerck}, W. Parys, J. Desmet, T. Coosemans, ``Voltage congestion monitoring through machine learning'', \textit{27th International Conference on Electricity Distribution (CIRED 2023),} Rome, Italy, 12--15 Jun 2023, pp. 1--5, doi: 10.1049/icp.2023.0576

    \item \textbf{R. Cleenwerck}, H. Azaioud, M. Messagie, J. Knockaert, T. Coosemans, J. Desmet, ``Enabling EV charging by introducing LVDC backbones in low-voltage distribution networks'', \textit{35th Electric Vehicle Symposium (EVS35),} Oslo, Norway, 11--15 Jun 2022, pp. 1--11.

    \item R. Claeys, \textbf{R. Cleenwerck}, K. Jalilpoor, J. Desmet, ``Getting the Timing Right: Integrating Occupancy Detection in EV Hosting Capacity Studies'', \textit{CIRED 2026 Brussels Workshop (CIRED 2026),} Brussels, Belgium, 9--10 Jun 2026, pp. 1--5.

    \item O. Van den bergh, \textbf{R. Cleenwerck}, C. De Cauwer, L. Vanhaverbeke, ``A Spatio-Temporal Framework for Assessing the V2G Potential of SAEVs: Trade-Off Between Energy and Mobility'', \textit{IEEE International Conference on Intelligent Transportation Systems (ITSC 2025),} Gold Coast, Australia, 18--21 Nov 2025, pp. 1--6, doi: 10.1109/ITSC60802.2025.11423724
    
    \item K. Jalilpoor, M. Asadi, \textbf{R. Cleenwerck}, J. Desmet, ``Dynamic Curtailment Strategies for Optimizing PV Hosting Capacity in Unbalanced Distribution Networks'', \textit{28th International Conference on Electricity Distribution (CIRED 2025),} Geneve, Switzerland, 16--19 Jun 2025, pp. 1--5, doi: 10.1049/icp.2025.2306

    \item M.A. Putratama, \textbf{R. Cleenwerck}, J. Desmet, M. Messagie, T. Coosemans, ``Flexibility Valorization in Energy Communities: Grid Constraints Impact and Mitigation'', \textit{IEEE PES Innovative Smart Grid Technologies Europe (ISGT-EUROPE 2023),} Grenoble, France, 23--26 Oct 2023, pp. 1--5, doi: 10.1109/ISGTEUROPE56780.2023.10408497

    \item R. Claeys, \textbf{R. Cleenwerck}, J. Knockaert, J. Desmet, ``Volumetric or capacity-based grid tariffs: a case study for residential consumers in Flanders'', \textit{27th International Conference on Electricity Distribution (CIRED 2023),} Rome, Italy, 12--15 Jun 2023, pp. 1--5, doi: 10.1049/icp.2023.0761

    \item H. Azaioud, \textbf{R. Cleenwerck}, J. Knockaert, L. Vandevelde, J. Desmet ``Reducing the residential PV-BESS size by means of an LVDC backbone: Impact on voltage unbalance and energy efficiency'', \textit{Conference on Sustainable Energy Supply and Energy Storage Systems (NEIS),} Hamburg, Germany, 13--14 Sep 2021, pp. 1--6.

\end{itemize}

\section*{Project contributions}

\begin{itemize}

    \item \textbf{R. Cleenwerck}, \textit{Deliverable 7.3: Replicability and feasibility of the massive roll-out of ECOFLEX solutions}, ECOsystem to leverage local FLEXibility from multi-energy and e-mobility assets for grid balancing and securing energy supply (ECOFLEX \textendash\ ETF project), 2025.

    \item \textbf{R. Cleenwerck}, \textit{Deliverable 5.3: Power quality and local network model}, ECOsystem to leverage local FLEXibility from multi-energy and e-mobility assets for grid balancing and securing energy supply (ECOFLEX \textendash\ ETF project), 2025.

    \item \textbf{R. Cleenwerck}, \textit{Deliverable 4.3: Digital twin model of public distribution network predicting maximum hosting capacity}, ECOsystem to leverage local FLEXibility from multi-energy and e-mobility assets for grid balancing and securing energy supply (ECOFLEX \textendash\ ETF project), 2024.
    
    \item W. Parys, \textbf{R. Cleenwerck}, T. Choné, L. Richaud, M. Garella and I. Katidioti, \textit{Deliverable 7.5: Belgian and Danish pilot description and results}, Big Data for OPen innovation Energy Marketplace (BD4OPEM \textendash\ H2020 project), 2023.
    
    \item S. Barja-Martinez, M. Jené, A. Saldaña, L. Cànaves, \textbf{R. Cleenwerck}, T. Choné and I. Katidioti, \textit{Deliverable 7.2: Spanish pilot description and results}, Big Data for OPen innovation Energy Marketplace (BD4OPEM \textendash\ H2020 project), 2023.
    
    \item S. Barja-Martinez, M. Jené, D. Sodin, A. Čampa, M. Hudomalj, \textbf{R. Cleenwerck}, L. Richaud and T. Choné, \textit{Deliverable 4.3: Grid monitoring and supervision}, Big Data for OPen innovation Energy Marketplace (BD4OPEM \textendash\ H2020 project), 2022.
    
\end{itemize}